\documentclass[11pt,a4paper]{article}
\usepackage{jheppub}
\usepackage{array}
\usepackage{amsmath,amsthm,amssymb}
\usepackage{comment}
\usepackage[dvipsnames,svgnames,x11names]{xcolor}
\usepackage[mathscr]{eucal}
\usepackage[normalem]{ulem}
\usepackage{tikz}
\usetikzlibrary{positioning,arrows.meta,calc}
\usepackage{tcolorbox}
\tcbuselibrary{breakable}
\definecolor{gethInk}{HTML}{243447}
\definecolor{gethBlue}{HTML}{247E9B}
\definecolor{gethRose}{HTML}{A75267}
\definecolor{gethGold}{HTML}{B47C22}
\definecolor{gethMuted}{HTML}{617E87}
\usepackage{pgfplots}
\pgfplotsset{compat=1.18}

\usepackage{tikz-cd}
\usepackage{braket}
\usepackage[normalem]{ulem} 
\usepackage{enumitem}
\usepackage{bm}

\usepackage{mathtools}
\usepackage{microtype}
\usepackage{booktabs}
\usepackage{graphicx}

\usepackage{listings}

\makeatletter
\newcommand{\fixed@sra}{$\vrule height 2\fontdimen22\textfont2 width 0pt\shortrightarrow$}
\newcommand{\shortarrow}[1]{%
  \mathrel{\text{\rotatebox[origin=c]{\numexpr#1*45}{\fixed@sra}}}
}
\makeatother
\usepackage[utf8]{inputenc}
\usepackage[T1]{fontenc}
\DeclareMathAlphabet{\mathbbold}{U}{bbold}{m}{n}
\usepackage{hyperref}
\hypersetup{
    colorlinks=true,                 
    linkcolor=blue,
    linktoc=all,                     
    citecolor=blue,                 
    filecolor=blue,                  
    urlcolor=blue                 
}
\usepackage{url}
\usepackage{cleveref}
\theoremstyle{plain}
\newtheorem{theorem}{Theorem}
\numberwithin{theorem}{section}
\newtheorem{proposition}[theorem]{Proposition}
\theoremstyle{definition}

\newtheorem{lemma}[theorem]{Lemma}

\newtheorem{corollary}[theorem]{Corollary}
\newtheorem*{theorem*}{Theorem}
\newtheorem{conjecture}[theorem]{Conjecture}

\DeclareRobustCommand{\revold}[1]{}

\title{How Black Holes Hide Information: \\Geometrized Eigenstate Thermalization}
\author[1]{Avik Chakraborty,}
\emailAdd{avik.phys88@gmail.com}
\affiliation[1]{Instituto de F\'{\i}sica, Pontificia Universidad Cat\'{o}lica de Valpara\'{\i}so, Avenida Universidad 330, Valpara\'{\i}so, Chile}
\author[2]{Tanay Kibe,}
\emailAdd{tanay.kibe@ib.edu.ar }
\affiliation[2]{Instituto Balseiro, Centro 
At{\'o}mico Bariloche, S.C. de Bariloche, 8400, 
R{\'i}o Negro, Argentina}
\author[1]{Ayan Mukhopadhyay,}
\emailAdd{ayan.mukhopadhyay@pucv.cl}
\author[1,3]{and Nicolas Pinochet}
\emailAdd{nicolas.pinochet.v@gmail.com}
\affiliation[3]{Departamento de F\'{\i}sica, Universidad T\'{e}cnica Federico Santa Mar\'{\i}a,
Casilla 110-V, Valpara\'{\i}so, Chile}

\begin{document}

\abstract{Black-hole formation in AdS is the thermalization of a closed quantum system. Eigenstate thermalization (ETH) explains why microstates look thermal, but it is blind to space. It does not say which regions forget the microstate, or how this relates
to recovery. 
For a holographic CFT on a circle, we propose geometrized ETH (G-ETH). On unions of intervals with bounded information about a microcanonical shell, energy eigenstates look thermal and their coherences vanish up to exponentially small errors. These G-ETH domains are regions whose complements admit an HRT surface containing the horizon. Geometry says where information hides, and G-ETH says how.
Together they reveal two threshold lengths. At leading order, an interval cannot tell energy eigenstates apart up to half the circle, but hides their superpositions only up to a shorter length set by the shell's charges. In between, diagonal ETH holds but off-diagonal ETH is too weak, so exponentially small coherences collectively carry extensive information.
Heredity of G-ETH  domains also predicts new gravitational theorems, which we prove. The entanglement wedges of all correctable erasures, even disconnected ones, lie in a single bulk region, the corona.  As erasures shrink, the complement's wedge stays connected, and the longest erased interval, the second longest and so on obey a hierarchy of tighter bounds. We find the largest erasure for any fixed number of intervals. Under G-ETH, a purification common to the whole shell implies that the codespace of the region between corona and black-hole interior splits into two factors, one purifying the corona and the other the interior. The hierarchy also caps how many regions of a given size can be probed jointly without revealing the microstate. Arbitrary superpositions are faithfully recoverable only from complements of G-ETH domains.}

\maketitle

\section{Introduction}
\label{sec:introduction}

When an isolated quantum system thermalizes, the information
about its initial conditions is not lost. It instead becomes hidden
from physical measurements. Black holes realize this phenomenon
in its most extreme form. In classical gravity, collapse erases every
feature of the infalling matter except for a few conserved charges.
Hawking showed that, once quantum fields are included, a black hole
emits thermal radiation whose spectrum does not depend on how
the black hole formed. Its complete evaporation would thus turn a
pure state into a mixed state, in conflict with unitarity
\cite{Hawking1975,Hawking1976Information}. This is the
black-hole information paradox. Holography settles the question in
principle. In anti-de Sitter (AdS) space, gravitational collapse \emph{is} the
thermalization of a closed quantum system. The dual conformal field
theory evolves unitarily from a pure state
\cite{MaldacenaAdSCFT,WittenAdSCFT,BhattacharyyaMinwalla2009,
BalasubramanianEtAl2011}, and nothing is lost. Holography also gives a
microscopic interpretation \cite{StromingerVafa1996,Strominger1998Entropy,Witten1998Thermal} of the Bekenstein--Hawking entropy,
which is geometrically given by one quarter of the horizon area
in Planck units \cite{BekensteinEntropy}. \textit{The
question is therefore not whether the information survives, but how it
is hidden, how a pure state can look exactly like a featureless black
hole, and how the geometry of that black hole decides what can and
cannot be learned about it.}\footnote{That almost every pure state in an energy window looks
thermal to a small subsystem is the content of canonical typicality
\cite{GoldsteinLebowitzTumulkaZanghi2006,PopescuShortWinter2006}; for
black-hole microstates, see~\cite{BalasubramanianDeBoerJejjalaSimon2005}.} Progress on holographic bulk reconstruction
in terms of quantum error correction
\cite{AlmheiriDongHarlow,PastawskiYoshidaHarlowPreskill,JLMS,
DongHarlowWall,HarlowQEC,KibeMandayamMukhopadhyayReview} and the
holographic derivation of the Page curve
\cite{PageInformation1993,HaydenPreskill2007,Penington2019,
AlmheiriEngelhardtMarolfMaxfield2019,AlmheiriMahajanMaldacenaZhao2020}
have revealed how much semiclassical geometry can tell us about
this encoding. In this paper, we investigate which microscopic principle
organizes the hiding of information.

The natural candidate is the eigenstate thermalization hypothesis
(ETH), proposed precisely to explain how closed quantum systems
thermalize \cite{Deutsch,Srednicki,Srednicki1999,RigolDunjkoOlshanii,
DAlessioEtAl}. According to ETH, individual energy eigenstates
already reproduce the equilibrium values of simple observables in a chaotic theory. The
diagonal matrix elements of the observables are smooth functions of the energy, with
fluctuations between neighboring eigenstates that are exponentially
small in the entropy. Thermal behavior therefore does not require a
thermal mixture, and nothing has to be forgotten. Subsystem ETH, due to
Dymarsky, Lashkari and Liu, extends the statement from selected
observables to entire reduced density matrices and transition matrices,
compared in trace distance, and so to every bounded observable of a
subsystem
\cite{DymarskyLashkariLiu,LashkariDymarskyLiuUniversality,
LashkariDymarskyLiuCFT}. ETH-type typicality has long been invoked to
explain why black-hole microstates look thermal
\cite{PapadodimasRaju2014,BaoOoguriMicrostates}, and eigenstates
satisfying ETH are known to form approximate error-correcting codes
\cite{BaoCheng,BrandaoEtAl}. Yet in all these forms ETH is blind to
space. It tells us what a given subsystem can learn. It does not tell
us which regions forget the microstate, which collections of regions
forget it together, how forgetting in one region is tied to recovery
from its complement, or why an emergent geometry in one higher dimension should organize any of this.
Without these answers, ETH cannot account for the geometric
architecture through which a black hole hides its microstates.

A first clue comes from \cite{Gannouji:2025nmh}, where the information
hiding of typical states was shown to have a precise holographic
signature, namely, the saturation of the Araki--Lieb (AL) inequality \cite{ArakiLieb}. For a boundary interval
shorter than a scale $L_{\rm UV}$, the entropy of its complement
exceeds its own entropy by exactly the black-hole entropy at leading
order, as on the entropy plateau of \cite{HubenyEtAl} in holographic two-dimensional conformal field theories. Such an interval
is erasable at leading order. The entanglement wedges of these intervals
sweep out a bulk region, the \emph{corona} (see Fig.~\ref{fig:intro-common-geometry}). Between its inner envelope
and the horizon lies the \emph{buffer}, whose codespace
factorizes into one factor purifying the corona and another purifying
the interior. That work found two more ingredients. Two equal,
diametrically opposite intervals can be erased together, with no mutual
information between them at leading order, only if neither exceeds
a second scale, the quantum-correlation length $L_{\rm QC}<L_{\rm UV}$.
Furthermore, a bottleneck argument estimated the ETH errors on erasable
intervals. The off-diagonal kernels, which carry the coherences between
microstates, should be suppressed as $e^{-S_{\mathcal W}/2}$ (where $S_{\mathcal W}$ is the entropy of the
microcanonical shell of microstates, equal to the black-hole entropy at
leading order) as in
ordinary ETH. The diagonal ones, which distinguish the microstates,
should be suppressed only as $e^{-S_<}$, where $S_<$ is the smaller of
the two chiral entropies, because correlations involving both chiral
sectors are limited by the smaller one. However, the general problem of multiple erasures was left open. The question remained whether a
single microscopic principle could explain how disconnected regions
hide information together and how that information can be recovered
from the remaining boundary.

In this paper, we propose \emph{geometrized ETH} (G-ETH)\footnote{Not to be confused
with the generalized ETH (GETH) of integrable systems
\cite{CassidyClarkRigol2011,Pozsgay2014GETH}.} to answer
this question. We formulate G-ETH algebraically, without reference to
the bulk. Its domains consist of unions of intervals that carry only
bounded information about the microcanonical shell. On these domains,
G-ETH requires that energy eigenstates look thermal and that the
coherences between them vanish, up to exponentially small errors
in the root-mean-square sense (see Sec.~\ref{sec:intro-geth}).
Holography then locates these domains as the unions of intervals
whose complements admit a Hubeny--Rangamani--Takayanagi (HRT) surface
containing the horizon. The black hole geometry tells us where
information is hidden, while G-ETH tells us how it is hidden.
Operationally, arbitrary superpositions of states in the microcanonical
shell can be faithfully recovered only from the complements of G-ETH domains.

A single interval already shows why both of these principles, where to hide and how to hide, are needed. 
Let $G$ be an interval of length $g$ on a circle of circumference
$C$ and let $A$ be its complement. The Holevo information alone
would have led us to half the circle. It bounds what measurements
on $G$ can reveal about \emph{which} energy eigenstate is present
and vanishes at leading order for $g\le C/2$
\cite{BaoOoguriMicrostates,GuoLinZhangHolevo}. To recover an arbitrary
superposition from the complement, we must also hide the coherences
between eigenstates. This is where the off-diagonal part of G-ETH
enters. Between $L_{\rm UV}$ and half the circle, these coherences
can be individually exponentially small and yet collectively carry
information of order $c$, the central charge. Thus, once $g$ exceeds
$L_{\rm UV}$, where the Araki--Lieb plateau ends, $A$ can no longer
faithfully recover the shell
(Sec.~\ref{sec:plateau-one-interval}).\footnote{In the
language of \cite{HaydenPeningtonAlphaBits}, let $\iota(G)$ denote
the Araki--Lieb deficit of Eq.~\eqref{eq:intro-information-deficit}.
For $g\le C/2$, the complement $A$ encodes the $\alpha$-bits of
the black hole with $\alpha=1-\iota(G)/S_{\mathcal W}$, and it
can decode every subspace of the shell with entropy below
$\alpha S_{\mathcal W}$. Small code subspaces therefore remain
protected up to half the circle, while the shell itself requires
$\alpha=1$ at leading order, that is, $g\le L_{\rm UV}$.}
When $G$ covers half the circle, no decoder acting on $A$ reaches
entanglement fidelity above one half in the large-entropy limit. For a BTZ black hole, $L_{\rm UV}$
is a thermal length, a vanishing fraction of the circle at high
temperature. Consequently, it is far easier for a black hole to hide which energy eigenstate
is present than to hide a generic quantum state in the microcanonical shell.

If hiding the identity of the eigenstate sufficed for
recovery, we would run into a contradiction with the holographic
formula for entanglement entropy. Faithful recovery of arbitrary
superpositions from the complement $A$ of the erased interval
$G$ would require $S(A)=S(G)+S_{\mathcal W}$ at leading order.
The horizon would therefore have to remain part of the HRT
surface of $A$ until $G$ covered half the circle. Yet it drops
out as soon as the length of $G$ exceeds $L_{\rm UV}$.
G-ETH gives a precise account of this apparent discrepancy.
Between the two thresholds, the information carried by the
coherences on $G$ accounts at leading order for the entire
difference between the two competing areas in entropy units
(Eq.~\eqref{eq:geth-area-coherences}).

Regions that reveal nothing separately may reveal information
together. It is therefore natural to ask how far into the bulk the disconnected erasures can reach,
and how much of the boundary can be erased without losing the
ability to recover the microscopic state at leading order.
Working directly with the bulk geometry and making a few assumptions
about interval entropies, we show that even disconnected erasures
with substantial correlations among their components cannot penetrate
beyond the corona defined by single intervals. We also show that if
the recovery region, the retained part of the boundary, has a fully
connected entanglement wedge, this property is hereditary. It survives
when erased intervals are shrunk or restored. Heredity then implies a
sharp hierarchy. Ordered by size, the erased lengths obey thresholds
$L_{\rm UV}=L_1>L_2>L_3>\cdots$, all fixed by the conserved charges
of the shell. One erased interval may approach $L_{\rm UV}$,
but no two can both exceed $L_2$, no three can all exceed $L_3$, and so
on. Here $L_2$ is the quantum-correlation length $L_{\rm QC}$
of~\cite{Gannouji:2025nmh}.

How much can we erase in total? For any fixed finite number of erased
intervals, which we call gaps, we prove that \emph{every configuration
maximizing the total erased length contains precisely one gap of
length $L_1$}. Having erased the largest interval we can erase on
its own, we can find the remaining gaps by solving successive
two-interval problems. At each step we vary the position and the
length of the next gap and the number of further erasures on
either side (Theorem~\ref{thm:global-family}).

Remarkably, within the algebraic framework of G-ETH we recover
the common corona, heredity, the hierarchy of erased lengths and the
maximum total erasure from the boundary, using only information
inequalities and the leading holographic entropies. The algebraic
analysis also shows why the hierarchy is natural for ETH.
Both the diagonal errors, which measure the
fluctuations of regional reduced density matrices about their common
equilibrium value, and the off-diagonal errors, which measure the
region's sensitivity to coherences between eigenstates, can only
decrease as erased degrees of freedom are restored to the recovery
region. The information available about the shell can only decrease
as well, so the domain of G-ETH is itself hereditary. The errors in
recovery and common purification obey the same ordering.

Furthermore, G-ETH turns this hierarchy into a statement about joint
measurements. By heredity, a union of regions can leave the domain
while every smaller collection stays inside, and microscopic
information can then first appear in the correlations involving all
the regions. We show that, on a large circle, the size of the
regions limits how many of them can be probed jointly while G-ETH
still guarantees exponential suppression of the microstate dependence
of their correlations (Sec.~\ref{sec:finite-connected-order}).
We illustrate this with a BTZ example, where eight such intervals together leak an extensive
amount of information about the shell, while no seven of them leak any
at leading order.

Our algebraic formulation also explains how forgetting and recovery
coexist. For exact erasure and recovery, the same purifier serves every state in
the microcanonical shell, while the entire microscopic quantum state is
encoded in an independent factor
(Theorem~\ref{thm:plateau-exact-common-purifier} in
Sec.~\ref{sec:plateau-common-purifier}). This gives the
corona--buffer--interior split of the black hole geometry an algebraic foundation.

This structure extends to finite error. The
information that the erased region holds about the shell bounds the
error of the best recovery (Theorem~\ref{thm:geth-recovery-bound}),
and the converse underlies the failure of faithful recovery past
$L_{\rm UV}$ (Corollary~\ref{cor:half-circle-recovery}). A common
purifier still exists at finite error, set by the same leaked
information and by the part of the erased region's spectrum that does
not fit in the recovery region alongside the shell
(Theorem~\ref{thm:geth-common-purifier}). Both errors can only
decrease as erased degrees of freedom are restored, and the approximate
purifiers can be inherited consistently along successive restorations
(Theorem~\ref{thm:geth-hereditary-common-purifier}). These results are
collected in Sec.~\ref{sec:regional-common-purification}.

{How much can we reconstruct from G-ETH itself? Suppose
we choose energy eigenstates at random from a sharp shell.
We can choose exponentially many of them and, with probability
exponentially close to one, recover \emph{every} superposition
of them from $A$ with exponentially small error. This gives
a simple form of entanglement wedge reconstruction
(Proposition~\ref{prop:geth-typical-subcode}).}

Finally, we ask what each new erasure costs. Remarkably, three
entropies within a single retained interval bound the additional
information available to an observer who already holds all the
previously erased intervals. These bounds add up to an information
budget. If it stays small, we can still recover the shell accurately
at every finite stage (Corollary~\ref{cor:geth-finite-stage-recovery}).
Repeated erasures can shrink the retained boundary toward a fractal
of vanishing length while its entanglement wedge stays fully
connected. Can we then recover the entire black-hole state from
this set (Sec.~\ref{sec:geth-cantor-paradox})?  We discuss it further in the conclusions.

We now summarize our results in more detail and outline the
organization of the paper.

\subsection{Summary of Results}

\subsubsection{Geometrizing eigenstate thermalization}
\label{sec:intro-geth}

Let us first summarize our central proposal, G-ETH. Consider a
microcanonical shell $\mathcal W$ of $D$ eigenstates whose energies
and conserved charges correspond to the same classical black hole.
The shell is a window in these charges, narrow on thermodynamic scales but containing
exponentially many states, with entropy $S_{\mathcal W}=\log D$.
In holographic CFT$_2$, we restrict the shell to Virasoro primaries,
whose higher conserved qKdV charges are fixed by their conformal
weights and the central charge \cite{DymarskyPavlenkoKdVETH}.
This removes the structured fluctuations associated with descendants
without changing the leading black-hole entropy
(see Sec.~\ref{sec:plateau-information}).

We compute entanglement for the shell as a whole, not for an
individual microstate. To this end, we entangle the shell maximally
with a reference system $R$ of the same dimension,
\begin{equation}
 |\Psi\rangle=\frac{1}{\sqrt D}\sum_{a=1}^{D}|a\rangle|a\rangle_R,
 \label{eq:intro-shell-reference}
\end{equation}
so that tracing out $R$ leaves the equally weighted shell state.
All regional entropies below are computed in this shell--reference
state, that is, from the microcanonical marginals. The domains built
from them are therefore properties of the shell and do not change
from one microstate to another. In a single pure microstate, by
contrast, a region and its complement have equal entropies.

Let $G$ be the erased region and $A=\bar G$ its complement. With
a spatial regulator in place, we define the regional transition
kernels and the microcanonical marginal as
\begin{equation}
 K_G^{ab}=\operatorname{Tr}_A|a\rangle\langle b|,
 \qquad \sigma_G=D^{-1}\sum_a K_G^{aa}.
\end{equation}
The diagonal kernels determine whether measurements in $G$ can
distinguish eigenstates, while the off-diagonal kernels determine
whether they can distinguish their superpositions. Let $\rho_{GR}$
be the joint state of $G$ and $R$ in Eq.~\eqref{eq:intro-shell-reference}
and $\pi_R=\mathbf1_R/D$ the marginal on $R$. Exact erasure requires
\begin{equation}
 K_G^{ab}=\delta_{ab}\sigma_G
 \quad\Longleftrightarrow\quad
 \rho_{GR}=\sigma_G\otimes\pi_R.
 \label{eq:intro-transition-kernel}
\end{equation}
A single decoder on $A$ can then recover every quantum state in
the shell
\cite{KnillLaflamme,SchumacherNielsen1996,KretschmannKribsSpekkens}.
How much information about the shell does $G$ retain when this
condition fails? We call its mutual information with $R$ the
\emph{reference information} $\iota(G)$. By purity it is precisely
the Araki--Lieb (AL) deficit~\cite{ArakiLieb}. Writing $S(G)$ and $S(A)$ for the entropies
of the microcanonical marginals, we obtain the following bound on the optimal
recovery error $\epsilon_{\rm corr}^{\rm mc}(G)$ in purified
distance for the shell entangled with its reference,
\begin{align}
 \iota(G)&:=I(G:R)=S_{\mathcal W}+S(G)-S(A),
 \label{eq:intro-information-deficit}\\
 [\epsilon_{\rm corr}^{\rm mc}(G)]^2
 &\le 1-e^{-\iota(G)}\le\iota(G),
 \label{eq:intro-recovery-bound}
\end{align}
where we have used the relation between relative entropy and fidelity
\cite{Uhlmann,BenyOreshkov,MullerLennert}. A small deficit thus suffices
for accurate recovery. A bounded deficit need not be small.

For unions $G=\bigcup_{i=1}^mG_i$ of $m$ disjoint intervals,
let $\mathcal T(G)$ denote the total correlation among them.
We distinguish the domain $\mathfrak D_m$ of bounded reference
information from its subdomain $\mathfrak F_m$ where the total
correlation is also bounded,
\begin{align}
 G\in\mathfrak D_m:\qquad &\iota(G)=O(1),\nonumber\\
 G\in\mathfrak F_m:\qquad &\iota(G)=O(1),\qquad
 \mathcal T(G):=\sum_{i=1}^m S(G_i)-S(G)=O(1).
\end{align}
Here $O(1)$ means bounded as the semiclassical parameter
$\mathcal C$ (the central charge $c$ in CFT$_2$) tends to
infinity, at fixed intensive thermodynamic data, system size,
spatial resolution and number of intervals. The bounds must
hold uniformly under small deformations of the endpoints. Assuming that the shell
entropy and the regional entropies agree with their leading
holographic values up to uniformly bounded corrections
\cite{RyuTakayanagi,HubenyRangamaniTakayanagi,HubenyEtAl},
$\mathfrak D_m$ is the stable domain where a minimizing HRT
surface of $A$ consists of the minimizing surface of $G$ together
with the horizon. In $\mathfrak F_m$, the entanglement wedge of
$A$ is also fully connected (see Sec.~\ref{sec:algebraic-fcew}).
We formulate G-ETH on the larger domain $\mathfrak D_m$, where
the erased intervals may share substantial correlations without
revealing the microscopic state.

As in subsystem ETH \cite{DymarskyLashkariLiu,GarrisonGrover},
we compare each eigenstate with the regional equilibrium state
$\omega_G(\mathbf q_a)$ at its own energy and charges $\mathbf q_a$.
Denote the root-mean-square (RMS) trace-norm errors in the diagonal
and off-diagonal kernels by $\widetilde\varepsilon_G^{\rm d}$ and
$\varepsilon_G^{\rm o}$, respectively. G-ETH conjectures that throughout
$\mathfrak D_m$ they obey the following bounds, with a diagonal
suppression exponent $\Gamma_{\rm d}$,
\begin{equation}
 \begin{aligned}
 \widetilde\varepsilon_G^{\rm d}
 &=\left[D^{-1}\sum_a
 \|K_G^{aa}-\omega_G(\mathbf q_a)\|_1^2\right]^{1/2}
 \lesssim e^{-\Gamma_{\rm d}},\\
 \varepsilon_G^{\rm o}
 &=\left[D^{-2}\sum_{a\ne b}
 \|K_G^{ab}\|_1^2\right]^{1/2}
 \lesssim e^{-S_{\mathcal W}/2}.
 \end{aligned}
\end{equation}
The diagonal exponent $\Gamma_{\rm d}$ grows at least linearly
with $S_{\mathcal W}$. The prefactors are assumed to remain bounded
independently of entropy, system size and the semiclassical parameter
on compact families of regions, at fixed intensive thermodynamic data,
number of intervals and spatial resolution.

We emphasize that it is the fluctuations about equilibrium, not the smooth variation
of equilibrium states across the window, that are exponentially
suppressed \cite{Srednicki1999,DAlessioEtAl}. Let $\Delta_G^{\rm eq}$
be the RMS trace-norm spread of the equilibrium states about their
average. The diagonal error $\varepsilon_G^{\rm d}$ measured instead
from $\sigma_G$ satisfies
\begin{equation}
 \varepsilon_G^{\rm d}
 \le 2\widetilde\varepsilon_G^{\rm d}+\Delta_G^{\rm eq}.
\end{equation}
The smooth variation
contributes to relative entropy at second order in the window
width. None of our recovery or hierarchy results requires an
exponentially narrow window (see Sec.~\ref{sec:geth-beyond-shell}).

It is natural to ask where the suppression exponents come from.
For any finite shell we derive exact sum rules without using
holography. To state one of them, let $\widetilde D_2$ denote the
sandwiched R\'enyi-2 divergence~\cite{MullerLennert} and
$\widetilde\iota_2(G)$ the corresponding reference information.
The weighted errors $\hat\varepsilon_G^{\rm d,o}$ are obtained
from $\varepsilon_G^{\rm d,o}$ by replacing the trace norm
of each kernel residual $X$ with the Hilbert--Schmidt norm
$\|\sigma_G^{-1/4}X\sigma_G^{-1/4}\|_2$, with the inverse taken
on the support of $\sigma_G$. We find
\begin{equation}
 (\hat\varepsilon_G^{\rm d})^2
 +D(\hat\varepsilon_G^{\rm o})^2
 =e^{\widetilde\iota_2(G)}-1,
 \qquad
 \widetilde\iota_2(G):=
 \widetilde D_2(\rho_{GR}\|\sigma_G\otimes\pi_R).
\end{equation}
These weighted errors bound the corresponding trace-norm errors
without a dimension-dependent factor.
The total fluctuation strength in this sum rule is independent
of the eigenbasis, whereas its distribution between diagonal and
off-diagonal kernels is not.

A bounded $\widetilde\iota_2(G)$ therefore establishes the
off-diagonal bound in every basis. For the diagonal bound,
we additionally assume a shell sharp in the conserved charges
and that its eigenbasis has no preferred direction at second
order, as in the random-matrix description of ETH
\cite{Deutsch,DAlessioEtAl,RichterDymarskySteinigewegGemmer2020,
WangEtAl2024UnitarySymmetry}.
The statistics of heavy OPE coefficients
\cite{CollierMaloneyMaxfieldTsiares2020,
ChandraCollierHartmanMaloney2022},
crossing symmetry and connected replica geometries
\cite{PeningtonShenkerStanfordYang2022,PeningtonRath2025}
provide holographic motivation for this assumption; apart from the
domains themselves, this is the only holographic input in the rate
estimates.\footnote{In this idealization, the smooth
variation of the equilibrium states $\omega_G(\mathbf q_a)$ across the
window is neglected, so every eigenstate is compared with the same
microcanonical marginal $\sigma_G$. In a window of finite width, the
assumption on the eigenbasis applies instead to the fluctuations about
$\omega_G(\mathbf q_a)$ (see Sec.~\ref{sec:regional-kernels}).} We
prove the ensemble identity
\begin{equation}
 \mathbb E[(\hat\varepsilon_G^{\rm d})^2]
 =\mathbb E[(\hat\varepsilon_G^{\rm o})^2]
 =\frac{e^{\widetilde\iota_2(G)}-1}{D+1},
\end{equation}
where $\mathbb E$ denotes the ensemble average with Haar second
moments under unitary rotations. This gives both ensemble RMS
errors the suppression bound $O(e^{-S_{\mathcal W}/2})$ when
the weighted deficit is bounded. The same assumptions bound
the ensemble-averaged Holevo information by
$(e^{\widetilde\iota_2(G)}-1)e^{-S_{\mathcal W}}$.
Their extension to microscopic fluctuations in finite windows
is a prediction (see Sec.~\ref{sec:regional-kernels}).

Whether the weighted deficit remains bounded throughout
$\mathfrak D_m$ and whether the assumed basis statistics hold
within a single physical shell remain open. In particular,
correlations between eigenstates sharing chiral data may
give the weaker diagonal rate $\Gamma_{\rm d}=S_<:=\min(S_+,S_-)$,
where $S_\pm$ are the chiral Cardy entropies, as proposed
in~\cite{Gannouji:2025nmh}. Thermalization can indeed coexist
with weaker diagonal suppression \cite{KliczkowskiEtAl2024Fading}.
We give reasons to expect the stronger rate away from extremality
and propose tests distinguishing the two possibilities.
The conjecture retains the weaker rate.

Remarkably, the spatial ordering of erasures is accompanied
by an ordering of the actual ETH errors. For a subregion $Y$ of $G$
we find
\begin{equation}
 Y\subseteq G
 \quad\Longrightarrow\quad
 \widetilde\varepsilon_Y^{\rm d}
 \le\widetilde\varepsilon_G^{\rm d},
 \qquad
 \varepsilon_Y^{\rm o}\le\varepsilon_G^{\rm o}.
\end{equation}
The common-reference and weighted errors obey the same inequalities.
Thus restoring erased degrees of freedom can only improve the
accuracy of ETH on what remains erased. This connects the microscopic
fluctuations to geometric heredity
(see Sec.~\ref{sec:geth-exact-recovery}).

A particularly interesting feature of G-ETH is that it extends
naturally to correlation functions. Even when correlations among
erased intervals are large, their dependence on the microstate
is suppressed. Let $B_m$ count the ordered partitions of the $m$
regions. For bounded operators $O_i$ supported on the components
$G_i$ of an admissible union, denote the operator norm by
$\|\cdot\|_\infty$ and the centered norm by $\|\cdot\|_{\rm c}$.
The diagonal and off-diagonal connected residuals have RMS bounds
\begin{equation}
 B_m\widetilde\varepsilon_G^{\rm d}\prod_{i=1}^m \|O_i\|_{\rm c},
 \qquad
 B_m\varepsilon_G^{\rm o}\prod_{i=1}^m \|O_i\|_{\rm c},
 \qquad
 \|O\|_{\rm c}=\inf_{z\in\mathbb C}\|O-z\mathbf1\|_\infty.
\end{equation}
The diagonal residuals
measure deviations of connected correlations from equilibrium,
while the off-diagonal residuals measure their linear response
to the transition kernels. At fixed correlation order, operators
with bounded centered norms retain the original ETH exponents,
while subexponentially growing norms retain exponential suppression.
We also establish universality of density-weighted modular
correlation functions, with suppression exponent
$\Gamma_{\rm d}/2$ at fixed modular time
(see Sec.~\ref{sec:finite-connected-order}).

G-ETH thus tells us which regions, which operators and which
orders of connected correlations retain their insensitivity
to the microscopic state. Yet the distinction between hiding
eigenstate labels and hiding quantum information has a striking
consequence even for a single interval.

\subsubsection{G-ETH and the puzzle of two thresholds}
\label{sec:intro-two-thresholds}

The need for a geometrized principle is already visible for a single
interval of length $g$ on a circle of circumference $C$, since two known
results seem to disagree. The Holevo information, which bounds what
measurements on the interval can reveal about \emph{which} eigenstate
is present, vanishes at leading order up to half the circle
\cite{BaoOoguriMicrostates,GuoLinZhangHolevo}, in agreement with
subsystem ETH \cite{DymarskyLashkariLiu,KudlerFlamRelativeEntropy2021}.
Araki--Lieb saturation, however, ends much earlier, at $L_{\rm UV}$
\cite{HubenyEtAl,Gannouji:2025nmh}. It is therefore not clear which scale tells us where the black hole forgets its microstate.

The two quantities answer different questions. The AL deficit
$\iota(G)$ of Eq.~\eqref{eq:intro-information-deficit} measures
the information available about the entire quantum state of the
shell. Dephasing the reference in the eigenbasis reduces $\iota(G)$
to the Holevo information, which therefore cannot exceed it.
Between $L_{\rm UV}$ and $C/2$, the eigenstate labels remain hidden at leading order,
yet the information available about their superpositions grows
with the central charge. Let $\rho_A^a$ be the reduced state of
eigenstate $|a\rangle$ on the complement $A$. The origin of this
leakage can be seen from the identity
\begin{equation}
 \|K_G^{ab}\|_2^2=\operatorname{Tr}(\rho_A^a\rho_A^b).
\end{equation}
As the reduced states on $A$ begin to
overlap, their coherences become visible on $G$ while their labels
remain hidden. The R\'enyi-2 sum rules make this quantitative
(Proposition~\ref{prop:renyi2-sum-rules}). This also explains why
the correctability of erasures up to half the system established
using ETH for small code subspaces \cite{BaoCheng} does not extend
to the entire shell. Strictly beyond $L_{\rm UV}$, the leaked
information is a finite fraction of $S_{\mathcal W}$, keeping
the recovery error bounded away from zero. At half the circle,
the optimal entanglement fidelity cannot exceed one half in the
large-entropy limit
(Corollary~\ref{cor:half-circle-recovery}).

For the BTZ black hole, the contrast is dramatic. At leading order, eigenstate labels
remain hidden on half the circle, whereas the AL plateau extends
only over a thermal length. At inverse temperature $\beta$ in
the nonrotating case, $L_{\rm UV}\simeq\beta\log 2/(2\pi)$,
a vanishing fraction of the circle at high temperature.
It is far easier for a black hole to make the microscopic energy eigenstates
indistinguishable than to make all quantum states within the
microcanonical shell indistinguishable. The diagonal part of ETH
addresses the first question. The second also requires the
off-diagonal part of G-ETH, since exponentially many small
coherences can contribute to the information lost by the recovery
region (see Sec.~\ref{sec:plateau-one-interval}).

\subsubsection{Common purification  and the emergence of corona--buffer--interior split}
\label{sec:intro-common-purification}

The next question we address is where quantum information resides
when $G$ reveals nothing about it. For an exactly correctable erasure,
let $I$ purify the state of $G$ and let $\Lambda$ be the $D$-dimensional
logical factor carrying the microscopic state. We can describe every
state $|\psi\rangle$ in the shell using the same entangled state
$|\phi_G\rangle_{GI}$ and the same isometry $W_G$ into the Hilbert
space of $A$,
\begin{equation}
 |\psi\rangle_{GA}=(\mathbf1_G\otimes W_G)
 \bigl(|\phi_G\rangle_{GI}\otimes|\psi\rangle_\Lambda\bigr),
 \qquad
 W_G:\mathcal H_I\otimes\Lambda\longrightarrow\mathcal H_A.
 \label{eq:intro-common-purifier}
\end{equation}
All the entanglement with the erased region is carried by the fixed
state $|\phi_G\rangle_{GI}$, while the entire microscopic quantum
state resides in the independent factor $\Lambda$. Remarkably,
the entanglement with $G$ need not change
at all as we explore the exponentially many states of the black hole.
This structure, familiar from quantum error correction
\cite{HarlowQEC}, is equivalent to the two kernel conditions in
Eq.~\eqref{eq:intro-transition-kernel}, whose accuracy in the
physical eigenbasis is quantified by G-ETH. 

Neither recovery nor common purification requires exactness. The
recovery bound~\eqref{eq:intro-recovery-bound} holds for every erasure
(Theorem~\ref{thm:geth-recovery-bound}). Conversely, recovery cannot
be asymptotically faithful once $\iota(G)$ is a fixed fraction of
$S_{\mathcal W}$, and at half the circle the entanglement fidelity is
at most one half in the large-entropy limit (Corollary~\ref{cor:half-circle-recovery}). For the
shell as a whole, we construct an approximate common purifier, with
the same entangled state and the same isometry for every basis state.
Its RMS error has two sources
(Theorem~\ref{thm:geth-common-purifier}): the information that $G$
still holds about the reference, and the part of the spectrum of
$\sigma_G$ that does not fit in $A$ alongside the $D$-dimensional
logical factor. Both the recovery and the purification errors can only
decrease as erased degrees of freedom are restored. Starting
from one common purification we obtain compatible purifications
for nested erasures, all preserving the same logical state
(Theorem~\ref{thm:geth-hereditary-common-purifier}).

\begin{figure}[tbp]
\centering
\begin{tikzpicture}[x=1cm,y=1cm,font=\small,>=Stealth,
 every node/.style={text=gethInk},line cap=round,line join=round]
\path[use as bounding box] (-.05,-.15) rectangle (14.35,5.25);
\node[anchor=west,font=\bfseries] at (0,5.00)
 {(a) Many gaps, one corona};
\fill[gethBlue!11] (1.95,2.85) circle (1.70);
\fill[gethGold!15] (1.95,2.85) circle (1.17);
\fill[gethMuted!9] (1.95,2.85) circle (.57);
\draw[gethBlue,dashed,line width=.65pt] (1.95,2.85) circle (1.17);
\draw[gethInk,line width=.85pt] (1.95,2.85) circle (1.70);
\foreach \aa/\bb/\cc/\name in {43/73/58/1,108/140/124/2,215/245/230/3}{
 \path[fill=gethRose!30]
  ($(1.95,2.85)+(\aa:1.70)$)
  arc[start angle=\aa,end angle=\bb,radius=1.70]
  .. controls ($(1.95,2.85)+(\cc:1.10)$) .. cycle;
 \draw[gethRose,line width=1.05pt]
  ($(1.95,2.85)+(\aa:1.70)$)
  .. controls ($(1.95,2.85)+(\cc:1.10)$) ..
  ($(1.95,2.85)+(\bb:1.70)$);
 \draw[gethRose,line width=3pt]
  ($(1.95,2.85)+(\aa:1.70)$)
  arc[start angle=\aa,end angle=\bb,radius=1.70];
 \foreach \ang in {\aa,\bb}{
  \fill[gethRose] ($(1.95,2.85)+(\ang:1.70)$) circle (1.3pt);}
 \node[text=gethRose,font=\small] at ($(1.95,2.85)+(\cc:1.97)$)
  {$G_{\name}$};
}
\draw[gethInk,line width=1.1pt] (1.95,2.85) circle (.57);
\node[font=\scriptsize] at (1.95,2.85) {interior};
\node[font=\small] at (2.82,1.32) {$A$};
\draw[gethBlue,thin] (3.22,3.63)--(3.95,3.88);
\node[anchor=west] at (4.02,3.88) {corona};
\draw[gethGold,thin] (2.90,2.96)--(3.95,2.96);
\node[anchor=west] at (4.02,2.96)
 {buffer: $\mathfrak K\otimes\mathfrak L$};
\draw[gethInk,thin] (2.46,2.60)--(3.95,2.03);
\node[anchor=west] at (4.02,2.03) {horizon $H$};
\node[align=center,font=\scriptsize] at (3.35,.66)
 {Connected retained wedge: $\gamma_A=H\cup_i\gamma(G_i)$};
\node[align=center,font=\scriptsize] at (3.35,.22)
 {$\mathfrak K$ purifies the corona; $\mathfrak L$ purifies the interior.};
\draw[gethMuted!35] (6.95,.02)--(6.95,4.62);
\node[anchor=west,font=\bfseries] at (7.25,5.00)
 {(b) One encoding for the shell};
\node[font=\scriptsize,text=gethMuted] at (10.70,4.48)
 {Exact encoding limit; finite-error extension in the text};
\draw[gethBlue,rounded corners,fill=gethBlue!5]
 (9.28,2.91) rectangle (14.05,3.96);
\node[draw=gethBlue,circle,fill=white,minimum size=.67cm,inner sep=1pt]
 (G) at (8.00,3.44) {$G$};
\node[draw=gethBlue,circle,fill=white,minimum size=.67cm,inner sep=1pt]
 (I) at (10.02,3.44) {$I$};
\draw[gethBlue,line width=1.15pt] (G)--(I);
\node[font=\scriptsize,fill=white,inner sep=1pt] at (8.98,3.98)
 {fixed $|\phi_G\rangle_{GI}$};
\node[font=\scriptsize] at (8.00,2.72) {$G=\bigcup_iG_i$};
\node at (11.03,3.44) {$\otimes$};
\node[draw=gethRose,rounded corners,fill=gethRose!6,
 minimum width=1.72cm,minimum height=.67cm]
 (logical) at (12.55,3.44) {$|\psi\rangle_\Lambda$};
\node[font=\scriptsize,text=gethRose] at (12.55,4.10) {variable state};
\draw[->,thick,gethInk] (11.66,2.84)--(11.66,2.08)
 node[midway,right] {$W_G$};
\node[draw=gethInk,rounded corners,fill=gethMuted!5,
 minimum width=4.77cm,minimum height=.86cm,align=center]
 at (11.66,1.58)
 {$\operatorname{im}W_G\subseteq\mathcal H_A$\\[-1pt]
  \scriptsize purifying partners and the logical state};
\node[align=center,font=\scriptsize] at (10.70,.66)
 {$W_G:\mathcal H_I\otimes\Lambda\longrightarrow\mathcal H_A$,
  \qquad $\dim\Lambda=D$};
\node[font=\scriptsize] at (10.70,.22)
 {One $W_G$ for every shell state at the chosen erasure.};
\end{tikzpicture}
\caption{A common geometry and a common encoding. Here $\gamma(G_i)$ denotes the HRT geodesic of $G_i$. (a) Pink entanglement  wedges of the disjoint erased gaps lie inside the corona. The fully connected wedge of the complement (connected retained wedge) is bounded by the horizon and HRT curves of the disjoint gaps. The erased union of gaps carries no reference information or total correlation at leading order. The buffer lies between the corona and the interior; its codespace factorizes with one factor purifying the corona in a state-independent way, and the other carrying the microscopic label and purifying the interior.
(b) Common purification for the joint erasure $G$ separates fixed
entanglement from the variable logical state, with a quantitative
finite-error extension. The exact factorization is on the image of
$W_G$; $I$ has no uniquely assigned bulk position. More details in Fig.~\ref{fig:corona-buffer-logical}.}
\label{fig:intro-common-geometry}
\end{figure}
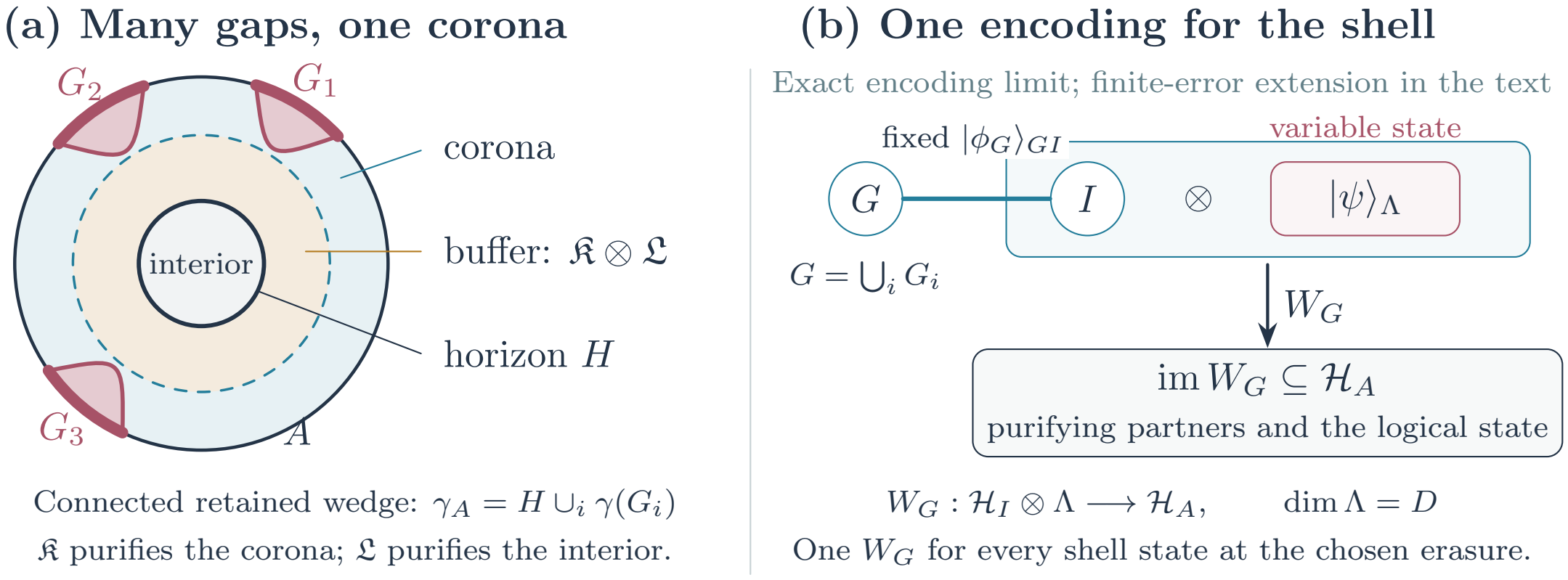

This algebraic structure has a natural geometric interpretation
in the corona--buffer--interior split of~\cite{Gannouji:2025nmh}.
The buffer codespace splits into two independent factors. One purifies the
corona, whose state is universal, while the other purifies the
interior, where the microscopic information is encoded.
Both factors belong to the same spatial region.
Common purification explains how these two kinds of
entanglement can coexist without revealing the microscopic state
in the corona, as illustrated in
Fig.~\ref{fig:intro-common-geometry}.

\subsubsection{The net of forgetting algebras}
\label{sec:intro-backbone}

Once ETH is geometrized, its errors acquire a spatial ordering.
The admissible erased regions and their complementary recovery
algebras form a net ordered by inclusion. As erased intervals
are restored to the recovery region, the information available
about the shell, the correlations among the remaining erased
intervals, and the errors in ETH, recovery and common purification
can only decrease. These results follow from simple information
inequalities. What is remarkable is that the black-hole geometry
respects the very same ordering.

The information inequalities establish heredity and the ordering
of the thresholds, while the leading interval entropies,
computable in the CFT at large central charge
\cite{HartmanLargeC}, determine their values and strict hierarchy.
With these inputs, we recover the geometry of erasure from the
boundary: which entanglement wedges contain the horizon, when
they remain fully connected, how far the erased regions can reach
into the bulk, and how much of the boundary can be erased.
The correspondence is summarized in
Table~\ref{tab:intro-dictionary}.

\begin{table}[tbp]
\centering
\small
\renewcommand{\arraystretch}{1.25}
\begin{tabular}{@{}p{0.42\textwidth}p{0.52\textwidth}@{}}
\toprule
Boundary information & Black-hole geometry\\
\midrule
$\iota^{(0)}(G)=0$
(Araki--Lieb saturation)
 & A minimizing HRT surface of $A$ consists of that of $G$
   together with the horizon\\
$\iota^{(0)}(G)=\mathcal T^{(0)}(G)=0$
 & The horizon and the individual curves around the erased
   intervals bound a fully connected entanglement wedge of $A$\\
Monotonicity of $\iota$ and $\mathcal T$
 & Heredity of the fully connected wedge and nonincreasing
   erasure thresholds\\
The interval spanned by each outermost HRT curve of the
erased region is itself AL-saturated
 & A common corona containing the entanglement wedges of
   all admissible erasures\\
Three entropies within a retained interval bound the information
exposed by a further erasure
 & A comparison of two surfaces can suffice to keep the recovery
   wedge fully connected\\
Entropy comparisons for every subset of the erased intervals
 & Maximum total length erasable in any fixed finite number
   of intervals\\
Monotonicity of ETH and recovery errors
 & The remaining erased regions inherit the bounds on
   microscopic fluctuations and recovery errors\\
\bottomrule
\end{tabular}
\caption{The correspondence between boundary quantum information
and black-hole geometry. The superscript $(0)$ denotes leading
semiclassical order. The single-interval
version of the first row was known
\cite{HubenyEtAl,Gannouji:2025nmh}. The remaining results reveal
how the geometry of multiple erasures is organized by information
inequalities and the leading holographic entropies. }
\label{tab:intro-dictionary}
\end{table}

\subsubsection{New results on the geometry of erasure}
\label{sec:intro-erasure-hierarchy}

Next we ask how much of the black-hole geometry we can understand from the
net of forgetting algebras. We establish a series of new geometric
results for homogeneous stationary black holes dual to two-dimensional
quantum field theories by comparing all noncrossing HRT candidates
(see Secs.~\ref{sec:disconnected-erasures} and~\ref{sec:maximum-erasure}).
We then recover these results from the boundary within the algebraic
framework of G-ETH (see Sec.~\ref{sec:regional-eth}).

The first result concerns how far erasures can reach into the bulk.
\emph{The entanglement wedge of every erasable finite union lies
within the corona defined by single intervals.} Even when the
minimizing surface joins several erased intervals, the interval
spanned on the boundary by each outermost curve has length at most
$L_1=L_{\rm UV}$.
Thus erasing more intervals does not allow us to penetrate deeper
into the bulk. The new restrictions concern which intervals can
be erased together.

A remarkable hierarchy emerges when the recovery region has a
fully connected entanglement wedge (FCEW). As discussed above,
this phase is characterized by the vanishing of both $\iota(G)$
and $\mathcal T(G)$ at leading order. A union can remain erasable
even outside this phase, since its components may develop substantial
correlations without revealing the microscopic state.
We prove \emph{FCEW heredity}: restoring any number of whole erased
intervals preserves the fully connected entanglement wedge of the
recovery region. The boundary explanation is particularly simple:
neither $\iota(G)$ nor $\mathcal T(G)$ can increase under this
restriction.

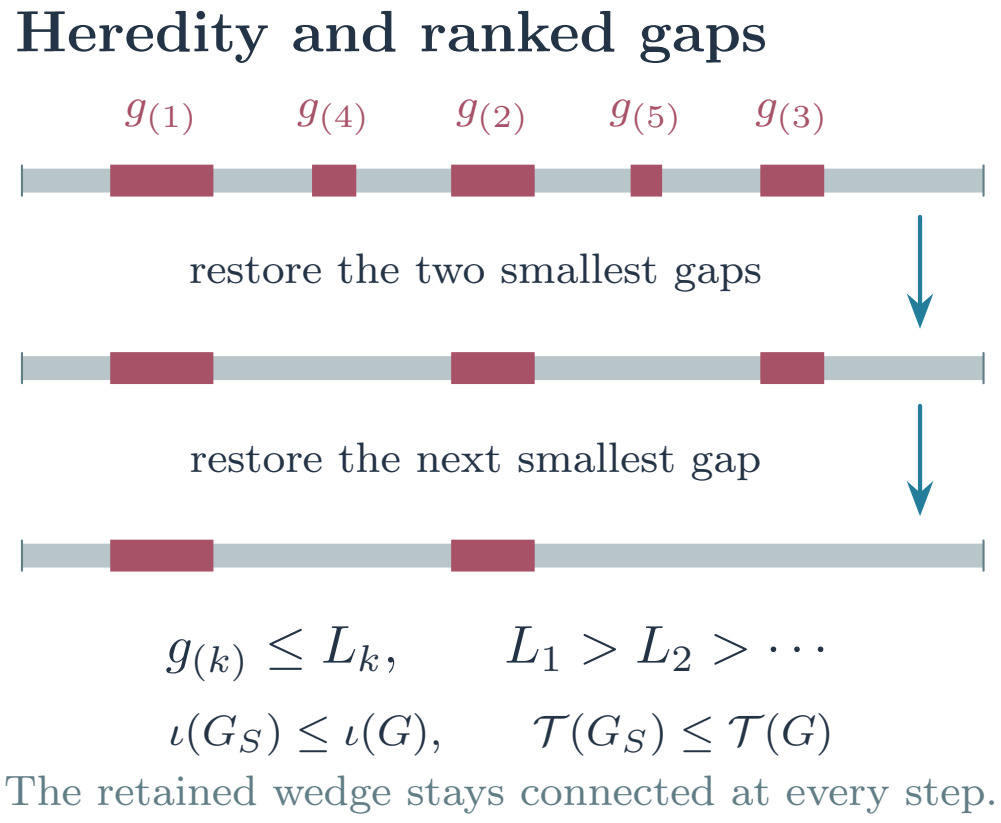
\begin{figure}[tbp]
\centering
\begin{tikzpicture}[x=1cm,y=1cm,font=\small,>=Stealth,
 every node/.style={text=gethInk},line cap=round,line join=round]
\path[use as bounding box] (-.05,-.10) rectangle (6.78,5.40);
\node[anchor=west,font=\bfseries] at (0,5.13)
 {Heredity and ranked gaps};
\foreach \yy in {4.18,2.94,1.70}{
 \draw[gethMuted!45,line width=4.5pt,line cap=butt] (.18,\yy)--(6.54,\yy);
 \foreach \xx in {.18,6.54}{\draw[gethMuted,thin] (\xx,\yy-.10)--(\xx,\yy+.10);}
}
\foreach \aa/\bb/\rk in {.76375/1.44625/1,2.09875/2.39125/4,3.01875/3.57125/2,4.206/4.414/5,5.06375/5.48625/3}{
 \draw[gethRose,line width=6pt,line cap=butt] (\aa,4.18)--(\bb,4.18);
 \node[font=\scriptsize,text=gethRose] at ({(\aa+\bb)/2},4.60)
  {$g_{(\rk)}$};
}
\foreach \aa/\bb in {.76375/1.44625,3.01875/3.57125,5.06375/5.48625}{
 \draw[gethRose,line width=6pt,line cap=butt] (\aa,2.94)--(\bb,2.94);
}
\foreach \aa/\bb in {.76375/1.44625,3.01875/3.57125}{
 \draw[gethRose,line width=6pt,line cap=butt] (\aa,1.70)--(\bb,1.70);
}
\draw[->,gethBlue,thick] (6.12,3.94)--(6.12,3.20);
\node[font=\scriptsize] at (3.18,3.57)
 {restore the two smallest gaps};
\draw[->,gethBlue,thick] (6.12,2.69)--(6.12,1.96);
\node[font=\scriptsize] at (3.18,2.32)
 {restore the next smallest gap};
\node[font=\small] at (3.35,1.05)
 {$g_{(k)}\le L_k$,\qquad $L_1>L_2>\cdots$};
\node[font=\scriptsize] at (3.35,.52)
 {$\iota(G_S)\le\iota(G)$,\qquad $\mathcal T(G_S)\le\mathcal T(G)$};
\node[font=\scriptsize,text=gethMuted] at (3.35,.12)
 {The retained wedge stays connected at every step.};
\end{tikzpicture}
\caption{Spatial heredity and ranked gaps.
Let $G_S$ be the union of the $k$ largest gaps. Restoring all
the other gaps preserves the fully connected entanglement wedge
of the complement. The shortest gap in $G_S$ has length $g_{(k)}$, hence
$g_{(k)}\le L_k$. Each row uses the same cut of the boundary circle.}
\label{fig:intro-heredity-horizon}
\end{figure}

Let $L_k$ be the largest possible length of the shortest interval
in an FCEW configuration of $k$ erased intervals. We show that
this maximum is attained only when the intervals and their
separations are equal. We call this the \emph{balanced configuration}.
Now order the erased lengths as
$g_{(1)}\ge g_{(2)}\ge\cdots$. By restoring all but the $k$
largest intervals, heredity gives the ranked bounds
\begin{equation}
 g_{(k)}\le L_k,\qquad
 L_1>L_2>\cdots,\qquad
 \sum_{i=1}^k g_{(i)}\le\sum_{i=1}^k L_i,
 \label{eq:intro-ranked-hierarchy}
\end{equation}
where the strict ordering follows from the holographic entropy
formula. Thus no two erased intervals can both exceed $L_2$,
no three can all exceed $L_3$, and so on, regardless of their
arrangement (see Fig.~\ref{fig:intro-heredity-horizon}).
Each ranked bound is individually sharp under our short-distance
assumptions. Remarkably, for a given theory and boundary
circumference, the entire hierarchy of lengths $L_k$ is determined
solely by the conserved charges of the shell.
The second scale $L_2$ is precisely the quantum-correlation length
$L_{\rm QC}$ discovered in~\cite{Gannouji:2025nmh}.
What appeared there as a second characteristic length of the black
hole is now seen to be part of an entire hierarchy. We also establish
the extent to which these bounds survive beyond the fully connected
phase.

The ranked hierarchy constrains individual erased lengths.
How much of the boundary can we erase in total? We allow at
most $m$ gaps, vary all their endpoints and require only that
their union be erasable at leading order.
We prove a \emph{compression theorem}
(Theorem~\ref{thm:notes-block-compression} in
Sec.~\ref{sec:maximum-erasure}). Erasing the intervening retained
intervals within the boundary span of each outermost curve preserves
the leading AL equality. The maximum total erased length can therefore
be sought entirely within the FCEW phase. We obtain general bounds
and prove that a positive length must be retained for any fixed
number of erased intervals. Surprisingly, while equal intervals
maximize the shortest erased length, unequal intervals maximize
the total erased length for \emph{every} $m\ge2$.

Theorem~\ref{thm:global-family} tells us how to find the least
length we must retain. When we vary the endpoints continuously
and include configurations for which several surfaces minimize,
every maximizer uses all $m$ gaps and contains exactly one gap of
length $L_1$. We can erase the remaining gaps in an order such
that each erasure splits a retained interval into two pieces
and the two competing surfaces for their union have equal area.
We call such a split \emph{saturated}. For $m=2$ the second gap
lies at the center of the remaining interval
(Theorem~\ref{thm:two-gap-global}). In general we optimize over
the position of each gap and the number of further erasures on
either side. Although some allowed configurations cannot be
obtained recursively, every maximizer can.

\subsubsection{Ranked G-ETH}
\label{sec:intro-ranked-geth}

The geometric hierarchy acquires a remarkable microscopic meaning in
G-ETH: the size of the regions limits how many of them can be probed
jointly without revealing the microstate. For a given length $x$,
let $n(x)$ be the largest number of intervals, each of length at
least $x$, that can be erased
together while the recovery wedge remains fully connected. Since $L_k$
is the greatest length that $k$ such intervals can all reach, attained
only in the balanced configuration,
\begin{equation}
 n(x)=\max\{k:\ L_k\ge x\}.
 \label{eq:intro-staircase}
\end{equation}
As $x$ decreases, $n(x)$ climbs a staircase whose steps sit at the
characteristic lengths $L_1>L_2>\cdots$ of the black hole. The ranked
bound $g_{(k)}\le L_k$ extends to all erasable unions, whose recovery
wedges need not be fully connected, whenever $L_k\ge L_1/2$; on a large
circle this holds at every fixed rank.

The physical significance of this staircase emerges when we consider
joint measurements. Since the G-ETH domains are hereditary, a union
can leave the domain while every proper subunion remains inside.
The microstate dependence of all lower-order connected correlations
then remains exponentially suppressed, and information about the
microscopic state can first
appear in the correlations involving all the regions. Wherever
$L_{n(x)+1}\ge L_1/2$, no arrangement of $n(x)+1$ intervals of
length $x$ can remain within the G-ETH domain. Remarkably, just
above each threshold, equally spaced intervals realize precisely
this order: every proper subunion remains protected, while the
full union does not. Elsewhere on the same step, or for closely
spaced intervals, protection can be lost at a lower order, even
in pairwise correlations (see Sec.~\ref{sec:finite-connected-order}).
The geometry thus organizes ETH into a hierarchy of connected
correlations, with characteristic lengths determined solely by
the conserved charges of the shell. We call this organization
\emph{ranked G-ETH}. Leaving the domain removes the guarantee
of exponential suppression; it does not necessarily produce
a detectable signal.

In the BTZ geometry, the thresholds crowd exponentially close
to $L_1$. At fixed chiral temperatures,
$L_1-L_k=O(e^{-12S_</(ck)})$. It is intriguing that the spacing
of the geometric thresholds is governed by the smaller chiral
entropy, the very quantity that the bottleneck argument associates
with the diagonal ETH exponent. If that argument is correct,
the spatial organization of forgetting and the statistical
suppression of microscopic fluctuations may have a common origin.

\subsubsection{Information budgets and the Cantor limit}
\label{sec:intro-information-budget}

Suppose we have erased a union $G$ of intervals and retained
its complement $A$. Can we erase a further interval $J$ strictly
inside a component $X$ of $A$, leaving two pieces $U,V$? Even if $J$
alone reveals nothing about the microstate, an observer who already
holds $G$ can measure $J$ and $G$ jointly.

Let $\mathcal T_R(G)$ be the sum of the reference information
$\iota(G)$ and the total correlation $\mathcal T(G)$ among the gaps.
The physical complement $X^c$ together with the reference $R$
purifies $X$. The local AL deficit $\delta_X(J)$ measures how much
information $J$ shares with this purifier. We show that
\begin{align}
 \delta_X(J)&:=S(X)+S(J)-S(X\setminus J)=I(J:X^cR),
 \label{eq:intro-local-deficit}\\
 \mathcal T_R(G\cup J)-\mathcal T_R(G)
 &=I(J:GR)\le\delta_X(J).
 \label{eq:intro-local-budget}
\end{align}
Thus three entropies within $X$ bound the increase.
Starting from an erased union $G_0$, at step $\nu$ erase $J_\nu$
inside a retained component $X_\nu$ and set $G_\nu=G_{\nu-1}\cup J_\nu$.
After $N$ steps the information budget $b_N$ gives
\begin{equation}
 \iota(G_N)\le b_N:=\iota(G_0)+
 \sum_{\nu=1}^{N}\delta_{X_\nu}(J_\nu).
 \label{eq:intro-refinement-recovery}
\end{equation}
Once we erase a gap of length $L_1$, no retained interval $X$
is longer than $C-L_1$. Hence $X$ and a minimizing curve bound
a disk outside the horizon. Within this disk there are only two
ways to pair the endpoints of $U\cup V$ without crossing.
If the curves around $X$ and $J$ cost no more than those around
$U$ and $V$, the leading local deficit vanishes and the recovery
wedge stays fully connected. Theorem~\ref{thm:global-family} shows
why optimizing over erasures passing this test gives the global maximum.

Now repeatedly erase the largest allowed central interval from
every retained piece. The retained length can approach zero while
the entanglement wedge remains fully connected, as in earlier
constructions of fractal recovery
\cite{PastawskiPreskill,AgeevUberholography,BaoNaskarFractal,
BhattacharjeeNaskar}. Can we then recover the entire black-hole
state from the limiting Cantor set? A small $b_N$ suffices for
accurate recovery at every finite stage by
Eq.~\eqref{eq:intro-recovery-bound}. A common purifier needs, in
addition, enough room for both the purifier and the entire logical
state. At fixed spatial resolution the recursion stops at positive
retained length. In the continuum, the existence of a decoder on
the limiting set requires a separate argument.

\subsection{Plan of the paper}
\label{sec:intro-plan}

The plan of the rest of the paper is as follows. Section~\ref{sec:information-plateau} develops the exact erasure
criterion, the single-interval transition and the two thresholds, and
common purification with its corona--buffer--interior interpretation.
Section~\ref{sec:disconnected-erasures} establishes the common corona,
FCEW heredity and the ranked hierarchy.
Section~\ref{sec:maximum-erasure} derives the local information budget,
solves the unrestricted maximum erasure problem for any finite number
of gaps and gives a Cantor-type construction.
Section~\ref{sec:regional-eth} formulates G-ETH, recovers the erasure
geometry from the net of forgetting algebras, and proves the bounds on
connected correlations and the finite-error recovery and purification
theorems. We conclude in Section~\ref{sec:discussion}. The appendices
contain detailed proofs, extensions and tests.
\label{sec:introduction-end}

\section{Erasure correction and the corona-buffer-interior split of the black hole}
\label{sec:information-plateau}

A black hole has many microstates with the same macroscopic energy
and conserved charges. The question is what is the geometry of recovery and forgetting, specifically which 
boundary regions can be erased (discarded) while
the retained complement still permits recovery of the state. The
recovery operation must work for arbitrary superpositions of
microstates in the microcanonical shell, preserving their relative phases and their entanglement
with other systems. This requirement is stronger than the inability
to distinguish energy eigenstates by measurements on the discarded
region discussed in the Introduction.

We begin with the exact criterion for erasure correction and then
examine its realization for single connected interval erasures. The main
result is the common-purifier theorem in
Section~\ref{sec:plateau-common-purifier} which shows that a subsystem of the retained region purifies the erased region in exactly the same way for every state in the microcanonical shell, while a separate subsystem carries the entire microscopic quantum information. This gives the
corona--buffer--interior split of the black hole geometry stated in \cite{Gannouji:2025nmh} an algebraic foundation and
explains how the \textit{same} semiclassical black hole geometry can support many
distinct pure microstates. Later sections extend this structure
to disconnected erasures and finite recovery errors.

Stated simply, the section establishes four results. First, a region
can be erased without \textit{loss} exactly when it carries no information about
which state of the shell is present. This is the same as saturating the
Araki--Lieb inequality for the shell, and it means that every
microstate, and every superposition of microstates, looks the same on
the erased region. 

Second, a single interval faces two thresholds. At leading order, it
cannot tell which microstate is present as long as it is shorter than
half the circle. But erasing this region leaves the shell's full quantum state
recoverable from its complement only if the region does not exceed
$L_{\rm UV}$. For a BTZ black hole on a large circle, this scale is
set by the horizon and is of order the thermal length. Between the two
thresholds, information leaks only through the coherences between
microstates, but enough of it to rule out faithful recovery of the
shell. At half the circle no decoder reaches entanglement fidelity above
one half in the large-entropy limit.

Third, the entanglement wedges of the intervals shorter than
$L_{\rm UV}$ sweep out a bulk region outside the horizon, the corona,
which is separated from the horizon by a buffer of fixed proper
thickness. 

Fourth, is the common-purifier theorem which provides the algebraic 
foundation of the corona--buffer--interior split of the black hole geometry, as stated above.

\subsection{The shell, the erased region and the reference}
\label{sec:plateau-information}

Let $\mathcal H_{\mathcal W}$ be a microcanonical shell of a
holographic QFT with energies and conserved charges corresponding
to a given black hole. The shell must be a window rather than
a single energy eigenspace. In a CFT$_2$, the Virasoro descendants of a primary at a given
level have the same energy and momentum, but can be distinguished
by the higher quantum Korteweg--de Vries (qKdV) charges
\cite{BazhanovLukyanovZamolodchikov1996,DymarskyPavlenkoKdVETH}. Their
degeneracy is expected to grow subexponentially with $c$.
Apart from symmetry-related degeneracies, exact degeneracies are
not expected in a chaotic theory. We therefore fix the quantized
momentum and restrict the energy and other conserved charges to
windows that are narrow on thermodynamic scales, but contain
exponentially many states. The dimension of the shell is
$D_{\mathcal W}=e^{S_{\mathcal W}}$, with $S_{\mathcal W}$ given
at leading order by the Cardy formula
\cite{Cardy1986,HartmanKellerStoica} in a CFT$_2$.
We restrict the CFT$_2$ shell to Virasoro primaries, whose qKdV
charges are determined by $h$, $\bar h$ and $c$. This resolves
the descendant degeneracies while changing the shell entropy
only at $O(c^0)$ in the regime considered here
(see Sec.~\ref{sec:regional-kernels}).
We refer to such a window as a \emph{sharp shell}.
The exact information identities derived below, however,
hold for any finite shell.

The width of the window affects the counting
of states and the variation of their regional equilibrium states.
In ETH, equilibrium expectation values vary smoothly with energy
\cite{Srednicki1999,DAlessioEtAl}, as do the equilibrium reduced
density matrices in subsystem ETH
\cite{DymarskyLashkariLiu,GarrisonGrover}.
In CFT$_2$, this smooth dependence extends to the qKdV charges
\cite{LashkariDymarskyLiuCFT,BasuDasDattaPalThermality,
DymarskyPavlenkoKdVETH,DattaKrausMichel}.
It is the fluctuations about these equilibrium states, not their
smooth variation across the window, that ETH predicts to be
exponentially small. Relative entropies respond to this smooth
variation only at second order. For the sharp shells considered
here, neither the entropy corrections nor the equilibrium variation
affects our leading geometric results. In particular, the window
needs not be exponentially narrow. We make its role in the G-ETH
estimates precise in Sec.~\ref{sec:regional-kernels}, and extend
our analysis to wider windows and transitions between nearby
shells in Sec.~\ref{sec:geth-beyond-shell}.

The semiclassical limit is controlled by a large parameter
$\mathcal C$, with shell entropy of order $\mathcal C$. In the
explicit examples below, the theory is a two-dimensional
holographic CFT with equal left- and right-moving central charges
$c$, and $\mathcal C=c$. We denote the circumference of its spatial
circle by $C$, which should not be confused with the large parameter $\mathcal C$.

We introduce a UV regulator so that a spatial partition gives a
Hilbert-space factorization,
\begin{equation}
 \mathcal H_{\rm CFT}=\mathcal H_G\otimes\mathcal H_A,
 \qquad A=\bar G.
 \label{eq:plateau-spatial-partition}
\end{equation}
Here $G$ is the erased region and $A$ is the retained region. All interval lengths and separations are
assumed to be much larger than the regulator scale.

Choose an orthonormal basis
$\{|a\rangle\}_{a=1}^{D_{\mathcal W}}$ of simultaneous eigenstates
of the energy and commuting charges that define the shell. Its equally
weighted microcanonical state and entropy are
\begin{equation}
 \rho_{\mathcal W}
 =\frac{1}{D_{\mathcal W}}\sum_{a=1}^{D_{\mathcal W}}
 |a\rangle\langle a|,
 \qquad
 S_{\mathcal W}=\log D_{\mathcal W}.
 \label{eq:plateau-shell-state}
\end{equation}
We write $D=D_{\mathcal W}$ and define the shell marginals by
$\sigma_X:=\operatorname{Tr}_{\bar X}\rho_{\mathcal W}$.
In particular,
\[
 \sigma_G
 =\operatorname{Tr}_A\rho_{\mathcal W}
 =\frac1D\sum_{a=1}^{D}
   \operatorname{Tr}_A|a\rangle\langle a|.
\]
Unless a state is specified, $S(X)$ means $S(\sigma_X)$;
in particular, $S(AG)=S_{\mathcal W}$.

The Holevo information bounds how much a measurement on a boundary
region can learn about the microstate label~\cite{BaoOoguriMicrostates}.
To test coherent quantum information as well, introduce a reference
system $R$ of dimension $D$ and purify the shell state as
\begin{equation}
 |\Psi\rangle_{GAR}
 =\frac{1}{\sqrt{D_{\mathcal W}}}
 \sum_{a=1}^{D_{\mathcal W}}|a\rangle_{GA}|a\rangle_R.
 \label{eq:plateau-shell-purification}
\end{equation}
Tracing out $R$ gives $\rho_{\mathcal W}$. The correlations
with $R$ retain both the distinguishability of the basis states
and their relative coherences. Equivalently, all information
available in $G$ is encoded in the regional transition kernels
$K_G^{ab}=\operatorname{Tr}_A|a\rangle\langle b|$. Their diagonal
entries are the reduced microstates, and their off-diagonal entries
determine how a superposition reduces to $G$.

\subsection{Exact erasure correction and the entropy deficit}
\label{sec:plateau-exact-recovery}

The erased region must contain no information about the reference
if a single operation on $A$ is to recover every logical state.
Because $GAR$ is pure, $S(GR)=S(A)$ and
$S(R)=S(GA)=S_{\mathcal W}$. Its mutual information therefore obeys
the exact identity
\begin{equation}
 \iota(G)\equiv I(G\!:\!R)_\Psi
 =S_{\mathcal W}+S(G)-S(A) = S(GA)+S(G)-S(A).
 \label{eq:plateau-deficit-identity}
\end{equation}
The right-hand side is the deficit in the Araki--Lieb (AL)
inequality $S(A)-S(G)\le S(AG)$~\cite{ArakiLieb}. This identity
uses the mixed shell state. For an individual pure microstate, $S(A)=S(G)$ instead.

\begin{proposition}[Privacy--Erasure--Recovery Equivalence]
\label{prop:privacy-erasure-recovery}
For the regulated shell encoding, the following conditions are
equivalent: the shell state saturates the Araki-Lieb inequality 
$S(A)-S(G)=S_{\mathcal W}$; the erased region is uncorrelated
with the reference; its transition kernels satisfy
$K_G^{ab}=\delta_{ab}\sigma_G$; and the same recovery operation on
$A$ corrects the erasure of $G$ for every state in the shell,
including states entangled with an auxiliary system.
\end{proposition}
\begin{proof}
By Eq.~\eqref{eq:plateau-deficit-identity}, AL saturation is
equivalent to $I(G\!:\!R)=0$. Mutual information vanishes
precisely when the joint state factorizes, so this is equivalent to
\begin{equation}
 \rho_{GR}=\rho_{\mathcal W,G}\otimes\pi_R,
 \qquad
 \pi_R=\frac{\mathbf 1_R}{D_{\mathcal W}}.
 \label{eq:plateau-exact-decoupling}
\end{equation}
Expanding in the reference basis used in
Eq.~\eqref{eq:plateau-shell-purification} gives
\begin{equation}
 \operatorname{Tr}_A|a\rangle\langle b|
 =\delta_{ab}\,\rho_{\mathcal W,G}.
 \label{eq:plateau-exact-erasure}
\end{equation}
Thus every superposition has the same (state-independent) reduction to $G$.
Equation~\eqref{eq:plateau-exact-erasure} is the Knill--Laflamme
condition for correcting the erasure~\cite{KnillLaflamme}; it
provides a single recovery operation on $A$ for the whole shell.
Conversely, exact correction requires decoupling from the
reference~\cite{SchumacherNielsen1996,KretschmannKribsSpekkens}.
\end{proof}

This is the standard equivalence between exact correction and
privacy of the complementary channel, with the Schumacher--Nielsen
entropy criterion expressed as AL saturation~\cite{KnillLaflamme,
SchumacherNielsen1996,KretschmannKribsSpekkens}.

The AL saturation thus describes two aspects of
one encoding: privacy in the erased region and recovery from its
complement. More general holographic entropy inequalities
constrain which patterns of erasure correction admit a bulk
realization~\cite{CzechShuaiWang2025}. We turn to disconnected
erasures in Section~\ref{sec:disconnected-erasures}.

The leading holographic entropy equality need not hold exactly
at finite entropy. We will use the residual kernels
$E_G^{ab}=K_G^{ab}-\delta_{ab}\sigma_G$ to quantify departures
from exact correction.

\subsection{The single-interval transition and the corona}
\label{sec:plateau-one-interval}

To locate the leading zero set of $\iota(G)$, consider a stationary and asymptotically AdS$_3$ black hole with one connected
outer horizon $H$. Its constant-time exterior is an annulus, with $H$
as the inner boundary, and it is dual to the sharp microcanonical shell with
the energy and conserved charges matching those of the black hole.

Let $S_H^{(0)}$ be the Bekenstein--Hawking entropy of the black hole and
$S_X^{(0)}$ the leading holographic entropy of a boundary region
$X$ as discussed below. The superscript distinguishes these quantities at the leading semiclassical order
from the exact regulated shell entropies. We assume that the regulated shell entropies agree with
their leading geometric values up to bounded corrections
\begin{equation}
 S_{\mathcal W}=S_H^{(0)}+O(c^0),
 \qquad
 S(X)=S_X^{(0)}+O(c^0).
 \label{eq:plateau-leading-matching}
\end{equation} as $c\rightarrow \infty$. In a nonconformal realization the analogous semiclassical limit
uses $\mathcal C$ in place of $c$. Typically, $\mathcal C$ (and $c$) scales as $N^2$, the square of the rank of the gauge group of the theory. 

The holographic prescriptions for the entanglement entropy of a boundary region of a bulk geometry dual to any state are as follows. The Ryu--Takayanagi (RT) prescription, applicable to a static geometry, computes
$S_X^{(0)}$ as the minimum total length of geodesics in $\Sigma$
anchored at the endpoints of $X$ and homologous to $X$,
divided by $4G_N$~\cite{RyuTakayanagi,RyuTakayanagiAspects}. The homology condition
means that the curves and $X$ together bound a bulk region
within $\Sigma$. 
The covariant Hubeny--Rangamani--Takayanagi (HRT) prescription, which generalizes RT beyond static geometries, selects the least-area
extremal surface with the same anchoring, possible disconnected components and homology
conditions~\cite{HubenyRangamaniTakayanagi}. In Wall's
maximin formulation, one first minimizes on each achronal
bulk slice and then maximizes the resulting minimum over
slices~\cite{WallMaximin}. The HRT and Wall prescriptions give identical results for the bulk geometry exterior to the 
outer horizon of a stationary black hole that is dual to the sharp microcanonical shell.

Consider the sharp microcanonical shell of a two-dimensional holographic QFT on a circle, and take $G$ to be one interval of length $g$ and $A$ its complement of length $C-g$. We assume that the stationary black hole geometry is invariant under
spatial translations around the boundary circle, so that
the minimum entropy candidates (of the candidate HRT surfaces) depend only on interval length.
For a boundary arc of length $x$, let $s_0(x)$ be the
smallest entropy contribution among connected geodesics homologous
to that arc \textit{without} the outer  horizon component. This geodesic defining $s_0(x)$ is only an HRT candidate. It is not necessarily the minimum HRT extremal surface for an interval of that length.

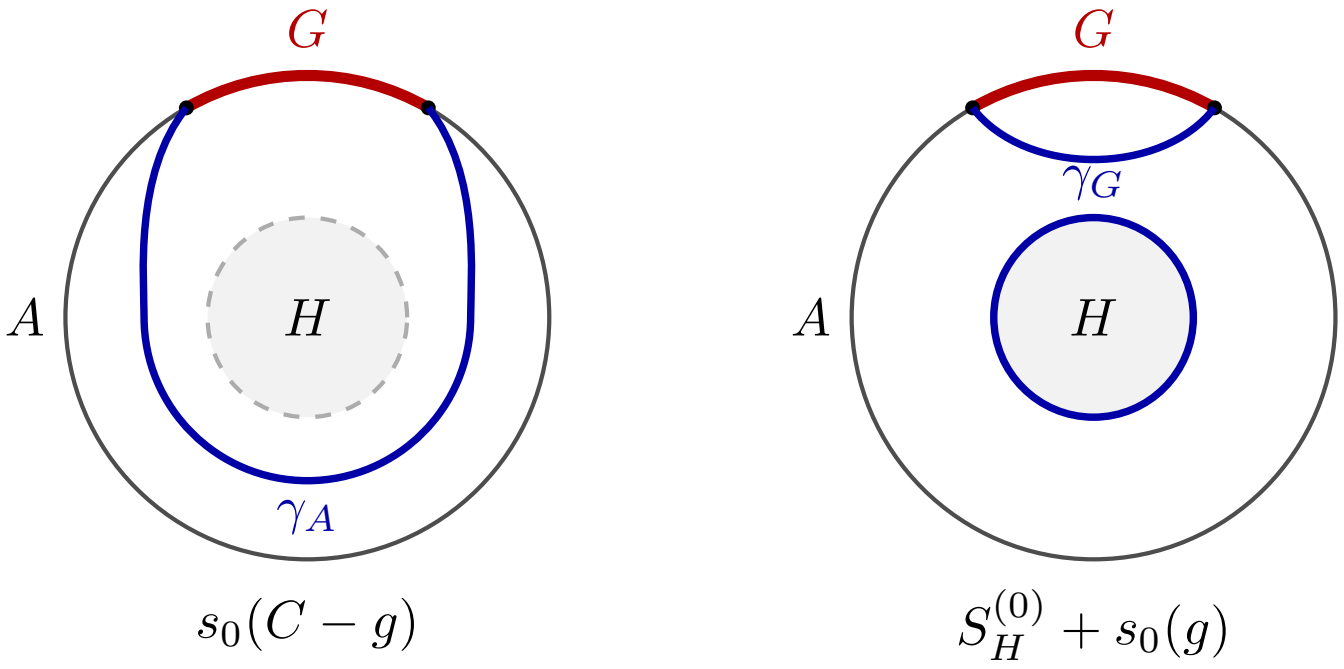
\begin{figure}[t]
 \centering
 \begin{tikzpicture}[x=1cm,y=1cm,font=\small]
  \foreach \shift in {0,5.2}{
   \begin{scope}[xshift=\shift cm]
    \fill[gray!10] (0,0) circle (0.66);
    \draw[black!70,thick] (0,0) circle (1.60);
    \draw[red!70!black,line width=2.1pt]
     (60:1.60) arc[start angle=60,end angle=120,radius=1.60];
    \fill (60:1.60) circle (1.4pt);
    \fill (120:1.60) circle (1.4pt);
    \node[red!70!black] at (0,1.91) {$G$};
    \node at (-1.87,0) {$A$};
    \node at (0,0) {$H$};
   \end{scope}
  }
  \draw[gray!65,dashed,thick] (0,0) circle (0.66);
  \draw[blue!65!black,line width=1.4pt]
   (120:1.60)
   .. controls (-1.15,0.95) and (-1.08,0.25) .. (-1.08,0)
   arc[start angle=180,end angle=360,radius=1.08]
   .. controls (1.08,0.25) and (1.15,0.95) .. (60:1.60);
  \node[blue!65!black] at (0,-1.32) {$\gamma_A$};
  \node at (0,-2.03) {$s_0(C-g)$};
  \begin{scope}[xshift=5.2cm]
   \draw[blue!65!black,line width=1.4pt] (0,0) circle (0.66);
   \draw[blue!65!black,line width=1.4pt]
    (120:1.60) .. controls (-0.45,0.93) and (0.45,0.93) .. (60:1.60);
   \node[blue!65!black] at (0,0.89) {$\gamma_G$};
   \node at (0,-2.03) {$S_H^{(0)}+s_0(g)$};
  \end{scope}
 \end{tikzpicture}
 \caption{The two competing surfaces for the retained interval $A$,
 shown schematically on a static slice. The erased interval $G$ is
 red. On the left, the connected curve $\gamma_A$ passes around the
 horizon, which is dashed because it is not part of that candidate.
 On the right, the candidate consists of the short curve $\gamma_G$
 and the horizon itself. Their entropy contributions agree at
 $g=L_{\rm UV}$.}
 \label{fig:plateau-candidates}
\end{figure}

Eventually, there are two HRT candidates for $A$, one of which is the minimal length element of the HRT candidates in the sector in which they do not contain the outer horizon (defining $s_0(x)$ with $x$ the length of $A$), and the other is that of the sector where each candidate includes the outer horizon component to satisfy the homology requirement. In Fig. \ref{fig:plateau-candidates}, the first candidate is the connected curve spanning $A$ while the other one consists of the curve spanning $G$ together with $H$.  The same alternatives
apply with $A$ and $G$ interchanged, giving
\begin{align}
 S_A^{(0)}
 &=\min\bigl\{s_0(C-g),\ S_H^{(0)}+s_0(g)\bigr\},
 \label{eq:plateau-entropy-A}\\
 S_G^{(0)}
 &=\min\bigl\{s_0(g),\ S_H^{(0)}+s_0(C-g)\bigr\}.
 \label{eq:plateau-entropy-G}
\end{align}
These competing surfaces are illustrated in
Fig.~\ref{fig:plateau-candidates}. Their exchange of dominance is
the origin of the holographic entanglement plateau
\cite{HubenyEtAl}.

Suppose that
\begin{equation}
 s_0(C-g)-s_0(g)\ge S_H^{(0)}.
 \label{eq:plateau-one-gap-condition}
\end{equation}
Then the entropy of $A$ is given by the horizon together with the short
curve spanning the erased gap, while that of $G$ is given by that short curve alone. Their
boundary-anchored geodesic contributions cancel in the difference, giving
\begin{equation}
 S_A^{(0)}-S_G^{(0)}=S_H^{(0)}
 \label{eq:plateau-classical-AL}
\end{equation}
and implying the saturation of the AL inequality at the leading order. Conversely, the minima in
Eqs.~\eqref{eq:plateau-entropy-A}--\eqref{eq:plateau-entropy-G}
give this equality only when
Eq.~\eqref{eq:plateau-one-gap-condition} holds. We call $G$
\emph{geometrically erasable} if this equality holds. In the
interior of this phase, assuming bounded subleading corrections,
Eqs.~\eqref{eq:plateau-deficit-identity}
and~\eqref{eq:plateau-leading-matching} give
\[
 \iota(G)=I(G\!:\!R)=O(c^0).
\]
Thus the extensive part of the reference information vanishes.
Exact correctability requires $\iota(G)=0$ by
Proposition~\ref{prop:privacy-erasure-recovery}. We discuss
the accuracy of approximate recovery in
Section~\ref{sec:regional-common-purification}. The $O(c^0)$
deficit that lifts the
semiclassical plateau is known explicitly in two-dimensional CFT
\cite{ChenLiZhangPlateau}. The corresponding plateau in the Holevo information is also
lifted by subleading corrections, in both the canonical and
microcanonical ensembles~\cite{GuoLinZhangHolevo}.

The microcanonical calculation in~\cite{GuoLinZhangHolevo}
fixes the total energy and includes fluctuations of its
division between the two chiral sectors. These fluctuations
are absent when both chiral energies are fixed. A test of
the exponential diagonal G-ETH bound therefore requires
the Holevo information in the same fixed-charge shell
and microstate basis used in the conjecture.

When $s_0(x)$ is strictly increasing with $x$, the left-hand side of
Eq.~\eqref{eq:plateau-one-gap-condition} decreases with $g$.
There is therefore \textit{at most one} transition. When a root exists, define its length $L_{\rm UV}$ by
\begin{equation}
 s_0(C-L_{\rm UV})-s_0(L_{\rm UV})=S_H^{(0)}.
 \label{eq:plateau-LUV-definition}
\end{equation}
The erased interval is geometrically erasable for $g\le L_{\rm UV}$.
The horizon-containing candidate for $A$ has strictly smaller entropy
when $g<L_{\rm UV}$. At $g=L_{\rm UV}$ the two candidates are
degenerate. Near such transitions the subleading corrections can be
parametrically enhanced~\cite{DongWang2020,MarolfWangWang2020}, so the
estimate $\iota(G)=O(c^0)$ is meant for $g<L_{\rm UV}$, uniformly on
compact subintervals, and the transition point is reached only as a
limit.
Since $S_H^{(0)}>0$,
we have $L_{\rm UV}<C/2$. The physical entropy of an interval
switches to the horizon-containing candidate when its length
reaches $C-L_{\rm UV}$.

For the nonrotating BTZ black hole~\cite{BTZ}, for instance, these statements can
be made explicit. Let $\beta$ be the inverse Hawking temperature,
set $\mu=\pi/\beta$, and write $\epsilon$ for the UV cutoff.
The connected geodesic contribution and horizon entropy are
\cite{RyuTakayanagiAspects,CalabreseCardy,CadoniMelis}
\begin{equation}
 s_0(x)=\frac c3\log\!\left[
 \frac{\sinh(\mu x)}{\mu\epsilon}\right],
 \qquad
 S_H^{(0)}=\frac{c\mu C}{3}.
 \label{eq:plateau-BTZ-entropies}
\end{equation}
The transition equation becomes
\begin{equation}
 \sinh\!\left[\mu(C-L_{\rm UV})\right]
 =e^{\mu C}\sinh(\mu L_{\rm UV}).
 \label{eq:plateau-BTZ-transition}
\end{equation}
Solving it gives
\begin{equation}
 L_{\rm UV}
 =\frac{1}{2\mu}\log\!\left[
 \frac{2}{1+e^{-2\mu C}}\right].
 \label{eq:plateau-BTZ-LUV}
\end{equation}
The regulator cancels from the transition condition. If the circumference is large compared
with the thermal length, then
\begin{equation}
 L_{\rm UV}
 =\frac{\beta\log 2}{2\pi}
 +O\!\left(\beta e^{-2\pi C/\beta}\right).
 \label{eq:plateau-BTZ-thermal-limit}
\end{equation}
Thus enlarging the circle does not allow a
proportionally larger connected erasure. The erased interval
occupies a vanishing fraction of the boundary as $C/\beta\to\infty$.

This scale should be compared with the one at which the
microstates themselves become distinguishable. Each eigenstate
in the shell is pure, so its reduced states on $G$ and $A$ have
equal entropy. We take their common entropy at leading order
to be given by the shorter of the two curves spanning $G$ and $A$~\cite{AsplundBernamontiGalliHartman}. The Holevo information
of the eigenstate ensemble on $G$,
\begin{equation}
 \begin{aligned}
 \chi(G)&=S(\sigma_G)-\frac1{D_{\mathcal W}}\sum_aS(K_G^{aa}),\\
 \chi^{(0)}(G)&=\min\bigl\{s_0(g),\,S_H^{(0)}+s_0(C-g)\bigr\}
 -\min\bigl\{s_0(g),\,s_0(C-g)\bigr\},
 \end{aligned}
 \label{eq:plateau-holevo}
\end{equation}
therefore vanishes at leading order for every $g\le C/2$ and
becomes positive only beyond half the
circle~\cite{BaoOoguriMicrostates,GuoLinZhangHolevo}. Measurements
on any interval shorter than half the circle cannot tell the
microstates apart at this order, in agreement with subsystem ETH
up to half the system~\cite{KudlerFlamRelativeEntropy2021,
DymarskyLashkariLiu,LashkariDymarskyLiuUniversality}. The reference
information behaves differently. For $L_{\rm UV}<g\le C/2$,
\begin{equation}
 \iota^{(0)}(G)=S_H^{(0)}+s_0(g)-s_0(C-g)>0,
 \label{eq:plateau-two-thresholds}
\end{equation}
rising from zero at $L_{\rm UV}$ to $S_H^{(0)}$ at $C/2$.

There are therefore two thresholds. Below $L_{\rm UV}$, the interval
can neither identify the eigenstate nor detect superpositions at
leading order. Between $L_{\rm UV}$ and $C/2$, it still cannot identify
the eigenstate at this order, but it holds an amount of information
about the shell that grows with $c$. Dephasing the reference in the
eigenbasis turns $\iota(G)$ into $\chi(G)$, so $\chi(G)\le\iota(G)$.
In this window the extensive information lost on dephasing is carried
by the coherences between eigenstates. In BTZ the
contrast is stark. On a large circle, eigenstate labels remain hidden
at leading order on half the circle, while the AL plateau extends
only over a thermal length, $\beta\log 2/(2\pi)$ in the nonrotating
case. Hiding which energy eigenstate is present is far easier than
hiding a generic quantum state inside the shell. It is the end of the
Araki--Lieb plateau, identified in~\cite{Gannouji:2025nmh}, that
governs recovery.

This is how the two thresholds arise in G-ETH
(Section~\ref{sec:regional-eth}). The eigenstate labels are carried
by the diagonal kernels $K_G^{aa}$, while the coherences are carried
by the off-diagonal kernels $K_G^{ab}$ with $a\ne b$. For exact
recovery from the complement, the former must all agree with
$\sigma_G$ and the latter must vanish
(Proposition~\ref{prop:privacy-erasure-recovery}). The Araki--Lieb
plateau is therefore where G-ETH requires both diagonal and
off-diagonal suppression.

The scale $L_{\rm UV}$ also defines a bulk region, the \textit{corona} \cite{Gannouji:2025nmh}. The
\emph{entanglement wedge} of a boundary interval $X$ is the
domain of dependence of the spatial region between $X$ and
its minimizing RT curve~\cite{CzechKarczmarekNogueiraVanRaamsdonk,
HeadrickHubenyLawrenceRangamani}. We denote this wedge by
$\operatorname{EW}^{(0)}(X)$, where the superscript indicates
that it is computed in the leading classical bulk geometry.
Following~\cite{Gannouji:2025nmh}, we define the
\emph{corona} by
\begin{equation}
 \mathcal C_{\rm cor}
 =\overline{
 \bigcup_{\substack{X\ {\rm connected}\\ |X|<L_{\rm UV}}}
 \operatorname{EW}^{(0)}(X)}.
 \label{eq:plateau-corona}
\end{equation}
Here the union includes all spatial and time translates of the
intervals, and the overline includes their limiting wedges as
$|X|$ approaches $L_{\rm UV}$. On a static slice, the corona is
the union of the spatial regions enclosed by the RT curves
spanning these intervals. In BTZ, the curves reach farther
inward as their intervals grow, so those of length $L_{\rm UV}$
form its inner envelope. This envelope lies outside the horizon.
The intervening exterior region was called the buffer
in~\cite{Gannouji:2025nmh}, see Fig. \ref{fig:corona-buffer-logical}.

The buffer has a definite size. In nonrotating BTZ, with horizon radius
$r_h$ and AdS radius $\ell_{\rm AdS}$, the geodesic spanning a boundary
interval of length $x$ turns at $r_*=r_h\coth(\mu x)$, a proper distance
$\ell_{\rm AdS}\operatorname{arccosh}\coth(\mu x)$ outside the
horizon~\cite{RyuTakayanagiAspects,CadoniMelis}. At $x=L_{\rm UV}$,
Eq.~\eqref{eq:plateau-BTZ-LUV} gives
$\coth(\mu L_{\rm UV})=(3+e^{-2\mu C})/(1-e^{-2\mu C})$. The buffer
therefore has proper thickness
\begin{equation}
 d_{\mathfrak B}
 =\ell_{\rm AdS}\operatorname{arccosh}
 \frac{3+e^{-2\mu C}}{1-e^{-2\mu C}}
 \;\longrightarrow\;
 \ell_{\rm AdS}\operatorname{arccosh}3\approx1.76\,\ell_{\rm AdS},
 \label{eq:plateau-buffer-thickness}
\end{equation}
where the limit holds when the circle is large compared with the thermal
length. The buffer is thus a slab of fixed size in AdS units,
independent of the temperature, not a thin layer at the horizon. Apart
from an exponentially thin layer at the horizon, it is swept out by the
geodesics of intervals with $L_{\rm UV}<x\le C/2$, the window in which
eigenstate labels remain hidden while coherences leak. The geodesic of a
half-circle interval already turns within a proper distance
$\simeq2\ell_{\rm AdS}e^{-\pi C/(2\beta)}$ of the horizon.

The corona is defined in the black-hole geometry dual to the
microcanonical state. So far, we have considered erasing one
boundary interval at a time. Several intervals may together
reveal information about the microstate through their
correlations, even when each interval separately reveals none
at leading order. Section~\ref{sec:disconnected-erasures} asks which collections can
be erased together and proves that every finite geometrically erasable
union has its wedge in this same corona. Furthermore it will be shown that when the erased components
also have no leading total correlation, the retained region has a
fully connected entanglement wedge (FCEW) where all retained intervals
join one bulk region whose inner boundary contains $H$. 

\subsection{Fixed purification: the operational meaning of the corona--buffer--interior split}
\label{sec:plateau-common-purifier}

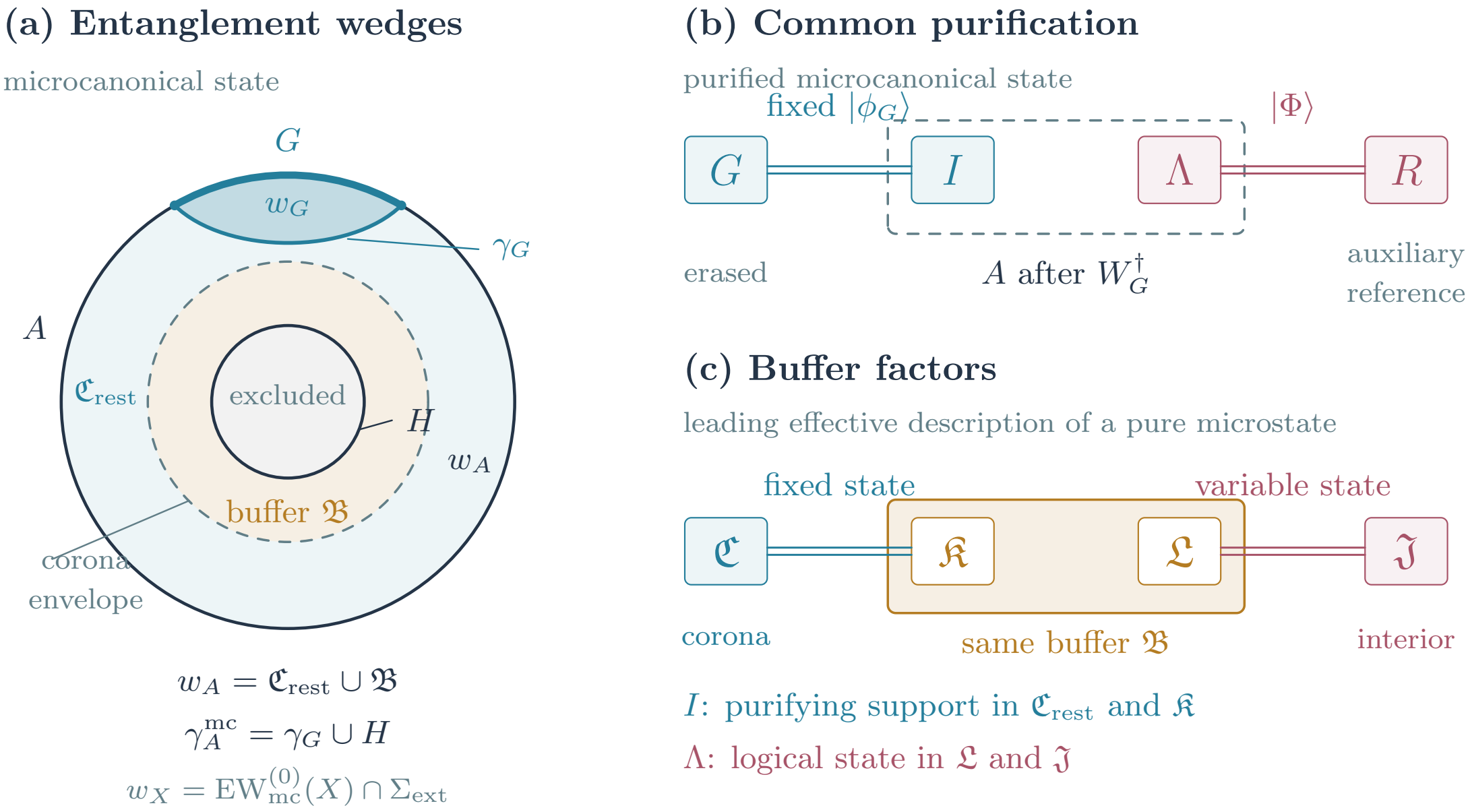
\begin{figure}[t]
\centering
\resizebox{\linewidth}{!}{%
\begingroup%
\definecolor{cpwInk}{HTML}{243447}%
\definecolor{cpwBlue}{HTML}{247E9B}%
\definecolor{cpwGold}{HTML}{B47C22}%
\definecolor{cpwRose}{HTML}{A75267}%
\definecolor{cpwMuted}{HTML}{617E87}%
\begin{tikzpicture}[
  x=1cm,y=1cm,
  font=\fontsize{9}{11}\selectfont,
  line cap=round,line join=round,
  every node/.style={text=cpwInk},
  cpw title/.style={anchor=west,font=\fontsize{10}{12}\selectfont\bfseries},
  cpw part/.style={draw,rounded corners=1.8pt,
    minimum width=.80cm,minimum height=.65cm,inner sep=1pt,
    font=\fontsize{12}{14}\selectfont},
  cpw note/.style={font=\fontsize{8}{10}\selectfont,text=cpwMuted}
]
\path[use as bounding box] (-.10,-3.85) rectangle (14.85,3.95);

\node[cpw title] at (0,3.65) {(a) Entanglement wedges};
\node[cpw note,anchor=west] at (0,3.12) {microcanonical state};
\begin{scope}[shift={(2.9,0)}]
  \fill[cpwBlue!8] (0,0) circle (2.20);
  \fill[cpwGold!12] (0,0) circle (1.36);
  \fill[gray!10] (0,0) circle (.74);
  \fill[cpwBlue!28]
    (60:2.20) arc[start angle=60,end angle=120,radius=2.20]
    .. controls (-.60,1.42) and (.60,1.42) .. (60:2.20)
    -- cycle;
  \draw[cpwInk,line width=.85pt] (0,0) circle (2.20);
  \draw[cpwMuted,dashed,line width=.65pt] (0,0) circle (1.36);
  \draw[cpwInk,line width=.85pt] (0,0) circle (.74);
  \draw[cpwBlue,line width=2pt]
    (60:2.20) arc[start angle=60,end angle=120,radius=2.20];
  \draw[cpwBlue,line width=1.05pt]
    (120:2.20) .. controls (-.60,1.42) and (.60,1.42) .. (60:2.20);
  \fill[cpwBlue] (60:2.20) circle (1.35pt);
  \fill[cpwBlue] (120:2.20) circle (1.35pt);
  \node[text=cpwBlue] at (0,2.54) {$G$};
  \node at (-2.46,.72) {$A$};
  \node[text=cpwBlue] at (0,1.89) {$w_G$};
  \draw[cpwBlue,line width=.45pt] (.58,1.58)--(1.85,1.48);
  \node[text=cpwBlue,anchor=west] at (1.85,1.48) {$\gamma_G$};
  \node[text=cpwBlue] at (-1.76,.10) {$\mathfrak C_{\rm rest}$};
  \node at (1.77,-.60) {$w_A$};
  \node[text=cpwGold] at (0,-1.06) {buffer $\mathfrak B$};
  \node[cpw note,align=center] at (0,.07) {excluded};
  \draw[cpwInk,line width=.45pt] (.69,-.27)--(1.01,-.18);
  \node[anchor=west] at (1.01,-.18) {$H$};
  \draw[cpwMuted,line width=.45pt] (-.96,-.96)--(-2.27,-1.52);
  \node[cpw note,align=center,anchor=west] at (-2.65,-1.78)
    {corona\\envelope};
\end{scope}
\node at (2.9,-2.71) {$w_A=\mathfrak C_{\rm rest}\cup\mathfrak B$};
\node at (2.9,-3.23) {$\gamma_A^{\rm mc}=\gamma_G\cup H$};
\node[cpw note] at (2.9,-3.73)
  {$w_X=\operatorname{EW}^{(0)}_{\rm mc}(X)\cap\Sigma_{\rm ext}$};

\node[cpw title] at (6.60,3.65) {(b) Common purification};
\node[cpw note,anchor=west] at (6.60,3.12)
  {purified microcanonical state};
\draw[cpwMuted,dashed,rounded corners=2.2pt,line width=.65pt]
  (8.72,1.63) rectangle (12.18,2.73);
\node[cpw part,draw=cpwBlue,fill=cpwBlue!8,text=cpwBlue]
  (cpwG) at (7.15,2.25) {$G$};
\node[cpw part,draw=cpwBlue,fill=cpwBlue!8,text=cpwBlue]
  (cpwI) at (9.35,2.25) {$I$};
\node[cpw part,draw=cpwRose,fill=cpwRose!8,text=cpwRose]
  (cpwLambda) at (11.55,2.25) {$\Lambda$};
\node[cpw part,draw=cpwRose,fill=cpwRose!8,text=cpwRose]
  (cpwR) at (13.75,2.25) {$R$};
\draw[cpwBlue,line width=.55pt] (7.55,2.215)--(8.95,2.215);
\draw[cpwBlue,line width=.55pt] (7.55,2.285)--(8.95,2.285);
\draw[cpwRose,line width=.55pt] (11.95,2.215)--(13.35,2.215);
\draw[cpwRose,line width=.55pt] (11.95,2.285)--(13.35,2.285);
\node[text=cpwBlue] at (8.25,2.85) {fixed $|\phi_G\rangle$};
\node[text=cpwRose] at (12.65,2.85) {$|\Phi\rangle$};
\node[cpw note] at (7.15,1.26) {erased};
\node at (10.45,1.25) {$A$ after $W_G^\dagger$};
\node[cpw note,align=center] at (13.75,1.26) {auxiliary\\reference};

\node[cpw title] at (6.60,.30) {(c) Buffer factors};
\node[cpw note,anchor=west] at (6.60,-.22)
  {leading effective description of a pure microstate};
\filldraw[fill=cpwGold!12,draw=cpwGold,rounded corners=2.2pt,line width=.65pt]
  (8.72,-2.05) rectangle (12.18,-.95);
\node[cpw part,draw=cpwBlue,fill=cpwBlue!8,text=cpwBlue]
  at (7.15,-1.45) {$\mathfrak C$};
\node[cpw part,draw=cpwGold,fill=white,text=cpwGold]
  at (9.35,-1.45) {$\mathfrak K$};
\node[cpw part,draw=cpwGold,fill=white,text=cpwGold]
  at (11.55,-1.45) {$\mathfrak L$};
\node[cpw part,draw=cpwRose,fill=cpwRose!8,text=cpwRose]
  at (13.75,-1.45) {$\mathfrak J$};
\draw[cpwBlue,line width=.55pt] (7.55,-1.485)--(8.95,-1.485);
\draw[cpwBlue,line width=.55pt] (7.55,-1.415)--(8.95,-1.415);
\draw[cpwRose,line width=.55pt] (11.95,-1.485)--(13.35,-1.485);
\draw[cpwRose,line width=.55pt] (11.95,-1.415)--(13.35,-1.415);
\node[text=cpwBlue] at (8.25,-.80) {fixed state};
\node[text=cpwRose] at (12.65,-.80) {variable state};
\node[cpw note,text=cpwBlue] at (7.15,-2.30) {corona};
\node[text=cpwGold] at (10.45,-2.33) {same buffer $\mathfrak B$};
\node[cpw note,text=cpwRose] at (13.75,-2.30) {interior};
\node[anchor=west,text=cpwBlue] at (6.60,-2.97)
  {$I$: purifying support in $\mathfrak C_{\rm rest}$ and $\mathfrak K$};
\node[anchor=west,text=cpwRose] at (6.60,-3.48)
  {$\Lambda$: logical state in $\mathfrak L$ and $\mathfrak J$};
\end{tikzpicture}%
\endgroup%

}%
\caption{Common purification and the corona--buffer--interior
interpretation. (a) The microcanonical entanglement wedges on a
static slice. The erased wedge $w_G$ lies in the corona; the
retained wedge $w_A$ contains the remaining corona and the
buffer, and ends at the horizon $H$. (b) Decoding $A$ separates
the fixed purification of $G$ from the logical factor $\Lambda$.
In the purified microcanonical state, $\Lambda$ purifies the
auxiliary reference $R$. (c) In the leading effective bulk
description, $\mathfrak K$ purifies the corona and $\mathfrak L$
purifies the interior. Both belong to the same buffer geometry.
For a particular erasure, $I$ is represented using the remaining
corona together with $\mathfrak K$, while $\Lambda$ is represented
by the interior together with $\mathfrak L$.}
\label{fig:corona-buffer-logical}
\end{figure}

{We now give an operational meaning to the corona--buffer--interior
split of the black-hole geometry shown in Fig.~\ref{fig:corona-buffer-logical}.} First we study how exact recovery allows $A$ to remain entangled with the erased complement $G$ while carrying the logical information of the microstate. 

\begin{theorem}[Exact common purification]
\label{thm:plateau-exact-common-purifier}
Let $\rho_{\mathcal W}$ be the microcanonical state of the
shell and $\sigma_G$ and $\sigma_A$ its reductions to $G$
and $A$, respectively. Let $\Lambda$ be a copy of the
shell Hilbert space, and fix a minimal purification
$|\phi_G\rangle_{GI}$ of $\sigma_G$.

The entropy deficit of the microcanonical state vanishes,
i.e.,
\[
 \iota(G)=S_{\mathcal W}+S(\sigma_G)-S(\sigma_A)=0,
\]
if and only if there exists a state-independent isometry
$W_G:\mathcal H_I\otimes\Lambda\to\mathcal H_A$ such that
every pure state $|\psi\rangle_{GA}$ in the shell admits
the representation
\[
 |\psi\rangle_{GA}
 =(\mathbf 1_G\otimes W_G)
 \bigl(|\phi_G\rangle_{GI}\otimes|\psi\rangle_\Lambda\bigr).
\]
Thus the purification of $G$ is identical for all pure
states in the shell, while the entire quantum information
distinguishing these states resides in the independent
logical factor $\Lambda$.
\end{theorem}

\begin{proof}
The vanishing of the entropy deficit of the microcanonical
state implies that $I(G:R)_\Psi=0$, where
$|\Psi\rangle_{GAR}$ is the purification of
$\rho_{\mathcal W}$. Consequently,
\[
 \rho_{GR}=\sigma_G\otimes\pi_R.
\]
Both $|\Psi\rangle_{GAR}$ and the product state
$|\phi_G\rangle_{GI}\otimes|\Phi\rangle_{\Lambda R}$,
where
\[
 |\Phi\rangle_{\Lambda R}
 =\frac{1}{\sqrt D}\sum_a |a\rangle_\Lambda|a\rangle_R,
\]
are purifications of this same density matrix.
Uniqueness of purification therefore gives an isometry
$W_G$ relating them~\cite{Uhlmann}. Comparing coefficients
in the reference basis establishes the claimed
representation for every basis state and, by linearity,
for every pure state in the shell.

Conversely, if this representation holds for every state
in the shell, the purification of the microcanonical
state satisfies $\rho_{GR}=\sigma_G\otimes\pi_R$.
Hence $\iota(G)=0$.
\end{proof}

When the microcanonical deficit $\iota(G)$ vanishes, the theorem
shows that a subsystem $I$ of the retained region $A$ purifies
$G$ in exactly the same way for every state in the shell.
The joint state $|\phi_G\rangle_{GI}$ remains fixed, while
$\Lambda$ carries the quantum information that distinguishes
the shell states. For a logical density matrix $\omega_\Lambda$,
the corresponding reduced state on $A$ is
\begin{equation}
 \omega_A=W_G(\sigma_I\otimes\omega_\Lambda)W_G^\dagger,
 \qquad
 \sigma_I=\operatorname{Tr}_G|\phi_G\rangle\langle\phi_G|.
 \label{eq:common-purification-retained-state}
\end{equation}
Both $|\phi_G\rangle_{GI}$ and $W_G$ are fixed once the
erased region and the shell are chosen. Applying $W_G^\dagger$
and tracing out $I$ therefore recovers $\omega_\Lambda$ for
any shell state. The tensor product $\mathcal H_I\otimes\Lambda$
describes $\operatorname{im}W_G$ inside $\mathcal H_A$.

Since $|\phi_G\rangle_{GI}$ is pure,
$S(\sigma_I)=S(\sigma_G)$, and hence
\begin{equation}
 S(\omega_A)=S(\sigma_G)+S(\omega_\Lambda).
 \label{eq:common-purification-entropy}
\end{equation}
For the microcanonical state,
$\omega_\Lambda=\mathbf1_\Lambda/D$, so the second term is
$\log D$, reproducing the AL equality. For an individual pure
microstate, $S(\omega_\Lambda)=0$, and the entropy of $A$
comes entirely from its entanglement with $G$.

Applied to the purification of the microcanonical state in
Eq.~\eqref{eq:plateau-shell-purification}, the same decoding gives
\begin{equation}
 (\mathbf1_G\otimes W_G^\dagger\otimes\mathbf1_R)
 |\Psi\rangle_{GAR}
 =|\phi_G\rangle_{GI}\otimes|\Phi\rangle_{\Lambda R},
 \label{eq:common-purification-decoded-shell}
\end{equation}
where $|\Phi\rangle_{\Lambda R}$ is maximally entangled.
Thus $I$ purifies $G$, while $\Lambda$ purifies the auxiliary
reference $R$, as shown in panel~(b) of Fig.~\ref{fig:corona-buffer-logical}.

The common-purifier theorem gives an algebraic foundation for the
corona--buffer--interior split discussed in~\cite{Gannouji:2025nmh}. To see how this is realized
geometrically, consider a connected erasure $G$ with
$|G|<L_{\rm UV}$.
In the leading black-hole geometry of the microcanonical state,
the RT surface of $G$ is the short curve $\gamma_G$, while
that of $A=\bar G$ is $\gamma_G\cup H$.
Their entanglement wedges are the domains of
dependence of the two regions shown on a static slice in
panel~(a) of Fig.~\ref{fig:corona-buffer-logical}. The region $w_G$
lies between $G$ and $\gamma_G$ and belongs entirely to the
corona; its bulk domain of dependence gives the entanglement wedge of $G$. The region $w_A$ occupies the rest of the exterior of the outer horizon,
bounded by $A$, $\gamma_G$ and the horizon $H$; its bulk domain of dependence gives the entanglement wedge of $A$.
Writing $\mathfrak C$ for the corona on this slice and
$\mathfrak C_{\rm rest}$ for its part outside $w_G$, we have
\begin{equation}
 \mathfrak C=w_G\cup\mathfrak C_{\rm rest},
 \qquad
 w_A=\mathfrak C_{\rm rest}\cup\mathfrak B,
 \label{eq:common-purification-wedge-regions}
\end{equation}
where $\mathfrak B$ is the buffer between the corona envelope
and the horizon. 

The bulk entanglement wedge is dual to its corresponding boundary subregion at leading order \cite{JLMS,AlmheiriDongHarlow,KibeMandayamMukhopadhyayReview}. 
{We now make the natural identification of the microstate labels
with those of the black-hole interior, assuming that the corona
is uncorrelated with the interior and the reference taken together.
The buffer must then accommodate both purifications, so that its
codespace factorizes as}
\begin{equation}
 \mathcal H_{\mathfrak B}
 \simeq\mathcal H_{\mathfrak K}\otimes\mathcal H_{\mathfrak L}
 \label{eq:common-purification-buffer-factors}
\end{equation}
as stated in~\cite{Gannouji:2025nmh}. For a typical pure microstate, $\mathfrak K$ purifies the
corona in a state-independent manner, while $\mathfrak L$
purifies the interior, denoted by $\mathfrak J$.
Both factors are supported by the same buffer geometry.
For the chosen erasure, $w_G$ covers only part of the corona,
so its purification uses $\mathfrak C_{\rm rest}$ and
$\mathfrak K$ together. Thus $\mathfrak C_{\rm rest}$ and
$\mathfrak K$ together provide the purifying factor
$I$ in the exact common purification theorem. The logical state in $\Lambda$
is represented by the interior together with $\mathfrak L$;
see panel~(c) of Fig.~\ref{fig:corona-buffer-logical}.
The corona and its purifier thus retain their common state,
while the interior and its buffer partner carry the
microscopic state dependence.

The AL deficit in Eq.~\eqref{eq:plateau-deficit-identity}
determines how privacy and recovery depend on the size of a
boundary interval $X$. Let $x=|X|$, with the scale
$L_{\rm UV}$ fixed by Eq.~\eqref{eq:plateau-LUV-definition}.
For $x\le L_{\rm UV}$, the leading deficit vanishes and
$X$ lies on the geometric privacy plateau. For
$L_{\rm UV}<x<C-L_{\rm UV}$, neither orientation of the
AL inequality is saturated. An interval in this range can
already reveal microscopic information without allowing
complete recovery of the shell state. Once
$x\ge C-L_{\rm UV}$, the complement of $X$ lies on the
privacy plateau, and $X$ enters the geometric recovery regime.

These plateaux locate the privacy and recovery regimes at
leading semiclassical order. Exact privacy of $X$ requires
$\iota(X)=0$, while exact recovery from $X$ requires
$\iota(\bar X)=0$, with both deficits evaluated in the
microcanonical state.
Theorems~\ref{thm:geth-common-purifier}
and~\ref{thm:geth-hereditary-common-purifier}
give the finite-error statement and show how common
purification and recovery are preserved when the erased
region is made smaller.

\section{Disconnected erasures and the ranked gap hierarchy}
\label{sec:disconnected-erasures}

To understand the algebra of forgetting, we must also consider the
erasure of several disjoint intervals. These intervals can carry
information of the microscopic state jointly even when each separately reveals none. The
single-interval bound therefore does not decide whether their union
can be erased. To extend the equivalence of privacy, erasure
and recovery (Proposition~\ref{prop:privacy-erasure-recovery}) to
several intervals, we must compare all HRT candidates, including those
whose curves enclose several erased intervals.

We continue with the spatially homogeneous, stationary black-hole
geometry of Section~\ref{sec:plateau-one-interval}. The exterior region is
an annulus, with the outer horizon $H$ as its inner boundary, and is dual to the microcanonical state.
Throughout the geometric argument, ``erasable'' means that the leading
entropies obey $S_A^{(0)}-S_G^{(0)}=S_H^{(0)}$. We keep the
number of intervals finite and their lengths and separations much
larger than the regulator $\epsilon$. We assume that $s_0(x)$ is strictly
increasing with $x$ (the length of the interval), as in our study of one-interval transition
$L_1=L_{\rm UV}$ in the previous section. Further assumptions
will be stated where needed.

Let us denote the erased intervals by $G_i$ and the retained
intervals between them by $A_i$, in cyclic order. Their lengths
are $g_i$ and $a_i$, respectively, so that
\begin{equation}
 G=\bigcup_{i=1}^m G_i,
 \qquad A=\bar G=\bigcup_{i=1}^m A_i,
 \qquad \sum_{i=1}^m(g_i+a_i)=C.
 \label{eq:erasures-partition}
\end{equation}
We write $\#G=m$ for the number of erased intervals and $|X|$ for
the boundary length of a region $X$. Indices are understood cyclically,
so $G_{m+1}=G_1$. We establish three key results:
\begin{enumerate}
 \item \textbf{A common corona:}
 The entanglement wedge of every geometrically erasable union lies
 in the corona defined by single-interval erasures. Disconnected
 erasures do not enlarge this bulk region.

 \item \textbf{The ranked gap hierarchy:}
 If the retained region has a fully connected entanglement wedge
 (FCEW), the $k$th largest erased interval has length at most $L_k$,
 where $L_1=L_{\rm UV}>L_2>\cdots$. Two erased intervals cannot both exceed
 $L_2$, three erased intervals cannot all exceed $L_3$, and so on, however many
 smaller erased intervals (gaps) are present. These bounds allow unequal lengths
 and separations. Crucially all $L_k$ are determined solely by the conserved charges of the 
 microcanonical shell.

 \item \textbf{Heredity of the fully connected entanglement wedge (FCEW) of the retained (recovery) region:}
If the entanglement wedge of the retained region is fully connected,
it remains fully connected upon adding back any of the erased
intervals in their entirety. In particular, we can leave
the $k$ largest gaps erased and add all the remaining gaps
back to the retained region. The $k$-interval bound must
therefore hold for the $k$ largest gaps of the original
configuration.
\end{enumerate}
The corona is thus unchanged, but the collections of intervals that
can be erased together obey collective restrictions. Section~\ref{sec:maximum-erasure} will determine how large
their total erased length can be.

In Section~\ref{sec:geth-exact-recovery}, we will recover the common corona, the ranked gap hierarchy and FCEW
heredity from the algebraic framework of G-ETH,
using only information inequalities and the leading holographic
entropies.

Phase transitions of multi-interval entanglement wedges have been studied
extensively~\cite{Headrick,HartmanLargeC,BenAmiCarmiSonnenschein2014,HubenyEtAl},
including thresholds for erasure correction and secret sharing in symmetric
configurations~\cite{CzechShuaiWang2025,BaoFuruyaMarch2026,BaoFuruyaMarchSecretSharing2026}.
For $m$ equal, equally spaced gaps, the threshold $L_m$ is the
single-interval threshold~\eqref{eq:plateau-LUV-definition} on a circle
of circumference $C/m$ at the same temperature; for $m=2$, it is the
quantum-correlation length $L_{\rm QC}$ of~\cite{Gannouji:2025nmh}. Our new results concern arbitrary
arrangements. However many erased intervals a boundary anchored geodesic of the HRT surface complex joins, the
boundary interval it encloses never exceeds $L_{\rm UV}$, so
every erasable union has its entanglement wedge in the common corona.
Among arrangements of $k$ gaps where the complement has a FCEW, the symmetric one alone
maximizes the shortest erased length, so $L_k$ bounds them all, and FCEW 
heredity turns these thresholds into ranked bounds on unequal gaps.

\subsection{HRT candidates for disconnected regions}
\label{sec:erasures-planar-channels}

\begin{figure}[t]
 \centering
 \begin{tikzpicture}[x=1cm,y=1cm,font=\small,line cap=round]
  \path[use as bounding box] (-2.65,-2.35) rectangle (8.85,1.65);
  \foreach \shift in {0,6.2}{
   \begin{scope}[xshift=\shift cm]
    \draw[black!65,thick] (-2.25,0)--(2.25,0);
    \draw[red!70!black,line width=2.4pt] (-2,0)--(-.6,0);
    \draw[red!70!black,line width=2.4pt] (.6,0)--(2,0);
    \foreach \x in {-2,-.6,.6,2}{\fill (\x,0) circle (1.2pt);}
    \node[above,red!70!black,font=\footnotesize] at (-1.3,.05) {$G_1\ (g_1)$};
    \node[above,font=\footnotesize] at (0,.05) {$A_1\ (a_1)$};
    \node[above,red!70!black,font=\footnotesize] at (1.3,.05) {$G_2\ (g_2)$};
   \end{scope}
  }
  \node[font=\bfseries\small] at (0,1.45) {(a) Separate gap curves};
  \fill[blue!7] (-2,0)
   .. controls (-1.8,-.8) and (-.8,-.8) .. (-.6,0)--cycle;
  \fill[blue!7] (.6,0)
   .. controls (.8,-.8) and (1.8,-.8) .. (2,0)--cycle;
  \draw[blue!65!black,thick] (-2,0)
   .. controls (-1.8,-.8) and (-.8,-.8) .. (-.6,0);
  \draw[blue!65!black,thick] (.6,0)
   .. controls (.8,-.8) and (1.8,-.8) .. (2,0);
  \node[blue!65!black] at (-1.3,-.89) {$\gamma(G_1)$};
  \node[blue!65!black] at (1.3,-.89) {$\gamma(G_2)$};
  \node at (0,-2.04) {$s_0(g_1)+s_0(g_2)$};
  \begin{scope}[xshift=6.2cm]
   \node[font=\bfseries\small] at (0,1.45) {(b) Curves enclosing both gaps};
   \draw[black!60] (-2,.66)--(-2,.8)--(2,.8)--(2,.66);
   \node[above,font=\footnotesize] at (0,.8) {$X=G_1\cup A_1\cup G_2$};
   \fill[blue!7] (-2,0)
    .. controls (-1.8,-1.75) and (1.8,-1.75) .. (2,0)
    --(.6,0)
    .. controls (.42,-.55) and (-.42,-.55) .. (-.6,0)--cycle;
   \draw[blue!65!black,thick] (-2,0)
    .. controls (-1.8,-1.75) and (1.8,-1.75) .. (2,0);
   \draw[blue!65!black,thick] (-.6,0)
    .. controls (-.42,-.55) and (.42,-.55) .. (.6,0);
   \node[blue!65!black,font=\footnotesize] at (0,-.64) {$\gamma(A_1)$};
   \node[blue!65!black] at (0,-1.59) {$\gamma(X)$};
   \node at (0,-2.04) {$s_0(g_1+a_1+g_2)+s_0(a_1)$};
  \end{scope}
 \end{tikzpicture}
 \caption{Two HRT candidates for $G_1\cup G_2$. The boundary is
 drawn as a line, with the horizon below the displayed region.
 The shading shows the homology region in each case. In (b),
 $\gamma(X)$ encloses both gaps and the intervening interval $A_1$;
 the inner curve $\gamma(A_1)$ excludes that retained interval.
 The entropy contributions are displayed below the panels.
 Theorem~\ref{thm:notes-corona-containment} will bound the whole
 span $X$ by $L_{\rm UV}$ whenever the union is erasable.}
 \label{fig:erasures-two-gap-surfaces}
\end{figure}
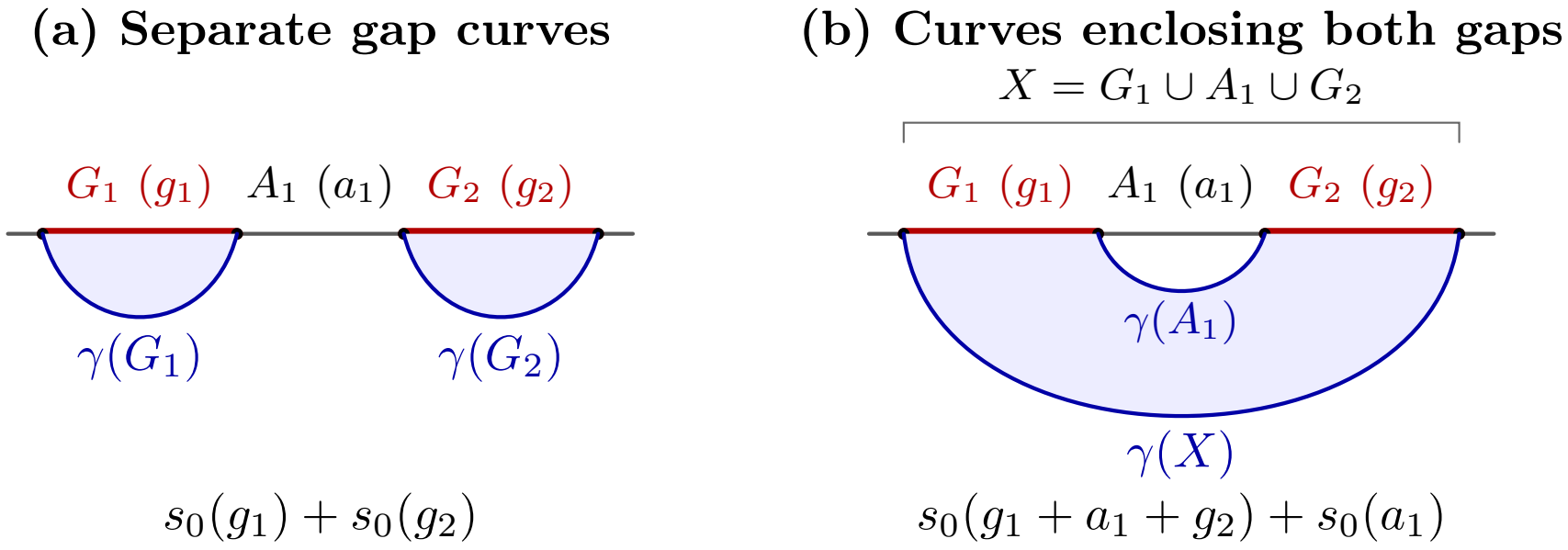

Let us consider first two erased intervals $G_1$ and $G_2$, separated
by a retained interval $A_1$. There are two ways of pairing the
four endpoints as shown in Fig.~\ref{fig:erasures-two-gap-surfaces}.
In panel~(a) each curve encloses one gap. In panel~(b) an outer
curve encloses the whole interval $X=G_1\cup A_1\cup G_2$,
while an inner curve excludes the region between $A_1$ and
its own curve. Denoting by $\gamma(X)$ the connected curve
contributing $s_0(|X|)$, the two candidates contribute
\begin{equation}
 s_0(g_1)+s_0(g_2),
 \qquad
 s_0(g_1+a_1+g_2)+s_0(a_1).
 \label{eq:erasures-two-gap-candidates}
\end{equation}
On a circle the two gaps can also be joined across the other
retained interval $A_2$. These are familiar comparisons in
the two-interval problem~\cite{Headrick,HartmanLargeC,BenAmiCarmiSonnenschein2014}.
For a black-hole geometry, we must also consider candidates
that include the horizon $H$.

For a union $Z$ of $m$ intervals, we need $m$ curves joining
the $2m$ endpoints. The following observation restricts the
possible pairings.

\begin{proposition}[Noncrossing on a minimizing slice]
\label{thm:achronal-noncrossing}
The curves in a minimizing RT configuration on an annular
spatial slice cannot cross. The same holds for an HRT
configuration admitting a maximin representative, on the
achronal slice on which it is minimal.
\end{proposition}

If two curves crossed, we could reconnect them and smooth
the corners to obtain a shorter configuration satisfying the
same boundary and homology conditions. The proof, including
the use of the minimizing slice in the covariant
case~\cite{WallMaximin}, is given in
Appendix~\ref{app:erasure-noncrossing}. Furthermore, the anchored
curves have no extra winding, and the only possible additional
component in a minimum is one copy of $H$. The arguments for
these restrictions are given in
Appendix~\ref{app:erasure-annular-reductions}.

\subsubsection*{Candidates with and without the horizon}

The important simplification is that we need not minimize
separately over all the candidates containing the horizon.
In the annular geometry, the two classes of candidates for
$Z$ are related to those for its complement $\bar Z$.

To see this, consider any candidate for $Z$ that does not
contain $H$. On the bulk slice $\Sigma_{\rm bulk}$, its homology
region is bounded by $Z$ and the anchored curves and does not
reach the horizon. Now consider the rest of the annulus.
This region meets the boundary along $\bar Z$ and reaches
$H$. Its boundary consists of $\bar Z$, the \emph{same}
anchored curves and the horizon. Thus adding $H$ to the
original surface gives a candidate for $\bar Z$. Conversely,
starting with a candidate for $\bar Z$ that contains $H$,
we can remove $H$ and obtain a candidate for $Z$ by taking
the complementary homology region. The horizon is added
when we change the boundary region from $Z$ to $\bar Z$;
it is not added to a candidate for the same region.

We call an allowed configuration of endpoint pairings
(with their spans specified) and its choice of whether to
include $H$ an \emph{HRT channel}. Let $F_Z$ be the minimum
entropy contribution among the channels for $Z$ without $H$.
The above correspondence implies that the minimum among the
channels for $\bar Z$ containing $H$ is $F_Z+S_H^{(0)}$.
Consequently, for the erased region $G$ and the retained
region $A=\bar G$,
\begin{equation}
 S_A^{(0)}=\min\{F_A,\ S_H^{(0)}+F_G\},
 \qquad
 S_G^{(0)}=\min\{F_G,\ S_H^{(0)}+F_A\}.
 \label{eq:erasures-two-sectors}
\end{equation}
Although $F_A$ and $F_G$ depend on the regulator, their
difference does not in the continuum limit, since $A$ and
$G$ have the same endpoints.

The leading Araki--Lieb equality
$S_A^{(0)}-S_G^{(0)}=S_H^{(0)}$ is now particularly easy to
understand. It is saturated precisely when the minimum for
$G$ excludes the horizon and a minimum for $A$ consists of
the same curves together with $H$. In fact, since
$S_H^{(0)}>0$, Eq.~\eqref{eq:erasures-two-sectors} gives the
necessary and sufficient condition
\begin{equation}
 F_A-F_G\ge S_H^{(0)}.
 \label{eq:erasures-AL-condition}
\end{equation}
When this condition holds, $S_G^{(0)}=F_G$ and
$S_A^{(0)}=F_G+S_H^{(0)}$. Equality in
Eq.~\eqref{eq:erasures-AL-condition} allows for a degenerate
minimum for $A$. Thus to decide whether $G$ is geometrically
erasable, we need only compare the horizon-excluding minima
of the two complementary regions.

\subsubsection*{Enumerating the horizon-excluding candidates}
Each anchored curve, together with one of the two boundary
arcs joining its endpoints, encloses a disk excluding $H$.
We call this arc the \emph{span} of the curve. For instance,
the span of the outer curve in panel~(b) of
Fig.~\ref{fig:erasures-two-gap-surfaces} is $X$. The disks
of noncrossing curves are either disjoint or nested. A curve
is \emph{outermost} if its disk is not contained in any other
such disk.

{For each noncrossing pairing we assign to a curve of span $X$
the entropy $s_0(|X|)$, even when the curve by itself does
not minimize the entropy of $X$.
In the covariant case we assume that the comparison curves
admit representatives on the relevant maximin slice with the
same spans and no greater cost.}

\begin{figure}[t]
 \centering
 \begin{tikzpicture}[x=1cm,y=1cm,font=\small,line cap=round]
  \path[use as bounding box] (-3.05,-2.65) rectangle (9.45,1.9);
  \node[font=\bfseries\small] at (0,1.65) {(a) Nested homology regions};
  \fill[blue!8] (-2.5,0)
   .. controls (-2.5,-2.5) and (2.5,-2.5) .. (2.5,0)--cycle;
  \fill[white] (-1.5,0)
   .. controls (-1.5,-1.5) and (1.5,-1.5) .. (1.5,0)--cycle;
  \fill[blue!8] (-.5,0)
   .. controls (-.5,-.55) and (.5,-.55) .. (.5,0)--cycle;
  \draw[black!60,thick] (-2.9,0)--(2.9,0);
  \foreach \left/\right/\mid/\lab in {-2.5/-1.5/-2/Z_1,-.5/.5/0/Z_2,1.5/2.5/2/Z_3}{
   \draw[blue!65!black,line width=2.4pt] (\left,0)--(\right,0);
   \node[above] at (\mid,.43) {$\lab$};
  }
  \foreach \x/\n in {-2.5/1,-1.5/2,-.5/3,.5/4,1.5/5,2.5/6}{
   \fill (\x,0) circle (1.2pt);
   \node[above,font=\scriptsize] at (\x,.02) {$\n$};
  }
  \draw[black!60] (-2.5,.91)--(-2.5,1.06)--(2.5,1.06)--(2.5,.91);
  \node[above,font=\footnotesize] at (0,1.06) {outermost span $X$};
  \draw[blue!65!black,thick] (-2.5,0)
   .. controls (-2.5,-2.5) and (2.5,-2.5) .. (2.5,0);
  \draw[blue!65!black,thick] (-1.5,0)
   .. controls (-1.5,-1.5) and (1.5,-1.5) .. (1.5,0);
  \draw[blue!65!black,thick] (-.5,0)
   .. controls (-.5,-.55) and (.5,-.55) .. (.5,0);
  \draw[black!50,dashed] (-2.85,-.18)--(-2.85,.24);
  \node[anchor=east,font=\scriptsize] at (-2.82,.39) {cut};
  \node[font=\footnotesize] at (0,-2.26) {horizon side};
  \begin{scope}[xshift=6.45cm]
   \node[font=\bfseries\small] at (0,1.65) {(b) A balanced span with $k=3$};
   \fill[blue!8] (-2.5,0)
    .. controls (-2.5,-2.2) and (2.5,-2.2) .. (2.5,0)--cycle;
   \foreach \l/\r in {-1.4/-.55,.55/1.4}{
    \fill[white] (\l,0)
     .. controls (\l,-.7) and (\r,-.7) .. (\r,0)--cycle;
    \draw[blue!65!black,thick] (\l,0)
     .. controls (\l,-.7) and (\r,-.7) .. (\r,0);
   }
   \draw[black!60,thick] (-2.9,0)--(2.9,0);
   \foreach \l/\r/\mid in {-2.5/-1.4/-1.95,-.55/.55/0,1.4/2.5/1.95}{
    \draw[black!80,line width=2.4pt] (\l,0)--(\r,0);
    \node[above] at (\mid,.12) {$a$};
   }
   \foreach \l/\r/\mid in {-1.4/-.55/-.975,.55/1.4/.975}{
    \draw[red!70!black,line width=2.4pt] (\l,0)--(\r,0);
    \node[above,red!70!black] at (\mid,.12) {$g$};
   }
   \foreach \x in {-2.5,-1.4,-.55,.55,1.4,2.5}{\fill (\x,0) circle (1.2pt);}
   \draw[blue!65!black,thick] (-2.5,0)
    .. controls (-2.5,-2.2) and (2.5,-2.2) .. (2.5,0);
   \draw[black!60] (-2.5,.78)--(-2.5,.93)--(2.5,.93)--(2.5,.78);
   \node[above,font=\footnotesize] at (0,.93) {$3a+2g=a+2p$,\quad $p=a+g$};
   \node[font=\footnotesize] at (0,-1.96) {one outer curve and two inner curves};
   \node[font=\footnotesize] at (0,-2.34) {horizon side};
  \end{scope}
 \end{tikzpicture}
 \caption{Outermost spans and the curves inside them.
 (a) The shaded homology region has two components: one joins
 $Z_1$ to $Z_3$, while the other ends on $Z_2$. They lie inside
 the same outermost span $X$. The indicated cut lies in the
 complementary boundary outside that span.
  (b) Each retained interval has length $a$, each erased gap has
  length $g$, and $p=a+g$. The outer span has length $3a+2g=a+2p$.
  The six endpoints require three curves:
 one outer curve and two inside it. Other nestings have the
 same count. This is the counting used in
 Eq.~\eqref{eq:erasures-balanced-block}.}
 \label{fig:erasures-nested-regions}
\end{figure}
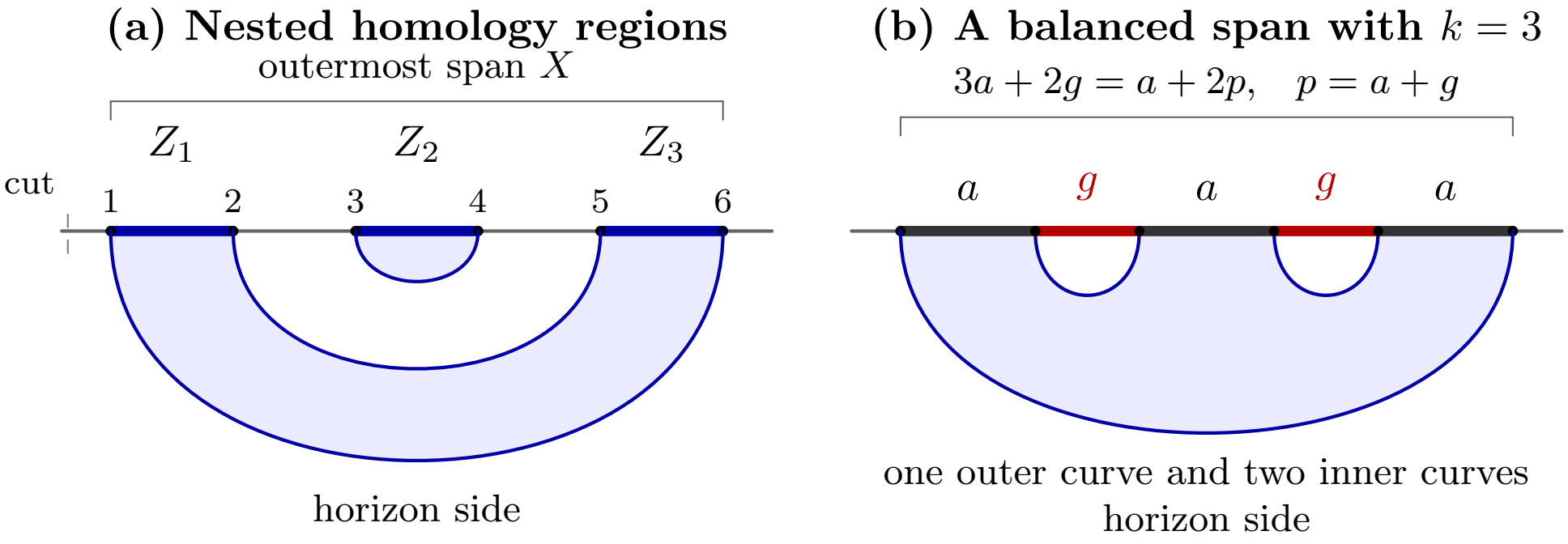

Starting from the horizon side, which is outside the
homology region in this sector, crossing a curve takes us
alternately into and out of the homology region. Thus a
single outermost span can contain several disconnected bulk
components, as illustrated in panel~(a) of
Fig.~\ref{fig:erasures-nested-regions}. An outermost span
containing $k$ intervals of $Z$ always has $2k$ endpoints,
so it requires one outer curve and $k-1$ curves inside it,
regardless of their nesting. Panel~(b) of the same figure
illustrates this counting for three equal retained intervals
separated by equal gaps. We will use these observations for
the corona bound and for the compression of the retained
region in Section~\ref{sec:erasures-total}.

At least one interval of $\bar Z$ lies outside all outermost
spans. Cutting the boundary circle in such an interval (see
panel~(a) of Fig.~\ref{fig:erasures-nested-regions}) reduces
the enumeration to noncrossing pairings of $2m$ ordered
endpoints on a line. We try a cut in each complementary
interval and minimize over the resulting pairings to obtain
$F_Z$. Appendix~\ref{app:erasure-pairing-completeness} shows
why this includes every horizon-excluding minimum, and
Appendix~\ref{app:erasure-pairing-algorithm} gives a recursion
for computing $F_Z$ at fixed endpoints.
{We optimize over the endpoints for two gaps in
Section~\ref{sec:erasures-two-gap} and for any finite number of
gaps in Section~\ref{sec:constructive-bellman}.}

\subsection{The fully connected entanglement wedge for recovery and its boundary criterion}
\label{sec:algebraic-fcew}

For the erased region $G$, we must distinguish information about the
microscopic state from correlations among its components. Geometric
erasability ensures that $G$ contains no information about the microscopic state at leading
order. We will see that correlations among its components also vanish
at this order when the entropy of $G$ is minimized by the geodesics
anchored at the endpoints of the individual erased intervals.

\begin{figure}[t]
 \centering
 \begin{tikzpicture}[x=1cm,y=1cm,font=\small]
  \def\boundaryradius{2.45}
  \def\horizonradius{0.72}

  \fill[blue!9] (0,0) circle (\boundaryradius);
  \fill[white] (0,0) circle (\horizonradius);

  \foreach \angle in {90,210,330}{
   \fill[white]
    ({\angle-22}:\boundaryradius)
    arc[start angle={\angle-22},end angle={\angle+22},
        radius=\boundaryradius]
    .. controls ({\angle+12}:1.58) and ({\angle-12}:1.58)
    .. cycle;
  }

  \draw[black!75,line width=1pt]
   (0,0) circle (\boundaryradius);
  \draw[blue!65!black,line width=1.3pt]
   (0,0) circle (\horizonradius);
  \node[blue!65!black] at (0,0) {$H$};

  \foreach \index/\angle in {1/90,2/210,3/330}{
   \draw[red!70!black,line width=2.5pt]
    ({\angle-22}:\boundaryradius)
    arc[start angle={\angle-22},end angle={\angle+22},
        radius=\boundaryradius];
   \draw[blue!65!black,line width=1.3pt]
    ({\angle+22}:\boundaryradius)
    .. controls ({\angle+12}:1.58) and ({\angle-12}:1.58)
    .. ({\angle-22}:\boundaryradius);
   \fill ({\angle-22}:\boundaryradius) circle (1.3pt);
   \fill ({\angle+22}:\boundaryradius) circle (1.3pt);
   \node[red!70!black] at (\angle:2.85) {$G_{\index}$};
   \node[blue!65!black] at (\angle:1.20)
    {$\gamma(G_{\index})$};
  }

  \foreach \index/\angle in {1/150,2/270,3/30}{
   \node at (\angle:2.85) {$A_{\index}$};
  }

  \fill[blue!65!black] (1.35,0) circle (1.1pt);
  \draw[black!55,thin] (1.35,0)--(3.05,0)
   node[right,black] {$\operatorname{EW}^{(0)}(A)\cap\Sigma_{\rm bulk}$};
 \end{tikzpicture}
 \caption{The fully connected entanglement wedge of the recovery
 region, shown on an annular slice. The erased intervals $G_i$ are red and the retained intervals
 $A_i$ are black. All the $A_i$ meet the same shaded homology region,
 whose inner boundary is $H$. The wedge is connected even though its
 HRT surface consists of the horizon and the three geodesics associated with the individual erased intervals.
 The drawing is schematic.}
 \label{fig:erasures-fully-connected-wedge}
\end{figure}
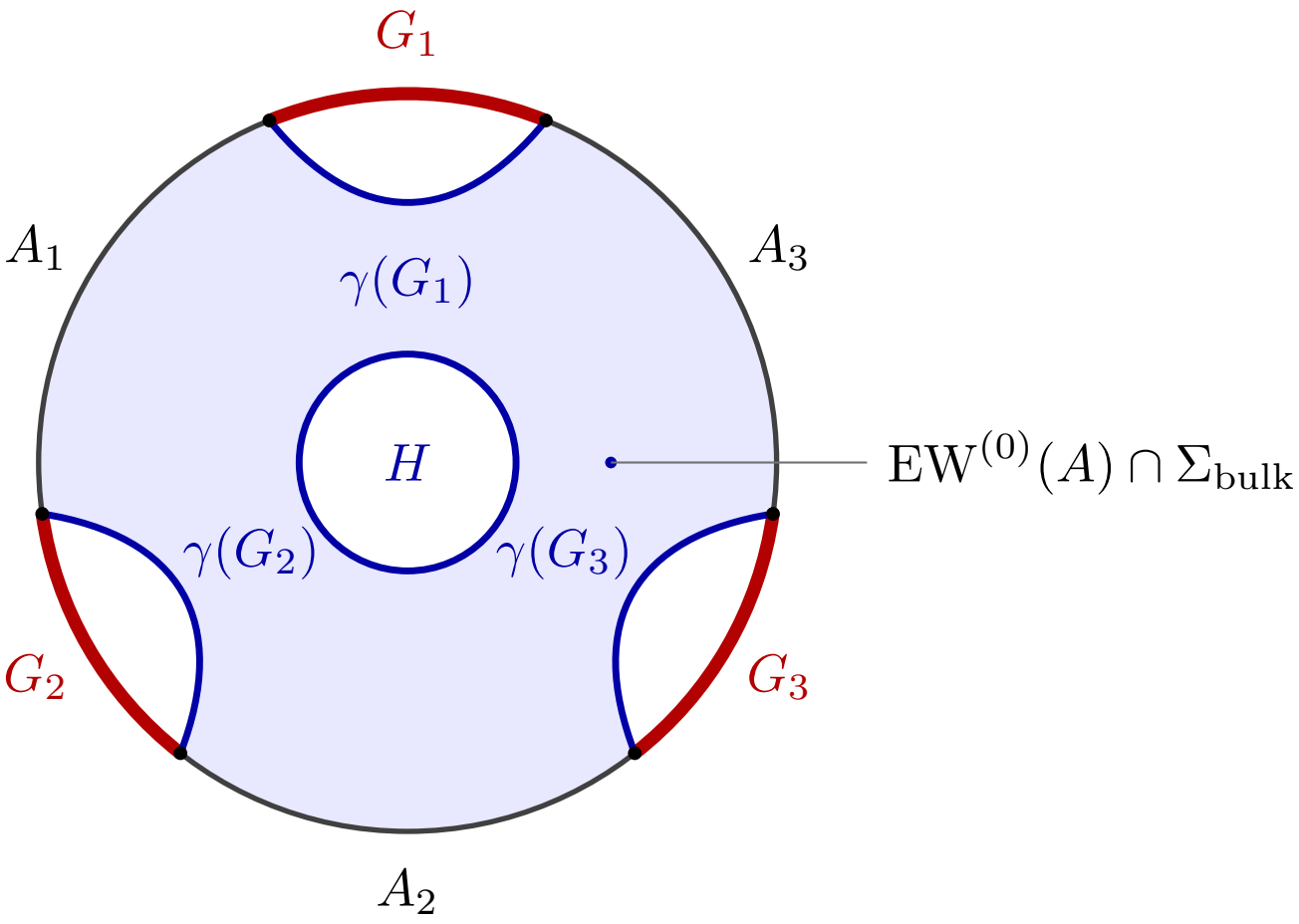

We call a configuration of erased intervals \emph{additive}
if the minimum $F_G$ in the horizon-excluding sector is
attained by the individual geodesics $\gamma(G_i)$, i.e.,
$F_G=\sum_i s_0(g_i)$.
If $G$ is also erasable, a minimizing surface
for $A$ is
\begin{equation}
 \gamma_A=H\cup\bigcup_{i=1}^m\gamma(G_i),
 \qquad
 F_G=\sum_{i=1}^m s_0(g_i).
 \label{eq:erasures-fully-connected}
\end{equation}
As shown in Fig.~\ref{fig:erasures-fully-connected-wedge},
all the retained intervals $A_i$ are connected through a
common bulk region whose inner boundary is the horizon $H$.
We call this the \emph{fully connected phase} of the
entanglement wedge of the recovery region $A$. Note that
the entanglement wedge is fully connected although its HRT
surface consists of $m+1$ disconnected components. We also
include the transition points at which the surface in
Eq.~\eqref{eq:erasures-fully-connected} is one of the minima.

Recall from Sections~\ref{sec:plateau-information}
and~\ref{sec:plateau-exact-recovery} that the information
about the microscopic quantum state available in the
erased region $G$ is measured by its mutual information
$\iota(G)$ with the reference $R$. The vanishing of
$\iota(G)$ ensures that the entire quantum state can be
recovered from $A=\bar G$. However, even when $G$ contains
no information about the microscopic state, its individual
components $G_i$ can be correlated with one another.
These correlations do not obstruct recovery, since they
are the same for every state in the shell.

To characterize the fully connected entanglement wedge
of the recovery region from the boundary point of view,
we therefore need to distinguish two kinds of correlations:
those between the erased region and the reference, and
those among the erased intervals themselves.
The latter are measured by the total correlation
\begin{equation}
 \mathcal T(G)=\sum_{i=1}^m S(G_i)-S(G)
 =D\!\left(\sigma_G\middle\|
           \bigotimes_{i=1}^m\sigma_{G_i}\right),
 \label{eq:algebraic-total-correlation}
\end{equation}
where $D(\rho\|\sigma)$ is the relative entropy and all
$\sigma$'s are reductions of the microcanonical state.
The vanishing of $\mathcal T(G)$ implies that the erased
intervals are completely uncorrelated. Including the reference
as one more system gives the total correlation of
$G_1,\ldots,G_m,R$, which we denote by
\[
 \mathcal T_R(G):=\iota(G)+\mathcal T(G)
 =S_{\mathcal W}+\sum_{i=1}^m S(G_i)-S(GR).
\]
Its relative entropy expression is given in
Eq.~\eqref{eq:app-joint-forgetting-deficit}.

Let us define two families of erasures consisting of
$m$ disjoint intervals purely from the boundary point
of view:
\begin{equation}
 \begin{aligned}
 G\in\mathfrak D_m&:\quad
 \iota(G)=O(\mathcal C^0),\\
 G\in\mathfrak F_m&:\quad
 \iota(G),\ \mathcal T(G)=O(\mathcal C^0),
 \qquad \mathfrak F_m\subseteq\mathfrak D_m.
 \end{aligned}
 \label{eq:erasure-domain-definitions}
\end{equation}
Both families satisfy the criterion for recovery from
$A=\bar G$ at leading semiclassical order. In
$\mathfrak D_m$, however, the erased intervals can have
correlations of order $\mathcal C$, whereas in
$\mathfrak F_m$ these correlations also vanish at leading
order. As we will show below, the vanishing of both quantities
at leading order means that the recovery region $A$ admits an FCEW.

We require the bounds in
Eq.~\eqref{eq:erasure-domain-definitions} to hold uniformly
in a small neighborhood of the endpoints, with constants
independent of $\mathcal C$. In this sense, both families
are stable under small deformations of the erased
intervals.

\paragraph{Conventions for limits:}
This stability requirement fixes how we treat thresholds in the rest of
the paper, and we state the conventions once. A configuration of
intervals is \emph{resolved} if all its interval lengths and separations
are much larger than the regulator $\epsilon$. The families
$\mathfrak D_m$ and $\mathfrak F_m$ are \emph{stable interiors}: their
defining conditions hold at leading order throughout a neighborhood of
the endpoints, with locally uniform control of subleading corrections.
Geometric thresholds, however, are often attained at transitions between
minimizing HRT configurations, on the boundary of these interiors.
Thresholds and suprema are therefore taken over the \emph{phase closure},
as limits of resolved configurations from the stable interiors at a fixed
number of components. When such a limit requires arbitrarily short
intervals, the regulator is removed along it with every interval
remaining resolved; we call this the \emph{resolved regulator-removal
limit}. At fixed spatial resolution these limits are not available.

From an operational point of view, consider observers
who have access to the individual erased intervals and
can also perform joint measurements on them. For an
exactly correctable erasure, even their joint measurements
cannot reveal any information about the microscopic
quantum state. Nevertheless, their measurement outcomes
can be correlated. If both $\iota(G)$ and $\mathcal T(G)$ vanish, the observers
cannot learn anything about the microscopic state, even by
performing joint measurements. Furthermore, the outcomes of
their individual local measurements are statistically
independent. The following theorem relates this stronger
information-theoretic condition to the geometry.

\begin{theorem}[Boundary characterization of the fully
connected entanglement wedge for recovery]
\label{thm:algebraic-fcew}
The erased intervals are mutually uncorrelated and
their union contains no information about the microscopic
quantum state if and only if
\begin{equation}
 \iota(G)=\mathcal T(G)=0
 \quad\Longleftrightarrow\quad
 \rho_{GR}=
 \left(\bigotimes_{i=1}^m\sigma_{G_i}\right)
 \otimes\pi_R.
 \label{eq:algebraic-fcew-factorization}
\end{equation}

In holography, $\mathcal T_R^{(0)}(G)=0$, or equivalently
$\iota^{(0)}(G)=\mathcal T^{(0)}(G)=0$, if and only if there
exists a fully connected
entanglement wedge for the recovery region $A=\bar G$.
In other words, a minimizing HRT surface for $A$ consists
of the horizon and the separate curves around each erased
interval, as in Fig.~\ref{fig:erasures-fully-connected-wedge}.

With bounded and locally uniform subleading entropy
corrections, $\mathfrak F_m$ coincides with the stable
interior of this geometric phase. Transition configurations
are included by taking limits from its interior.
\end{theorem}

\begin{proof}
The vanishing of $\iota(G)$ implies that
$\rho_{GR}=\sigma_G\otimes\pi_R$, while the vanishing of
$\mathcal T(G)$ implies that
$\sigma_G=\bigotimes_i\sigma_{G_i}$.
The converse is immediate, proving
Eq.~\eqref{eq:algebraic-fcew-factorization}.

To establish the geometric correspondence, suppose first
that the leading contribution to $\iota(G)$ vanishes.
Since mutual information cannot increase upon restricting
to a smaller region, its leading contribution also
vanishes for every individual erased interval $G_i$.
Each $G_i$ therefore lies on the single-interval AL
plateau, and its leading entropy is $s_0(g_i)$.

Furthermore, from Eq.~\eqref{eq:erasures-two-sectors},
the vanishing of the leading contribution to $\iota(G)$
implies
\[
 F_A-F_G\geq S_H^{(0)},
 \qquad S_G^{(0)}=F_G.
\]
If the leading contribution to $\mathcal T(G)$ also
vanishes, we obtain
\[
 F_G=\sum_{i=1}^m s_0(g_i).
\]
The first condition ensures that a minimizing HRT surface
for $A$ contains the horizon, while the second ensures
that its remaining components can be chosen to be the
separate curves around each erased interval. Together
they give
\[
 \gamma_A=H\cup\bigcup_{i=1}^m\gamma(G_i),
\]
which defines the fully connected entanglement wedge
of the recovery region.

Conversely, if this configuration minimizes the entropy
of $A$, both conditions are satisfied, and the leading
contributions to $\iota(G)$ and $\mathcal T(G)$ vanish.
The identification of the stable domains then follows
from the assumed bounds on the subleading entropy
corrections.
\end{proof}

Thus the existence of a fully connected entanglement
wedge for the recovery region has a purely boundary
characterization. Recovery alone does not require the
erased intervals to be mutually uncorrelated. The fully
connected entanglement wedge imposes this additional
condition at leading semiclassical order. This distinction
will be crucial for establishing the ranked gap hierarchy.

We emphasize that the $O(\mathcal C^0)$ bounds defining
$\mathfrak D_m$ and $\mathfrak F_m$ do not imply exact
recovery or exact absence of correlations. These require
the corresponding deficits to vanish, rather than just
their leading semiclassical contributions.

\subsection{The common corona and separation of neighboring gaps}
\label{sec:erasures-corona}

A geodesic joining the endpoints of different erased intervals
can reach deeper into the bulk than the geodesics associated
with the individual intervals. Nevertheless, geometric
erasability bounds the length of its entire boundary span,
including the intervening retained intervals. Recall from
Section~\ref{sec:erasures-planar-channels} that the span is
the boundary interval which, together with the geodesic,
encloses a bulk disk excluding the horizon. The bound on
this span explains why disconnected erasures do not enlarge
the corona.

\begin{figure}[t]
 \centering
 \begin{tikzpicture}[x=1cm,y=1cm,font=\small,line cap=round]
  \path[use as bounding box] (-2.7,-3.08) rectangle (8.9,2.95);
  \foreach \shift in {0,6.2}{
   \begin{scope}[xshift=\shift cm]
    \draw[black!65,thick] (0,0) circle (1.9);
    \draw[red!70!black,line width=2.3pt]
     (50:1.9) arc[start angle=50,end angle=80,radius=1.9];
    \draw[red!70!black,line width=2.3pt]
     (100:1.9) arc[start angle=100,end angle=130,radius=1.9];
    \draw[red!70!black,line width=2.3pt]
     (235:1.9) arc[start angle=235,end angle=265,radius=1.9];
    \foreach \a in {50,80,100,130,235,265}{\fill (\a:1.9) circle (1.2pt);}
    \draw[black!35,thick] (100:1.9)
     .. controls (-.18,1.2) and (.18,1.2) .. (80:1.9);
    \draw[black!35,thick] (235:1.9)
     .. controls (245:1.3) and (255:1.3) .. (265:1.9);
    \node[font=\footnotesize,red!70!black] at (140:2.18) {$G_1$};
    \node[font=\footnotesize,red!70!black] at (40:2.18) {$G_2$};
    \node[font=\footnotesize,red!70!black] at (245:2.15) {$G_3$};
    \draw[black!60] (-1.22,2.02)--(-1.22,2.17)--(1.22,2.17)--(1.22,2.02);
    \node[above,font=\footnotesize] at (0,2.17) {$X$, length $x$};
   \end{scope}
  }
  \node[font=\bfseries\small] at (0,2.77) {(a) Original HRT minimum};
  \draw[blue!65!black,line width=1.4pt] (0,0) circle (.57);
  \node[blue!65!black] at (0,0) {$H$};
  \draw[blue!65!black,line width=1.4pt] (130:1.9)
   .. controls (-.78,.55) and (.78,.55) .. (50:1.9);
  \node[blue!65!black,font=\footnotesize] at (1.03,.67) {$\gamma(X)$};
  \node at (0,-2.58) {$S_H^{(0)}+s_0(x)$};
  \begin{scope}[xshift=6.2cm]
   \node[font=\bfseries\small] at (0,2.77) {(b) Complementary HRT channel};
   \draw[black!35,dashed] (0,0) circle (.57);
   \node[black!45] at (0,0) {$H$};
   \draw[blue!65!black,line width=1.4pt] (130:1.9)
    .. controls (-1.47,.96) and (-1.17,.4) .. (-1.17,0)
    arc[start angle=180,end angle=360,radius=1.17]
    .. controls (1.17,.4) and (1.47,.96) .. (50:1.9);
   \node[blue!65!black,font=\footnotesize] at (.65,-1.45) {$\gamma(\bar X)$};
   \node[font=\footnotesize] at (.7,-2.1) {$\bar X$, length $C-x$};
   \node at (0,-2.58) {$s_0(C-x)$};
  \end{scope}
 \end{tikzpicture}
 \caption{The comparison proving the common-corona bound.
 The erased gaps are red; all other boundary intervals belong
 to $A$. The highlighted horizon and outer curve in (a) are
 replaced by the curve spanning $\bar X$ in (b). The inner
 curve below the retained interval between $G_1,G_2$, and
 the curve around $G_3$, remain unchanged and are drawn in grey.
 Their contributions cancel, leaving the comparison displayed
 below the panels. The horizon is dashed in (b) because it no
 longer belongs to the surface. Any intersections in a more
 general comparison are treated on the relevant minimizing slice
 as explained in the proof.}
 \label{fig:erasures-corona-comparison}
\end{figure}
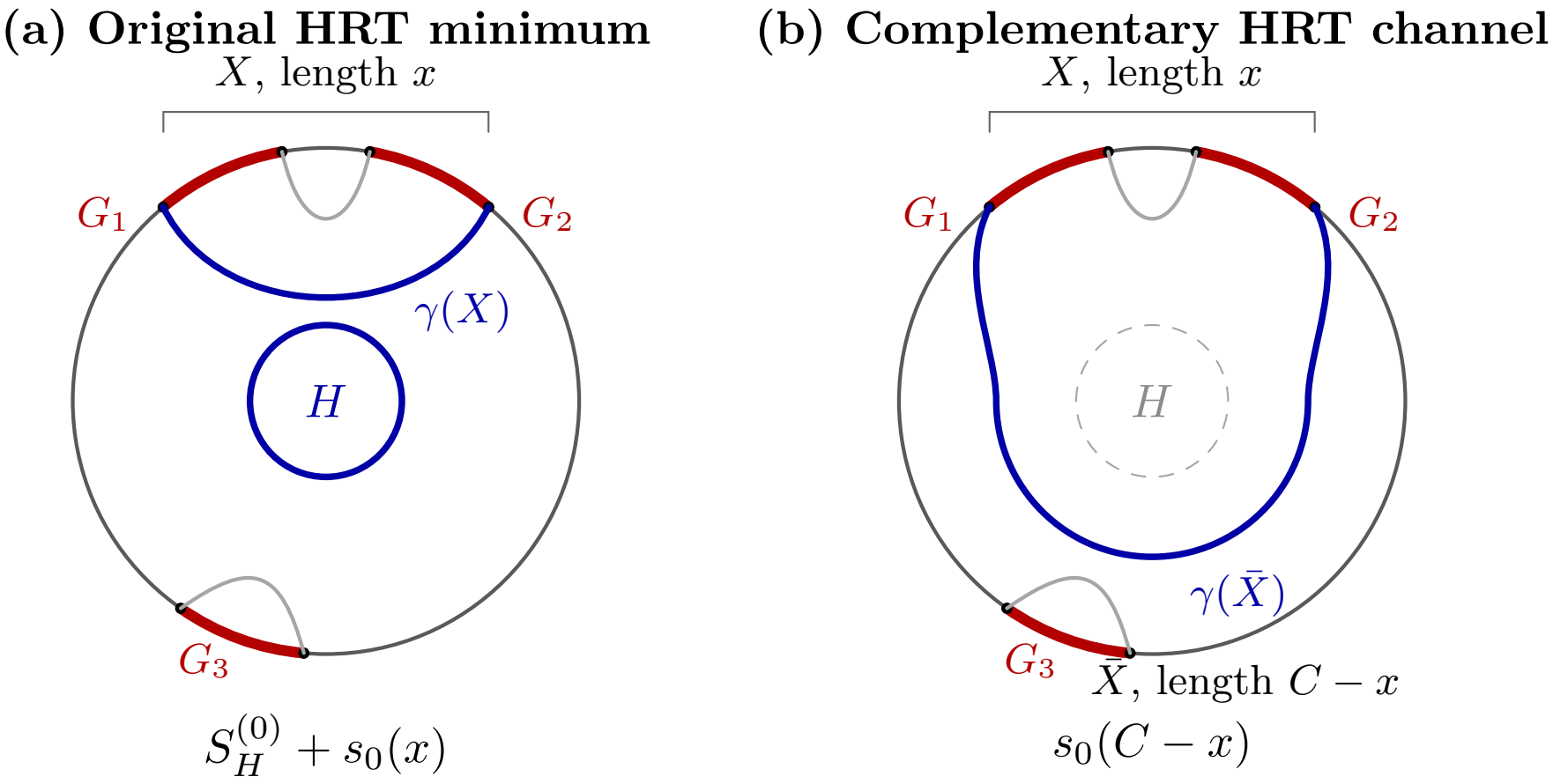

\begin{theorem}[The common corona and the span bound]
\label{thm:notes-corona-containment}
\label{prop:notes-block-hull-bound}
Let $G$ be a geometrically erasable union of finitely many
intervals. The boundary span $X$ of every outermost curve
in a minimizing horizon-excluding configuration for $G$
satisfies $|X|\le L_1$. The inequality is strict if
$F_A-F_G>S_H^{(0)}$.

Consequently, each erased interval has length $g_i\le L_1$,
and $\operatorname{EW}^{(0)}(G)\subseteq\mathcal C_{\rm cor}$.
The closure of the union of the entanglement wedges of all
such erasable regions is precisely the corona. These
results do not require gap additivity.
\end{theorem}
\begin{proof}
Let us consider a configuration of curves attaining $F_G$
for an erasable union $G$, and choose one of its outermost
curves $\gamma(X)$ with boundary span $X$ of length $x=|X|$.
As illustrated in panel~(a) of
Fig.~\ref{fig:erasures-corona-comparison}, $X$ includes
the erased intervals enclosed by the curve as well as
the retained intervals separating them. Since $G$ is
erasable, adding the horizon $H$ to the original
configuration gives an HRT minimum for $A$.

Figure~\ref{fig:erasures-corona-comparison} shows the comparison.
We replace $H$ and the outer curve $\gamma(X)$ by the curve
$\gamma(\bar X)$, leaving all other curves unchanged. This is the
same exchange used for a single interval in
Section~\ref{sec:plateau-one-interval}. The two spanning curves
differ in homology by $H$, so the replacement preserves the
boundary region $A$. Reconnection on the minimizing slice removes
any intersections without increasing the comparison length, as proved
in Appendix~\ref{app:erasure-noncrossing}. Minimality then gives
\begin{equation}
 S_H^{(0)}+F_G
 \le F_G-s_0(x)+s_0(C-x).
 \label{eq:erasures-span-comparison}
\end{equation}
All unchanged contributions cancel. What remains is precisely
the one-interval erasure condition
\eqref{eq:plateau-one-gap-condition}, giving
\begin{equation}
 x\le L_{\rm UV}.
 \label{eq:erasures-span-bound}
\end{equation}
The replacement also lies in the sector without $H$, so
$F_A\le F_G-s_0(x)+s_0(C-x)$.
If $F_A-F_G>S_H^{(0)}$, the one-interval comparison is strict
and $x<L_1$. In particular, every erased interval lies within
an outermost span and hence obeys
\begin{equation}
 g_i\le L_{\rm UV}.
\end{equation}

As illustrated in panel~(a) of
Fig.~\ref{fig:erasures-nested-regions}, the bulk homology
region of $G$ is contained in the union of the disjoint
disks bounded by the outermost curves and their respective
boundary spans. Since each span has length at most
$L_{\rm UV}$, the domain of dependence of each of these
disks belongs to the corona by its definition in
Eq.~\eqref{eq:plateau-corona}, where the closure includes
the limiting case $x=L_{\rm UV}$. It follows that
\begin{equation}
 \operatorname{EW}^{(0)}(G)\subseteq\mathcal C_{\rm cor}.
 \label{eq:erasures-common-corona}
\end{equation}
Conversely, every connected interval used to define the corona is
itself erasable. Taking the closure over all erasable unions with
finitely many components therefore gives exactly $\mathcal C_{\rm cor}$.
This extends the connected-interval result
of~\cite{Gannouji:2025nmh} to disconnected erasures, including
those whose HRT surfaces join several gaps.
\end{proof}

The HRT configuration shown in panel~(b) of
Fig.~\ref{fig:erasures-two-gap-surfaces} suggests a simple
criterion for gap additivity. If the combined length of
two neighboring erased intervals and the retained interval
between them exceeds $L_1$, no outermost curve of an
erasable region can have a boundary span containing both.
If this condition holds for every neighboring pair,
the individual geodesics must minimize $F_G$.

\begin{proposition}[Gap additivity and adjacent separation]
\label{prop:notes-FCEW-characterization}
\label{thm:notes-local-separation}
The retained region $A=\bar G$ has a fully connected entanglement
wedge precisely when
\[
 F_A-F_G\ge S_H^{(0)},\qquad F_G=\sum_i s_0(g_i).
\]
If $G$ is erasable and
\begin{equation}
 g_i+a_i+g_{i+1}>L_1\quad\hbox{for every adjacent pair},
 \label{eq:erasures-adjacent-separation}
\end{equation}
then the retained entanglement wedge is fully connected.
\end{proposition}
\begin{proof}
The second equality ensures that $F_G$ is attained by
the individual geodesics $\gamma(G_i)$.
The first inequality then makes $H\cup_i\gamma(G_i)$ an HRT
minimum for $A$, by Eq.~\eqref{eq:erasures-two-sectors}.
Conversely, a minimum of this form implies both conditions.
If gap additivity fails, a minimizing surface for $G$ has an
outermost span containing at least two neighboring gaps and the
retained interval between them. Its length is at least
$g_i+a_i+g_{i+1}$, contradicting the span bound when
Eq.~\eqref{eq:erasures-adjacent-separation} holds.
\end{proof}

\subsection{Balanced erasures and their thresholds}
\label{sec:erasures-smallest-gap}

The common-corona bound limits the length of each erased interval.
Let us now ask how large $m$ intervals can all be while the retained
entanglement wedge remains fully connected. We seek the largest
value of the shortest gap, allowing both the lengths and the
positions of the intervals to vary.

The optimum is attained by equal gaps with equal separations.
We call this a \emph{balanced configuration} and denote the common
gap length at its threshold by $L_m$. No other arrangement allows
all $m$ gaps to be larger. The common threshold decreases as the
number of erased intervals grows. In the next subsection, these
same scales will bound the ranked lengths in any configuration
for which the recovery region has an FCEW.

To establish this result, we assume that the connected-geodesic
contribution $s_0$ satisfies
\begin{equation}
 s_0'(x)>0,
 \qquad s_0''(x)<0,
 \qquad s_0'(x)\ge\rho_H,
 \qquad \rho_H=\frac{S_H^{(0)}}{C},
 \label{eq:erasures-entropy-assumptions}
\end{equation}
throughout the relevant range of lengths.
Strong subadditivity implies concavity of the physical interval
entropy~\cite{LiebRuskaiSSA,HeadrickTakayanagiSSA}. Here we assume
concavity of the connected branch $s_0$ throughout the range
used, including where it does not give the physical entropy.
The lower bound on its slope is also an assumption; it is not inferred
from strong subadditivity. All three properties hold for the BTZ
entropy in Eq.~\eqref{eq:plateau-BTZ-entropies}, for which $s_0'(x)=(c\mu/3)\coth(\mu x)$ and
$\rho_H=c\mu/3$.

For a balanced configuration, let $p=C/m$ be the period,
$g$ the common erased length and $a=p-g$ the common
retained length. Consider two HRT candidates for $A$.
The first consists of the horizon and the geodesics
$\gamma(G_i)$ associated with the erased intervals,
giving a contribution $S_H^{(0)}+m s_0(g)$.
The second consists of the geodesics $\gamma(A_i)$
associated with the retained intervals, giving a
contribution $m s_0(a)$. Equating these contributions
defines the threshold $L_m$ through
\begin{equation}
 m\bigl[s_0(C/m-L_m)-s_0(L_m)\bigr]=S_H^{(0)},
 \qquad 0<L_m<\frac{C}{2m}.
 \label{eq:erasures-Lm}
\end{equation}
Thus each period contributes $S_H^{(0)}/m$ to the entropy
difference. The left-hand side decreases strictly with $L_m$,
so the root is unique when it exists. We consider values of $m$
for which both $L_m$ and $C/m-L_m$ remain well above the cutoff.
For $m=1$, this is the scale already defined in
Section~\ref{sec:plateau-one-interval}, so $L_1=L_{\rm UV}$.

\begin{theorem}[Balanced Gap Hierarchy]
\label{thm:notes-maxmin}
\label{thm:strict-balanced-hierarchy}
Under the assumptions in Eq.~\eqref{eq:erasures-entropy-assumptions},
if $m$ intervals can be erased while the recovery region has an
FCEW, at least one of them has
length at most $L_m$:
\[
 \min_i g_i\le L_m,
\]
where $L_m$ is defined by Eq.~\eqref{eq:erasures-Lm}.

Equality holds if and only if every erased interval has length
$L_m$ and every intervening retained interval has length $C/m-L_m$.
The balanced configuration is therefore the unique optimum,
up to rotation and relabeling.

The thresholds decrease strictly as the number of gaps increases,
$L_1>L_2>\cdots$, for all $m$ for which $L_m$ and $C/m-L_m$
remain well above the cutoff.
\end{theorem}
\begin{proof}
\emph{The upper bound.}
Let us consider any configuration for which the recovery region
has an FCEW, and denote its shortest
gap by $q=\min_i g_i$. The individual geodesics $\gamma(A_i)$
form an allowed HRT candidate for $A$.
Gap additivity, the erasure condition and monotonicity give
\begin{align}
 S_H^{(0)}+m s_0(q)
 &\le S_H^{(0)}+\sum_i s_0(g_i)
 \le F_A
 \le\sum_i s_0(a_i)
 \nonumber\\
 &\le m s_0\!\left(\frac{\sum_i a_i}{m}\right)
 \le m s_0(C/m-q).
 \label{eq:erasures-smallest-gap-bound}
\end{align}
The last line uses concavity and the fact that the total retained
length is at most $C-mq$. Comparing with
Eq.~\eqref{eq:erasures-Lm} gives $q\le L_m$. Equality forces
every gap to have length $L_m$ and, by strict concavity, every
retained interval to have length $C/m-L_m$.

\emph{Attainment of the bound.}
So far, the threshold equation has been obtained by comparing
only two HRT candidates. We must now establish minimality
against all other candidates for the balanced configuration
with $g\le L_m$, $p=C/m$ and $a=p-g$. Since $a>g$, the
boundary span of every curve in a horizon-excluding
candidate for $G$ has length at least $g$. The individual
geodesics $\gamma(G_i)$ therefore attain $F_G=m s_0(g)$.

Consider next a horizon-excluding candidate for $A$.
As discussed in Section~\ref{sec:erasures-planar-channels},
we can group its curves according to the outermost disks
in which they lie. If the boundary span of an outermost
curve contains $k$ retained intervals, its length is
$ka+(k-1)g=a+(k-1)p$. The corresponding bulk disk contains
$k-1$ additional curves, each with a boundary span of
length at least $g$. This counting is illustrated in
panel~(b) of Fig.~\ref{fig:erasures-nested-regions}. The slope bound and
$s_0(a)-s_0(g)\ge S_H^{(0)}/m$ imply
\begin{equation}
 s_0\bigl(a+(k-1)p\bigr)+(k-1)s_0(g)
 \ge k s_0(g)+\frac{k}{m}S_H^{(0)}.
 \label{eq:erasures-balanced-block}
\end{equation}
Since every retained interval belongs to precisely one
outermost span, the sum of these contributions is at least
$S_H^{(0)}+m s_0(g)$. This lower bound is attained by the
configuration consisting of the horizon and the individual
geodesics $\gamma(G_i)$. The endpoint classification in
Appendix~\ref{app:erasure-pairing-completeness} supplies the same count
for arbitrary inner nestings.
The recovery region thus has a fully connected entanglement
wedge for $g\le L_m$, and
\begin{equation}
 \sup_{\substack{\#G=m\\
       \operatorname{EW}^{(0)}(\bar G)\ \mathrm{fully\ connected}}}
       \min_i g_i=L_m.
 \label{eq:erasures-maxmin-result}
\end{equation}
The equality conditions already established give the unique balanced
maximizer, up to rotation and relabeling.

\emph{Strict ordering.}
Let us now regard the period $p$ as continuous and write the
threshold equation as $s_0(p-L)-s_0(L)=\rho_Hp$.
Differentiation gives
\begin{equation}
 \frac{dL}{dp}
 =\frac{s_0'(p-L)-\rho_H}
 {s_0'(p-L)+s_0'(L)}>0.
 \label{eq:erasures-hierarchy-derivative}
\end{equation}
The numerator is strictly positive. If $s_0'$ reached $\rho_H$
at an interior point, strict concavity would make it smaller
than $\rho_H$ immediately to the right. Since $p=C/m$ decreases
with $m$, it follows that
\begin{equation}
 L_{\rm UV}=L_1>L_2>L_3>\cdots.
 \label{eq:erasures-hierarchy}
\end{equation}
\end{proof}

\subsection{Heredity and the ranked gap hierarchy}
\label{sec:erasures-ranked-hierarchy}

An interval shorter than $L_1=L_{\rm UV}$ is geometrically erasable,
but several such intervals need not be erasable together. The scales
$L_k$, although attained by balanced configurations, constrain every
arrangement for which the recovery region has a fully connected
entanglement wedge. Its $k$th largest gap cannot exceed $L_k$, however many smaller gaps are present.

One gap may therefore approach $L_1$, but two cannot both exceed $L_2$,
three cannot all exceed $L_3$, and so on. Testing each interval against
$L_1$ misses these restrictions. The principal result of this section is the ranked hierarchy, which
bounds the distribution of erased lengths rather than just their
minimum or sum.

This is a restriction on which boundary intervals can be erased
together, not a new radial boundary for each number of intervals.
The entanglement wedges of all such erased regions still lie in the
same corona.
Section~\ref{sec:geth-exact-recovery} gives the boundary reconstruction
of this spatial organization and its consequences for G-ETH.

Why should a threshold obtained for $k$ erased intervals
also constrain a configuration with more than $k$ intervals?
The reason is that adding any of the erased intervals
back to $A$ in their entirety preserves the fully connected
entanglement wedge of the recovery region. We call this
property \emph{heredity}. Although geometric in nature,
it follows most naturally from the boundary characterization
of the fully connected phase established in
Theorem~\ref{thm:algebraic-fcew}.

\begin{theorem}[FCEW Heredity]
\label{thm:FCEW-heredity}
If $A=\bar G$ has an FCEW, restoring any
selection of whole erased intervals preserves this property. For
every nonempty subunion $G_J$ of $k$ components, its larger retained
complement therefore also has an FCEW.
The same
restriction maps $\mathfrak F_m$ into $\mathfrak F_k$, with the boundary
domains defined in Eq.~\eqref{eq:erasure-domain-definitions}.
\end{theorem}
\begin{proof}
Let us denote the remaining erased union by
$G_J=\bigcup_{j\in J}G_j$, with $k=|J|$. Its joint state with $R$
is obtained from $\rho_{GR}$ by tracing out the restored components.
Monotonicity of mutual information and relative entropy gives
\[
 \iota(G_J)\le\iota(G),
 \qquad
 \mathcal T(G_J)\le\mathcal T(G).
\]
For the second inequality, partial trace sends the product reference
$\bigotimes_i\sigma_{G_i}$ in
Eq.~\eqref{eq:algebraic-total-correlation} to
$\bigotimes_{j\in J}\sigma_{G_j}$.

These inequalities are exact boundary statements. If the leading
terms of $\iota(G)$ and $\mathcal T(G)$ vanish, they also vanish
for $G_J$. Theorem~\ref{thm:algebraic-fcew} then shows that the
entanglement wedge of its complement is fully connected, proving geometric
heredity. The stable-domain statement follows in the same way:
small endpoint displacements of $G_J$ extend to small displacements
of the original configuration, so the same uniform bounds pass to
the subunion. No G-ETH assumption is needed for this argument.\footnote{At the regulator, regional kernel residuals also restrict
by partial trace. Their trace norms cannot increase, so a bound on the
original region passes to its subunions at fixed finite component
number. Section~\ref{sec:geth-exact-recovery} applies this fact to G-ETH.}
\end{proof}

\begin{figure}[t]
\centering
\begin{tikzpicture}[x=1cm,y=1cm,font=\small,>=Stealth,
 every node/.style={text=gethInk},line cap=round]
\path[use as bounding box] (-.2,-1.15) rectangle (12.8,3.45);
\node[anchor=west,font=\bfseries] at (0,3.12)
 {(a) Restore the smaller gaps};
\foreach \y in {2.35,1.35,.35}{
 \draw[gethMuted,thick] (0,\y)--(5.2,\y);
 \draw[gethMuted] (0,\y-.08)--(0,\y+.08);
 \draw[gethMuted] (5.2,\y-.08)--(5.2,\y+.08);
}
\foreach \y in {2.35,1.35,.35}{
 \draw[gethRose,line width=4pt] (1.7,\y)--(3.05,\y);
 \draw[gethRose,line width=4pt] (3.95,\y)--(4.9,\y);
}
\foreach \y in {2.35,1.35}{
 \draw[gethRose,line width=4pt] (.1,\y)--(.7,\y);
}
\draw[gethRose,line width=4pt] (1.05,2.35)--(1.35,2.35);
\draw[gethRose,line width=4pt] (3.4,2.35)--(3.55,2.35);
\node[anchor=west,font=\scriptsize] at (5.4,2.35) {$m=5$};
\node[anchor=west,font=\scriptsize] at (5.4,1.35) {$k=3$};
\node[anchor=west,font=\scriptsize] at (5.4,.35) {$k=2$};
\node[text=gethRose,font=\scriptsize] at (.4,1.65) {$g_{(3)}$};
\draw[gethRose] (3.95,.05)--(3.95,-.08)--(4.9,-.08)--(4.9,.05);
\node[below,font=\scriptsize,text=gethRose] at (4.425,-.08) {$g_{(2)}$};
\node[font=\scriptsize,align=center] at (2.6,-.75)
 {surviving gaps keep their positions;\\
 the shortest has length $g_{(k)}$};
\node[anchor=west,font=\bfseries] at (7.0,3.12)
 {(b) Rank controls length};
\draw[->] (7.15,0)--(12.45,0) node[right,font=\scriptsize] {$k$};
\draw[->] (7.15,0)--(7.15,2.8);
\node[rotate=90,font=\scriptsize] at (6.88,1.6) {length};
\foreach \x/\h/\k in {7.75/2.25/1,8.65/1.65/2,9.55/1.15/3,10.45/.72/4,11.35/.36/5}{
 \fill[gethRose!28] (\x-.19,0) rectangle (\x+.19,\h);
 \draw[gethRose,thick] (\x-.19,\h)--(\x+.19,\h);
 \node[below,font=\scriptsize] at (\x,0) {\k};
}
\draw[gethBlue,thick,dashed] (7.75,2.5)--(8.65,2.32)--(9.55,2.16)--(10.45,2.03)--(11.35,1.93);
\node[anchor=west,text=gethBlue,font=\scriptsize] at (11.55,1.93) {$L_k$};
\node[text=gethRose,font=\scriptsize] at (9.55,.67) {$g_{(k)}$};
\node[align=center,font=\scriptsize] at (9.85,-.65)
 {$g_{(k)}\le L_k$,\quad
 $\sum_{k\le r}g_{(k)}\le\sum_{k\le r}L_k$};
\end{tikzpicture}
\caption{The ranked hierarchy follows by restoring erased
 components, without moving the gaps that remain.
 (a) The top row shows five gaps in their spatial order.
 Restoring the two smallest leaves three erased intervals whose
 complement still has an FCEW; restoring the next
 smallest leaves two.
 The shortest surviving gap is $g_{(k)}$ and is bounded by $L_k$.
 (b) The schematic bars show the ranked lengths, not their spatial
 positions. Each lies below its corresponding threshold; the
 bounds on their partial sums follow. No simultaneous saturation
 of all the bounds is implied.}
\label{fig:ranked-gap-hierarchy}
\end{figure}
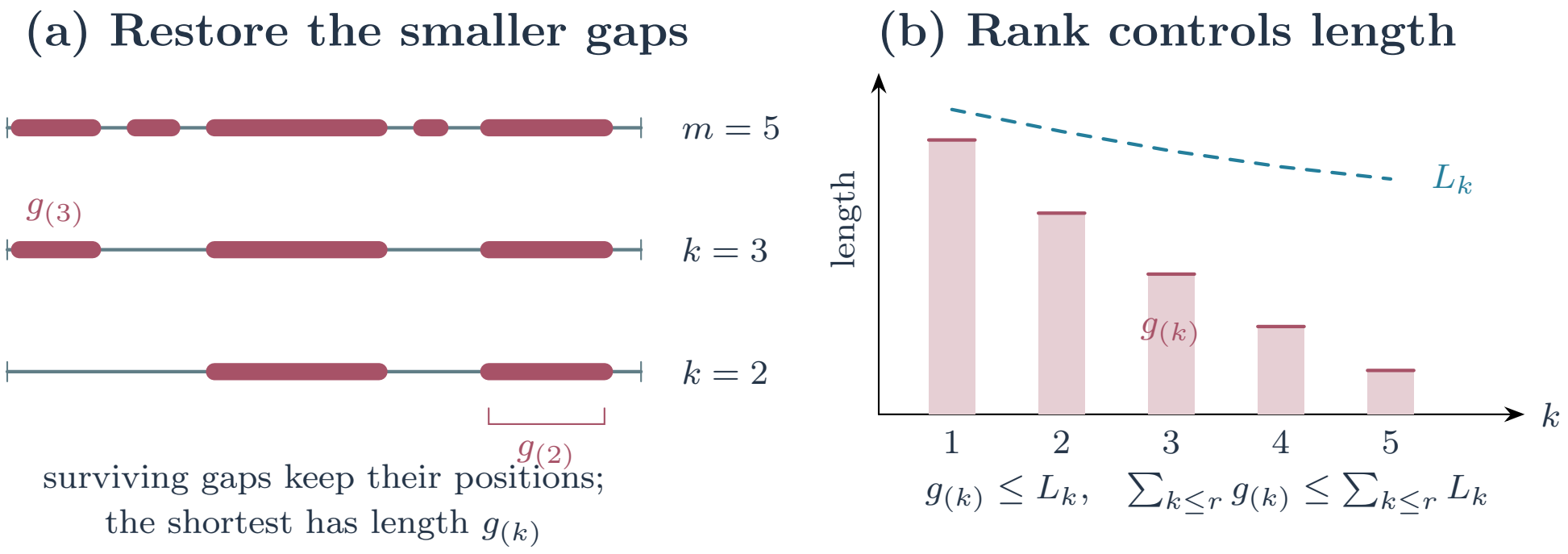

Let us order the erased lengths as
$g_{(1)}\ge\cdots\ge g_{(m)}$ and add all but the $k$
largest erased intervals back to $A$, as illustrated in
panel~(a) of Fig.~\ref{fig:ranked-gap-hierarchy}.
The $k$ remaining erased intervals retain their original
lengths and positions, while some of the retained intervals
merge. By heredity, the new recovery region still has
an FCEW. The shortest of
the remaining erased intervals has length $g_{(k)}$.
Applying the Balanced Gap Hierarchy Theorem to this
configuration gives $g_{(k)}\le L_k$.

For the sharpness statement, we additionally assume the small-interval
form $s_0(x)=\eta\log(x/\epsilon)+O(1)$ with $\eta>0$.
Lemma~\ref{lem:small-hole} then permits sufficiently small erased
intervals to be added within retained intervals. This assumption is not needed
for the upper bounds.

\begin{theorem}[Ranked Gap Hierarchy]
\label{thm:ranked-gap-hierarchy}
\label{thm:notes-ranked erasure}
For $m$ erased intervals whose retained complement has a fully connected
entanglement wedge, let $g_{(1)}\ge\cdots\ge g_{(m)}$ be the ordered
lengths. Then
\begin{equation}
 g_{(k)}\le L_k,\qquad
 \sum_{k=1}^{r}g_{(k)}\le\sum_{k=1}^{r}L_k
 \quad(1\le k,r\le m).
 \label{eq:erasures-ranked-bounds}
\end{equation}
Equivalently, let $N_G(x)=\#\{i:g_i>x\}$ count gaps longer than $x$.
Then
\begin{equation}
 x\ge L_k\quad\Longrightarrow\quad N_G(x)\le k-1.
 \label{eq:erasures-tail-count}
\end{equation}
If $g_{(k)}=L_k$, the $k$ largest gaps form the balanced $k$-interval
maximizer, up to rotation and relabeling. Under the stated UV
hypothesis, each $g_{(k)}$ can approach $L_k$ at any fixed total number
of gaps as the regulator is removed, with every interval remaining
resolved. This individual sharpness does not assert that all ranked
bounds can be saturated simultaneously.
\end{theorem}
\begin{proof}
Let us consider the union of the $k$ largest erased intervals.
Heredity ensures that its complement has a fully connected
entanglement wedge, and its
shortest gap has length $g_{(k)}$. The Balanced Gap Hierarchy Theorem gives
$g_{(k)}\le L_k$. Its equality condition fixes this subunion to be
the balanced $k$-gap configuration. Adding the inequalities bounds
the sum of the $r$ largest gaps. Equivalently, if $x\ge L_k$,
there can be at most $k-1$ gaps longer than $x$, as illustrated in
Fig.~\ref{fig:ranked-gap-hierarchy}(b).

For sharpness at a fixed total of $m\ge k$ gaps, let us begin with
a balanced $k$-gap configuration whose gaps are slightly smaller
than $L_k$. Lemma~\ref{lem:small-hole} allows us to insert $m-k$
sufficiently small erased intervals into the retained intervals while
preserving the fully connected phase. The new gaps can be chosen
shorter than all the original ones, whose lengths remain unchanged.
Thus $g_{(k)}$ can approach $L_k$ at any fixed total number $m$.

Every interval and separation remains well above the cutoff at
each regulated stage. The cutoff is removed only in taking the
supremum, allowing the added gaps to become arbitrarily small.
This is where the extra UV assumption enters.
\end{proof}

The sharpness of each bound separately does not give simultaneous
equality. For example, $g_{(2)}=L_2$ forces the two largest gaps
to be equal, whereas $L_1>L_2$. We will use this observation in
Section~\ref{sec:maximum-erasure}.

Recall that an FCEW of the recovery region requires both
$\iota(G)$ and $\mathcal T(G)$ to vanish at leading order.
A violation of the ranked
bounds need not therefore imply that the erased region
contains information about the microscopic state. It may
simply indicate that its individual components are correlated
at leading order.
Corollary~\ref{cor:AL-ordered-gaps} gives the ranked bound for general
geometrically erasable unions, and Theorem~\ref{thm:AL-FCEW-equivalence}
states when it reduces to the same $L_k$ bounds.

The hierarchy does not require every gap in an $m$-gap configuration
to be shorter than $L_m$. A single gap can still approach $L_1$,
provided the remaining gaps are sufficiently small. The span bound
shows that no finite erasure can exceed this individual-gap limit,
even outside the fully connected phase. The small-hole construction
approaches the same supremum within that phase.

\begin{corollary}[The largest individual erased interval]
\label{thm:notes-maxmax}
For every fixed finite $m$, taking the supremum as the regulator is
removed while every interval remains resolved gives
\begin{equation}
 \sup_{\substack{G\ {\rm erasable}\\\#G=m}}\max_i g_i=L_1.
 \label{eq:erasures-maxmax-sharp}
\end{equation}
The same supremum is obtained when the recovery region is required
to have an FCEW.
\end{corollary}
\begin{proof}
The span bound gives the upper bound. Let us begin with one gap
of length arbitrarily close to $L_1$ from below and insert $m-1$
sufficiently small erased gaps into its retained complement.
Lemma~\ref{lem:small-hole} preserves the fully connected
entanglement wedge of the recovery region at each insertion. The original long gap is unchanged, proving
sharpness. All inserted gaps can remain resolved as the cutoff
is removed.
\end{proof}

\subsection{The BTZ hierarchy and its large-circle limit}
\label{sec:erasures-btz-hierarchy}

Let us evaluate the thresholds for BTZ. The hierarchy remains
strict at finite circumference, but its first finitely many
levels become exponentially close when the circle is large
compared with the thermal lengths.

\subsubsection*{Nonrotating BTZ}
With $\mu=\pi/\beta$, the balanced threshold equation
\eqref{eq:erasures-Lm} is precisely the single-interval equation
of Section~\ref{sec:plateau-one-interval}, with $C$ replaced by
$C/m$. Equation~\eqref{eq:plateau-BTZ-LUV} therefore gives
\begin{equation}
 L_m=\frac{\beta}{2\pi}
 \log\!\left[\frac{2}{1+e^{-2\pi C/(m\beta)}}\right].
 \label{eq:btz-hierarchy-nonrotating}
\end{equation}
The separation from the single-interval threshold is
\begin{equation}
 L_1-L_m
 =\frac{\beta}{2\pi}
 \log\!\left[
 \frac{1+e^{-2\pi C/(m\beta)}}{1+e^{-2\pi C/\beta}}
 \right]
 \sim\frac{\beta}{2\pi}e^{-2\pi C/(m\beta)},
 \qquad m>1,
 \label{eq:btz-hierarchy-collapse}
\end{equation}
where the asymptotic relation holds at fixed $m$ as
$C/\beta\to\infty$. Thus every fixed level approaches the same
length $L_\infty=\beta\log2/(2\pi)$, and $L_m/L_1\to1$.

\subsubsection*{Rotating BTZ}
Let us denote the two chiral inverse temperatures by
$\beta_\pm$ and write $\mu_\pm=\pi/\beta_\pm>0$.
The connected-geodesic contribution and horizon entropy are
\cite{RyuTakayanagiAspects,CadoniMelis}
\begin{equation}
 s_0(x)=\frac c6\log\!\left[
 \frac{\sinh(\mu_+x)\sinh(\mu_-x)}
 {\mu_+\mu_-\epsilon^2}\right],
 \qquad
 S_H^{(0)}=\frac{cC}{6}(\mu_++\mu_-).
 \label{eq:btz-hierarchy-rotating-entropy}
\end{equation}
Substitution into Eq.~\eqref{eq:erasures-Lm}, with $p=C/m$,
gives
\begin{equation}
 \prod_{\sigma=\pm}\bigl(e^{2\mu_\sigma L_m}-1\bigr)
 =
 \prod_{\sigma=\pm}
 \bigl[1-e^{-2\mu_\sigma(p-L_m)}\bigr].
 \label{eq:btz-hierarchy-rotating}
\end{equation}
The cutoff and central charge cancel. This equation determines
$L_m$ uniquely in $0<L_m<p/2$ and reduces to
Eq.~\eqref{eq:btz-hierarchy-nonrotating} when
$\beta_+=\beta_-=\beta$.

When $p$ is large compared with both chiral thermal lengths,
the right-hand side approaches one. All fixed levels, including
$L_1$, therefore approach the same positive root $L_\infty$ of
\begin{equation}
 \bigl(e^{2\mu_+L_\infty}-1\bigr)
 \bigl(e^{2\mu_-L_\infty}-1\bigr)=1,
 \qquad\text{or equivalently}\qquad
 e^{-2\mu_+L_\infty}+e^{-2\mu_-L_\infty}=1.
 \label{eq:btz-hierarchy-rotating-limit}
\end{equation}
The longer chiral thermal length controls the approach. At
fixed $m>1$ and fixed $\beta_\pm$, expansion of
Eq.~\eqref{eq:btz-hierarchy-rotating} gives
\begin{equation}
 0<L_1-L_m
 =O\!\left(\kappa^{-1}e^{-\kappa C/m}\right),
 \qquad
 \kappa=2\min(\mu_+,\mu_-)
       =\frac{2\pi}{\max(\beta_+,\beta_-)}.
 \label{eq:btz-hierarchy-rotating-collapse}
\end{equation}

The collapse to $L_1$ is therefore asymptotic, not an equality
at finite circumference. Nor is it uniform in the number of
gaps: it requires $C/m$, rather than $C$ alone, to be large
compared with the thermal lengths. For a rotating black hole,
both chiral sectors must satisfy this condition.

Section~\ref{sec:geth-exact-recovery} reconstructs the hierarchy from
the boundary information conditions and the leading interval entropies,
and shows how G-ETH bounds are inherited on these regions. 

\section{Maximum erasure and recovery from fragmented regions}
\label{sec:maximum-erasure}

In the previous section, we established a hierarchy bounding
the lengths of the individual erased intervals when the recovery
region has a fully connected entanglement wedge. We now seek
the largest total length that can be erased in at most $m$ intervals.
As we will see, maximizing the total erased length is quite
different from maximizing the length of the shortest erased
interval. Remarkably, although we need not require the
entanglement wedge of the recovery region to be fully connected,
it is always possible to choose a fully connected wedge at the
maximum. In the continuum, for any fixed finite $m$, every
maximizer contains precisely one gap of length $L_{\rm UV}$,
the largest interval we can erase on its own. We can find the
remaining gaps by solving a succession of two-interval problems.

To see how such a simplification comes about, suppose that we
can recover the microscopic quantum state from a fragmented
region of the boundary. How much more of this region can we
erase without compromising recovery? Erasing another interval
can make additional information about the microscopic state
accessible to an observer who already has access to the erased
intervals. Even if the new interval reveals no microscopic
information on its own, its correlations with the previously
erased intervals could reveal such information.

Crucially, we can bound this additional information using only
three entropies within a single retained interval $X$. Let $J$
lie strictly inside $X$, let $X^c$ denote the physical complement
of $X$, and let $R$ purify the microcanonical state. Since $X^cR$
purifies $X$, the local Araki--Lieb deficit of the proposed
erasure is
\[
 \delta_X(J)=S(X)+S(J)-S(X\setminus J)=I(J:X^cR).
\]
It measures the correlation of $J$ with the exterior of $X$ and
the reference taken together. In fact, it bounds the sum of the
additional information about the microscopic state available
to the observer and the increase in the total correlation among
the erased intervals.

Adding the bounds for successive erasures gives an information
budget for an arbitrarily fragmented recovery region. We can
thus bound the recovery error without computing the entropy of
the entire retained region at every step. 

At leading semiclassical order, the same deficit gives a local
criterion for further erasure. Once we have erased an interval
of length $L_{\rm UV}$, no retained interval $X$ can be longer
than $C-L_{\rm UV}$. As we will show, to determine whether the
local deficit vanishes at this order, we need only compare the
two competing surfaces for the two intervals left in $X$ on
erasing $J$. We can therefore optimize subsequent erasures
independently within each of these intervals, once we have
decided how many further erasures to make in each.

Why should optimizing over erasures allowed by a sufficient
local criterion give the global maximum? By considering all
possible ways of restoring subsets of the erased intervals,
we derive necessary conditions which force every maximizing
arrangement to admit a sequence of erasures satisfying the
local criterion.

Can we make the total retained length arbitrarily small by
increasing the number of erased intervals? Reconstruction from
fractal boundary regions was established through
uberholography~\cite{PastawskiPreskill} and extended to thermal
and mixed-state settings~\cite{AgeevUberholography,
BaoNaskarFractal,BhattacharjeeNaskar}. Here we use the same
local criterion to construct a sequence in which the retained
length approaches zero while the entanglement wedge of the
recovery region remains fully connected.

The information budget is particularly important in this
limit. Although the leading geometric criterion may be
satisfied at every stage, the subleading deficits can
accumulate as the number of erased intervals grows.
In Section~\ref{sec:geth-cantor-paradox} we examine what
control of these corrections would suffice for recovery at
every finite stage and what remains to be established for
the limiting set.

We retain the geometric assumptions of
Section~\ref{sec:disconnected-erasures}, including their
applicability to nonconformal QFT$_2$ under the conditions
specified there. Additional assumptions about the
short-distance behavior of the entropies will be stated
where needed.
\subsection{Maximum erased length and retained price}
\label{sec:erasures-total}

For an erased region $G$, let $\#G$ denote its number of connected
components and $|G|$ their total length. Let us denote the supremum of
the total length of at most $m$ geometrically erasable intervals by
\begin{equation}
 E_{\le m}^{\max}
 =\sup\bigl\{|G|\ \big|\ G\ \text{geometrically erasable},
                  \ 1\le\#G\le m\bigr\}.
 \label{eq:erasures-total-definition}
\end{equation}
We take a supremum to allow for gaps shrinking to zero along a
maximizing sequence. Let $E_{\le m}^{\rm FC}$ denote the corresponding
supremum when we require the recovery region to admit a fully connected
entanglement wedge (FCEW).

Following Pastawski and Preskill~\cite[Definition~4]{PastawskiPreskill},
the \emph{price} of a logical algebra is the size of the smallest
physical region on which all its operators can be reconstructed.
With length as the measure of size, we call $C-E_{\le m}^{\max}$
the \emph{geometric retained price}. This is the infimum of the
length retained under the leading AL equality. The accuracy of
quantum recovery at finite entropy is a separate question.

Recall from Section~\ref{sec:erasures-planar-channels} that
the boundary span of an outermost curve can contain several
erased intervals and the retained intervals between them,
as illustrated in panel~(a) of
Fig.~\ref{fig:erasures-nested-regions}. Let us erase these
intervening retained intervals, thereby merging the erased
intervals into a single one. We call this operation
\emph{compression}. Since compression can reduce the number of
gaps, we allow at most $m$ gaps in Eq.~\eqref{eq:erasures-total-definition}.
The following theorem establishes
that compression preserves geometric erasability.

\begin{theorem}[Maximum erasure and compression]
\label{thm:notes-block-compression}
\label{thm:Emax-bounds}
Under the geometric and interval-entropy assumptions of
Section~\ref{sec:disconnected-erasures}, let $G$ be geometrically
erasable. Replacing $G$ by the union of the outermost spans of any
of its minimizing horizon-excluding configurations preserves geometric
erasability. This compression leaves a recovery region with an FCEW,
erases at least as much length and uses at most as many gaps. Hence
\begin{equation}
 E_{\le m}^{\max}=E_{\le m}^{\rm FC}.
 \label{eq:erasures-total-FC}
\end{equation}
Every configuration attaining this supremum has a recovery region
with an FCEW. For each $m$ for which
the balanced configuration is resolved,
\begin{equation}
 mL_m\le E_{\le m}^{\max}
 \le\min\!\left\{C,\ \sum_{k=1}^m L_k\right\}
 \le\min\{C,\ mL_1\}.
 \label{eq:erasures-total-bounds}
\end{equation}
\end{theorem}
\begin{proof}
Let us choose a minimizing horizon-excluding configuration
for a geometrically erasable region $G$. We perform
compression by erasing the intervening retained intervals
in the boundary spans of all its outermost curves.
The new erased region $G'$ is thus the union of these
boundary spans and satisfies
\begin{equation}
 G\subseteq G',\qquad |G'|\ge|G|,\qquad \#G'\le\#G.
 \label{eq:erasures-compression}
\end{equation}
Let $A'=\bar G'$ and let $B=A\setminus A'$ consist of the retained
pieces that compression erases. Denote the sums of the contributions
of the outermost and nested curves by $O$ and $N$, respectively.
Since $G$ is erasable, $S_A^{(0)}=S_H^{(0)}+O+N$. The outermost
curves together with the horizon give a candidate for $A'$. Within
each outermost disk, crossing the nested curves takes us alternately
into and out of the part homologous to $B$. These nested curves
therefore give a candidate for $B$. By subadditivity,
\[
 S_H^{(0)}+O+N=S_A^{(0)}
 \le S_{A'}^{(0)}+S_B^{(0)}\le S_H^{(0)}+O+N .
\]
Both candidates must minimize. In particular, the horizon and
the individual curves around the compressed gaps minimize for $A'$,
which proves the FCEW assertion.

Compression proves $E_{\le m}^{\max}\le E_{\le m}^{\rm FC}$; the reverse
inequality follows because the latter optimization uses a subset of
the allowed configurations. We need ``at most $m$'' because the
operation can merge gaps. The balanced configuration gives the lower
bound in Eq.~\eqref{eq:erasures-total-bounds}. The ranked inequalities
bound the sum of the $n\le m$ gaps after compression by
$\sum_{k=1}^nL_k\le\sum_{k=1}^mL_k$. Their individual bounds need not
be attained by the same configuration, so the sum is only an upper
bound.

Finally, suppose that in a configuration attaining the
supremum, the boundary span of an outermost curve contains
a retained interval of positive length. Compression would
allow us to erase this interval as well, contradicting
optimality. Every configuration attaining the supremum
must therefore have a recovery region with a fully
connected entanglement wedge.
Corollary~\ref{cor:exact-atmost} below addresses the case
of exactly $m$ erased intervals.
\end{proof}

\paragraph{The number of erased intervals:}
Compression may reduce the number of erased intervals
to fewer than $m$. We can restore their number by erasing
additional intervals of arbitrarily small length, provided
that the spatial resolution is not kept fixed.

\begin{lemma}[Adding a short erased interval]
\label{lem:small-hole}
Assume $s_0(x)=\eta\log(x/\epsilon)+O(1)$ at short distances, with
$\eta>0$. If the recovery region has a fully connected entanglement
wedge, a sufficiently short interval can be erased from the interior
of any retained component while preserving that property. The entropy comparisons
use one regulator $\epsilon$, with the new interval and its separations
much larger than $\epsilon$.
\end{lemma}
The logarithmic behavior of the entropy at short distances
favors the HRT candidate containing the geodesic associated
with the newly erased interval $J$.
Appendix~\ref{app:erasure-small-hole} establishes this
comparison and its validity for the entire recovery region.
Note that we take $|J|\to0$ with $\epsilon/|J|\to0$.
At fixed spatial resolution, we cannot erase intervals
of arbitrarily small length.

Let us denote the supremum for exactly $m$ gaps by $E_m^{\rm AL}$,
and the corresponding supremum restricted to recovery regions with a
fully connected entanglement wedge by $E_m^{\rm FC}$. Both use the
continuum limit just specified.
\begin{corollary}[Exactly and at most $m$ gaps]
\label{cor:exact-atmost}
Under the short-distance hypothesis of Lemma~\ref{lem:small-hole},
\begin{equation}
 E_m^{\rm AL}=E_m^{\rm FC}
 =E_{\le m}^{\max}=E_{\le m}^{\rm FC}.
 \label{eq:Emax-exact-atmost}
\end{equation}
The equality between the two suprema allowing at most $m$ gaps follows
from compression alone, and also holds at fixed resolution whenever
compression leaves all intervals and separations above that scale.
\end{corollary}
The additional erased intervals can have arbitrarily small total length,
so they do not change the limiting optimum. Appendix~\ref{app:erasure-fixed-number}
gives the supremum argument. Inserting a retained interval into an
erased gap is a different operation and is not used here.

\begin{corollary}[Positive retained price at fixed gap number]
\label{prop:finite-component-price}
Under the short-distance logarithm of Lemma~\ref{lem:small-hole},
\[
 E_{\le m}^{\max}<C\qquad\text{for every fixed finite }m.
\]
\end{corollary}
To understand this result, suppose that the total retained
length could approach zero while keeping the number of
erased intervals finite. Eventually, two erased intervals
of nonvanishing length would be separated by an arbitrarily
short retained interval. The HRT candidate joining the
two erased intervals would then be favored over the
configuration consisting of their individual geodesics.
This is incompatible with the fully connected entanglement
wedge of the recovery region obtained by compression.
The limiting argument, including the possibility that some
of the erased lengths also tend to zero, is given in
Appendix~\ref{app:erasure-positive-price}.

\subsubsection{The large-circle limit at fixed gap number}
\label{app:geom-thermal-limit}

The collapse of the BTZ hierarchy in
Section~\ref{sec:erasures-btz-hierarchy} makes the lower and upper
bounds in Eq.~\eqref{eq:erasures-total-bounds} approach the same value.
For nonrotating BTZ at fixed $m$ and temperature,
\begin{equation}
 \lim_{C\to\infty}E_{\le m}^{\max}
 =\frac{m\log2}{2\mu}=\frac{m\beta\log2}{2\pi},
 \qquad \mu=\frac\pi\beta.
 \label{eq:erasures-large-circle}
\end{equation}
Finitely many gaps therefore erase a length set by the thermal scale,
not a fixed fraction of an increasingly large circle.

More generally, suppose $s_0(\ell)=\rho_H\ell+s_\infty+o(1)$ for long
spans, where $\rho_H=S_H^{(0)}/C$ and $s_\infty$ are fixed by the
background and the common regulator. If $L_\infty>0$ solves $s_0(L_\infty)+\rho_HL_\infty=s_\infty$, then
\begin{equation}
 L_k\longrightarrow L_\infty,\qquad
 E_{\le m}^{\max}\longrightarrow mL_\infty
 \quad(C\to\infty,\ m\ \text{fixed}).
 \label{eq:geom-general-large-circle}
\end{equation}
In a sequence approaching this optimum, all $m$ gaps approach
$L_\infty$: each is bounded by $L_1\to L_\infty$, while their sum
approaches $mL_\infty$. Here $\infty$ denotes large circumference,
not large gap number.

\makeatletter
\@ifundefined{r@eq:btz-hierarchy-nonrotating}{}{%
 \protected@write\@auxout{}{%
  \string\newlabel{eq:erasures-BTZ-Lm}{\csname r@eq:btz-hierarchy-nonrotating\endcsname}}}
\@ifundefined{r@eq:btz-hierarchy-nonrotating@cref}{}{%
 \protected@write\@auxout{}{%
  \string\newlabel{eq:erasures-BTZ-Lm@cref}{\csname r@eq:btz-hierarchy-nonrotating@cref\endcsname}}}
\makeatother

\subsection{The information deficit and further erasures}
\label{sec:erasures-fragmented-support}

Suppose that several intervals have already been erased.
Can we decide whether to erase another interval without having
to examine the correlations across the entire boundary? We
first derive a sufficient condition in the boundary theory
and then explain its geometric realization.

\subsubsection{The exact boundary statement}

Let $G$ be the union of $m$ previously erased intervals
$G^{(i)}$, $i=1,\ldots,m$, and let $A=\bar G$. We wish to erase an interval $J$ strictly inside a
component $X$ of $A$. In their spatial order the pieces of
$X$ are $U,J,V$. Write $Y=A\setminus X$ for the rest of the recovery
region, so that the physical complement of $X$ is $X^c=G\cup Y$.
We abbreviate unions of disjoint regions by juxtaposition, in
particular $GJ=G\cup J$ and $UV=X\setminus J$.

All entropies are evaluated in the same regulated microcanonical
state or its purification by $R$. Erasing $J$ changes which degrees of
freedom are accessible to each observer. Recall that the reference
information $\iota(G)=I(G:R)$ is the AL deficit of the erasure of $G$,
and that $\mathcal T(G)=\sum_i S(G^{(i)})-S(G)$ measures correlations
among the erased intervals. Their sum $\mathcal T_R(G)$ is the total
correlation of the erased intervals and $R$. For any function $f$ of
the erased region write $\Delta f=f(GJ)-f(G)$. We use the conditional
mutual information $I(J:R\mid G)=I(J:GR)-I(J:G)$.

\begin{theorem}[Local erasure extension]
\label{thm:local-erasure-extension}
\label{thm:local-to-global-FCEW}
\label{thm:geth-CFT-local-global}
Since $X^cR$ purifies $X$, the local AL deficit for erasing $J$ from
$X$ obeys
\begin{equation}
 \delta_X(J)=S(X)+S(J)-S(X\setminus J)
 =I(J:X^cR)\ge0.
 \label{eq:local-erasure-deficit}
\end{equation}
The changes in the reference information, the correlations among
the gaps and their sum obey
\begin{align}
 \Delta\iota&=I(J:R\mid G)\ge0,\nonumber\\
 \Delta\mathcal T&=I(J:G)\ge0,\nonumber\\
 \Delta\mathcal T_R&=I(J:GR)\le\delta_X(J).
 \label{eq:local-erasure-extension}
\end{align}
The first increment measures the additional information about the
reference accessible to an observer who already holds $G$. The second
measures the correlation of the new gap with all the old gaps. The
local deficit can exceed their sum only to the extent that $X$ is
correlated with $Y$. More precisely,
\[
 0\le \delta_X(J)-\Delta\mathcal T_R
 =I(J:Y\mid GR)=I(X:Y)-I(UV:Y)\le I(X:Y).
\]

Now begin with a union $G_0$ of $m$ erased intervals and make
$N$ further erasures. At step $\nu=1,\ldots,N$ let
$X_\nu$ be a component of $\overline{G_{\nu-1}}$, choose $J_\nu$
strictly inside $X_\nu$ and set $G_\nu=G_{\nu-1}\cup J_\nu$.
Define the accumulated information budget $b_N$ by
\begin{equation}
 b_N:=\iota(G_0)+\sum_{\nu=1}^{N}\delta_{X_\nu}(J_\nu).
 \label{eq:refinement-error-budget}
\end{equation}
Then
\[
 \iota(G_N)\le b_N,\qquad
 \mathcal T_R(G_N)\le b_N+\mathcal T(G_0).
\]
The first estimate holds irrespective of the initial correlations.
For a single initial gap, $b_N$ bounds $\mathcal T_R(G_N)$ as well.

If the local deficit vanishes, an exactly correctable
erasure remains exactly correctable upon erasing $J$.
Moreover, if the erased intervals were initially
uncorrelated, they remain uncorrelated. If only the leading deficit vanishes,
the corresponding equalities are preserved at leading order.
For fixed $N$ and resolved intervals, locally uniform $O(\mathcal C^0)$
bounds on the deficits carry an initial union in $\mathfrak D_m$ into
$\mathfrak D_{m+N}$, and one in $\mathfrak F_m$ into $\mathfrak F_{m+N}$.
\end{theorem}
\begin{proof}
The shell--reference state is pure, so $S(X^cR)=S(X)$ and
$S(JX^cR)=S(X\setminus J)$. This proves
Eq.~\eqref{eq:local-erasure-deficit}. The first increment in
Eq.~\eqref{eq:local-erasure-extension} is the mutual-information chain
rule. Expanding $\mathcal T(GJ)$ gives the second. Their sum is
$I(J:GR)$. Since $X^c=G\cup Y$, discarding $Y$ cannot increase
mutual information, and hence $I(J:GR)\le I(J:X^cR)$.
The chain rule applied to $I(J:GRY)$ gives the difference
$I(J:Y\mid GR)$. By purity this equals $I(J:Y\mid UV)$, which is
$I(X:Y)-I(UV:Y)$ by the chain rule once more. Summing the nonnegative
increments proves both estimates. For a finite sequence one may take
a common neighborhood of the endpoints on which all the assumed
bounds hold, as detailed in Appendix~\ref{app:constructive-recovery-proof}.
\end{proof}

The remarkable feature of this result is that all three
entropies defining $\delta_X(J)$ involve regions contained
in a single retained interval $X$. Nevertheless, they
bound the additional information available to the entire
collection of erased intervals. If $X$ is uncorrelated with the other
retained intervals, the three entropies give the actual increase in
$\mathcal T_R$. Otherwise a positive local deficit alone need not
exclude the proposed erasure.

While the heredity established in the previous section
allows us to restore erased intervals without compromising
recovery, the present theorem gives a sufficient condition
for erasing additional intervals. Both statements have
a purely information-theoretic origin.

\subsubsection{The geometric rule for a local erasure}

Let us construct a family of erasures for which this test requires
only the familiar comparison of two HRT surfaces for two intervals.
We start at the single-interval transition and then erase intervals
from the pieces that remain. Related constructions occur in the
uberholographic literature cited above and in pure-state
geometries whose boundaries include RT
geodesics~\cite{BaoFuruyaMarch2026}.

Let us denote the initial erased interval and its complement by
$G_0,X_0$, with lengths $g_0,\ell_0$:
\begin{equation}
 g_0=L_1=L_{\rm UV},\qquad X_0=\bar G_0,\qquad
 \ell_0=C-L_{\rm UV}.
 \label{eq:erasures-recursive-root}
\end{equation}
The two HRT candidates for $X_0$ are equally minimal,
\begin{equation}
 S_{X_0}^{(0)}=s_0(\ell_0)=S_H^{(0)}+s_0(g_0).
 \label{eq:erasures-root-entropy}
\end{equation}
Every interval of length at most $\ell_0$ consequently has a
horizon-excluding minimizing curve with contribution $s_0$.

Take a retained interval $X$ of length $\ell\le\ell_0$ and erase
an interval $J$ of length $x$ from its interior. Let $u,v$ be
the lengths of $U,V$, so that $u+x+v=\ell$. The first two entropies
in Eq.~\eqref{eq:local-erasure-deficit} are $s_0(\ell)$ and $s_0(x)$
at leading order. We need only determine the entropy of $U\cup V$.

The geodesic $\gamma(X)$ and its boundary span $X$
enclose a bulk disk excluding the horizon.
By entanglement-wedge nesting~\cite{WallMaximin}, a
minimizing surface for $U\cup V$ can be chosen within
this disk. For $X=X_0$, we choose this disk rather
than the other minimizing homology region which extends
to the horizon. There are only two noncrossing
configurations within the disk: the individual geodesics
$\gamma(U)$ and $\gamma(V)$, or the nested geodesics
$\gamma(X)$ and $\gamma(J)$. Thus
\begin{equation}
 S_{X\setminus J}^{(0)}
 =\min\{s_0(u)+s_0(v),\ s_0(\ell)+s_0(x)\}.
 \label{eq:boundary-two-interval-split}
\end{equation}
In Appendix~\ref{app:erasure-pairing-algorithm} we verify this
formula directly by comparing all six candidates, including at the
transition $\ell=\ell_0$.

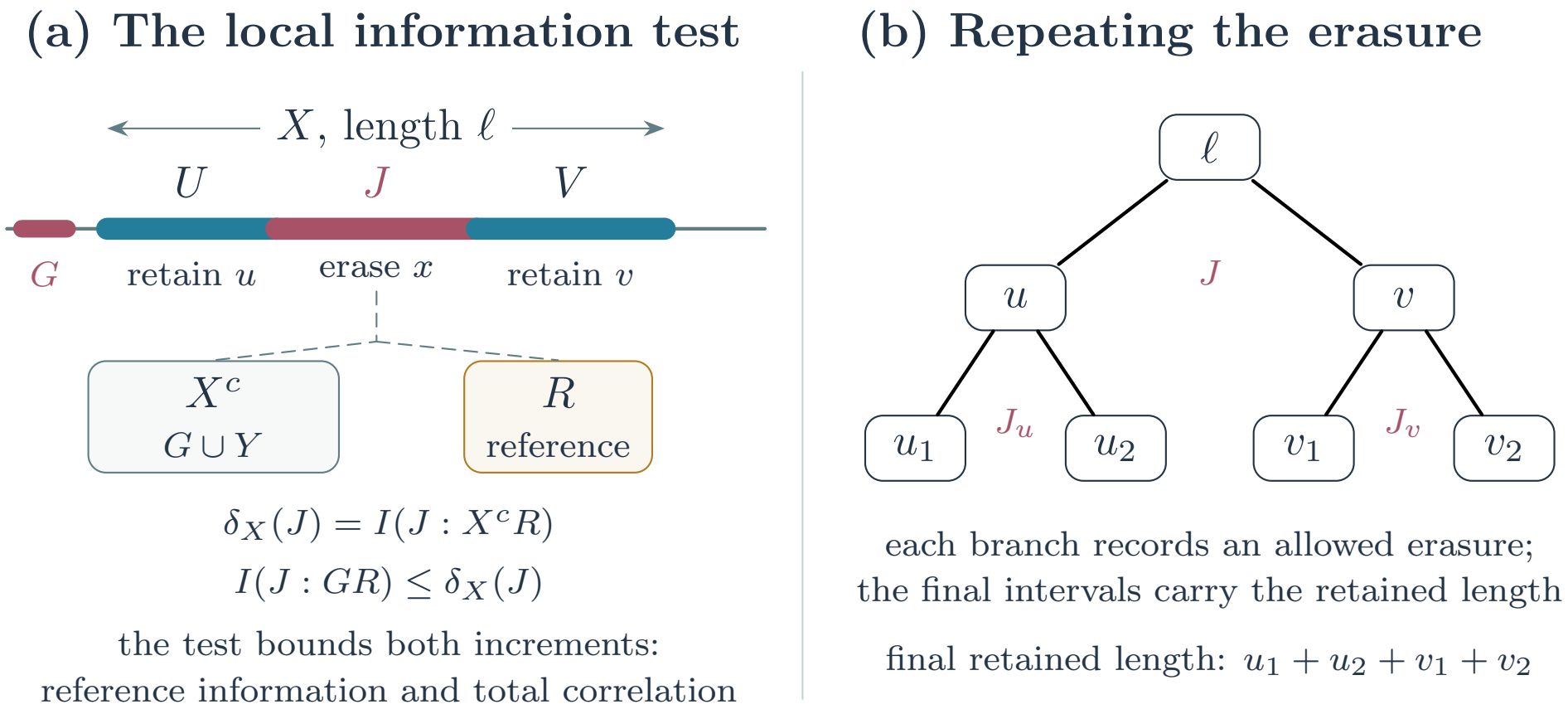
\begin{figure}[t]
\centering
\begin{tikzpicture}[x=1cm,y=1cm,font=\small,>=Stealth,
 every node/.style={text=gethInk},line cap=round,
 treebox/.style={draw=gethInk,rounded corners,fill=white,
 minimum width=.8cm,minimum height=.52cm,inner sep=3pt}]
\path[use as bounding box] (-.15,-.65) rectangle (13.05,5.10);
\node[anchor=west,font=\bfseries] at (0,4.8)
 {(a) The local information test};
\draw[<->,gethMuted] (.8,4.05)--(5.25,4.05);
\node[fill=white] at (3.025,4.05) {$X$, length $\ell$};
\draw[gethMuted,thick] (0,3.25)--(6.05,3.25);
\draw[gethRose,line width=4pt] (.12,3.25)--(.48,3.25);
\node[below,font=\scriptsize,text=gethRose] at (.3,3.12) {$G$};
\draw[gethBlue,line width=5pt] (.8,3.25)--(2.15,3.25);
\draw[gethRose,line width=5pt] (2.15,3.25)--(3.75,3.25);
\draw[gethBlue,line width=5pt] (3.75,3.25)--(5.25,3.25);
\node[above] at (1.475,3.37) {$U$};
\node[above,text=gethRose] at (2.95,3.37) {$J$};
\node[above] at (4.5,3.37) {$V$};
\node[below,font=\scriptsize] at (1.475,3.12) {retain $u$};
\node[below,font=\scriptsize] at (2.95,3.12) {erase $x$};
\node[below,font=\scriptsize] at (4.5,3.12) {retain $v$};
\node[draw=gethMuted,rounded corners,fill=gethMuted!5,
 minimum width=2.0cm,minimum height=.7cm,align=center]
 (outside) at (1.65,1.75) {$X^c$\\[-2pt]\scriptsize $G\cup Y$};
\node[draw=gethGold,rounded corners,fill=gethGold!7,
 minimum width=1.5cm,minimum height=.7cm,align=center]
 (reference) at (4.4,1.75) {$R$\\[-2pt]\scriptsize reference};
\draw[gethMuted,densely dashed] (2.95,2.75)--(2.95,2.35)
 --(outside.north);
\draw[gethMuted,densely dashed] (2.95,2.35)--(reference.north);
\node[align=center,font=\scriptsize] at (3.05,.65)
 {$\delta_X(J)=I(J:X^cR)$\\[3pt]
  $I(J:GR)\le\delta_X(J)$};
\node[align=center,font=\scriptsize] at (3.05,-.24)
 {the test bounds both increments:\\
  reference information and total correlation};
\draw[gethMuted!35] (6.35,-.5)--(6.35,4.5);
\node[anchor=west,font=\bfseries] at (6.65,4.8)
 {(b) Repeating the erasure};
\node[treebox] (root) at (9.6,3.9) {$\ell$};
\node[treebox] (u) at (8.05,2.7) {$u$};
\node[treebox] (v) at (11.15,2.7) {$v$};
\node[treebox] (u1) at (7.25,1.5) {$u_1$};
\node[treebox] (u2) at (8.85,1.5) {$u_2$};
\node[treebox] (v1) at (10.35,1.5) {$v_1$};
\node[treebox] (v2) at (11.95,1.5) {$v_2$};
\draw[thick] (root)--(u) (root)--(v)
 (u)--(u1) (u)--(u2) (v)--(v1) (v)--(v2);
\node[fill=white,font=\scriptsize,text=gethRose] at (9.6,2.9) {$J$};
\node[font=\scriptsize,text=gethRose] at (8.05,1.7) {$J_u$};
\node[font=\scriptsize,text=gethRose] at (11.15,1.7) {$J_v$};
\node[align=center,font=\scriptsize] at (9.6,.53)
 {each branch records an allowed erasure;\\
  the final intervals carry the retained length};
\node[align=center,font=\scriptsize] at (9.6,-.2)
  {final retained length: $u_1+u_2+v_1+v_2$};
\end{tikzpicture}
\caption{A local test and its repeated use.
(a) Erasing $J$ from $X$ leaves $U,V$. The physical exterior
$X^c$ consists of the earlier gaps $G$ and the other retained
intervals $Y$. The dashed lines indicate the correlation measured
by $\delta_X(J)$. Discarding $Y$ gives $I(J:GR)\le\delta_X(J)$, which bounds the sum
of the two increments in Theorem~\ref{thm:local-erasure-extension}.
Zero deficit preserves initial exact decoupling, and a vanishing leading
deficit preserves the geometric condition. (b) Each branching
represents an allowed erasure. Once the two lengths and the number
of final intervals on each side are fixed, the two sides can be
optimized independently. The objective is to minimize the sum of
the final retained lengths.}
\label{fig:algebraic-bellman}
\end{figure}

Writing $[z]_+=\max\{z,0\}$ and subtracting this minimum from the
sum of the two single-interval entropies, we obtain
\[
 \delta_X^{(0)}(J)
 =\bigl[s_0(\ell)+s_0(x)-s_0(u)-s_0(v)\bigr]_+ .
\]
The leading deficit therefore vanishes precisely when
\begin{equation}
 s_0(\ell)+s_0(x)\le s_0(u)+s_0(v),
 \label{eq:erasures-local-split}
\end{equation}
a condition we will call the \emph{disk rule}. It gives
\begin{equation}
 S_{X\setminus J}^{(0)}=S_X^{(0)}+S_J^{(0)}.
 \label{eq:erasures-local-entropy-equality}
\end{equation}
By Theorem~\ref{thm:local-erasure-extension}, neither the reference
information nor the total correlation among the gaps can then increase
at leading order. If the recovery region initially admits an FCEW,
Theorem~\ref{thm:algebraic-fcew} shows that it still does after
erasing $J$. Panel~(a) of Fig.~\ref{fig:algebraic-bellman} illustrates
the local test. The restriction $\ell\le\ell_0$ matters here.
For a longer retained interval $X$, the exact local test still
applies, but the minimizing surface for $X$ includes the horizon
(see Appendix~\ref{app:recursion-counterexample}).

\paragraph{Why the local comparison suffices for the whole region.}
Could a surface joining $U$ or $V$ to another retained interval have
a smaller area? To see directly how the preceding argument excludes
this possibility, apply strong subadditivity to $A\setminus J$ and
$X$. Their union is $A$ and their intersection is $X\setminus J$, so
\begin{equation}
 S_{A\setminus J}^{(0)}+S_X^{(0)}
 \ge S_A^{(0)}+S_{X\setminus J}^{(0)}.
 \label{eq:erasures-split-SSA}
\end{equation}
The local equality implies
$S_{A\setminus J}^{(0)}\ge S_A^{(0)}+S_J^{(0)}$.
Araki--Lieb gives the opposite bound, so
\begin{equation}
 S_{A\setminus J}^{(0)}=S_A^{(0)}+s_0(x).
 \label{eq:erasures-global-split}
\end{equation}
The difference of the two sides in Eq.~\eqref{eq:erasures-split-SSA}
is precisely the leading term of $I(J:Y\mid GR)$ in the proof of
Theorem~\ref{thm:local-erasure-extension}. Equation~\eqref{eq:erasures-global-split}
states that the leading term of $I(J:GR)$ vanishes.
Adding the geodesic $\gamma(J)$ to the original minimizing
surface for $A$ gives a candidate for $A\setminus J$
which attains this entropy. Thus the local comparison
within $X$ guarantees minimality against all HRT
candidates for the new recovery region. Starting from
$G_0$, every allowed erasure therefore preserves a
minimizing surface consisting of the horizon and the
individual geodesics associated with the erased intervals.
The entanglement wedge of the recovery region remains
fully connected. Furthermore, these individual geodesics
must minimize $F_G$, since otherwise adding the horizon
to a configuration with a smaller contribution would
contradict the minimality of the surface for $A$.

Interestingly, another minimizing surface survives
throughout the construction. It consists of the original
geodesic $\gamma(X_0)$ together with the geodesics
associated with all subsequently erased intervals.
Since replacing $\gamma(X_0)$ by $H\cup\gamma(G_0)$
does not change the entropy contribution by
Eq.~\eqref{eq:erasures-root-entropy}, every finite stage
satisfies $F_A=S_H^{(0)}+F_G$. The construction thus
remains at the transition between the horizon-containing
and horizon-excluding phases.

We have thus obtained the geometric rule for successive
erasures from a local entropy condition in the boundary
theory. If the initial reference information and all
subsequent local deficits vanish exactly, the entire
quantum state remains recoverable at every stage.
The geometric rule ensures that these quantities vanish at leading
order. In Section~\ref{sec:geth-cantor-paradox} we examine how
subleading contributions at the successive transitions can
accumulate and affect recovery.

\subsection{The two-gap optimum}
\label{sec:erasures-two-gap}
\label{app:global-pairing}

For a given arrangement of erased intervals, the algorithm
in Appendix~\ref{app:erasure-pairing-algorithm} allows us
to decide whether their union is geometrically erasable
by comparing all noncrossing configurations in the
horizon-containing and horizon-excluding sectors.
Finding the largest total erased length requires a
further optimization over the positions of the endpoints.

For two gaps the disk rule suggests a simple answer. Erase an
interval of length $L_1$. For a second gap of length $x$ in $X_0$,
the lengths $u,v$ that we retain sum to $\ell_0-x$. By concavity,
$s_0(u)+s_0(v)$ is largest when $u=v$. With the first gap fixed at
$L_1$, we can therefore erase the longest second gap by placing it
at the center of $X_0$. Let $x_*$ be the length
at which the two local HRT contributions then coincide. Could we
erase more in total by making the first gap shorter?

\begin{theorem}[Two-gap optimality]
\label{thm:two-gap-global}
Assume Eq.~\eqref{eq:erasures-entropy-assumptions} and vary the endpoints
continuously, with the transition lengths $L_1,x_*$ and the two retained
pieces resolved. The maximum with at most two gaps is attained by
gaps of lengths $L_1$ and $x_*$ separated by equal retained intervals,
where
\begin{equation}
 E_{\le2}^{\max}=L_1+x_*,\qquad
 s_0(C-L_1)+s_0(x_*)
 =2s_0\!\left(\frac{C-L_1-x_*}{2}\right).
 \label{eq:two-gap-optimum}
\end{equation}
\end{theorem}
\begin{proof}
Let us first obtain an upper bound without using the disk rule.
By compression we can restrict ourselves to configurations for which
the recovery region has an FCEW. Let us fix the
total erased length $E>L_1$. Since neither erased
interval can be longer than $L_1$, we have $E\le2L_1$.
By concavity, the sum $s_0(g_1)+s_0(g_2)$ is minimized
when one erased interval has the largest allowed
length $L_1$ and the other has length $E-L_1$.
On the other hand, the sum $s_0(a_1)+s_0(a_2)$ is
maximized when the two retained intervals have equal
lengths $a_1=a_2=(C-E)/2$.
The horizon and the two gap curves must together cost at most
$s_0(a_1)+s_0(a_2)$. The preceding two bounds therefore imply
\[
 S_H^{(0)}+s_0(L_1)+s_0(E-L_1)
 \le2s_0((C-E)/2).
\]
As $E$ increases, the left side increases and the right side decreases.
The single-interval transition gives
$S_H^{(0)}+s_0(L_1)=s_0(\ell_0)$. Thus the crossing occurs precisely
when the disk rule for a central gap in $X_0$ is saturated, at
$E=L_1+x_*$. This is why the local construction attains the global
upper bound. By Section~\ref{sec:erasures-fragmented-support} the resulting
recovery region admits an FCEW. Since $x_*>0$, the total also exceeds
the one-gap maximum.
\end{proof}
At fixed circumference the two gaps are unequal. Indeed, equality
would require both to have length $L_1>L_2$. The gain over the
balanced pair is small on a large BTZ circle. With $\mu=\pi/\beta$,
$E_{\le2}^{\max}-2L_2\sim 2\mu(L_1-L_2)^2$ as $\mu C\to\infty$.
At $\mu C=6$ the gain is about $3\times10^{-6}\mu^{-1}$
(see Appendix~\ref{app:btz-numerics}).

\subsection{Optimizing recursive erasure}
\label{sec:constructive-bellman}

For many gaps the difference between the two optimization problems
becomes striking. In nonrotating BTZ, Eq.~\eqref{eq:btz-hierarchy-nonrotating}
gives the total length erased by the balanced configuration,
\begin{equation}
 mL_m=\frac C2-\frac{\mu C^2}{4m}+O(m^{-3})
 \label{eq:erasures-balanced-refinement}
\end{equation}
as $m\to\infty$ at fixed $C$ and temperature. The balanced gaps
thus erase only half the circle in the limit. We will see that
unequal gaps can erase almost all of it.

Already for three gaps we have to decide how much to erase at the
second step. Moving the second gap away from the center of $X_0$
and shortening it can leave a longer interval on one side. The
additional length we can erase there at the third step may more
than compensate for what we gave up at the second.

Let us define the \emph{recursive family}. We erase $G_0$ of length
$L_1$. At each subsequent step we erase an interior interval from
one retained component, subject to the disk rule
\eqref{eq:erasures-local-split}. We vary both the length and the
position of each gap, as well as the number of further erasures
on either side. We call the interval being split the \emph{parent}
of the two retained pieces. For a parent of length $\ell\le\ell_0$,
let $\mathcal P_m(\ell)$ be the infimum of the total length of
$m$ final intervals retained within it. If there is no further
erasure, $\mathcal P_1(\ell)=\ell$.
Panel~(b) of Fig.~\ref{fig:algebraic-bellman} illustrates
the construction as a tree, with each branching
corresponding to an erasure and each leaf to a
final retained interval. Thus $\mathcal P_m(\ell)$
is the geometric retained price within this family.\footnote{The
same length recursion can be defined for $0<\ell<C$ when comparing
initial gaps. For $\ell>\ell_0$ this definition does not establish
geometric erasability. Appendix~\ref{app:recursion-contraction}
explains the extension and the resulting comparison.}

For $m\ge2$, let the first split within this parent leave two
intervals of lengths $u,v$, separated by a gap of length $x$.
If $k$ of the final intervals, with $1\le k<m$, are
left on the first side, $m-k$ are left on the second.
Why can the two sides be optimized independently? Every subsequent
test uses only the lengths within the component being split and
the same function $s_0$. Theorem~\ref{thm:local-erasure-extension}
certifies each step irrespective of the intervals already erased
on the other side. The two retained regions may be correlated.
It is the freedom to combine the two choices of erasures that gives
\begin{equation}
 \mathcal P_m(\ell)
 =\min_{1\le k<m}
 \inf_{\substack{u,x,v>0\;;\ u+x+v=\ell\\
 s_0(\ell)+s_0(x)\le s_0(u)+s_0(v)}}
 \bigl[\mathcal P_k(u)+\mathcal P_{m-k}(v)\bigr].
 \label{eq:erasures-family-recursion}
\end{equation}

\begin{theorem}[Minimum retained length under recursive erasures]
\label{thm:local-price-recursion-new}
\label{thm:geth-CFT-Bellman}
Equation~\eqref{eq:erasures-family-recursion} determines the infimum
total length of $m$ intervals left by the allowed erasures. Starting
from $X_0$, every finite construction preserves geometric erasability.
For the exact boundary state, zero local deficits preserve initial
vanishing reference information and total correlation.
\end{theorem}
\begin{proof}
For $m\ge2$, every construction has a first split $(u,x,v)$ and leaves some $k$
final intervals on the first side. Its retained length is at least
$\mathcal P_k(u)+\mathcal P_{m-k}(v)$, proving one inequality.

Conversely, let us fix $\tau>0$ and choose a first split and $k$
within $\tau/3$ of the infimum on the right. On each side choose a
construction within $\tau/3$ of its infimum. Together they leave $m$
intervals with total length within $\tau$ of the right-hand side.
Taking $\tau\to0$ proves equality without assuming attainment.
The local extension theorem applies at every erasure. Nonzero exact
deficits accumulate according to Eq.~\eqref{eq:refinement-error-budget}.
\end{proof}

Starting from $X_0$, the $m-1$ erasures leave $m$ retained intervals.
Including $G_0$, there are also $m$ erased gaps on the circle, so
\begin{equation}
 E_{\le m}^{\max}\ge C-\mathcal P_m(C-L_1).
 \label{eq:erasures-recursive-lower-bound}
\end{equation}
The disk rule gives us a family over which we can optimize. It
does not generate every geometrically erasable arrangement. Consider
the balanced pair of gaps of length $L_2$. Whichever gap we erase
first, its complement is longer than $\ell_0$. The disk rule does
not apply, yet the leading local deficit for the second erasure
vanishes, as we show in Appendix~\ref{app:recursion-counterexample}. Why then should the
family contain an arrangement erasing the largest possible length?

The answer follows from comparing the recovery surfaces obtained on
restoring \emph{every possible subset} of the erased intervals. We
keep only one necessary inequality for each such comparison. This
gives more freedom in the optimization. Remarkably, every maximizer
subject to these inequalities alone belongs to the recursive family.
\begin{theorem}[Global optimality of recursive erasure]
\label{thm:global-family}
Assume the annular entropy prescription of
Section~\ref{sec:erasures-planar-channels}. Let $S_H^{(0)}>0$ and
assume that $s_0$ is strictly concave with
$s_0'(x)\ge S_H^{(0)}/C$ as in
Eq.~\eqref{eq:erasures-entropy-assumptions}. After subtracting the
common endpoint divergence, let $s_0$ be continuous on $(0,C]$
with $s_0(0^+)=-\infty$. In the resolved continuum, including ties
between minimizing surfaces, for every finite $m\ge1$,
\begin{equation}
 E_{\le m}^{\max}=C-\mathcal P_m(C-L_1).
 \label{eq:global-family-target}
\end{equation}
The maximum is attained. Every maximizing configuration has exactly
$m$ gaps, a unique gap of length $L_1$, and an ordering of all the
remaining gaps in which each erasure saturates the disk rule.
\end{theorem}
\begin{proof}
\emph{Necessary inequalities.}
Write $s=s_0$ and $h=S_H^{(0)}$ for the connected curve contribution
and the horizon entropy. By Theorem~\ref{thm:notes-block-compression}
we can maximize over configurations for which the recovery region
admits an FCEW. Label the gaps in cyclic order and denote their
lengths by $g_i$. For a nonempty set $T$ of labels, keep only the
gaps in $T$ erased and restore the rest. Let $\mathcal B(T)$ be
the resulting retained intervals. By
Theorem~\ref{thm:FCEW-heredity} the horizon together with the curves
around the selected gaps still minimizes. Its cost cannot exceed that
of the individual curves around the intervals in $\mathcal B(T)$.
Hence
\begin{equation}
 \Phi_{\rm circ}(T):=
 \sum_{B\in\mathcal B(T)}s(|B|)-h-\sum_{i\in T}s(g_i)\ge0.
 \label{eq:global-circle-slack}
\end{equation}
Put $\Phi_{\rm circ}(\varnothing)=0$. The number of curve contributions
on both sides of each comparison is the same, so the common additive
cutoff constant in $s$ cancels.

Let us maximize the total erased length subject only to these
inequalities, allowing at most $m$ gaps. Denote this relaxed supremum
by $M_m$. We will also need the corresponding problem on an interval
of length $p$ with a prescribed number of gaps strictly inside it.
Now $\mathcal B(T)$ consists of the retained intervals within the
parent. The inequalities we impose are
\begin{equation}
 \Phi_p(T):=\sum_{B\in\mathcal B(T)}s(|B|)-s(p)
                  -\sum_{i\in T}s(g_i)\ge0 .
 \label{eq:global-parent-slack}
\end{equation}
Here $\Phi_p(\varnothing)=0$ follows directly. For either problem
we call a set of labels \emph{tight} when its inequality is saturated.

\emph{Attainment on the circle.}
Along a sequence approaching $M_m$, pass to a subsequence with a
fixed gap count and convergent gap and retained lengths. Let $I$
be the labels of the gaps with positive limiting lengths. Since
$M_m\ge L_1>0$, at least one survives. In
Eq.~\eqref{eq:global-circle-slack} for $T=I$, the gap terms stay
finite. No interval of $\mathcal B(I)$ can shrink to zero, since
its contribution would tend to $-\infty$ while the others are
bounded above by $s(C)$. We can thus discard the vanishing gaps.
All inequalities on subsets of $I$ pass to the limit by continuity,
and the total length is $M_m$.

If fewer than $m$ gaps survive, insert a short gap about an interior
point of a retained interval. Comparisons omitting it are unchanged.
For every comparison including it, the negative of its curve cost
tends to $+\infty$ as its length tends to zero, with all other
contributions bounded. There are only finitely many comparisons.
A sufficiently short positive gap would therefore improve the
maximum. Thus all $m$ gaps are present.

\emph{How the comparisons change when we add a gap.}
For either function $\Phi$ and $i\notin T$, write
$\Delta_i\Phi(T)=\Phi(T\cup\{i\})-\Phi(T)$. If selecting gap $i$
splits one retained interval of length $p$ into lengths $u,g_i,v$
in this order, then
\begin{equation}
 \Delta_i\Phi(T)=s(u)+s(v)-s(p)-s(g_i),\qquad p=u+g_i+v.
 \label{eq:global-increment}
\end{equation}
For fixed $g_i$ this increases strictly with each of $u,v$.
Indeed the derivative with respect to $u$ is $s'(u)-s'(p)>0$ by
strict concavity. Selecting more gaps can only shorten the pieces
on either side of $i$. Thus for $S\subseteq T$ and $i\notin T$,
\begin{equation}
 \Delta_i\Phi(S)\ge\Delta_i\Phi(T).
 \label{eq:global-decreasing-increments}
\end{equation}
On an interval this is strict when $S=\varnothing$ and $T$ is
nonempty, since at least one side then shortens.

On the circle we must check the first gap separately. For nonempty
$T$ use the lengths in Eq.~\eqref{eq:global-increment}. Then
\begin{align}
 \Delta_i\Phi_{\rm circ}(\varnothing)-\Delta_i\Phi_{\rm circ}(T)
 &=s(C-g_i)-s(u)+s(p)-s(v)-h \nonumber\\
 &>\frac{h}{C}\big[(C-g_i-u)+(p-v)\big]-h=0 .
 \label{eq:global-first-gap}
\end{align}
Both differences of lengths are positive. The slope bound in
Eq.~\eqref{eq:erasures-entropy-assumptions} and strict concavity
make the average slope on each interval strictly greater than $h/C$.

\emph{Why one gap must saturate its own inequality.}
For any two sets $S,T$, add the labels of $S\setminus T$ in the
same order to $S\cap T$ and to $T$. Summing
Eq.~\eqref{eq:global-decreasing-increments} yields the submodularity
inequality
\begin{equation}
 \Phi(S)+\Phi(T)\ge\Phi(S\cap T)+\Phi(S\cup T).
 \label{eq:global-submodularity}
\end{equation}
For disjoint nonempty sets the first addition makes this strict.
Since $\Phi$ is nonnegative, two nonempty tight sets must intersect
and their intersection is tight.

At a maximum with at least one gap, some nonempty set must be tight.
Otherwise we could enlarge a gap slightly into an adjacent retained
interval. It follows by taking successive intersections that the
set of labels common to all nonempty tight sets is nonempty and
itself tight.

Suppose it contained two labels $i,j$, with $g_i\ge g_j$. Increase
$g_i$ by $t$ and decrease $g_j$ by $t$, keeping every other gap
length and every retained length fixed. Such a displacement of the
endpoints is possible for sufficiently small $t>0$ on either the
circle or an interval. Every nonempty tight comparison selects both
gaps. Hence all its complementary lengths stay fixed, whereas
strict concavity gives
\[
 s(g_i+t)+s(g_j-t)<s(g_i)+s(g_j).
\]
All these comparisons become strict, even if $g_i=g_j$ initially.
The finitely many other nonempty comparisons remain strict by
continuity. We have kept the total erased length fixed and can now
increase it, a contradiction. The common set therefore consists of
a single label $r$. This is the unique tight singleton.

\emph{Why the remaining optimizations separate.}
For any $T$ omitting $r$, Eq.~\eqref{eq:global-decreasing-increments}
gives
\[
 \Phi(T\cup\{r\})-\Phi(T)\le\Phi(\{r\})-\Phi(\varnothing)=0 .
\]
Consequently, imposing the inequalities containing $r$ suffices.
This remains true after any rearrangement of the other gaps that
keeps $\{r\}$ tight.

On the circle the singleton equality is $s(C-g_r)=h+s(g_r)$,
so $g_r=L_1$. Cutting there leaves an interval of length $\ell_0$,
and $\Phi_{\rm circ}(T\cup\{r\})=\Phi_{\ell_0}(T)$. In this identity
the interval has fixed endpoints at the ends of the gap. The
remaining gaps must maximize this interval problem for their count. Any
improvement could be substituted back on the circle.

On an interval of length $p$, the tight gap leaves lengths $u,v$
with $s(u)+s(v)=s(p)+s(g_r)$. This is precisely the saturated disk
rule. For arbitrary subsets $T_L,T_R$ of the remaining gaps on
the two sides we now have
\begin{equation}
 \Phi_p(\{r\}\cup T_L\cup T_R)=\Phi_u(T_L)+\Phi_v(T_R).
 \label{eq:global-factorization}
\end{equation}
Taking either subset empty gives the inequalities for the other
side. Conversely, any two feasible choices on the two sides give
a feasible parent. Since their erased lengths add, both choices at
a maximum must be optimal for their respective gap counts.

Repeat the singleton argument on each side still containing a gap.
We obtain a tree with $m$ retained leaves in which every split
saturates the disk rule. Thus
\[
 C-\mathcal P_m(\ell_0)
 \le E_{\le m}^{\max}\le M_m\le C-\mathcal P_m(\ell_0).
\]
The first bound is Eq.~\eqref{eq:erasures-recursive-lower-bound},
the second follows from compression and the necessary comparisons,
and the last follows from the tree just constructed. This tree
attains the geometric maximum. Finally, every geometric maximizer
admits an FCEW for its complement by
Theorem~\ref{thm:notes-block-compression}. It therefore maximizes
the relaxed problem as well and has the stated form.
\end{proof}

\paragraph{Which ranked bounds can an optimum attain?}
Under the hypotheses of Theorem~\ref{thm:global-family}, the
longest gap must have length $L_1$. If the $k$th longest gap
had length $L_k$ for some $k\ge2$, Theorem~\ref{thm:ranked-gap-hierarchy}
would require the $k$ longest gaps all to have length $L_k<L_1$.
Thus every later ranked bound is strict. The balanced configuration
itself has no gap of length $L_1$ for $m\ge2$. At finite circumference
we can therefore sharpen Eq.~\eqref{eq:erasures-total-bounds} to
\[
 mL_m<E_{\le m}^{\max}<\min\left\{C,\sum_{k=1}^m L_k\right\},
 \qquad m\ge2 .
\]
In particular, optimizing the shortest gap and optimizing the total
erased length give different answers for every $m\ge2$.

\paragraph{When is the local test also necessary?}
Along any sequence of saturated splits starting from $X_0$, the
individual curves around the retained intervals $A_i$ also minimize
for $A$. Indeed this holds initially, and at each split
Eq.~\eqref{eq:erasures-global-split} increases the entropy by $s_0(x)$,
exactly the change $s_0(u)+s_0(v)-s_0(\ell)$ in the sum of the
individual contributions. Thus
\[
 S_A^{(0)}=\sum_i S_{A_i}^{(0)}.
\]
The retained components, like the erased ones, have vanishing total
correlation at leading order. In particular $I^{(0)}(X:A\setminus X)=0$
for any retained component $X$. Theorem~\ref{thm:local-erasure-extension}
then gives $\Delta\mathcal T_R^{(0)}=\delta_X^{(0)}(J)$.
For the next erasure in $X$, the disk rule is now both necessary
and sufficient for preserving an FCEW of the recovery region.
The coexistence of the separate retained curves with the two
minimizers of Section~\ref{sec:erasures-fragmented-support} reflects
the degeneracy at saturation. A particular choice of saturated
splits need not minimize the final retained length.

\paragraph{Evaluating the recursion.}
For each allocation $k$ in Eq.~\eqref{eq:erasures-family-recursion} one can
now impose equality in the disk rule when computing the global
optimum. For a given
parent length $\ell$ and a chosen $u\in(0,\ell)$, set $v=\ell-u-x$.
The difference $s_0(\ell)+s_0(x)-s_0(u)-s_0(v)$ increases strictly
from $-\infty$ to $+\infty$ as $x$ runs from zero to $\ell-u$.
Its unique zero fixes both the gap and the second retained length.
We thus minimize over one length $u$ for each allocation $k$.

To find the endpoints as well as the value, begin with $X_0$ and
$m$ final intervals. If $m>1$, record a minimizing split and its allocation.
Repeat the construction in the two pieces with $k$ and $m-k$
final intervals, stopping in each piece assigned just one. Theorem~\ref{thm:global-family}
ensures that a minimizing tree exists. Appendix~\ref{app:btz-recursion}
gives the explicit recursion for nonrotating BTZ.
Theorem~\ref{thm:global-family} also applies to rotating BTZ with positive chiral temperatures under the
same annular prescription, since both chiral contributions satisfy
the required entropy inequalities.

Appendix~\ref{app:recursion-enlargement} gives a useful comparison
under enlargement of the retained pieces. When $q(x)=xs_0'(x)$
is nondecreasing and convex, Appendix~\ref{app:recursion-contraction}
also proves that uniform shrinking preserves allowed splits and
compares different initial lengths in the extended recursion. The
global proof above requires no condition on $q$. Table~\ref{tab:appendix-constructions}
evaluates explicit symmetric splits in BTZ. The full optimization
also varies the relative lengths of the two retained pieces.

{How much do we gain by shortening the second of three gaps?
Consider nonrotating BTZ with $\mu C=6$. If we erase the largest
allowed central interval from $X_0$ and do the same in either
of the two pieces left over, we obtain $\mu|G|\simeq0.990966$.
Even three equal gaps at equal separations do better, with
$3\mu L_3\simeq1.012496$. Let us now move the second gap away
from the center of $X_0$. Denote the lengths on either side by
$u$ and $v$ and erase the third gap in the interval of length $v$.
Once we choose $u$, saturation of the disk rule fixes $v$.
The minimum of $u+\mathcal P_2(v)$ occurs at $\mu u\simeq1.668308$
and
$\mu v\simeq3.647681$.\footnote{{For this choice of $\mu C$,
$e^{2\mu(C-L_1)}>2$, so Eq.~\eqref{eq:btz-D-map} gives
$v''(u)>0$. If the last erasure leaves two pieces of length
$b$, then $\mathcal P_2(v)=2b$ and
$\mu v=\mu b+\operatorname{arsinh}(\sqrt2\sinh(\mu b))$.
The right-hand side is increasing and concave in $b$, so
$\mathcal P_2$ is increasing and convex. The stationary point
of $u+\mathcal P_2(v(u))$ is therefore the unique minimum.}}
What we gain in the third gap more than compensates for what
we give up in the second, bringing the total to
$\mu E_{\le3}^{\max}\simeq1.012659$.}

\subsection{Fractal retained regions and finite resolution}
\label{sec:erasures-fractal}

How little boundary can we retain as we increase the number of
gaps? To show that the retained length can tend to zero, one
explicit sequence suffices. Starting with $X_0$, let us erase a
central interval from every retained piece at each generation,
choosing its length so that the two local HRT contributions agree.
We call this the \emph{Cantor-type construction}. After $n$ generations
we have performed $N=1+2+\cdots+2^{n-1}=2^n-1$ additional erasures
for $n\ge1$. At $n=0$ we take $N=0$. Let $A_N=\bar G_N$ be the
retained region after these $N$ erasures.
As the retained intervals become progressively smaller,
the logarithmic behavior of the entropy fixes the
fraction of each interval that remains, and hence the
Hausdorff dimension of the limiting retained set.

\begin{theorem}[Fractal erasure]
\label{thm:fractal-erasure}
Assume the interval-entropy rule used above. Let $\eta>0$ and $s_*$
be constants such that $s_0(\ell)=\eta\log(\ell/\epsilon)+s_*+o(1)$ as
$\ell\to0$ and $\epsilon/\ell\to0$. At generation $n$ of the
Cantor-type construction the union $G_N$, with $N=2^n-1$, is
geometrically erasable. The retained length $|A_N|$ tends to zero. Thus
$E_{\le m}^{\max}\to C$ as $m\to\infty$, with the regulator removed
so every finite construction remains resolved. The limiting retained
set has Hausdorff dimension
\[
 d_H=\frac{\log2}{\log(1+\sqrt2)}.
\]
This dimension follows from the short-distance logarithm alone.
The symmetric construction need not solve the finite-$m$ optimization.
\end{theorem}
\begin{proof}
In an interval of length $\ell$, let us choose a central erased interval of
length $x$ and equal retained intervals of length $u=(\ell-x)/2$,
with $s_0(\ell)+s_0(x)=2s_0((\ell-x)/2)$. The difference of the two
sides increases strictly from $-\infty$ to $+\infty$ as $x$ runs from
zero to $\ell$, so the solution is unique. Since $u<\ell/2$, repeated
splits reach the short-distance regime. The logarithmic form then gives
$\ell x/u^2\to1$, and hence
\begin{equation}
 \frac{u}{\ell}\longrightarrow\sqrt2-1,\qquad
 \frac{x}{\ell}\longrightarrow3-2\sqrt2.
 \label{eq:erasures-Cantor-ratios}
\end{equation}
After $n$ generations the $2^n$ retained intervals have equal length
$\ell_n$. Each late generation keeps a fraction approaching
$2(\sqrt2-1)<1$ of the preceding retained length. Therefore
\begin{equation}
 |A_N|=2^n\ell_n\longrightarrow0,\qquad |G_N|\longrightarrow C.
 \label{eq:erasures-Cantor-limit}
\end{equation}
The disk rule ensures geometric erasability at every finite stage.
Since $E_{\le m}^{\max}$ is nondecreasing, the subsequence $m=2^n$
establishes its limit. The two equal pieces remain separated by a
fixed positive fraction of the parent length at short distances.
Appendix~\ref{app:erasure-fractal-dimension} uses this separation and
the limiting contraction ratio to prove both bounds on the dimension.
\end{proof}

For nonrotating BTZ the equation for the central erased interval is
\begin{equation}
 \sinh(\mu\ell)\sinh(\mu x)=\sinh^2(\mu u),\qquad 2u+x=\ell.
 \label{eq:erasures-symmetric-BTZ-split}
\end{equation}
Appendix~\ref{app:btz-symmetric-splits} gives its closed solution
$x=h(\ell)$ and the iteration. The same logarithmic short-distance
entropy fixes the limiting dimension in the nonconformal QFT$_2$
realizations covered by our assumptions; their own $s_0$ determines
the finite splits.

\paragraph{What a fixed resolution allows.}
For nonrotating BTZ let $r=\sqrt2-1$, $m=2^n$ and $N=m-1$.
Denote the limiting value of $\ell_n/r^n$ by $\ell_*$.
The iteration obeys
\begin{equation}
 \ell_n\sim\ell_* r^n,\qquad |A_N|\sim \ell_* m^{-\alpha},\qquad
 \alpha=\frac{\log(1+\sqrt2)}{\log2}-1,
 \label{eq:appendix-Cantor-scaling}
\end{equation}
where $\ell_*>0$ depends on the temperature and initial length $\ell_0$.
The exponent is fixed by the short-distance ratio, not by temperature
\cite{PastawskiPreskill,AgeevUberholography}.

Let us require every erased and retained interval to have length at
least $\ell_{\min}$, with $\ell_{\min}\gg\epsilon$. This chosen spatial resolution
is distinct from the microscopic regulator $\epsilon$. The newly erased
intervals are asymptotically shorter than the retained pieces and reach
$\ell_{\min}$ first. With $d=d_H=1/(1+\alpha)$, the largest allowed gap number and
least retained length in this symmetric construction satisfy
\begin{equation}
 m_{\rm sym,max}\asymp(\ell_*/\ell_{\min})^d,\qquad
 |A_{\rm sym,min}|\asymp\ell_*^d\ell_{\min}^{1-d}.
 \label{eq:appendix-Cantor-cutoff}
\end{equation}
Here $\ell_{\min}\to0$, $\epsilon/\ell_{\min}\to0$, and $\asymp$ denotes equality
up to positive factors bounded above and below independently of
$\ell_{\min}$. Appendix~\ref{app:btz-cutoff} derives $\ell_*$ and the stopping
estimate. Neither the dimension $d_H=0.7864397\ldots$ nor this cutoff
law asserts optimality of the symmetric construction. Every arrangement
also obeys the simpler bound $2m\ell_{\min}\le C$.

\paragraph{The apparent Cantor paradox.}
At every finite generation the recovery region admits a fully
connected entanglement wedge, yet the limiting set has zero length.
Can we recover the entire microscopic state from this set?
G-ETH for a fixed number of intervals does not guarantee that the
accumulated deficit remains small as the number of intervals grows
without bound. We return to this question in
Section~\ref{sec:geth-cantor-paradox}.

\section{Geometrized ETH and the algebra of forgetting}
\label{sec:regional-eth}
\label{sec:cft-reconstruction}

This section contains the main results of the paper. Here we propose a
geometrized version of the eigenstate thermalization
hypothesis (G-ETH), which we introduce in this work, and
show how it organizes the information-hiding and recovery
properties of black-hole microstates established
geometrically in
Sections~\ref{sec:information-plateau}--\ref{sec:maximum-erasure}.

Why should eigenstate thermalization underlie the information
hiding properties of black holes? A pure microstate can reproduce
equilibrium expectation values of observables without losing
any of its microscopic quantum information. ETH describes how
this is possible. The diagonal matrix elements of suitable
observables depend smoothly on energy and conserved charges,
with small fluctuations between eigenstates, while the
suppression of off-diagonal matrix elements limits access to
the relative phases in a superposition of
eigenstates~\cite{Deutsch,Srednicki,Srednicki1999}.
Subsystem ETH makes a stronger statement about the reduced
density matrices and transition matrices themselves, thereby
controlling all bounded measurements in a given
subsystem~\cite{DymarskyLashkariLiu,LashkariDymarskyLiuUniversality}.
What is missing is a spatial characterization of the regions,
possibly consisting of several disconnected intervals, in
which such universality is realized, and of how it is
related to recovery of the microstate from their complements.

The hypothesis we propose supplies this characterization.
G-ETH concerns the complete regional transition kernels
$K_G^{ab}=\operatorname{Tr}_A|a\rangle\langle b|$ of the
physical eigenstates, rather than the matrix elements of
selected observables, and therefore controls every bounded
measurement on $G$, including joint measurements on its
disconnected components. Exact erasure requires
$K_G^{ab}=\delta_{ab}\sigma_G$. Here the diagonal condition makes
the eigenstates indistinguishable in $G$, while the
off-diagonal condition gives every superposition the same
reduced state. These are precisely the conditions under
which the common purifier of
Section~\ref{sec:plateau-common-purifier} exists. G-ETH
asserts that the physical eigenstates realize them up to
exponentially small root-mean-square errors on a specified
family of regions. Its new ingredient is that the black-hole geometry identifies this
family as unions of intervals whose complements admit a minimizing
HRT surface containing the horizon, with this property preserved
under small endpoint deformations. Earlier connections between ETH and
approximate quantum error correction~\cite{BaoCheng,BrandaoEtAl}
did not identify such spatial domains. Two regions may each
forget the microstate while their union does not, so the
family is not closed under unions. Its structure is part of
the content of the hypothesis.

Formulating ETH on a family of regions makes questions
meaningful that have no counterpart for a single subsystem.
The diagonal and off-diagonal errors become functions on
the admissible erased regions, and they can only decrease
when erased intervals are restored to the recovery region.
The proof is immediate, since partial trace cannot increase
the trace norm. The content lies in the fact that this
ordering of microscopic fluctuations coincides with the
heredity of the geometric domains, which follows
independently from the monotonicity of the reference
information and the total correlation. The errors in common
purification and recovery obey the same ordering. The
hierarchy of erased lengths then determines which joint
measurements remain insensitive to the microstate, and at
how many regions this protection can first be lost.

We begin in Section~\ref{sec:regional-domains} by recalling
how common purification allows the entanglement between an
erased region and its complement to remain fixed while the
microscopic quantum state varies. This leads us to organize
the algebras of observables in regions which forget the
microscopic state, together with the algebras of their
complements from which the state can be recovered.
In Section~\ref{sec:regional-kernels}, we formulate G-ETH
explicitly in Conjecture~\ref{conj:regional-statistical-ETH},
specifying for a sharp shell the suppression scales of the
diagonal deviations from its common marginal and of the
off-diagonal regional transition kernels, with bounded
prefactors.

In Section~\ref{sec:geth-exact-recovery}, we establish the
ordering of the ETH errors and explain the hierarchy of
erased lengths of Section~\ref{sec:disconnected-erasures}
from the boundary point of view. Information inequalities
alone imply the existence of a non-increasing hierarchy of
thresholds. Using the leading holographic entropies, we then
recover the common corona, the heredity of the fully
connected entanglement wedge of the recovery region, the
sharp ranked gap hierarchy and the bounds on the maximum
total erased length.

An important consequence of G-ETH is that microscopic
information can remain hidden not only from measurements
on individual intervals, but also from joint measurements
on several intervals. In Section~\ref{sec:geth-connected-eth},
we quantify the universality of connected correlations and
show how the bounds depend on the number of regions involved
in a measurement and on the norms of the observables.
We also establish universality for a class of modular
correlation functions.

The suppression of microscopic fluctuations, however,
does not by itself guarantee accurate recovery of an
arbitrary quantum state in an exponentially large shell.
In Section~\ref{sec:regional-common-purification}, we
establish finite-error versions of the recovery and
common-purification results of
Section~\ref{sec:information-plateau}. We quantify both
the accuracy of recovery and the Hilbert space required
in the recovery region to accommodate the logical state
together with the common purifying degrees of freedom,
and we show how these purifications are related when
erased degrees of freedom are restored.

In Section~\ref{sec:geth-constructive-erasure}, we show how to
enlarge the forgetting domains and recover the global optimum
of Section~\ref{sec:maximum-erasure} for any fixed finite
number of erased intervals. In
Section~\ref{sec:geth-cantor-paradox}, we use the information
budget and the finite-error recovery and common-purification
bounds to explain why the vanishing retained length in the
Cantor limit does not by itself imply recovery of the
microscopic quantum state from the limiting set.
Finally, Section~\ref{sec:geth-beyond-shell} extends the
discussion to finite energy-and-charge windows and
transitions between nearby shells, relates this extension
to full ETH, and discusses the open questions of Lyapunov
growth and the microscopic origin of the spatial hierarchy.

Throughout, three kinds of input play distinct roles.
Exact information inequalities govern how the regional
quantities change when erased degrees of freedom are
restored or additional intervals are erased. The leading
holographic entropies determine the geometric domains and
their thresholds. G-ETH supplies the suppression of
microscopic fluctuations on these domains. Detailed proofs
are given in
Appendices~\ref{app:regional-reference}--\ref{app:geth-recovery-proofs}.

\subsection{Common purification and the algebras that forget}
\label{sec:regional-domains}
\label{sec:forgetting-net}

Let us first recall what exact erasure means. By
Proposition~\ref{prop:privacy-erasure-recovery}, saturation of the shell
Araki--Lieb inequality, $I(G:R)=0$, state-independent diagonal kernels
with vanishing off-diagonal kernels, and recovery of the whole shell by
one decoder on $A=\bar G$ are equivalent. We reiterate that privacy concerns the entire
logical state, not only the inability to distinguish its energy
eigenstate labels.

The common-purifier theorem of Section~\ref{sec:plateau-common-purifier}
explains how this is possible:
\begin{equation}
 |\psi\rangle_{GA}=(\mathbf1_G\otimes W_G)
 \bigl(|\phi_G\rangle_{GI}\otimes|\psi\rangle_\Lambda\bigr).
 \label{eq:forgetting-common-purifier}
\end{equation}
For an exactly correctable erasure, the state
$|\phi_G\rangle_{GI}$ and the isometry $W_G$ are the same
for every state in the shell. The recovery region $A$
thus contains both the degrees of freedom that purify $G$
in a state-independent manner and the entire microscopic
quantum state.
In the eigenbasis, this common purification gives
$K_G^{ab}=\delta_{ab}\sigma_G$. The diagonal condition
makes the eigenstates indistinguishable in $G$, while
the off-diagonal condition ensures that their
superpositions also have the same reduced state.
G-ETH will quantify the deviations from these two
conditions in the physical eigenbasis.
An important question is how these two
factors change when we change the erased region.
In Section~\ref{sec:regional-common-purification},
we will show how common purifications for different
erasures can be constructed from one another, including
when recovery is only approximate.

As explained in Section~\ref{sec:plateau-common-purifier},
this gives an algebraic foundation for the
corona--buffer--interior split illustrated in
Fig.~\ref{fig:corona-buffer-logical}. Note that the
factorization is of $\operatorname{im}W_G$, rather than
of the entire Hilbert space $\mathcal H_A$.
The identification of these factors with bulk degrees
of freedom uses the geometric interpretation discussed
there.

Equation~\eqref{eq:forgetting-common-purifier} gives a simple
form of entanglement wedge reconstruction
\cite{JLMS,DongHarlowWall,HarlowQEC}. In the exactly correctable
case, every observable $O$ of the microcanonical code has a
representative on $A$,
\[
 O_A=W_G(\mathbf 1_I\otimes O)W_G^\dagger .
\]
For instance, an operator interchanging two black-hole
microstates can be implemented on $A$ alone, leaving the
purification of $G$ undisturbed. The representation works
for all superpositions and for any number of gaps corrected
together. Identifying particular logical operators with local
fields behind the horizon is a further question.
Proposition~\ref{prop:geth-typical-subcode} below shows how much
we can still reconstruct when we know only the RMS errors.

Let us denote the algebra of bounded observables of a
regulated region $G$ by $\mathcal A(G)$.
Recall the two families of erased regions, $\mathfrak D_m$
and $\mathfrak F_m$, introduced in
Section~\ref{sec:algebraic-fcew} and defined in
Eq.~\eqref{eq:erasure-domain-definitions}.
In both families, $\iota(G)$ remains bounded as
$\mathcal C$ increases, while in $\mathfrak F_m$ the total
correlation $\mathcal T(G)$ among the erased intervals
also remains bounded. These bounds must hold uniformly
under sufficiently small deformations of the endpoints.
They ensure that the corresponding deficits vanish at
leading order, but do not imply exact decoupling.
By Theorem~\ref{thm:algebraic-fcew}, $\mathfrak F_m$
describes the stable interior of the phase in which the
recovery region has a fully connected entanglement wedge.

We call the family of algebras $\mathcal A(G)$ associated
with these regions, together with their inclusion maps,
the \emph{net of forgetting algebras}. When we add some
of the erased degrees of freedom back to the recovery
region, the algebra of the erased region becomes smaller
while that of the recovery region becomes larger:
\begin{equation}
 Y\subseteq G
 \quad\Longrightarrow\quad
 \mathcal A(Y)\subseteq\mathcal A(G),\qquad
 \mathcal A(\bar Y)\supseteq\mathcal A(\bar G).
 \label{eq:forgetting-recovery-inclusions}
\end{equation}
An observer with access to the smaller erased region $Y$
can perform fewer measurements, whereas the observer
attempting to recover the microscopic state has access
to a larger algebra of observables. We will see that
the bounds on microscopic fluctuations and recovery
errors respect these inclusions.

However, if two regions separately forget the microscopic
state, their union need not do so: joint measurements can
reveal information that is inaccessible to measurements
on either region alone. Thus the algebras associated with
all such regions cannot in general be combined into a
single forgetting algebra. This is why the existence of
a common corona is compatible with a nontrivial hierarchy
of simultaneous erasures.

For an exactly correctable erasure, the common-purifier
theorem gives
$\langle\psi|X^\dagger Y|\psi\rangle
=\operatorname{Tr}(\sigma_GX^\dagger Y)$ for bounded
regional operators $X,Y$. Thus the inner product between
states obtained by acting with these operators on a
microstate is independent of the choice of microstate
in the shell. In the appropriate limit, this allows
the construction of a common representation of the
regional algebra, as explained in
Appendix~\ref{app:common-regional-representation}.

\subsection{Regional G-ETH: eigenstate labels and quantum coherence}
\label{sec:regional-kernels}

We now examine how closely the physical eigenstates of the theory
realize the exact information-hiding structure described above. 
Let us recall the regional transition kernels and quantify
their deviations from the exact erasure condition:
\begin{align}
 K_G^{ab}&=\operatorname{Tr}_A|a\rangle\langle b|,
 &\sigma_G&=D^{-1}\sum_aK_G^{aa},
 &E_G^{ab}&=K_G^{ab}-\delta_{ab}\sigma_G,
 \label{eq:regional-kernels}\\
 \varepsilon_G^{\rm d}
 &=\left[D^{-1}\sum_a\|E_G^{aa}\|_1^2\right]^{1/2},
 &\varepsilon_G^{\rm o}
 &=\left[D^{-2}\sum_{a\ne b}\|K_G^{ab}\|_1^2\right]^{1/2}.
 \label{eq:regional-rms-errors}
\end{align}
The diagonal kernels are the reduced density matrices
of the individual eigenstates. However, for a superposition
$|\psi\rangle=\sum_a c_a|a\rangle$, the reduced state is
$\rho_G^\psi=\sum_{a,b}c_ac_b^*K_G^{ab}$.
Even if measurements in $G$ cannot distinguish individual
eigenstates, they could still reveal the relative phases
in a superposition. This is why we must also control the
off-diagonal kernels.
These are the two conditions required by common
purification. G-ETH specifies how accurately they hold
for physical eigenstates, with the errors measured in
the RMS sense of Eq.~\eqref{eq:regional-rms-errors}.
Both errors can only decrease when the erased region
is made smaller. We prove this in
Section~\ref{sec:geth-exact-recovery}, together with
the heredity of the geometric erasure conditions.

As in ordinary ETH, the equilibrium state varies smoothly with
the energy and conserved charges~\cite{Srednicki1999,DAlessioEtAl}.
The fluctuations of individual eigenstates about this smooth
dependence are exponentially small~\cite{DymarskyLashkariLiu}. For simplicity, we first state
G-ETH for an idealized sharp shell, in which we compare every
eigenstate with the same microcanonical marginal $\sigma_G$.
In Section~\ref{sec:geth-beyond-shell} we return to the finite
window of Section~\ref{sec:plateau-information}.

We are now in a position to formulate the main hypothesis
of this paper. Recall from Section~\ref{sec:algebraic-fcew}
that $\mathfrak D_m$ consists of unions of $m$ intervals
for which the information about the microscopic quantum
state, measured by $\iota(G)$, remains bounded in the
semiclassical limit, uniformly under sufficiently small
deformations of the endpoints.

The geometric characterization of these regions is
particularly simple. A union $G$ of intervals is
geometrically erasable if its minimizing HRT surface
excludes the horizon and a minimizing HRT surface of its
complement $A=\bar G$ consists of the same curves together
with the horizon. Equivalently, the entanglement wedge
of $G$ does not reach the horizon, while that of $A$
contains the horizon as part of its boundary. As shown in
Section~\ref{sec:erasures-planar-channels}, the corresponding
condition is
\[
 F_A-F_G\ge S_H^{(0)}.
\]
Here $F_A$ and $F_G$ are the minimum entropy contributions
among the horizon-excluding candidates for the two
complementary regions. With locally uniform control
of the subleading entropy corrections, $\mathfrak D_m$
is the stable interior of this geometric domain.

Our conjecture is that the microscopic fluctuations
of the entire regional transition kernels are
exponentially suppressed in these domains. We do not
require the recovery region to have a fully connected
entanglement wedge, or the erased intervals to be
mutually uncorrelated at leading order. Those additional
conditions characterize the smaller domain
$\mathfrak F_m$. G-ETH thus concerns arbitrary joint
measurements on geometrically erasable unions of
intervals, even when the intervals themselves have
substantial correlations.

\begin{tcolorbox}[
 breakable,
 colback=white,
 colframe=black!70,
 boxrule=0.5pt,
 arc=0pt,
 left=8pt,
 right=8pt,
 top=6pt,
 bottom=6pt
]
\begin{conjecture}[Geometrized eigenstate thermalization hypothesis (G-ETH)]
\label{conj:regional-statistical-ETH}
Consider the physical energy-and-charge eigenbasis of a
family of sharp microcanonical shells at fixed intensive
thermodynamic data. In the CFT$_2$ examples, these are
shells of Virasoro primaries, sharp in the qKdV charges
(Section~\ref{sec:plateau-information}). At fixed system size,
$S_{\mathcal W}/\mathcal C$ tends to a positive limit.

\smallskip
\noindent\textbf{Geometric domain.}
Let $G=\bigcup_{i=1}^mG_i$ be a union of finitely many
disjoint boundary intervals and $A=\bar G$.
G-ETH holds in the domain in which a minimizing HRT surface
for $A$ consists of a minimizing horizon-excluding surface
for $G$ together with the horizon $H$, i.e.,
\[
 F_A-F_G\ge S_H^{(0)}.
\]
This property must persist under sufficiently small
deformations of the endpoints. With the locally uniform
control of subleading entropy corrections specified in
Section~\ref{sec:algebraic-fcew}, this is precisely the
domain $\mathfrak D_m$.

\smallskip
\noindent\textbf{Microscopic universality:}
For every fixed $m$ and at fixed spatial resolution,
the reduced density matrices of the eigenstates agree with
the common shell marginal $\sigma_G$ up to exponentially
small fluctuations, and the off-diagonal regional transition
kernels are exponentially suppressed. These bounds hold
uniformly on every compact family
$\mathcal K\Subset\mathfrak D_m$. More precisely, in the
root-mean-square trace norm,
\begin{equation}
 \begin{aligned}
 \varepsilon_G^{\rm d}
 &=\left[D^{-1}\sum_a
       \|K_G^{aa}-\sigma_G\|_1^2\right]^{1/2}
 \le C^{\rm d}_{m,\mathcal K}e^{-\Gamma_{\rm d}},\\
 \varepsilon_G^{\rm o}
 &=\left[D^{-2}\sum_{a\ne b}\|K_G^{ab}\|_1^2\right]^{1/2}
 \le C^{\rm o}_{m,\mathcal K}e^{-S_{\mathcal W}/2},\\
 &\hspace{1em}\liminf\frac{\Gamma_{\rm d}}{S_{\mathcal W}}>0.
 \end{aligned}
 \label{eq:intro-sharp-geth}
\end{equation}
The prefactors can be chosen as constants independent of
$D$, $S_{\mathcal W}$, the total system size and the
semiclassical parameter $\mathcal C$ (equal to $c$ in the
CFT examples). They may depend on the fixed intensive
thermodynamic data, $m$, the compact family of regions
and the spatial resolution. Uniformity in system size
refers to families with these data fixed and with the
regions remaining within the stable geometric domain.
The prefactors contain no growing powers or exponentials
of the entropy, system size or central charge. 
For a finite window, replace $\sigma_G$ in the diagonal
bound by the equilibrium state $\omega_G(\mathbf q_a)$ at
each eigenstate's own charges (Section~\ref{sec:geth-beyond-shell}).

The spatial domains, the suppression exponents and these
uniform prefactor bounds are all part of the conjecture.
The equilibrium states on smaller regions are obtained by
restriction.
We do not assume that these estimates remain uniform
as the number of intervals increases, the spatial
resolution is increased, or the endpoints approach
the boundary of $\mathfrak D_m$.
\end{conjecture}
\end{tcolorbox}

G-ETH controls the RMS fluctuations of every bounded
observable supported on the union $G$, including
observables that measure correlations between its
components. It does not require these
intervals to be mutually uncorrelated at leading order,
or equivalently, the recovery region to have a fully
connected entanglement wedge. Thus G-ETH holds in
$\mathfrak D_m$ rather than only in $\mathfrak F_m$.

Furthermore, although the entanglement wedge of every
geometrically erasable region lies within the common
corona, containment within the corona alone does not
guarantee that a union of intervals belongs to
$\mathfrak D_m$. The conjecture therefore specifies not
only where microscopic information is hidden, but also
which collections of regions remain unable to access
this information even through joint measurements, in the
statistical sense specified by the conjecture.

For the nonextremal CFT$_2$ sectors considered here, the bottleneck
argument of~\cite{Gannouji:2025nmh} motivates the choice
\begin{equation}
 \Gamma_{\rm d}=S_<:=\min(S_+,S_-),\qquad
 \Gamma_{\rm o}=S_{\mathcal W}/2,\qquad
 S_\pm=2\pi\sqrt{ce_\pm/6},\quad e_\pm=h_\pm-c/24>0.
 \label{eq:regional-ETH}
\end{equation}
Here $S_\pm$ are the Cardy entropy scales, while
$S_{\mathcal W}=\log D$ is the entropy of the actual shell.
We work in the Cardy regime, where
$S_{\mathcal W}/(S_++S_-)\to1$
\cite{Cardy1986,HartmanKellerStoica}.\footnote{The BTZ backgrounds considered here have constant
chiral stress-tensor profiles within the Bañados
family~\cite{Banados1999Geometry}. In the quasiclassical
regime of~\cite{DymarskyPavlenkoKdVETH}, the leading values
of the higher qKdV charges are fixed by the chiral energies.
Their quantum corrections matter for the exponential accuracy
assumed in G-ETH. Virasoro descendants of a common primary, the
boundary gravitons, are nearly free at large $c$, and in a shell
fixed only by energy and momentum they produce diagonal
fluctuations that are not exponentially small in $c$. The
exponential bounds therefore refer to a shell that is also sharp
in the qKdV charges, which at large $c$ means a shell of Virasoro
primaries; this changes $S_{\mathcal W}$ only at $O(c^0)$. More
general geometries and ensembles with higher-charge chemical
potentials require a separate
analysis~\cite{DymarskySugishita2020KdV}.}
Note that bounded prefactors at these specified suppression scales are
part of our hypothesis, and they do not follow from the leading
Cardy asymptotics alone.

In the bottleneck argument, correlations involving both chiral
sectors are limited by the smaller sector, with effective
dimension $D_<\sim e^{S_<}$.
The estimate $N_{\rm eff}\sim D_<^2$ for the number of independent
normalized components then motivates a fluctuation scale
$N_{\rm eff}^{-1/2}\sim e^{-S_<}$
\cite{Gannouji:2025nmh}. Equal chiral entropies recover the
conventional leading rate $S_{\mathcal W}/2$.
Fading ergodicity provides an explicit example in which
thermalization persists with slower suppression of diagonal
and low-frequency off-diagonal fluctuations, motivating a
separately specified diagonal rate
\cite{KliczkowskiEtAl2024Fading}.
The frequency-dependent formulation is discussed in
Section~\ref{sec:geth-beyond-shell}.
Extending this motivation for fixed probes to the complete
regional kernels is part of our conjecture.

Below we find a second value, which we regard as the more
likely one. If the shell singles out no preferred basis at
second order and a weighted R\'enyi-2 deficit stays bounded, the
diagonal clause holds with $\Gamma_{\rm d}=S_{\mathcal W}/2\ge S_<$
(Theorem~\ref{thm:rotational-geth}). The bottleneck corresponds
to a specific failure of the first condition, namely
correlations among eigenstates that share chiral data. We give
physical reasons to expect $S_{\mathcal W}/2$ generically, while
the bottleneck remains plausible near extremality. The
conjecture is stated with the weaker rate $S_<$ of
Eq.~\eqref{eq:regional-ETH}, which holds in both scenarios.

\paragraph{Why does the HRT surface miss the half-circle threshold?}
Consider any union $G=\bigcup_{j=1}^m G_j$ and its complement $A$.
How much can the coherences on $G$ tell us about the shell?
We can answer this question by asking how well $A$ distinguishes
the eigenstates. Each eigenstate is pure, so its entanglement
entropy is the same on either side. The mean eigenstate entropy
therefore cancels when we subtract the two Holevo informations.
Hence
$\chi(A)-\chi(G)=S(A)-S(G)$, and
\begin{equation}
 \iota(G)=\chi(G)+\bigl[S_{\mathcal W}-\chi(A)\bigr].
 \label{eq:geth-two-sided-holevo}
\end{equation}
To see the role of the off-diagonal kernels, dephase the reference
in the energy eigenbasis, obtaining $\rho_{GR}^{\rm deph}$.
This removes precisely the blocks with $a\ne b$ and leaves both
marginals unchanged. After dephasing, $R$ is a classical register recording the
eigenstate label $a$, and the conditional state of $G$ given
this label is $\rho_G^a$. The mutual information between $G$
and $R$ is therefore precisely the Holevo information $\chi(G)$.
Since both marginals are unchanged, the loss of mutual information
$\iota(G)-\chi(G)$ equals the increase in the joint entropy.
Using Eq.~\eqref{eq:geth-two-sided-holevo}, we obtain
\begin{equation}
 S_{\mathcal W}-\chi(A)
 =S(\rho_{GR}^{\rm deph})-S(\rho_{GR})
 =D(\rho_{GR}\|\rho_{GR}^{\rm deph}).
 \label{eq:geth-dephasing-cost}
\end{equation}
The last equality follows because dephasing leaves the expectation
of $\log\rho_{GR}^{\rm deph}$ unchanged on its support. Both
terms in Eq.~\eqref{eq:geth-two-sided-holevo} are nonnegative.
We can thus state the criterion for exact quantum recovery
entirely in terms of the eigenstate labels. The reduced
eigenstates on $G$ must all be identical and those on $A$
must have mutually orthogonal supports. Together these
conditions suffice to recover even the relative phases in
a superposition. For several gaps the first condition must
hold on their \emph{union}, even if the gaps are strongly
correlated with one another.

Suppose we inferred correctability from the vanishing
of the leading term $\chi^{(0)}(G)$ for a single interval. For
$L_{\rm UV}<g<C/2$ we would predict $S(A)=S(G)+S_{\mathcal W}$
at leading order. By how much would we overestimate the entropy
of $A$? Equations~\eqref{eq:plateau-two-thresholds}
and~\eqref{eq:geth-dephasing-cost} give
\begin{equation}
 D(\rho_{GR}\|\rho_{GR}^{\rm deph})
 = S_H^{(0)}+s_0(g)-s_0(C-g)+o(c).
 \label{eq:geth-area-coherences}
\end{equation}
The information carried by the coherences accounts for the
\emph{entire} area difference, in entropy units, between the
surface containing the horizon and the one that replaces it.
The change at half the circle comes from
the entropy of a pure eigenstate in Eq.~\eqref{eq:plateau-holevo}.
It enters $\chi(G)$ and $\chi(A)$ equally and cancels from their
difference. This is why it produces no second transition in the
HRT surface of $A$ in the microcanonical state.

\subsubsection*{Exact R\'enyi-2 sum rules}
The trace norms in Eq.~\eqref{eq:intro-sharp-geth} are difficult to
compute directly. Their Hilbert--Schmidt counterparts,
\begin{equation}
 \varepsilon^{\rm d}_{G,2}
 =\Bigl[D^{-1}\sum_a\|K_G^{aa}-\sigma_G\|_2^2\Bigr]^{1/2},\qquad
 \varepsilon^{\rm o}_{G,2}
 =\Bigl[D^{-2}\sum_{a\ne b}\|K_G^{ab}\|_2^2\Bigr]^{1/2},
 \label{eq:renyi2-hs-errors}
\end{equation}
obey exact identities in terms of R\'enyi-2 entropies
$S_2(\rho)=-\log\operatorname{Tr}\rho^2$. Let
\begin{equation}
 \iota_2(G)=S_{\mathcal W}+S_2(\sigma_G)-S_2(\sigma_A),\qquad
 \chi_2(G)=\log\frac{D^{-1}\sum_a\operatorname{Tr}(K_G^{aa})^2}
 {\operatorname{Tr}\sigma_G^2}.
 \label{eq:renyi2-deficits}
\end{equation}
\begin{proposition}[R\'enyi-2 sum rules]
\label{prop:renyi2-sum-rules}
For any regulated finite shell, with
$\rho_A^a=\operatorname{Tr}_G|a\rangle\langle a|$,
\begin{align}
 (\varepsilon^{\rm d}_{G,2})^2
 &=e^{-S_2(\sigma_G)}\bigl(e^{\chi_2(G)}-1\bigr),\nonumber\\
 D\,(\varepsilon^{\rm o}_{G,2})^2
 &=e^{-S_2(\sigma_G)}\bigl(e^{\iota_2(G)}-e^{\chi_2(G)}\bigr),
 \label{eq:renyi2-sum-rules}\\
 \|K_G^{ab}\|_2^2&=\operatorname{Tr}(\rho_A^a\rho_A^b),
 \qquad 0\le\chi_2(G)\le\iota_2(G).
 \label{eq:renyi2-overlap}
\end{align}
\end{proposition}
The proof, given in Appendix~\ref{app:renyi2-diagonal}, uses only the
purity of $GAR$ and $\sum_aK_G^{aa}=D\sigma_G$. The deficit $\iota_2$
compares the purity of $\rho_{GR}$ with that of $\sigma_G\otimes\pi_R$,
and dephasing the reference in the eigenbasis turns it into $\chi_2$.

The sum rules are the R\'enyi-2 form of the two thresholds of
Section~\ref{sec:plateau-one-interval}. The quantity $\chi_2$ is a
R\'enyi-2 Holevo information, which measures how well the eigenstate
labels can be distinguished on $G$, while $\iota_2-\chi_2$ measures the
coherences. The overlap identity shows that the coherence between two
eigenstates visible on $G$ is the overlap of their images on the
complement. Averaged over pairs, the sum rules give
\begin{equation}
 \frac{\overline{\operatorname{Tr}(\rho_A^a\rho_A^b)}_{\,a\ne b}}
      {\overline{\operatorname{Tr}(\rho_A^a)^2}}
 =\frac{e^{\iota_2-\chi_2}-1}{D-1}.
 \label{eq:renyi2-overlap-ratio}
\end{equation}
A bounded R\'enyi-2 deficit would suppress the overlap of distinct
eigenstates on $A$ by a factor of order $e^{-S_{\mathcal W}}$ relative to
their self-overlap. Equation~\eqref{eq:renyi2-overlap-ratio}
gives an order-one ratio if $\iota_2-\chi_2=S_{\mathcal W}-O(1)$,
and an exponentially small ratio if the difference falls short
of $S_{\mathcal W}$ by a fixed positive fraction. At half the circle
translation symmetry gives $\iota_2=S_{\mathcal W}$, but we still
need $\chi_2$ to determine the ratio. These purity estimates
require input beyond the von Neumann entropies. The latter
already show that between $L_{\rm UV}$ and $C/2$ the coherences
collectively carry information of order $c$
(Section~\ref{sec:plateau-one-interval}). A typical coherence may be
exponentially small in Hilbert--Schmidt norm, but there are
exponentially many of them.

\paragraph{Weighted sum rules and trace norms:}
Hilbert--Schmidt norms bound trace norms only through spectral
information about $\sigma_G$~\cite{TomamichelColbeckRenner2010,
KoenigRennerSchaffner2009}, and they are not contractive under partial
trace. Both defects disappear when the residuals are weighted by the
shell marginal. With the sandwiched R\'enyi-2 divergence
$\widetilde D_2(\rho\|\tau)=\log\operatorname{Tr}
(\tau^{-1/4}\rho\,\tau^{-1/4})^2$~\cite{MullerLennert}, let
\begin{equation}
 \widetilde\iota_2(G)=\widetilde D_2(\rho_{GR}\|\sigma_G\otimes\pi_R),
 \qquad
 \widetilde\chi_2(G)=\widetilde D_2(\rho^{\rm deph}_{GR}\|\sigma_G\otimes\pi_R),
 \label{eq:weighted-deficits}
\end{equation}
where $\rho^{\rm deph}_{GR}=D^{-1}\sum_aK_G^{aa}\otimes|a\rangle\langle a|_R$
is obtained by dephasing the reference in the eigenbasis, and define the
weighted errors
\begin{equation}
 \begin{aligned}
 \hat\varepsilon^{\rm d}_G
 &=\Bigl[D^{-1}\sum_a\|\sigma_G^{-1/4}E_G^{aa}\sigma_G^{-1/4}\|_2^2\Bigr]^{1/2},\\
 \hat\varepsilon^{\rm o}_G
 &=\Bigl[D^{-2}\sum_{a\ne b}\|\sigma_G^{-1/4}K_G^{ab}\sigma_G^{-1/4}\|_2^2\Bigr]^{1/2}.
 \end{aligned}
 \label{eq:weighted-errors}
\end{equation}
\begin{proposition}[Weighted R\'enyi-2 sum rules]
\label{prop:weighted-renyi2}
For any regulated finite shell,
\begin{equation}
 (\hat\varepsilon^{\rm d}_G)^2=e^{\widetilde\chi_2(G)}-1,\qquad
 D\,(\hat\varepsilon^{\rm o}_G)^2
 =e^{\widetilde\iota_2(G)}-e^{\widetilde\chi_2(G)},
 \label{eq:weighted-sum-rules}
\end{equation}
and the trace-norm errors of Eq.~\eqref{eq:regional-rms-errors} obey
$\varepsilon_G^{\rm d}\le\hat\varepsilon_G^{\rm d}$ and
$\varepsilon_G^{\rm o}\le\hat\varepsilon_G^{\rm o}$, with no
spectral factor. Moreover $\iota\le\widetilde\iota_2$ and
$\chi\le\widetilde\chi_2$, and $\widetilde\iota_2$, $\widetilde\chi_2$
and $\hat\varepsilon^{\rm d,o}_G$ can only decrease under
restriction to $Y\subseteq G$ and, more generally, under any completely
positive trace-preserving map on the erased region.
\end{proposition}
Appendix~\ref{app:renyi2-diagonal} gives the proof. The sum rules follow
as in Proposition~\ref{prop:renyi2-sum-rules}, the trace-norm bounds from
H\"older's inequality, and the monotonicity from the data-processing
inequality for $\widetilde D_2$~\cite{FrankLieb2013}. In particular,
$D(\hat\varepsilon^{\rm o}_G)^2\le e^{\widetilde\iota_2}$, so a bounded
weighted deficit gives the off-diagonal clause with
$\Gamma_{\rm o}=S_{\mathcal W}/2$ for every eigenbasis. The diagonal sum
rule gives only $\hat\varepsilon^{\rm d}_G=(e^{\widetilde\chi_2}-1)^{1/2}
\le(e^{\widetilde\iota_2}-1)^{1/2}$, which is of order one.

\subsubsection*{Assumptions for the diagonal clause}
The weighted sum rules fix only the total
$(\hat\varepsilon^{\rm d}_G)^2+D(\hat\varepsilon^{\rm o}_G)^2
=e^{\widetilde\iota_2}-1$, and $\widetilde\iota_2$ does not depend on the
choice of eigenbasis, which acts on $\rho_{GR}$ by a unitary on $R$. How
the total divides between diagonal and off-diagonal entries depends on
how the eigenbasis sits inside the shell. The diagonal clause therefore
needs input beyond the sum rules, which we isolate in three assumptions.

\begin{tcolorbox}[
 breakable,
 colback=white,
 colframe=black!70,
 boxrule=0.5pt,
 arc=0pt,
 left=8pt,
 right=8pt,
 top=6pt,
 bottom=6pt
]
\begin{enumerate}[label=\textbf{A\arabic*.},leftmargin=*,itemsep=3pt]
\item \textbf{Sharp primary shell:} The shell is sharp in all conserved
charges that act nontrivially within it. In a holographic CFT$_2$ at
large $c$, this means a shell of Virasoro primaries, sharp in the qKdV
charges (Section~\ref{sec:plateau-information}).
\item \textbf{No preferred basis at second order:} Apart from the
smooth dependence of the regional states on the charges, the eigenbasis
singles out no direction in the shell. In the sharp-shell idealization,
the eigenbasis is drawn from an ensemble in which the average of
$|a\rangle\langle a|\otimes|b\rangle\langle b|$ coincides with its average
over Haar-random bases of $\mathcal W$, under $U(D)$, or under real
orthogonal rotations for time-reversal-invariant shells. In a window of
finite width, this applies to the fluctuations of the kernels around
$\delta_{ab}\,\omega_G(\mathbf q_a)$, as in the usual random-matrix form
of ETH.
\item \textbf{Weighted plateau:} The weighted deficit satisfies
$\widetilde\iota_2(G)=O(1)$ uniformly on the compact family of regions
under consideration.
\end{enumerate}
\end{tcolorbox}

\noindent A3 alone gives the off-diagonal clause, as shown above. A2 is
the random-matrix input behind ETH in narrow
windows~\cite{DAlessioEtAl,ValliniFoiniPappalardi2026}, and A1 removes
the most obvious violation of it. Together, A2 and A3 give the diagonal
clause.
\begin{theorem}[Rotational invariance ties the two clauses]
\label{thm:rotational-geth}
In the sharp-shell idealization, if Assumption A2 holds under $U(D)$, then
\begin{equation}
 \mathbb E(\hat\varepsilon^{\rm d}_G)^2
 =\mathbb E(\hat\varepsilon^{\rm o}_G)^2
 =\frac{e^{\widetilde\iota_2(G)}-1}{D+1},
 \label{eq:rotational-equipartition}
\end{equation}
and hence the trace-norm errors obey
\begin{equation}
 \bigl[\mathbb E(\varepsilon^{\rm d}_G)^2\bigr]^{1/2},\
 \bigl[\mathbb E(\varepsilon^{\rm o}_G)^2\bigr]^{1/2}
 \le e^{-S_{\mathcal W}/2}\bigl(e^{\widetilde\iota_2(G)}-1\bigr)^{1/2}.
 \label{eq:rotational-geth-bound}
\end{equation}
If the invariance holds only under real orthogonal rotations, as for
time-reversal-invariant shells, the same bounds hold up to a factor of two.
\end{theorem}
The proof, in Appendix~\ref{app:renyi2-diagonal}, evaluates both averages
with the second-moment Weingarten formulas~\cite{CollinsSniady2006}; only
the basis-independent $\widetilde\iota_2$ survives. The theorem concerns
the ensemble average. By Markov's inequality, a basis drawn from the
ensemble obeys the same bounds up to a constant factor, except with small
probability.

The theorem is exact in the sharp-shell idealization, where the
eigenbasis itself has Haar second moments. In a window of finite width
this cannot be literally true. A Haar average assigns the same reduced
state $\sigma_G$ to every eigenstate, whereas the physical reduced states
follow $\omega_G(\mathbf q_a)$ across the window. Assumption A2 then
refers to the fluctuations around $\omega_G(\mathbf q_a)$. The same
second-moment counting, applied to these fluctuations with the same
weights, bounds $\mathbb E(\widetilde\varepsilon^{\rm d}_G)^2$, the error
measured from each eigenstate's own equilibrium state in
Eq.~\eqref{eq:regional-smooth-errors}, by the right-hand side of
Eq.~\eqref{eq:rotational-equipartition}. The comparison with $\sigma_G$
then follows from Eq.~\eqref{eq:regional-drift-bound}, up to
$\Delta_G^{\rm eq}$. We do not prove this finite-window version
separately. It is the form in which random-matrix behavior enters ETH:
diagonal and off-diagonal fluctuations have equal variances, or a ratio
of two in time-reversal-invariant systems~\cite{DAlessioEtAl}. That
ratio has been confirmed numerically in chaotic lattice
models~\cite{MondainiRigol2017}, and random-matrix behavior of the
fluctuations is found to set in on sufficiently small energy
scales~\cite{RichterDymarskySteinigewegGemmer2020,
WangEtAl2024UnitarySymmetry}.

The theorem also gives a definite rate for the Holevo information. Write
$B_G=e^{\widetilde\iota_2(G)}-1$. Since $\chi\le\widetilde\chi_2
=\log[1+(\hat\varepsilon^{\rm d}_G)^2]$ by
Proposition~\ref{prop:weighted-renyi2}, and the logarithm is concave,
\begin{equation}
 \mathbb E\,\chi(G)\le\log\Bigl(1+\frac{B_G}{D+1}\Bigr)
 \le B_G\,e^{-S_{\mathcal W}}
 \label{eq:rotational-holevo}
\end{equation}
establishes that eigenstate labels are hidden on the weighted plateau
to exponential accuracy at the rate $S_{\mathcal W}$, rather than
merely at leading order.
In a window of finite width, $\chi$ also receives a smooth
contribution, approximately $\frac12F_G\operatorname{Var}(E_a)$ with
$F_G$ the Bogoliubov--Kubo--Mori Fisher information of
Appendix~\ref{app:reference-comparison}. It records how well $G$ resolves
the energies within the window and is only polynomially small. Removing
it leaves, besides the microscopic part, a cross term that is linear
both in the fluctuations $K_G^{aa}-\omega_G(\mathbf q_a)$ and in the
drift. This term averages to zero if the fluctuations are uncorrelated
with the drift, but we have not controlled it. In a finite window we
therefore state the exponential bound on the remainder as a prediction. This does not extend to half the circle. There
$\iota=S_{\mathcal W}$ by Corollary~\ref{cor:half-circle-recovery}, so
$\widetilde\iota_2\ge S_{\mathcal W}$ and A3 fails. Exponential smallness
of $\chi$ at half the circle would be a separate conjecture.

Theorem~\ref{thm:rotational-geth} reduces the diagonal clause to the
off-diagonal one. Under A1--A3, both clauses hold with the common rate
$\Gamma_{\rm d}=\Gamma_{\rm o}=S_{\mathcal W}/2$. At leading Cardy order
$S_{\mathcal W}/2\ge S_<$, so this is compatible with
Eq.~\eqref{eq:regional-ETH}, and stronger than it when $S_+\ne S_-$. When
$S_+=S_-$, the two rates agree only at leading order, and whether the
prefactors stay bounded then depends on the subleading terms in
$S_{\mathcal W}$. A
diagonal rate as small as the bottleneck value $S_<$ would instead signal
that A2 or A3 fails, and we show below how to tell which.

\subsubsection*{Status of the assumptions}
Assumption A2 does not say that energy eigenstates are random vectors in
the full Hilbert space. Within the shell, the Hamiltonian and the charges
are constant up to the shell width, so they do not single out a basis by
themselves. The eigenbasis is fixed by exponentially small splittings,
and A2 asserts that this choice is generic with respect to regional
operators, as in Deutsch's random-matrix picture of
ETH~\cite{Deutsch,DAlessioEtAl}. Holography supports it in three ways. In
a holographic CFT$_2$, the universal Gaussian statistics of heavy OPE
coefficients~\cite{CollierMaloneyMaxfieldTsiares2020,
ChandraCollierHartmanMaloney2022} give the same variance for the diagonal
and off-diagonal coefficients $C_{abp}$ within a narrow shell of
primaries, up to the time-reversal factor of the theorem, and the
regional kernels inherit these statistics. Crossing symmetry makes the
mechanism explicit: the excess overlap of a single microstate on a
region resums into the identity block of the complementary channel,
which gives the overlap of distinct microstates on the complement; in
the bulk it is the connected two-replica
saddle~\cite{PeningtonShenkerStanfordYang2022,PeningtonRath2025}
(Appendix~\ref{app:renyi2-diagonal}). Finally, in matrix-model
descriptions of two-dimensional gravity the eigenvectors are Haar
distributed~\cite{SaadShenkerStanford2019}, and wormhole contributions
reproduce the statistics of
ETH~\cite{PollackRozaliSullyWakeham2020,StanfordYangYao2021}.

Three caveats limit this support. The first is the window.
Random-matrix behavior of the fine-grained spectrum is expected only for
energy differences below a Thouless
energy~\cite{GharibyanHanadaShenkerTezuka2018}. For matrix elements of
observables the relevant scale is smaller still. It must lie
parametrically below the inverse lifetime of the slowest thermalization
mode coupled to the operator~\cite{Dymarsky2022Bound}, and correlations
between matrix elements persist in windows as narrow as the inverse
thermalization time~\cite{WangEtAl2022Deviations}. In a CFT on a circle
of circumference $C$, these scales are at most of the order of the
inverse light-crossing time $1/C$, which corresponds to $\Delta h=O(1)$. The
shells used here are therefore at or beyond this scale, and A2 is an
assumption there rather than a consequence of chaos. The second is the
difference between a single theory and an ensemble. The OPE statistics
and the wormhole saddles describe averaged data, either over an ensemble
of theories or over coarse-grained data of one theory, whereas G-ETH
concerns the eigenbasis of a single theory. A2 requires these statistics
to be self-averaging within one shell. The third is structured
violations. Virasoro descendants of a common primary share chiral data
and violate A2, which is why A1 is imposed. More generally, eigenstates
that share chiral data could remain correlated even among primaries. The
bottleneck argument of~\cite{Gannouji:2025nmh} posits precisely such
correlations, limited by the smaller chiral sector. If they are present,
A2 fails across chiral sectors, the equipartition of
Eq.~\eqref{eq:rotational-equipartition} does not hold, and the diagonal
rate would be $S_<$, as in Eq.~\eqref{eq:regional-ETH}. The bottleneck
estimate therefore cannot be excluded.

\paragraph{Which rate to expect:}
On physical grounds we expect the rate $S_{\mathcal W}/2$ in generic
holographic CFTs away from extremality, for three reasons. First, the
bottleneck counting $N_{\rm eff}\sim D_<^2$ treats the shell as if it
factorized into chiral factors of dimensions $e^{S_+}$ and $e^{S_-}$.
Although the Cardy density of primaries factorizes, the shell of
Virasoro primaries in an irrational CFT has no tensor-product
structure. Once $h$, $\bar h$ and the qKdV charges are fixed, no
further chiral quantum number distinguishes the eigenstates.
There is
then nothing for the eigenbasis to align with. Second, the universal
variance of heavy OPE coefficients is set by the full Cardy densities of
the operators involved and treats $a=b$ and $a\ne b$
alike~\cite{CollierMaloneyMaxfieldTsiares2020,
ChandraCollierHartmanMaloney2022}.  No chiral bottleneck appears in
the averaged data. Third, in the bulk the diagonal excess is a connected
replica saddle, and in the known saddles its weight relative to the
disconnected geometry is set by the horizon entropy $S_++S_-$. No
saddle weighted by a single chiral entropy is known.

The bottleneck stays plausible where these arguments weaken. Near
extremality the colder sector has few states, the window in which
random-matrix behavior can be assumed shrinks with it, and A2 becomes a
strong assumption. In theories with extended chiral algebras the
primaries carry additional chiral quantum numbers, and a shell sharp
only in the Virasoro and qKdV charges need not satisfy A2. The colder
sector also visibly organizes the spatial distribution of information
through the ladder of Eq.~\eqref{eq:geth-hierarchy-bottleneck}, although
at a scale $e^{-12S_</(cm)}$ that is not exponential in $c$.

The two rates can be distinguished. Under A2, a diagonal RMS error of
order $e^{-S_<}$, measured from the equilibrium state at each
eigenstate's own charges, in a shell with $S_+\ne S_-$ requires, by
Eq.~\eqref{eq:rotational-geth-bound} and its finite-window form,
\begin{equation}
 \widetilde\iota_2(G)\ge S_{\mathcal W}-2S_<+O(1),
 \label{eq:bottleneck-test}
\end{equation}
whose leading term is $|S_+-S_-|$. Measuring the weighted deficit
alongside the diagonal fluctuations therefore separates a failure of the
weighted plateau from a preferential alignment of the eigenbasis, which
is what the bottleneck requires. The Holevo information gives a second
handle. Under A2 and A3 it obeys Eq.~\eqref{eq:rotational-holevo} in a
sharp shell, and its microscopic part is predicted to do so in a finite
window, whereas a diagonal rate $S_<$ allows it to be of order
$e^{-2S_<}$. The bottleneck exponent itself remains a
separate physical prediction.

\paragraph{The weighted plateau:}
Assumption A3 is the remaining gravitational input. Since
$\widetilde\iota_2\ge\iota$, the region where it holds lies inside the
Araki--Lieb plateau, and by Proposition~\ref{prop:weighted-renyi2} it is
hereditary. Whether it fills the plateau at leading order is open, and we
return to it in Section~\ref{sec:discussion}. The sum rules also give a
simple consistency check. Weighting a kernel by $\sigma_G^{-1/4}$ on both
sides can only increase its Hilbert--Schmidt norm, so
\begin{equation}
 \widetilde\iota_2(G)\ge S_{\mathcal W}-S_2(\sigma_A)
 =\iota_2(G)-S_2(\sigma_G)
 \label{eq:weighted-unweighted-bound}
\end{equation}
(Appendix~\ref{app:renyi2-diagonal}). Assumption A3 therefore implies
$\iota_2(G)\le S_2(\sigma_G)+O(1)$. At fixed $G$ and $c$, $S_2(\sigma_G)$
stays bounded as the circumference grows, although it can grow with the
central charge, so the unweighted deficit may not grow with the size of
the system. This condition holds for short intervals in the microcanonical ensemble
of a large-$c$ CFT$_2$. The R\'enyi entropy of the complement exceeds
that of the interval by the total entropy, independently of the R\'enyi
index~\cite{Dong2019HighEnergyRenyi,GuoLinZhang2019Renyi}, so $\iota_2$
vanishes at leading order. The corresponding calculation for a shell of
primaries remains to be done. The weighted deficit is still the natural
quantity, because only the weighted norms control trace norms without a
factor of the rank.

The essential difference from the usual formulation of
ETH is thus not merely the suppression of matrix elements
of particular observables. We conjecture the suppression
of the entire regional transition kernels and identify
the spatial domains in which this suppression holds.
This controls the RMS fluctuations of all bounded
observables supported on these regions, including
observables which probe correlations among several
disconnected intervals.

\paragraph{The measurements covered by the statement}
\begin{proposition}[Bounded regional observables]
\label{prop:geth-bounded-operator-ETH}
For a bounded operator $O_G$, the diagonal RMS deviation from
the common expectation $\operatorname{Tr}(\sigma_G O_G)$ is at most
$\varepsilon_G^{\rm d}\|O_G\|_\infty$, and the off-diagonal
RMS is at most $\varepsilon_G^{\rm o}\|O_G\|_\infty$.
\end{proposition}
The bounds follow from trace-norm duality. The importance
of controlling the trace norm is that it bounds the
deviation even for the observable which best distinguishes
the reduced states being compared. This observable may
depend on the pair of eigenstates $(a,b)$.
An estimate established for one fixed observable is
therefore insufficient to establish G-ETH in this stronger
form, as explained in
Appendix~\ref{app:fixed-probe-kernels}.
The operator norm must be retained explicitly, especially
for heavy probes or observables whose norms increase
with the entropy.

The reference $\sigma_G$ is the same state that enters
the privacy and recovery conditions of
Section~\ref{sec:plateau-exact-recovery}. Thus the diagonal
part of sharp-shell G-ETH directly controls the
distinguishability of the eigenstates in $G$.
The RMS bounds concern the physical eigenbasis.
Recovery of an arbitrary quantum state in the shell also
requires control of its correlations with the reference
system $R$; Section~\ref{sec:geth-common-purifier}
gives the corresponding error bounds and common-purifier
construction.

\subsection{Reconstructing the common corona and the sharp erasure hierarchy}
\label{sec:geth-exact-recovery}
\label{sec:geth-entropy-realization}

Let us now understand the geometric hierarchy established
in Section~\ref{sec:disconnected-erasures} from the boundary
point of view. We will first show that the existence of
a hierarchy follows directly from the properties of
mutual information and relative entropy, without using
a bulk geometry. We will then use the leading holographic
entropies to determine the sharp values of the thresholds
and recover their geometric interpretation.

It is worth asking what this argument leaves for G-ETH
to explain. Rotate the basis of the shell. The microcanonical
state is unchanged. So are all its HRT surfaces and the
inequalities that order the erasures. Yet the division of
$\iota(G)$ between labels and coherences in
Eq.~\eqref{eq:geth-two-sided-holevo} can change. G-ETH predicts
how accurately the \emph{energy eigenstates of the Hamiltonian}
realize both conditions for erasure on the regions singled out
by the geometry. In Sec.~\ref{sec:regional-common-purification} we show how
a single bit invisible to the classical areas can determine
whether a typical set of states spans a correctable code.

We use the conventions of Section~\ref{sec:algebraic-fcew}.
The bounds defining $\mathfrak D_m$ and $\mathfrak F_m$ in
Eq.~\eqref{eq:erasure-domain-definitions} must hold uniformly
under small displacements of the endpoints. We omit the subscript $m$ when
the number of intervals is clear.

\paragraph{FCEW heredity and its microscopic extension}
\begin{theorem}[Boundary reconstruction of FCEW heredity]
\label{thm:geth-privacy-correctability}
\label{thm:geth-hereditary-support}
For a resolved finite union $Y\subseteq G\in\mathfrak D_m$, with $j$
components, $Y\in\mathfrak D_j$ and
\begin{align}
 \iota(Y)&\le\iota(G),&
 E_Y^{ab}&=\operatorname{Tr}_{G\setminus Y}E_G^{ab},&
 \varepsilon_Y^{\rm d,o}&\le\varepsilon_G^{\rm d,o}.
 \label{eq:geth-error-heredity}
\end{align}
If $G=\bigcup_{i=1}^mG_i\in\mathfrak F_m$, every nonempty subunion of
whole erased components satisfies
\begin{equation}
 \mathcal T(G_S)\le\mathcal T(G),\qquad
 G_S:=\bigcup_{i\in S}G_i\in\mathfrak F_{|S|}.
 \label{eq:geth-FCEW-heredity}
\end{equation}
These conclusions preserve the local uniformity defining the domains.
By Theorem~\ref{thm:algebraic-fcew}, the enlarged recovery region
$\overline{G_S}$ therefore still has an FCEW. In the exact case, $\iota(G)=0$ is equivalent to
$K_G^{ab}=\delta_{ab}\sigma_G$ and correction of the whole shell, as in
Proposition~\ref{prop:privacy-erasure-recovery}.
\end{theorem}
\begin{proof}
Partial trace decreases reference information and the trace norms of
all kernel residuals. When erased intervals are restored in their entirety, partial trace also sends
$\bigotimes_i\sigma_{G_i}$ to $\bigotimes_{i\in S}\sigma_{G_i}$, so relative
entropy contracts the total correlation.
Appendix~\ref{app:regional-heredity-proof} supplies the neighborhood
argument and the phase-boundary qualification.
\end{proof}
This explains the role of whole intervals in
Theorem~\ref{thm:FCEW-heredity}. If we restore the whole
interval, the total correlation among the remaining gaps can
only decrease. If we restore just the middle, the two pieces
left on either side may be strongly correlated, taking us
outside $\mathfrak F$. In either case, the diagonal and
off-diagonal ETH errors can only decrease
by Eq.~\eqref{eq:geth-error-heredity}.
Section~\ref{sec:regional-common-purification} will extend
this ordering to common purification and recovery, while
showing how the same logical state is preserved.

\paragraph{How much of the boundary must two recovery regions share?}
Could two observers, each holding a different collection of
intervals, both reconstruct the same unknown state? Heredity
gives a quantitative consistency check. Write $G_i=A_i^c$
for the erasures and $X=A_1\cap A_2$ for the boundary shared
by the observers. By purity, $\iota(A_1)+\iota(G_1)=2S_{\mathcal W}$.
Since $A_1\subseteq G_2\cup X$, the same monotonicity of
reference information that gives heredity, followed by the
chain rule, yields
\begin{align}
 2S_{\mathcal W}-\iota(G_1)-\iota(G_2)
 &=\iota(A_1)-\iota(G_2)\nonumber\\
 &\le I(X{:}R\mid G_2)\le 2S(X).
 \label{eq:geth-overlap-heredity}
\end{align}
In the last step we used $-S(X)\le S(X\mid Y)\le S(X)$
for either conditioning system $Y$. Thus, at fixed regulator,
the part of the boundary common to two recovery regions must
have entropy at least $S_{\mathcal W}-O(1)$ if both erasures
belong to G-ETH domains. The common part need not suffice for
recovery on its own. In particular, two disjoint regions cannot
both have the horizon on their minimizing HRT surfaces. This
is how the geometry avoids the cloning of an unknown quantum
state, however fragmented the recovery regions may be.

\paragraph{Coarse graining beyond restriction:}
Restoring erased intervals is only one way of coarse graining the data
available to the erased observer. Let $\Phi$ be any completely positive
trace-preserving map on the erased region, for instance a restriction
followed by a local channel, or a conditional expectation onto a
subalgebra of $\mathcal A(G)$. It maps the kernels to
$\Phi(K_G^{ab})$, the reference to $\Phi(\sigma_G)$ and the residuals to
$\Phi(E_G^{ab})$. The dual of $\Phi$ is unital and completely positive,
hence of unit operator norm, so trace-norm duality gives
$\|\Phi(X)\|_1\le\|X\|_1$ also for non-Hermitian $X$. Denoting by
$\varepsilon^{\rm d,o}_{G,\Phi}$ the errors of the coarse-grained
kernels relative to $\Phi(\sigma_G)$, and using data processing,
\begin{equation}
 \varepsilon^{\rm d,o}_{G,\Phi}\le\varepsilon_G^{\rm d,o},\qquad
 I(G:R)_{(\Phi\otimes{\rm id}_R)(\rho_{GR})}\le\iota(G).
 \label{eq:geth-channel-monotonicity}
\end{equation}
When the channels act separately on the components, the bounds
on the microstate dependence of connected correlations in
Section~\ref{sec:geth-connected-eth} are inherited as well.
The ETH errors and the leaked information can therefore only decrease
under any coarse graining, not only under spatial restriction. This is
the monotonicity one expects of a renormalization group flow, and we
return to it in Section~\ref{sec:discussion}.

\paragraph{The hierarchy of erased lengths from the boundary:}
We now examine how heredity alone constrains the lengths of the
erased intervals. Let us introduce the supremum of the shortest
erased length in $\mathfrak F_m$ and the suprema of the total
erased length in the two families, allowing at most $m$ intervals
in the latter two optimizations,
\begin{equation}
 \begin{aligned}
 L_m^{\rm F}&=\sup_{G\in\mathfrak F_m}\min_i g_i,\\
 E_{\le m}^{\rm AL}&=\sup_{G\in\bigcup_{1\le n\le m}\mathfrak D_n}|G|,
 &E_{\le m}^{\rm F}&=\sup_{G\in\bigcup_{1\le n\le m}\mathfrak F_n}|G|.
 \end{aligned}
 \label{eq:geth-intrinsic-scales}
\end{equation}
For a single interval, $\mathfrak F_1=\mathfrak D_1$.
Since the state is homogeneous, admissibility depends
only on the length of the interval. By heredity, if an
interval of a given length is admissible, so is every
shorter resolved interval. For a nonempty family, the
allowed positive lengths therefore have the closure
$(0,L_1^{\rm F}]$ in the resolved continuum convention.
No assumption about the slope of the interval entropy
is needed for this conclusion.

For $G\in\mathfrak F_m$, order its erased lengths as
$g_{(1)}\ge\cdots\ge g_{(m)}$ and restore all but the $k$ largest
components. The surviving union belongs to $\mathfrak F_k$ and has
shortest gap $g_{(k)}$. The definition of $L_k^{\rm F}$ then gives
\begin{equation}
 g_{(k)}\le L_k^{\rm F},\qquad
 \sum_{k=1}^{r}g_{(k)}\le\sum_{k=1}^{r}L_k^{\rm F},\qquad
 L_{k+1}^{\rm F}\le L_k^{\rm F}.
 \label{eq:geth-intrinsic-ranked}
\end{equation}
The second inequality sums the individual bounds. For the last, apply
the $k$th-rank bound to a $(k+1)$-component union and take the supremum
of its shortest gap. The same ordering implies that at most $k-1$ gaps
can exceed any $x\ge L_k^{\rm F}$. Thus restriction already constrains
which erased lengths can occur together. The entropy data will determine
the values of these scales and the configurations that attain them.

\paragraph{Recovering the geometric hierarchy:}
What fixes the values of the thresholds? Here we need the
leading holographic entropies of
Section~\ref{sec:erasures-planar-channels}, with
$S_{\mathcal W}^{(0)}=S_H^{(0)}$, and the assumptions on
$s_0$ in Eq.~\eqref{eq:erasures-entropy-assumptions}.
As in Section~\ref{sec:algebraic-fcew}, we assume locally
uniform bounds on the subleading corrections wherever the
leading deficits vanish in an open set. The minimizing
pairing may change within this set.

\begin{lemma}[Entropy correspondence]
\label{lem:geth-entropy-correspondence}
Let $F_G,F_A$ be the minima in the horizon-excluding sector of this
holographic entropy formula. Then
\[
 \begin{aligned}
 \iota^{(0)}(G)=0
 &\quad\Longleftrightarrow\quad F_A-F_G\ge S_{\mathcal W}^{(0)},\\
 \iota^{(0)}(G)=\mathcal T^{(0)}(G)=0
 &\quad\Longleftrightarrow\quad
 F_A-F_G\ge S_{\mathcal W}^{(0)},\qquad
 F_G=\sum_i s_0(g_i).
 \end{aligned}
\]
The first condition characterizes geometric erasability.
The second characterizes the fully connected entanglement
wedge of the recovery region, for which the horizon
together with the individual geodesics $\gamma(G_i)$
constitutes a minimizing HRT surface.
Within the stated regime of locally uniform subleading control, the
stable interiors of the two leading zero-deficit sets are
$\mathfrak D_m$ and $\mathfrak F_m$. Every configuration in either leading zero-deficit set
with positive margin to the resolution bound is a limit of stable
configurations at the same component number. Threshold conclusions use these resolved limits,
with the stated regulator-removal convention at the cutoff.
\end{lemma}
\begin{proof}
Insert the two-sector entropy formula
\eqref{eq:erasures-two-sectors} into
$\iota^{(0)}=S_{\mathcal W}^{(0)}+S_G^{(0)}-S_A^{(0)}$.
It vanishes precisely when $F_A-F_G\ge S_{\mathcal W}^{(0)}$;
in that region $S_G^{(0)}=F_G$. Reference-information monotonicity makes
each $G_i$ a leading one-interval erasure, with
$S_{G_i}^{(0)}=s_0(g_i)$. Hence
$\mathcal T^{(0)}(G)=\sum_i s_0(g_i)-F_G$, proving the second
equivalence. Complete agreement of the candidate contributions preserves
every comparison of minima in both homology sectors. The locally uniform
subleading bounds identify the stable interiors. Shrinking each erased
component to a connected interior interval places a neighborhood of the
new configuration inside the original components. Reference-information
monotonicity, and product-channel contraction of total correlation,
preserve the respective leading zero conditions throughout that
neighborhood. These configurations approach the original lengths.
Appendix~\ref{app:boundary-reconstruction} gives the resolution and
uniformity details of this passage to threshold suprema.
\end{proof}
For a single interval the lemma identifies $L_1^{\rm F}=L_1$ through
the AL transition of Section~\ref{sec:plateau-one-interval}. We now use
the same correspondence for disconnected erasures. The following theorem
collects the resulting boundary reconstruction of
Sections~\ref{sec:disconnected-erasures} and~\ref{sec:maximum-erasure}.

\begin{theorem}[Boundary reconstruction of the geometric hierarchy]
\label{thm:geth-corona-reconstruction}
\label{thm:geth-CFT-hierarchy}
\label{thm:geth-CFT-maxmin-hierarchy}
\label{prop:geth-CFT-balanced-endpoint}
\label{thm:geth-max-erasure-FCEW}
With the stated holographic entropy formula, and with closures, thresholds
and suprema taken in the resolved regulator-removal limit from the stable
interiors (Section~\ref{sec:algebraic-fcew}), the following hold.
\begin{enumerate}[label=(\alph*),leftmargin=*,itemsep=3pt]
\item \emph{Connectedness and the common corona.} The vanishing of
$\iota(G)$ at leading order is equivalent to geometric erasability. If
the leading contribution to $\mathcal T(G)$ also vanishes, the horizon
together with the individual geodesics $\gamma(G_i)$ constitutes a
minimizing HRT surface for the recovery region, which therefore has an
FCEW. The stable interiors of these two geometric phases are
$\mathfrak D_m$ and $\mathfrak F_m$, respectively. For any geometrically
erasable union of finitely many intervals, the boundary span $X$ of every
outermost curve in a minimizing horizon-excluding configuration for $G$
satisfies $|X|\le L_1$, strictly when $F_A-F_G>S_H^{(0)}$. Consequently,
every erased interval has length $g_i\le L_1$, and
\begin{equation}
 \operatorname{EW}^{(0)}(G)\subseteq\mathcal C_{\rm cor},\qquad
 \overline{\bigcup_{m\ge1}\ \bigcup_{G\in\mathfrak D_m}
       \operatorname{EW}^{(0)}(G)}=\mathcal C_{\rm cor}.
 \label{eq:geth-corona-exhaustion}
\end{equation}
No gap-additivity assumption is required for the span or corona bound. If
an erasable union also satisfies $g_i+a_i+g_{i+1}>L_1$ for every adjacent
pair, where $a_i$ is the intervening retained length, its recovery region
has an FCEW.
\item \emph{The sharp gap hierarchy.} For every fixed finite $m$ with a
resolved balanced root,
\begin{equation}
 \begin{gathered}
 L_m^{\rm F}=L_m,\qquad 0<L_m<C/(2m),\\
 m\bigl[s_0(C/m-L_m)-s_0(L_m)\bigr]=S_{\mathcal W}^{(0)}.
 \end{gathered}
 \label{eq:geth-boundary-balanced-root}
\end{equation}
The equal-spacing family with $0<g<C/(2m)$ is in the leading fully
connected phase if and only if $g\le L_m$. The length of the shortest
erased interval is maximized uniquely by the balanced configuration with
all erased lengths equal to $L_m$ and all retained lengths equal to
$C/m-L_m$, up to rotation and relabeling, and $L_{m+1}<L_m$ whenever both
remain resolved in the assumed entropy range. For $G\in\mathfrak F_m$ and
its phase closure, with the erased lengths ordered as
$g_{(1)}\ge\cdots\ge g_{(m)}$ and $1\le k,r\le m$,
\begin{equation}
 \begin{gathered}
 g_{(k)}\le L_k,\qquad
 \sum_{k=1}^{r}g_{(k)}\le\sum_{k=1}^{r}L_k,\\
 x\ge L_k\ \Longrightarrow\ N_G(x):=\#\{i:g_i>x\}\le k-1.
 \end{gathered}
 \label{eq:geth-reconstructed-ranked}
\end{equation}
If $g_{(k)}=L_k$, the surviving $k$ largest gaps form the balanced
$k$-gap maximizer. Under the short-distance hypothesis of
Lemma~\ref{lem:small-hole}, each ranked bound is individually sharp at any
fixed total gap number $m\ge k$; this does not assert simultaneous
saturation of all ranks.
\item \emph{Maximum erasure.} Whenever the balanced configuration is
resolved,
\begin{equation}
 E_{\le m}^{\rm AL}=E_{\le m}^{\rm F},\qquad
 mL_m\le E_{\le m}^{\rm AL}
 \le\min\!\left\{C,\sum_{k=1}^{m}L_k\right\}
 \le\min\{C,mL_1\}.
 \label{eq:geth-reconstructed-erasure-bounds}
\end{equation}
Every configuration attaining the leading geometric maximum has a
recovery region with an FCEW. With the short-distance hypothesis of
Lemma~\ref{lem:small-hole} and the continuum convention of
Corollary~\ref{cor:exact-atmost}, requiring exactly $m$ erased components
gives the same suprema.
\end{enumerate}
\end{theorem}
For part~(a), the complementary-pairing comparison of
Theorem~\ref{thm:notes-corona-containment} applies to the entropy
contributions identified in Lemma~\ref{lem:geth-entropy-correspondence}.
Replacing one outermost curve and the horizon leaves every other
contribution unchanged, so
\begin{equation}
 S_{\mathcal W}^{(0)}+s_0(x)\le s_0(C-x),\qquad x=|X|.
 \label{eq:boundary-corona-comparison}
\end{equation}
Thus the whole span, including any retained intervals
between the gaps, obeys the single-interval bound $x\le L_1$.
This is why disconnected erasures cannot reach beyond the corona.
Appendix~\ref{app:boundary-corona-proof}
gives the details of the containment and exhaustion of
the corona and the separation criterion for neighboring
erased intervals.

\paragraph{The sharp thresholds and their saturation:}

\begin{proof}[Proof of part~(b)]
By Lemma~\ref{lem:geth-entropy-correspondence}, each
$G\in\mathfrak F_m$ is a leading fully connected configuration.
The bound in Theorem~\ref{thm:notes-maxmin} therefore gives
$L_m^{\rm F}\le L_m$. Conversely, its complete pairing comparison
places the balanced configurations with $g<L_m$ in that phase.
Approaching the resolved endpoint from the stable interior gives
$L_m^{\rm F}\ge L_m$. The same comparison and its equality conditions
supply the balanced optimizer, rigidity and strict ordering.

Substituting $L_k^{\rm F}=L_k$ into
Eq.~\eqref{eq:geth-intrinsic-ranked} proves the ranked and partial-sum
bounds; their counting form follows from the ordering of the gaps.
If $g_{(k)}=L_k$, adding all but the $k$ largest erased
intervals back to the recovery region leaves a configuration
which maximizes the length of the shortest erased interval.
By the equality conditions of the balanced theorem, this
configuration must be balanced. Each ranked bound can
be saturated individually in the resolved regulator-removal
limit at a fixed total number of intervals by erasing
additional intervals of arbitrarily small length, as in
Lemma~\ref{lem:small-hole}.
Appendix~\ref{app:boundary-hierarchy-proof} specifies the
limits from the stable interior and the removal of the
regulator.
\end{proof}
Comparing all allowed endpoint pairings supplies attainment; the equality
of the two displayed contributions alone would only locate a candidate
threshold. When G-ETH holds uniformly on a family of regions, every subunion
inherits the corresponding fluctuation bounds. A violation of the FCEW ranked bound
need not reveal shell information: correlations between erased components
can take the union outside $\mathfrak F_m$ while it remains in
$\mathfrak D_m$.

For part~(c), Theorem~\ref{thm:notes-block-compression}
allows us to erase every retained interval within an outermost
span. The resulting recovery wedge is fully connected. By
Lemma~\ref{lem:geth-entropy-correspondence}, we therefore have
$E_{\le m}^{\rm AL}\le E_{\le m}^{\rm F}$. The reverse
inequality follows from $\mathfrak F\subseteq\mathfrak D$.
Appendix~\ref{app:boundary-compression-proof} establishes
the remaining bounds, including the limits from stable
configurations. We will return to the question of how
additional erasures can be constructed and tested using
local information in
Section~\ref{sec:geth-constructive-erasure}.

\subsubsection{General erasures and ranked bounds}
\label{sec:screening-general-erasures}
The sharp $L_k$ hierarchy above applies when the recovery region
has an FCEW.
Let us also retain the unrestricted shortest-gap scale $L_m^{\rm AL}$,
the supremum among all geometrically erasable $m$-interval unions.
\begin{theorem}[The shortest gap among general erasures]
\label{thm:AL-FCEW-equivalence}
Under the stated geometric and interval-entropy assumptions, at fixed
finite $m$ and resolved intervals,
\begin{equation}
 L_m\le L_m^{\rm AL}\le\max\{L_m,L_1/2\},\qquad
 L_m^{\rm AL}=L_m\quad\text{if }L_m\ge L_1/2.
 \label{eq:screening-AL-comparison}
\end{equation}
\end{theorem}
Suppose that the boundary span of an outermost curve
contains two neighboring erased intervals and the
retained interval separating them. The span bound implies
$g_i+a_i+g_{i+1}\le L_1$. Since $a_i>0$, at least one of
the two erased intervals must have length smaller than
$L_1/2$. On the other hand, if the minimum is attained by
the individual geodesics $\gamma(G_i)$, the balanced theorem
bounds the shortest erased length by $L_m$.
The balanced configuration itself provides the lower bound.
\begin{corollary}[Ranked bounds for general erasures]
\label{cor:AL-ordered-gaps}
Every finite geometrically erasable union obeys
\begin{equation}
 g_{(k)}\le L_k^{\rm AL}\le\max\{L_k,L_1/2\}.
 \label{eq:general-ranked-bound-stage3}
\end{equation}
Where $L_k\ge L_1/2$, this reduces to $g_{(k)}\le L_k$.
\end{corollary}
As before, we can add all but the $k$ largest erased
intervals back to the recovery region. Geometric
erasability is preserved by this operation even without
gap additivity. In particular, the length of the largest
erased interval cannot exceed $L_1$, irrespective of the
number of erased intervals.
By erasing additional intervals of arbitrarily small
length, this bound can be approached at any fixed number
of intervals, as in Corollary~\ref{thm:notes-maxmax}.
Note that the equality of the two optimal lengths in
some parameter ranges does not imply that the two
families of erasures coincide.

This completes the reconstruction of Section~\ref{sec:disconnected-erasures}'s
spatial hierarchy, including its general-erasure extension. Substituting
the BTZ interval entropy recovers the explicit thresholds of
Section~\ref{sec:erasures-btz-hierarchy}.
We next ask what the inherited bounds imply for joint measurements.

\subsection{What joint measurements can reveal}
\label{sec:finite-connected-order}
\label{sec:regional-correlations}
\label{sec:geth-connected-eth}

Section~\ref{sec:geth-exact-recovery} identifies the
admissible unions of erased intervals. Let us now ask
what a joint measurement on such a union can reveal
about the microscopic state. Let $O_1$ and $O_2$ be observables
on two of the intervals. Knowing their individual expectation
values does not determine
their connected correlation,
$\langle O_1O_2\rangle-\langle O_1\rangle\langle O_2\rangle$.
It is the G-ETH bound on the union that controls the
variation of this correlation between microstates.
The correlation itself can be large because shared entanglement
can produce a contribution that is the same throughout the shell.

Let $\rho$ be the joint state of $m$ regions and let $O_i$ be an
observable on the $i$th region. To isolate correlations involving
all $m$ regions, let us introduce the connected density operator
$\mathcal C_m[\rho]$. Its contraction with
$\bigotimes_iO_i$ gives the coefficient of $t_1\cdots t_m$
in $\log\operatorname{Tr}(\rho\,\bigotimes_i e^{t_iO_i})$.
This removes the contributions arising from products of
correlations within smaller groups of regions. For example,
$\mathcal C_2[\rho]=\rho_{12}-\rho_1\otimes\rho_2$.
A product channel $\Phi=\bigotimes_i\Phi_i$ acting separately
on the regions commutes with taking marginals. Hence
$\mathcal C_m[\Phi(\rho)]=\Phi(\mathcal C_m[\rho])$.

For the diagonal kernels, we can directly compare the
connected density operators of an eigenstate and the
common shell marginal. An off-diagonal kernel, however,
is not a density matrix. To isolate its contribution to
the connected correlation, we consider the term linear
in the off-diagonal kernel in the expansion of
$\mathcal C_m$ about the reference state.
For two intervals, we thus obtain
\begin{align}
 E_{12}^{a,{\rm conn}}
 &=E_{12}^{aa}-K_1^{aa}\otimes K_2^{aa}
       +\sigma_1\otimes\sigma_2,\nonumber\\
 E_{12}^{ab,{\rm conn}}
 &=K_{12}^{ab}-K_1^{ab}\otimes\sigma_2-\sigma_1\otimes K_2^{ab},
 \qquad a\ne b.
 \label{eq:geth-connected-two-regions}
\end{align}
At general order, these definitions are
$E^{a,{\rm conn}}=\mathcal C_m[K^{aa}]
-\mathcal C_m[\sigma]$ and
$E^{ab,{\rm conn}}=\mathcal C'_{m,\sigma}[K^{ab}]$.
The derivative is algebraic; it does not assume that $\sigma+tK^{ab}$
is positive. Appendix~\ref{app:connected-polynomial-proof} gives the
partition formula and its extension to smooth references.

\begin{theorem}[Hereditary connected ETH]
\label{thm:geth-hereditary-connected-ETH}
Let $G_S=\bigcup_{i\in S}G_i\in\mathfrak D_{|S|}$ and
$\varnothing\ne T\subseteq S$, with the marginals of the same
microcanonical state as references.
Then
\begin{align}
 \left[D^{-1}\sum_a\|E_{G_T}^{a,{\rm conn}}\|_1^2\right]^{1/2}
 &\le B_{|T|}\varepsilon_{G_S}^{\rm d},\nonumber\\
 \left[D^{-2}\sum_{a\ne b}\|E_{G_T}^{ab,{\rm conn}}\|_1^2\right]^{1/2}
 &\le B_{|T|}\varepsilon_{G_S}^{\rm o},\qquad
 B_m=\sum_{k=1}^m k!\,\genfrac{\{} {\}}{0pt}{}{m}{k}.
 \label{eq:geth-connected-bound}
\end{align}
The braces count partitions into $k$ nonempty groups.
The same estimates hold for compatible smooth references in
the extension of Section~\ref{sec:geth-beyond-shell}, with the
corresponding diagonal error. The off-diagonal estimate holds
for the derivative at any compatible density-matrix reference. On a compact G-ETH family, the errors for the original union of intervals have the rates
in Eq.~\eqref{eq:intro-sharp-geth}.
\end{theorem}
The factor $B_m$ arises because the connected correlation
involves all possible partitions of the $m$ regions.
For a partition into $k$ groups, we must compare the
product of $k$ reduced density matrices in the eigenstate
with the corresponding product in the reference state.
There are $k$ such replacements, each weighted by
$(k-1)!$. This gives $B_1=1$, $B_2=3$ and $B_3=13$.
By restriction, the error associated with each group is
bounded by the error for the entire union.
The detailed proof is given in
Appendix~\ref{app:connected-polynomial-proof}.
Note that the theorem requires only membership in
$\mathfrak D_m$, not the absence of leading correlations
among the erased intervals required by $\mathfrak F_m$.

Adding a scalar multiple of the identity cannot reveal a connected
fluctuation. Let us therefore use
\begin{equation}
 \|O\|_{\rm c}=\inf_{z\in\mathbb C}\|O-z\mathbf1\|_\infty.
 \label{eq:geth-quotient-norm}
\end{equation}
For probes on the components indexed by $T$, let $\delta\kappa_T^a$
and $\delta\kappa_T^{ab}$ be the contractions of their connected residuals
with $\bigotimes_{i\in T}O_i$.
\begin{theorem}[Norm-controlled connected ETH]
\label{thm:geth-norm-controlled-connected-ETH}
Under the preceding hypotheses, for $m=|T|$ and bounded regional probes,
\begin{align}
 \left[D^{-1}\sum_a|\delta\kappa_T^a|^2\right]^{1/2}
 &\le B_m\varepsilon_{G_S}^{\rm d}\prod_{i\in T}\|O_i\|_{\rm c},\nonumber\\
 \left[D^{-2}\sum_{a\ne b}|\delta\kappa_T^{ab}|^2\right]^{1/2}
 &\le B_m\varepsilon_{G_S}^{\rm o}\prod_{i\in T}\|O_i\|_{\rm c}.
 \label{eq:geth-connected-operator-bound}
\end{align}
The probes are fixed across the eigenstate comparison; they may vary along the semiclassical family, with their
norms retained explicitly.
\end{theorem}
Scalar-shift invariance and trace-norm duality give the theorem, including
the one-region case (Appendix~\ref{app:connected-operator-proof}). It applies
to light or heavy regulated probes subject to the same norm requirement;
a scaling dimension alone does not determine that norm.

For a fixed number of regions and bounded operator norms,
the connected fluctuations are suppressed with the same
ETH exponents as the regional kernels. However, as we
increase the number of regions involved in the measurement,
the number of terms required to extract the connected
correlation grows very rapidly. In fact,
$B_m\sim m!/[2(\log2)^{m+1}]$.
If the regional G-ETH estimates remain uniform as $m$
increases, the bound on the connected fluctuations still
vanishes provided
\begin{equation}
 S_*-\log B_m-\log C_m-\sum_i\log \|O_i\|_{\rm c}\longrightarrow+\infty,
 \qquad S_*=\Gamma_{\rm d}\ \text{or}\ S_{\mathcal W}/2.
 \label{eq:geth-connected-operator-budget}
\end{equation}
Here $C_m$ is the corresponding regional prefactor in
fixed operator units. If any one of the probes is a
multiple of the identity, the connected residual
vanishes. When the remaining factors do not affect the
leading growth, the combinatorial factor compensates
the exponential suppression near
$m\sim S_*/\log S_*$. Beyond this scale, the bound no
longer guarantees that connected fluctuations are small.
This does not imply a physical transition in recovery.
Appendix~\ref{app:connected-counting} gives a more precise
estimate of this scale and numerical values.

We can now understand the significance of the spatial
hierarchy for joint measurements. Suppose that the union
of several erased intervals lies outside $\mathfrak D$,
although all its proper subunions lie within compact
families on which G-ETH holds uniformly.
Every connected correlation involving fewer intervals
then remains subject to the corresponding G-ETH bound,
whereas the correlation involving all the intervals need
not be. Microscopic information could therefore become
accessible only through joint measurements on all these
intervals. The loss of the bound, however, does not by
itself establish the existence of such information.
Leaving $\mathfrak F$ alone need not invalidate the G-ETH
bounds, since $\mathfrak F\subseteq\mathfrak D$.

The order at which protection is first lost depends on how the regions
are placed, and ranked G-ETH concerns its maximum. For regions of length
at least $x$, no arrangement of $n(x)+1$ regions lies in $\mathfrak F$.
Leaving $\mathfrak F$ alone would not remove the G-ETH bounds, but
Corollary~\ref{cor:AL-ordered-gaps} gives
$g_{(k)}\le\max\{L_k,L_1/2\}$ for every erasable union, so when
$L_{n(x)+1}\ge L_1/2$ no such arrangement lies in $\mathfrak D$ either.
Every placement therefore loses protection by order $n(x)+1$.

Near the lower edge of a step this upper bound is attained. In
nonrotating BTZ with $\mu C=6$ and $\mu x=0.25$, for example,
Eq.~\eqref{eq:btz-hierarchy-nonrotating} gives $n(x)=7$, with
$L_8>L_1/2$. Take eight equally spaced intervals of this length. All
$254$ nonempty proper subunions lie in $\mathfrak F$, so every connected
correlation among seven or fewer of the intervals keeps its G-ETH
protection. The full union, however, has
$\iota^{(0)}/S_H^{(0)}\approx0.0346$: the eight intervals together leak
an extensive amount of information about the shell, although no smaller
collection leaks any at leading order.

What changes when we erase the eighth interval? More
generally, let $G$ denote the gaps already erased and $J$ the
next gap in $A=G^c$. By Eq.~\eqref{eq:geth-two-sided-holevo},
\begin{equation}
 I(J{:}R\mid G)=
 \bigl[\chi(GJ)-\chi(G)\bigr]
 +\bigl[\chi(A)-\chi(A\setminus J)\bigr].
 \label{eq:geth-two-sided-increment}
\end{equation}
Both terms are nonnegative by data processing. The first
measures how much more the erased intervals can reveal about
the eigenstate. The second measures the loss of Holevo
information on the retained intervals. By
Eq.~\eqref{eq:geth-dephasing-cost}, this loss is exactly the
gain in information carried by coherences on the erased side.
Whichever interval we erase last, the sum is extensive.
The classical areas give this sum.
G-ETH predicts the exponential accuracy with which the diagonal
and off-diagonal erasure conditions hold on \emph{every} choice
of seven intervals, in the RMS sense of
Eq.~\eqref{eq:intro-sharp-geth}.

Higher up the step the bound is no longer attained. Since $x>L_1/2$ here,
protecting a seven-interval subunion requires its recovery region to
have an FCEW. Omitting one erased interval merges the two neighboring
retained intervals, and averaging the resulting HRT comparison over the
eight omissions, with the concavity of $s_0$, gives a necessary
condition for every placement,
\begin{equation}
 S_H^{(0)}+7s_0(x)\le6s_0(p-x)+s_0(2p-x),\qquad p=C/8.
 \label{eq:ranked-attainment-condition}
\end{equation}
For $\mu C=6$ it holds only up to $\mu x\approx0.2545$, roughly the lower
half of the step between $L_8$ and $L_7$, and the equally spaced
arrangement reaches this edge. Beyond it, every placement of eight
intervals loses protection at order seven or below, although $n(x)$ is
still $7$. Closely spaced regions, by contrast, can leave $\mathfrak D$
much earlier. Two intervals of length $x$ placed
diametrically opposite have $\iota^{(0)}=0$, whereas two separated by a
retained interval of length $a$ with $\mu a=0.01$ have
$\iota^{(0)}/S_H^{(0)}\approx0.096$, so the pair alone already leaves
the domain. The order $n(x)+1$ is therefore an upper bound over all
placements, attained near the lower edge of each step, and not a
universal order.

Note that to obtain a connected density operator for a
smaller number of regions, we must first restrict the
state and then perform the connected subtraction.
Tracing out a component of $\mathcal C_m[\rho]$ itself
gives zero for $m\ge2$, as illustrated in
Fig.~\ref{fig:connected-eth-regions}.

\subsubsection*{A quantitative connection to modular observables}
So far, we have compared expectation values of the same
observables in different eigenstates and their common
microcanonical reference. We now examine whether universality also extends to correlations
involving modular evolution generated by each eigenstate's reduced
density matrix.
Let us consider the following density-weighted modular
correlation functions for real $s$:
\begin{align}
 F_\rho(s;O_1,O_2)
 &=\operatorname{Tr}\bigl[\rho^{1/2+is}O_1\rho^{1/2-is}O_2\bigr],\nonumber\\
 F_\rho^c
 &=F_\rho-\operatorname{Tr}(\rho O_1)\operatorname{Tr}(\rho O_2).
 \label{eq:regional-modular-correlator}
\end{align}
The density weights suppress rare spectral components whose modular
phases can be sensitive to small changes of state. Powers are zero on
the kernel of $\rho$; the two bounded probes need not have disjoint supports.
\begin{proposition}[Universality of connected modular correlations]
\label{prop:geth-modular-correlations}
For $\rho_a=K_G^{aa}$, the common reference $\sigma_G$, and the same
bounded probes in every comparison,
\begin{equation}
 \begin{split}
 \left[D^{-1}\sum_a
 |F_{\rho_a}^c(s;O_1,O_2)-F_{\sigma_G}^c(s;O_1,O_2)|^2\right]^{1/2}
 \quad\qquad\\[-1mm]
 \le 2\|O_1\|_{\rm c}\|O_2\|_{\rm c}
 \left[\sqrt{1+4s^2}\sqrt{\varepsilon_G^{\rm d}}
       +\varepsilon_G^{\rm d}\right].
 \end{split}
 \label{eq:geth-modular-correlation-bound}
\end{equation}
There is no lower spectral cutoff or dimension factor. The same estimate
holds on admissible subregions with their own reduced states, using the error for the original union of intervals on the right-hand side.
\end{proposition}
Comparing each eigenstate with the equilibrium state at its
own charges gives the same bound with
$\widetilde\varepsilon_G^{\rm d}$ in place of $\varepsilon_G^{\rm d}$.
At fixed modular time and for bounded probes, the connected
modular correlations thus agree with their equilibrium values
up to an RMS error of $O(e^{-\Gamma_{\rm d}/2})$ under G-ETH.
The reduction of the suppression exponent by a factor
of two is in general unavoidable, as demonstrated by
the example in Appendix~\ref{app:modular-correlation-proof},
where the bound is proved.
The result concerns the density-weighted correlation
functions defined above; it does not imply that the
modular flows themselves or the logarithms of the
density matrices agree in operator norm.

\subsection{Recovery and compatible common purifiers}
\label{sec:geth-algebra-nesting}
\label{sec:geth-common-purifier}
\label{sec:regional-common-purification}

Let us now return to the two aspects of quantum recovery
discussed in Section~\ref{sec:information-plateau}.
First, we quantify how accurately the microscopic quantum state,
including its entanglement with the reference, can be recovered
when the erased region retains a small amount of microscopic
information. Second, we examine whether the recovery region still
contains two approximately independent factors, one providing
a common purification of the erased region and the other carrying
the microscopic quantum state.

We will see that the first question can be answered
using the deficit $\iota(G)$, with the accuracy measured
by the recovery of the shell--reference state.
For the second, we must also ask whether the Hilbert
space of the recovery region is sufficiently large to
accommodate both factors.
Finally, we will show how the accuracy of recovery and
common purification improves when erased degrees of
freedom are restored.

We take the fidelity to be $F(\rho,\tau)=\|\sqrt\rho\sqrt\tau\|_1$.
The purified distance is $P(\rho,\tau)=\sqrt{1-F(\rho,\tau)^2}$.
For the maximally entangled state
$|\Phi\rangle=D^{-1/2}\sum_a|a\rangle_R|a\rangle_\Lambda$,
write $\Phi_{R\Lambda}=|\Phi\rangle\langle\Phi|$.
The error $\epsilon_{\rm corr}^{\rm mc}(G)$ is the infimum of the distance
to this target after a channel on $A$ decodes the encoded state. The two
privacy comparisons are
\begin{equation}
 \epsilon_{\rm priv}^{\rm mc}(G)=P(\rho_{GR},\sigma_G\otimes\pi_R),
 \qquad
 \epsilon_{\rm dec}^{\rm mc}(G)=\inf_{\tau_G}
 P(\rho_{GR},\tau_G\otimes\pi_R).
 \label{eq:geth-privacy-mc}
\end{equation}
The first uses the actual shell marginal, and the second optimizes over all
regional states.

\begin{theorem}[Privacy and recovery of the shell--reference state]
\label{thm:geth-recovery-bound}
For the regulated encoding and any finite-dimensional shell,
\begin{equation}
 \epsilon_{\rm corr}^{\rm mc}=\epsilon_{\rm dec}^{\rm mc}
 \le\epsilon_{\rm priv}^{\rm mc}
 \le\sqrt{1-e^{-\iota(G)}}\le\sqrt{\iota(G)}.
 \label{eq:geth-recovery-P-bound}
\end{equation}
With $F_e^{\rm opt}$ the supremum of the squared decoding fidelity,
$1-F_e^{\rm opt}=(\epsilon_{\rm corr}^{\rm mc})^2\le1-e^{-\iota(G)}$.
\end{theorem}
With an isometric decoder we can compare purifications.
Uhlmann's theorem equates the optimum to the best product-state
comparison in Eq.~\eqref{eq:geth-privacy-mc}. Relative entropy
then bounds the fidelity~\cite{Uhlmann,KretschmannKribsSpekkens,BenyOreshkov,MullerLennert}.
We give the proof in Appendix~\ref{app:reference-recovery-proof}.
An $O(1)$ deficit need not give a small error. The theorem tests
the shell--reference input. A dimension-independent worst-case
bound would require further control.

Theorem~\ref{thm:geth-recovery-bound} bounds the recovery error from
above. A converse shows that recovery cannot be asymptotically faithful
once $\iota(G)$ is a fixed positive fraction of $S_{\mathcal W}$.
For fixed resolved endpoints outside the closure of the G-ETH domains,
the holographic entropies imply precisely this extensive leakage.
Thus arbitrary superpositions within the shell can be faithfully
recovered only from the complements of regions in this closure.
At a transition we must also control the subleading terms.
For an interval covering half the circle the entanglement fidelity
is at most $1/2+o(1)$.

\begin{corollary}[No recovery from half the circle]
\label{cor:half-circle-recovery}
For any finite shell of dimension $D\ge2$,
\begin{equation}
 \iota(G)\le h_2(p)+p\log(D^2-1),\qquad p=1-F_e^{\rm opt},
 \label{eq:geth-recovery-converse}
\end{equation}
where $h_2(p)=-p\log p-(1-p)\log(1-p)$. If the shell state and the
regulator are invariant under translation by $C/2$ and $G$ is an interval
of length $C/2$, then $\iota(G)=S_{\mathcal W}$ exactly, and
\begin{equation}
 F_e^{\rm opt}\le\frac12+\frac{\log2}{2S_{\mathcal W}}.
 \label{eq:geth-half-circle-fidelity}
\end{equation}
\end{corollary}
\begin{proof}
Purity of $GAR$ gives $I(R:A)=2S_{\mathcal W}-\iota(G)$, and since
$\rho_R=\pi_R$, $I(R:A)=D(\rho_{RA}\|\pi_R\otimes\rho_A)$. Neither a
decoder $\mathcal R:A\to\Lambda$ nor the subsequent binary measurement
$\{\Phi,\mathbf 1-\Phi\}$ can increase this relative entropy, where
$\Phi$ projects onto the maximally entangled state of $R\Lambda$. For any
state $\tau_\Lambda$, $\operatorname{Tr}[\Phi(\pi_R\otimes\tau_\Lambda)]=D^{-2}$,
while $\operatorname{Tr}[\Phi(\mathrm{id}_R\otimes\mathcal R)(\rho_{RA})]$
approaches $1-p$ along a sequence of decoders approaching the supremum.
Hence $2\log D-\iota(G)$ is at least the binary relative entropy
$d(1-p\,\|\,D^{-2})$, which rearranges to
Eq.~\eqref{eq:geth-recovery-converse}. Translation by $C/2$ maps $G$ to
$A$ and leaves the shell state invariant, so $S(\sigma_G)=S(\sigma_A)$
and $\iota(G)=S_{\mathcal W}$. Using $h_2\le\log2$ and
$\log(D^2-1)<2S_{\mathcal W}$ gives
Eq.~\eqref{eq:geth-half-circle-fidelity}.
\end{proof}
The same inequality applies throughout the window between the two
thresholds. At fixed geometry and for $g$ strictly between $L_{\rm UV}$
and $C/2$, Eq.~\eqref{eq:plateau-two-thresholds} makes $\iota^{(0)}$ a
fixed positive fraction of $S_{\mathcal W}$, and Eq.~\eqref{eq:geth-recovery-converse}
gives
\begin{equation}
 1-F_e^{\rm opt}\ge\frac{\iota(G)-\log2}{2S_{\mathcal W}},
 \label{eq:geth-window-converse}
\end{equation}
which stays bounded away from zero. Throughout this window the Holevo
information about the eigenstate label vanishes at leading order, yet
the leakage through the coherences already rules out asymptotically
faithful recovery of the shell. At $L_{\rm UV}$ itself $\iota^{(0)}$
vanishes and the bound says nothing. At half the circle, no decoder does
better than entanglement fidelity $1/2+o(1)$.

\paragraph{Required Hilbert-space dimension of the recovery region:}
A general recovery operation may use additional auxiliary
degrees of freedom. In the common-purification structure
of Section~\ref{sec:plateau-common-purifier}, however,
both the purifying partners of $G$ and the entire logical
Hilbert space $\Lambda$ must be accommodated within $A$
itself. We would therefore like to quantify how much
of the state of $G$ can be purified within $A$ after
reserving a $D$-dimensional factor for the logical state.

For this purpose, we use a finite-dimensional truncation
compatible with the regional tensor factors, since a spatial
cutoff alone need not make their dimensions finite.
Let $d_A=\dim\mathcal H_A$ and order the eigenvalues of
$\sigma_G$ as $s_1\ge s_2\ge\cdots$. Define
\begin{align}
 r_A&=\lfloor d_A/D\rfloor,\qquad
 \theta_A(G)=\sum_{i=1}^{r_A}s_i,
 \label{eq:geth-capacity-weight}\\
 d_A&=r_AD+q_A,\qquad 0\le q_A<D.
 \label{eq:geth-capacity-division}
\end{align}
Empty sums and eigenvalues beyond the spectrum are zero.
The integer $r_A$ is the largest possible dimension of
the purifying factor after reserving the logical factor
of dimension $D$. The quantity $\theta_A(G)$ is therefore
the largest spectral weight of $\sigma_G$ that can be
accommodated in this common purification.

\begin{proposition}[Physical capacity and reference information]
\label{prop:geth-capacity-bound}
At this truncation,
\begin{equation}
 e^{-\iota(G)}\le F(\rho_{GR},\sigma_G\otimes\pi_R)^2
 \le\theta_A(G)+\frac{q_A}{D}s_{r_A+1}.
 \label{eq:geth-hereditary-capacity-bound}
\end{equation}
In particular, exact decoupling requires
$d_A\ge D\,\operatorname{rank}\sigma_G$.
\end{proposition}
The product state repeats each eigenvalue $s_i/D$ exactly $D$ times,
whereas $\rho_{GR}$ has rank at most $d_A$. This gives the spectral
obstruction proved in Appendix~\ref{app:capacity-proof}. Insufficient Hilbert space for purification forces information about the reference to remain in $G$.

\paragraph{One purifier for the whole shell:}
For a candidate $\widehat\sigma_G$, choose a minimal purification
$|\phi_{\widehat\sigma_G}\rangle_{GI}$ and an isometry
$W_G:I\otimes\Lambda\to\mathcal H_A$. The admissibility condition is
$\operatorname{rank}\widehat\sigma_G\,D\le d_A$. Let us measure the best
common approximation by
\begin{equation}
 \widehat\Delta_G^2=
 \inf_{\widehat\sigma_G,W_G}\frac1D\sum_a
 \left\||a\rangle_{GA}-(\mathbf1_G\otimes W_G)
 (|\phi_{\widehat\sigma_G}\rangle\otimes|a\rangle_\Lambda)\right\|^2,
 \label{eq:geth-hatDelta-def}
\end{equation}
where the infimum is over admissible pairs. A single pair is used for all
labels. The norm is the Hilbert-space norm, and the error is an RMS over
the shell, not a uniform estimate on every superposition.

\begin{theorem}[Common purification at finite error]
\label{thm:geth-common-purifier}
At the stated truncation, if $d_A\ge D$, the infimum is attained and
\begin{equation}
 \widehat\Delta_G^2
 =2\left[1-\max_{\operatorname{rank}\widehat\sigma_G\,D\le d_A}
 F(\rho_{GR},\widehat\sigma_G\otimes\pi_R)\right].
 \label{eq:geth-hatDelta-Uhlmann}
\end{equation}
Moreover,
\begin{equation}
 \widehat\Delta_G\le\sqrt2
 \left[\epsilon_{\rm priv}^{\rm mc}(G)+\sqrt{1-\theta_A(G)}\right].
 \label{eq:geth-hatDelta-privacy-capacity}
\end{equation}
\end{theorem}
The variational formula determines the smallest possible
RMS error in approximating the shell basis states using
the same purification and the same isometry.
The bound includes contributions from both the information about
the reference that remains in $G$, as quantified by the privacy
error, and the spectral weight of $\sigma_G$ that cannot be
accommodated in its common purification within $A$.
The proof is given in Appendix~\ref{app:common-purifier-proof}.
When both contributions vanish, we recover the exact
factorization in Eq.~\eqref{eq:forgetting-common-purifier}.
Although the encoded state may be pure, the same
factorization must accommodate the entire $D$-dimensional
logical Hilbert space.

\paragraph{Common purification after restoring erased degrees
of freedom:}
Suppose that we have constructed a common purification
for an erased region $X$. After restoring some of the erased degrees of freedom to the recovery
region, we seek to construct a purification of the smaller erased
region from the original one.
We will show that this is possible without changing
the logical state or increasing the approximation error.
Moreover, the construction can be made compatible with
successive restorations of erased degrees of freedom.
\begin{theorem}[Hereditary common purification and complementary recovery]
\label{thm:geth-hereditary-common-purifier}
\label{thm:geth-hereditary-capacity}
\label{thm:geth-algebra-net}
For erased regions $Y\subseteq X$, let $Z=X\setminus Y$,
$A_X=\bar X$ and $A_Y=Z\cup A_X$. At compatible finite-dimensional
truncations,
\begin{equation}
 \theta_{A_Y}(Y)\ge\theta_{A_X}(X),\qquad
 \widehat\Delta_Y\le\widehat\Delta_X,\qquad
 \epsilon_{\rm corr}^{\rm mc}(Y)\le\epsilon_{\rm corr}^{\rm mc}(X).
 \label{eq:regional-capacity-heredity}
\end{equation}
Only the common-purifier comparison requires $d_{A_X}\ge D$.
Every admissible pair for $X$ induces
$\widehat\sigma_Y=\operatorname{Tr}_Z\widehat\sigma_X$ and
\begin{equation}
 W_Y=(\mathbf1_Z\otimes W_X)(U_{Y|X}\otimes\mathbf1_\Lambda),\qquad
 U_{Y|X}:I_Y\longrightarrow Z\otimes I_X.
 \label{eq:regional-inherited-common-purifier}
\end{equation}
This pair gives the same approximating global vector for every label,
with the same logical space and error. Embeddings inherited from a fixed
parent can be chosen consistently under successive restorations.

For a fixed $G=\bigcup_{i=1}^mG_i\in\mathfrak F_m$, let
$G_S=\bigcup_{i\in S}G_i$ and $A_S=\overline{G_S}$.
Every nonempty $T\subseteq S\subseteq[m]$ obeys
\begin{align}
 \mathcal A(G_T)&\subseteq\mathcal A(G_S),
 &\mathcal A(A_T)&\supseteq\mathcal A(A_S),
 \label{eq:geth-forgetful-net}\\[-1mm]
 \varepsilon_{G_T}^{\rm d,o}&\le\varepsilon_{G_S}^{\rm d,o},
 \label{eq:geth-kernel-error-poset}\\
 \theta_{A_T}(G_T)&\ge\theta_{A_S}(G_S),
 &\widehat\Delta_{G_T}&\le\widehat\Delta_{G_S},
 \label{eq:geth-capacity-poset}\\
 \epsilon_{\rm corr}^{\rm mc}(G_T)&\le\epsilon_{\rm corr}^{\rm mc}(G_S).
 \label{eq:geth-recovery-error-poset}
\end{align}
All $2^m-1$ nonempty subunions retain their FCEW domain and the stated
bounds. The common-purifier inequality requires $d_{A_S}\ge D$; the
algebra, kernel and recovery comparisons require no finite-capacity
assumption.
\end{theorem}
The algebra inclusions and kernel bounds follow from
Eq.~\eqref{eq:forgetting-recovery-inclusions} and
Theorem~\ref{thm:geth-privacy-correctability}. The inherited isometry acts trivially on $\Lambda$, so restoration
changes the representation of the purifying partners while preserving
the logical state.
Appendix~\ref{app:inherited-purifier-proof} proves the compatibility of
these embeddings and the capacity and recovery inequalities. A family inherited from one parent is compatible, but independently
optimized purifiers for different regions need not form that same family.
Restoring erased degrees of freedom can only decrease
the ETH errors, the common-purification error and the
recovery error. These inequalities describe the same
physical change. The remaining erased region has less
access to microscopic information, while the enlarged
recovery region is better able to retain the quantum
state. The inherited isometry makes this explicit by
preserving the logical state while changing the
representation of the purifying partners of the remaining
erased region.

The same regional kernels enter both ETH and quantum
recovery. G-ETH bounds their RMS deviations from the
exact erasure condition. For recovery, these deviations
must also be small when combined in the state of the
shell entangled with the reference. The RMS bounds give
\begin{equation}
 \|\rho_{GR}-\sigma_G\otimes\pi_R\|_1
 \le\varepsilon_G^{\rm d}
       +\sqrt{D(D-1)}\,\varepsilon_G^{\rm o}.
 \label{eq:regional-kernel-sum}
\end{equation}
Since the factor multiplying $\varepsilon_G^{\rm o}$
grows exponentially with the shell entropy, the
exponential suppression of the individual RMS errors
does not ensure that this upper bound is small.
The information deficit $\iota(G)$ controls the resulting
recovery error. Common purification also requires enough
Hilbert space in $A$ to accommodate both the purifying
partners of $G$ and the entire logical state.
Appendix~\ref{app:channel-errors} further distinguishes
recovery of the shell--reference state from a
worst-case bound on the recovery channel.

\paragraph{Reconstruction from G-ETH:}
We can now turn the question around. Suppose $\iota(G)$
stays bounded but need not tend to zero. How many
energy eigenstates can we typically superpose while retaining
a single decoder for \emph{every} state in their span?
Building on the connection between ETH and approximate error
correction~\cite{BrandaoEtAl,BaoCheng}, we give a sufficient
rate using only the two regional RMS errors.
\begin{proposition}[Reconstruction on typical spans of energy eigenstates]
\label{prop:geth-typical-subcode}
Assume the sharp-shell bounds~\eqref{eq:intro-sharp-geth}.
At fixed resolution, take a compact family
$\mathcal K\Subset\mathfrak D_m$ independent of the shell
entropy. Use a common diagonal exponent $\Gamma_{\rm d}$ on
a compact neighborhood of this family inside the domain. Choose $d=\lfloor e^{rS_{\mathcal W}}\rfloor$
distinct eigenstates uniformly without replacement, where
\begin{equation}
 0<r<\min\left\{\frac12,\,
 2\liminf_{\mathcal C\to\infty}\frac{\Gamma_{\rm d}}{S_{\mathcal W}}
 \right\}.
 \label{eq:geth-sufficient-subcode-rate}
\end{equation}
With probability exponentially close to one, the same span
is approximately correctable for every $G\in\mathcal K$. For each $G$ there
is a single decoder on $A$ that recovers every superposition in
this span, including its entanglement with an auxiliary system,
with exponentially small error in diamond norm. Restoring any part of $G$ preserves this guarantee.
\end{proposition}

\begin{proof}
Fix $G$. Write $B$ for the chosen set of labels and $\mathcal N_{G,B}$
for the channel that encodes their span and retains only $G$.
Let $\mathcal C_{\sigma_G}(X)=\operatorname{Tr}(X)\sigma_G$
and $\eta_B=\|\mathcal N_{G,B}-\mathcal C_{\sigma_G}\|_\diamond$.
On a matrix unit $|a\rangle\langle b|$ the difference of the
channels is $E_G^{ab}$ of Eq.~\eqref{eq:regional-kernels}.
For unit vectors $u=\sum_{a\in B}|a\rangle u_a$ and
$v=\sum_{b\in B}|b\rangle v_b$ with arbitrary auxiliary
vectors, the trace norm of the output difference on
$|u\rangle\langle v|$ is at most
\[
 \sum_{a,b\in B}\|E_G^{ab}\|_1\,\|u_a\|\,\|v_b\|
 \le \left(\sum_{a,b\in B}\|E_G^{ab}\|_1^2\right)^{1/2}.
\]
A singular value decomposition gives the same bound for any
input of unit trace norm. Averaging its square over $B$ gives
\begin{equation}
 \mathbb E_B\,\eta_B^2\le
 d(\varepsilon_G^{\rm d})^2+
 \frac{d(d-1)D}{D-1}(\varepsilon_G^{\rm o})^2 .
 \label{eq:geth-sampled-privacy}
\end{equation}
Indeed a given label occurs with probability $d/D$ and an
ordered pair of distinct labels with probability
$d(d-1)/[D(D-1)]$. Both terms are exponentially small by
Eq.~\eqref{eq:geth-sufficient-subcode-rate}. Markov's inequality
then makes $\eta_B$ exponentially small except on an exponentially
small fraction of choices. By complementarity of privacy and
recovery~\cite{KretschmannKribsSpekkens} and continuity of the Stinespring dilation \cite{KretschmannSchlingemannWerner2008}, there is a decoder
$\mathcal R_A$ with
$\|\mathcal R_A\circ\mathcal N_{A,B}-\operatorname{id}_B\|_\diamond
\le 2\sqrt{\eta_B}$.

So far we have fixed the erasure before choosing the
eigenstates. Heredity allows us to reverse the order.
Enlarge each $G\in\mathcal K$ slightly within the chosen
neighborhood. The enlargement contains
every erasure in a neighborhood of $G$. Compactness gives a
finite list of such enlargements, independent of the shell
entropy. The RMS bounds apply uniformly to this finite list.
By a union bound, the probability that even one enlargement
fails the estimate remains exponentially small. For each smaller
erasure the same privacy bound follows by partial trace.
Equivalently, we may discard the restored degrees of freedom
and use the decoder for the enlargement, with the same error.
\end{proof}

In particular, $O_A=\mathcal R_A^\dagger(O)$ represents
any observable $O$ of the chosen code on the retained boundary.
For the decoder constructed at $G$, the error in any expectation
value is at most $2\sqrt{\eta_B}\,\|O\|_\infty$. Upon restoring
part of $G$, we extend $O_A$ by the identity on the part
restored. Thus we can vary the support of an observable while
preserving its action on the code to the same accuracy. The
probability concerns the choice of eigenstates. Once chosen,
the bound is uniform over \emph{all} their superpositions.
It does not extend to the whole shell.

\paragraph{What can a classical area miss?}
Even knowing the exact microcanonical state would not give
this result. Consider the following finite code as a test of
what can follow from entropies and data processing alone. Let
$D=2n$ and compare two bases of the same shell,
\[
 |b\rangle_G|j,b\rangle_A
 \quad\text{and}\quad
 |j,\pm\rangle=
 \frac{|0\rangle_G|j,0\rangle_A\pm
       |1\rangle_G|j,1\rangle_A}{\sqrt2},
 \qquad b=0,1,\quad 1\le j\le n ,
\]
where the $2n$ kets on $A$ are orthonormal. In both bases
the microcanonical state is the same and $\iota(G)=\log 2$.
In the first basis $G$ reveals the bit $b$. Tracing out $G$
then erases the relative sign in an equal superposition of
two states with opposite bits. Almost every growing sample
contains such a pair.

In the second basis every diagonal kernel equals
$\mathbf1_G/2$. The only nonzero off-diagonal kernels connect
the two signs at a given $j$ and have trace norm one. Thus
$\varepsilon_G^{\rm d}=0$ and $\varepsilon_G^{\rm o}=D^{-1/2}$.
A sampled span is exactly correctable unless it contains both
signs for some $j$, in which case $A$ cannot even tell those
two states apart. In either example, two orthogonal inputs
then give the same output on $A$, so any decoder incurs trace
distance at least $1/2$ on one of them. For the second basis
and $d\le n$ the probability of exact recovery
is therefore
\[
 \frac{2^d\binom nd}{\binom{2n}d}
 =\prod_{k=0}^{d-1}\left(1-\frac{k}{D-k}\right).
\]
The probability tends to one for $d\ll\sqrt D$, to $e^{-1/2}$
for $d=\lfloor\sqrt D\rfloor$, and to zero for $d\gg\sqrt D$. Thus
the restriction $r<1/2$ from the
off-diagonal errors cannot in general be relaxed using the
two RMS bounds alone. This is a finite code, with no bulk
dual assumed. It shows why entropy inequalities for the
microcanonical state cannot tell us whether the span of
randomly chosen \emph{energy eigenstates} is correctable.

\subsection{Successive erasures and optimization of the retained length}
\label{sec:geth-constructive-erasure}

Heredity tells us what happens when we add erased intervals
back to the recovery region. When can we go in the other
direction and erase one more interval?

Suppose an observer already has access to the erased region $G$.
Let $J$ lie strictly inside a component $X$ of the recovery region.
How much more can the observer learn by measuring $G$ and $J$
jointly? By Theorem~\ref{thm:local-erasure-extension}, the local
AL deficit $\delta_X(J)$ bounds the sum of the additional reference
information and the correlations of $J$ with $G$. Remarkably, we
need only three entropies within $X$, however many intervals we
have already erased.

\begin{corollary}[Constructing larger forgetting domains]
\label{cor:geth-constructive-domains}
For a fixed finite number of resolved erasures, locally uniform
$O(\mathcal C^0)$ bounds on the local deficits preserve $\mathfrak D$
from an initial region in $\mathfrak D$, and preserve $\mathfrak F$ from
an initial region in $\mathfrak F$. Zero exact deficits preserve initial
exact privacy. If the initial total correlation also vanishes, it remains
zero. Vanishing leading deficits preserve the corresponding leading
entropy conditions, but do not by themselves imply bounded subleading
corrections. Under G-ETH, the resulting compact interior families
have the regional and connected bounds stated above.
\end{corollary}
The proof uses Theorem~\ref{thm:local-erasure-extension} in a
common neighborhood of the finitely many endpoints, as shown
in Appendix~\ref{app:constructive-recovery-proof}.

Under these assumptions, the information budget shows that the
enlarged union remains in the domain of G-ETH. G-ETH then bounds
the microscopic fluctuations and coherences accessible to joint
measurements on the enlarged union. We could not infer these
bounds by partial trace.

Let us now ask how much we can erase. Erasing a first gap of
length $L_1$ leaves an interval of length $\ell_0=C-L_1$.
For any retained component $X$ of length at most $\ell_0$,
the holographic
entropy formula of Section~\ref{sec:geth-entropy-realization}
shows that the condition $\delta_X^{(0)}(J)=0$
is precisely the disk rule, Eq.~\eqref{eq:erasures-local-split}.
Since each of the two pieces left in $X$ is shorter, the boundary and
geometric tests allow the same erasures at every step. All
entropies are evaluated in the original microcanonical state.
Only the regions accessible to the observers change.

This identifies the two recursive constructions, including
the lengths of their final retained intervals. The unrestricted
problem also allows arrangements outside this family. For
instance, the balanced pair of Appendix~\ref{app:recursion-counterexample}
passes the leading local test even though the parent left by
the first erasure is too long for the disk rule. To see why
such arrangements cannot improve the optimum, we need
Theorem~\ref{thm:global-family}.

Recall that $E_{\le m}^{\rm AL}$ and $E_{\le m}^{\rm F}$ are
the suprema of the total erased length over at most $m$
intervals in $\mathfrak D$ and $\mathfrak F$, respectively.
We use the resolved continuum and phase closures of
Section~\ref{sec:geth-exact-recovery}.
\begin{theorem}[Boundary reconstruction of successive erasures]
\label{thm:geth-constructive-optima}
Assume the entropy correspondence of
Lemma~\ref{lem:geth-entropy-correspondence}, including locally
uniform control of subleading terms in the stable interiors,
and the hypotheses of Theorem~\ref{thm:global-family}.
For every fixed finite $m\ge1$, the least retained length in
the leading phase closure is $\mathcal P_m(C-L_1)$ of
Eq.~\eqref{eq:erasures-family-recursion}. Thus
\begin{equation}
 E_{\le m}^{\rm AL}=E_{\le m}^{\rm F}
 =E_{\le m}^{\max}=C-\mathcal P_m(C-L_1)<C.
 \label{eq:geth-constructive-erasure-bound}
\end{equation}
The same suprema result if we require exactly $m$ intervals.
Every maximizer in the leading closure contains one gap of
length $L_1$. The remaining gaps admit an ordering in which
each successive erasure saturates the disk rule. For $m=2$
the second gap is the central interval of length $x_*$
in Theorem~\ref{thm:two-gap-global}.
Under the thermal asymptotics stated in Section~\ref{app:geom-thermal-limit},
$E_{\le m}^{\rm AL}\to mL_\infty$ at fixed $m$ as $C\to\infty$, and every
gap in a sequence approaching that optimum tends to $L_\infty$.
\end{theorem}
\begin{proof}
By Lemma~\ref{lem:geth-entropy-correspondence}, every member
of either stable family is geometrically erasable. Hence its
length cannot exceed the maximum in
Theorem~\ref{thm:global-family}. Conversely that theorem supplies
a maximizing configuration with $m$ positive gaps for which
the recovery region admits an FCEW. Both leading deficits
$\iota^{(0)}$ and $\mathcal T^{(0)}$ therefore vanish.

Shrink each of these gaps slightly at both ends. All sufficiently
small variations of the new gaps still lie inside the original
ones, one in each. By data processing both leading quantities
vanish throughout this neighborhood. The assumed locally uniform
bounds on the subleading terms then put the shrunken configuration
in $\mathfrak F_m\subseteq\mathfrak D_m$. Taking the displacements
to zero recovers the full length, proving the reverse inequalities
even for exactly $m$ gaps.

The characterization of the maximizers follows from the same
correspondence and Theorem~\ref{thm:global-family}. The thermal
limit follows from Section~\ref{app:geom-thermal-limit}.
See Appendix~\ref{app:constructive-recovery-proof} for the
order of the limits.
\end{proof}
The distinction between the supremum and the maximum matters
here. A gap of length $L_1$ lies at the one-interval transition.
Any neighborhood of the maximizing configuration includes
a longer gap, which would reveal extensive reference information
by itself. Thus the supremum in either stable interior is
approached from within, while the maximum is attained in the
leading closure.

Finally, minimizing the retained length using the leading
entropies need not minimize the information lost through
successive erasures. The latter is bounded by the sum
of the exact local deficits. Neither a small retained
length nor saturation of the leading entropy comparisons
determines the accuracy of recovery.
This distinction becomes particularly important when we
increase the number of erased intervals without bound.

\subsection{The Cantor limit at finite entropy}
\label{sec:geth-cantor-paradox}
\label{sec:finite-entropy}

Can we recover the entire microscopic quantum state of the
black hole from a set of vanishing length? This apparent
paradox arises if we start with the
largest single gap and repeatedly erase the largest allowed
central interval from each retained interval. After $n$ generations
we have made $N=2^n-1$ further erasures. Write $G_N$ for the
erased union and $A_N$ for its complement. At any finite
generation $|A_N|>0$, yet $|A_N|$ tends to zero. Thus we can
erase a fraction of the circle arbitrarily close to one.
By Theorem~\ref{thm:geth-constructive-optima} the supremum
$E_{\le m}^{\rm AL}$ of the total erased length therefore tends
to the circumference $C$ as we increase the number $m$ of gaps.
Theorem~\ref{thm:fractal-erasure} gives the Hausdorff dimension
$d_H$ of the limiting retained set from the short-distance
behavior of the interval entropy. We obtain
\begin{equation}
 E_{\le m}^{\rm AL}\longrightarrow C\quad(m\to\infty),\qquad
 d_H=\frac{\log2}{\log(1+\sqrt2)}.
 \label{eq:geth-fractal-reconstruction}
\end{equation}
Here we resolve all the intervals at each finite stage before
taking the limit. The symmetric construction suffices even if a
different choice of splits erases more at a given generation.

The first gap is at the transition between the two homology
sectors. At every subsequent split the two competing surfaces
for the retained pieces have equal leading entropy. Near such
transitions, subleading corrections can be parametrically
enhanced~\cite{DongWang2020,MarolfWangWang2020}. Even though
the local bound on the increase in $\mathcal T_R$ is tight at
leading order along this sequence,
this equality gives no uniform upper bound
on the sum of the corrections.

For any sequence of $N$ erasures after $G_0$, let $b_N$
be the exact budget of Eq.~\eqref{eq:refinement-error-budget}.
We denote the dimension of the retained Hilbert space by
$d_{A_N}$ and recall that $\theta_{A_N}(G_N)$ is the weight
of the spectrum of the erased state that can be accommodated
in a common purification together with the logical system.
\begin{corollary}[Recovery and common purification along refinements]
\label{cor:geth-finite-stage-recovery}
For every such finite stage,
\begin{equation}1-F_e^{\rm opt}(G_N)
 =(\epsilon_{\rm corr}^{\rm mc}(G_N))^2
 \le1-e^{-\iota(G_N)}\le1-e^{-b_N}\le b_N.
 \label{eq:fractal-recovery-error-budget}
\end{equation}
At a compatible finite-dimensional truncation with $d_{A_N}\ge D$,
\begin{equation}
 \widehat\Delta_{G_N}\le\sqrt2
 \left[\sqrt{1-e^{-b_N}}+\sqrt{1-\theta_{A_N}(G_N)}\right].
 \label{eq:geth-refinement-purifier-budget}
\end{equation}
A uniformly small accumulated deficit is sufficient for accurate
shell--reference recovery at every finite stage. If the spectral weight that cannot be accommodated in the common
purification is also uniformly small, there is an accurate physical
common purifier at each stage, in the stated RMS sense.
\end{corollary}
\begin{proof}
Theorem~\ref{thm:local-erasure-extension} gives
$0\le\iota(G_N)\le b_N$ for any initial total correlation.
Theorem~\ref{thm:geth-recovery-bound} then gives
Eq.~\eqref{eq:fractal-recovery-error-budget} and
$\epsilon_{\rm priv}^{\rm mc}(G_N)\le\sqrt{1-e^{-b_N}}$.
At the stated truncation, Theorem~\ref{thm:geth-common-purifier}
applies to this privacy error and the capacity weight
$\theta_{A_N}(G_N)$, proving
Eq.~\eqref{eq:geth-refinement-purifier-budget}.
\end{proof}
This gives the construction rule of
Section~\ref{sec:erasures-fragmented-support} a quantitative recovery meaning. Recovery tests preservation of the logical information. A physical common
purifier must also fit the fixed entanglement partners inside the retained
region. The converse capacity bound
\eqref{eq:geth-hereditary-capacity-bound} remains a necessary constraint
on the actual state.

\begin{center}\begin{minipage}{\linewidth}
\centering
\begin{tikzpicture}
\begin{semilogyaxis}[width=.46\textwidth,height=5.15cm,
 xmin=0,xmax=30,ymin=0.001,ymax=1,
 xlabel={generation $n$ ($m=2^n$)},ylabel={$|A_N|/C$},
 title={(a) Classical retained support},
 tick label style={font=\scriptsize},label style={font=\small},
 title style={font=\small},grid=major,grid style={gethMuted!15},
 xtick={0,5,10,15,20,25,30},
 legend style={font=\scriptsize,draw=none,at={(.98,.98)},anchor=north east}]
\addplot[gethBlue,thick,mark=*,mark size=1.2pt] coordinates {(0,0.9422382469695) (1,0.884887575872) (2,0.7847904822678) (3,0.6634674902429) (4,0.5518614259656) (5,0.4575036143971) (6,0.3790550882352) (7,0.3140261587028) (8,0.260148731945) (9,0.2155144002192) (10,0.1785379939908) (11,0.1479057197311) (12,0.1225291105157) (13,0.101506438777) (14,0.08409068722705) (15,0.06966300623855) (16,0.05771072395953) (17,0.04780912911684) (18,0.03960637937088) (19,0.03281099898383) (20,0.02718152154822) (21,0.02251790974242) (22,0.01865444722321) (23,0.01545385007685) (24,0.01280238858543) (25,0.01060584596571) (26,0.008786170478872) (27,0.007278701947342) (28,0.006029874126121) (29,0.004995311284884) (30,0.004138251364948)};
\addlegendentry{BTZ, $\mu C=6$}
\addplot[gethRose,dashed,thick] coordinates {(7,0.001) (7,1)};
\node[anchor=south west,font=\scriptsize,text=gethRose,rotate=90]
 at (axis cs:7,0.0015) {last resolved generation};
\end{semilogyaxis}
\begin{axis}[at={(.52\textwidth,0)},width=.46\textwidth,height=5.15cm,
 xmin=1,xmax=50,ymin=-105,ymax=100,
 xlabel={number of regions $m$},ylabel={$\log B_m-S_*$},
 title={(b) A fixed-entropy upper bound},
 tick label style={font=\scriptsize},label style={font=\small},
 title style={font=\small},grid=major,grid style={gethMuted!15},
 xtick={1,10,20,30,40,50}]
\addplot[gethGold,thick] coordinates {(1,-100) (2,-98.9013877113) (3,-97.4350506425) (4,-95.6825118865) (5,-93.7065807212) (6,-91.5483057908) (7,-89.235882428) (8,-86.7899279887) (9,-84.2261904949) (10,-81.5570924811) (11,-78.7926842877) (12,-75.9412647173) (13,-73.0098024393) (14,-70.0042321891) (15,-66.9296690674) (16,-63.7905674246) (17,-60.59084116) (18,-57.3339564815) (19,-54.0230045817) (20,-50.6607593876) (21,-47.2497240293) (22,-43.7921686553) (23,-40.2901615188) (24,-36.7455947679) (25,-33.1602060225) (26,-29.5355965639) (27,-25.8732467773) (28,-22.1745293465) (29,-18.4407205959) (30,-14.6730102937) (31,-10.8725101686) (32,-7.04026134525) (33,-3.1772408632) (34,0.715632581996) (35,4.63749356407) (36,8.5875254231) (37,12.5649562563) (38,16.5690553366) (39,20.5991299034) (40,24.654522278) (41,28.7346072653) (42,32.8387898042) (43,36.9665028405) (44,41.117205395) (45,45.2903808053) (46,49.4855351224) (47,53.7021956447) (48,57.9399095762) (49,62.1982427949) (50,66.4767787209)};
\addplot[gethMuted,dashed] coordinates {(1,0) (50,0)};
\addplot[gethRose,dotted,thick] coordinates {(34,-105) (34,100)};
\node[anchor=north west,font=\scriptsize,align=left]
 at (axis cs:3,90) {$S_*=100$, $C_m=1$\\first crossing: $m=34$};
\end{axis}
\end{tikzpicture}
\makeatletter\def\@captype{figure}\makeatother
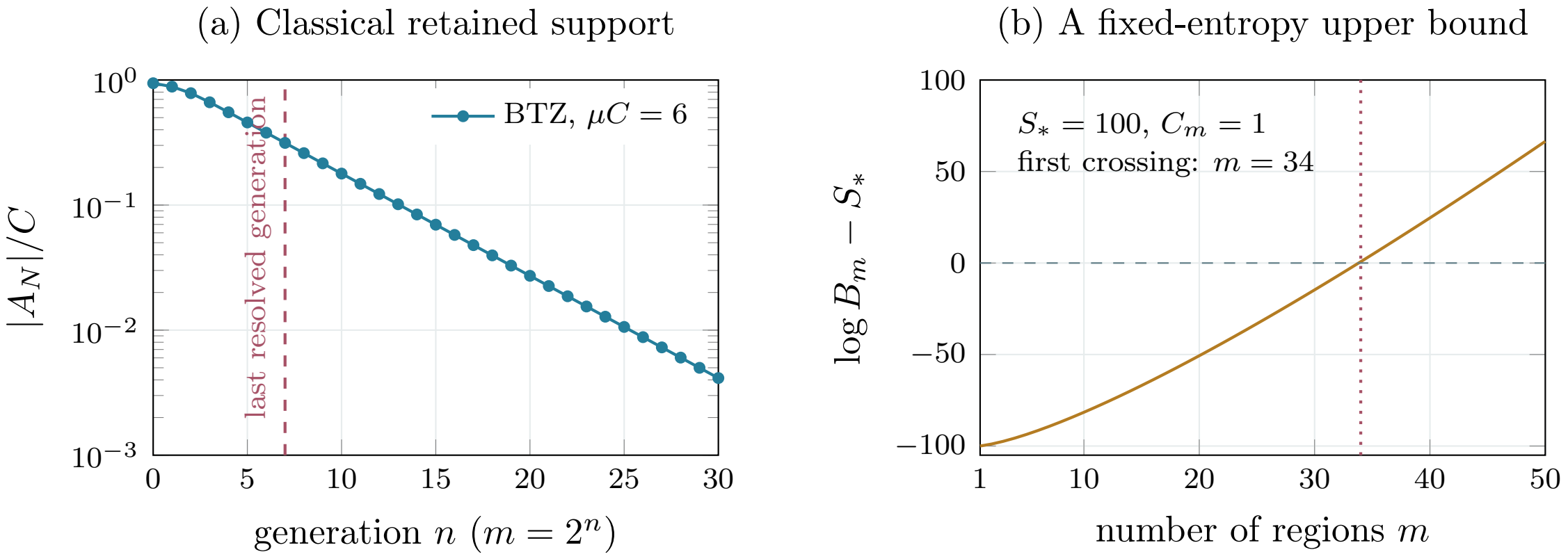
\caption{The Cantor limit and the scope of fixed-order control.
(a) The exact symmetric BTZ construction has decreasing retained
length. The vertical line is the final generation for which both
new gaps and retained intervals exceed $\ell_{\min}=10^{-3}C$. Later
points require finer resolution. (b) Exact Fubini numbers give the
logarithm of the connected upper-bound factor with $S_*=100$ and
additional prefactors set to one. Crossing zero marks loss of
suppression of that estimate, not a physical ETH or recovery
transition. The exact accumulated-deficit bound addresses the separate
question of recovery along the sequence.}
\label{fig:cantor-paradox-resolution}
\end{minipage}\end{center}

To understand the apparent paradox, we must distinguish
two different limits. G-ETH controls the microscopic
fluctuations for a fixed finite number of resolved
intervals as the entropy increases. In the Cantor
construction, however, the number of intervals increases
without bound while their lengths become arbitrarily
small. G-ETH as formulated in
Conjecture~\ref{conj:regional-statistical-ETH} guarantees
neither uniform suppression of the regional fluctuations
nor a uniformly small accumulated information deficit
in the latter limit.

For example, recall the factors in the bounds on the diagonal
and off-diagonal connected fluctuations, respectively,
\begin{equation}
 B_m C_m^{\rm d}e^{-\Gamma_{\rm d}},\qquad
 B_m C_m^{\rm o}e^{-S_{\mathcal W}/2}.
 \label{eq:cantor-connected-bounds}
\end{equation}
As the number of regions increases, the factorial growth
of $B_m$ can compensate the exponential suppression of
the regional fluctuations. This is illustrated in
panel~(b) of Fig.~\ref{fig:cantor-paradox-resolution}.
The fact that the bound is no longer small does not
establish that the actual fluctuations or the recovery
error become large.
A fixed resolution gives a different restriction. In the symmetric BTZ
construction, Eq.~\eqref{eq:appendix-Cantor-cutoff} gives
$m_{\rm sym,max}\asymp(\ell_*/\ell_{\min})^{d_H}$ and
$|A_{\rm sym,min}|\asymp\ell_*^{d_H}\ell_{\min}^{1-d_H}$,
where $\ell_*$ is the length scale in
Eq.~\eqref{eq:appendix-Cantor-scaling}. These expressions
determine how far the symmetric construction can proceed at fixed
spatial resolution, but they do not determine a general threshold for
quantum recovery.

Can the information budget grow even if the gaps together
reveal very little about the microstate? Consider two successive
generations of the symmetric construction. Let $X$ be one of
the intervals left on erasing a central gap $K$, and let $J$
be the central gap we next erase from $X$. As we proceed, the
distance between two such gaps shrinks in proportion to their
lengths. Indeed, writing $\ell=|X|$ and $r=\sqrt2-1$, we find from
Eq.~\eqref{eq:erasures-Cantor-ratios} that
\[
 \frac{|K|}{\ell}\longrightarrow r,\qquad
 \frac{|J|}{\ell}\longrightarrow r^2,\qquad
 \frac{\operatorname{dist}(J,K)}{\ell}\longrightarrow r.
\]
The cross ratio of their endpoints therefore tends to
$(2-\sqrt2)/4$.

Let us keep $c$ fixed and remove the regulator at each finite
stage. Suppose that at short distances $I(J:K)$ approaches
its vacuum value at this cross ratio, uniformly over the
splits in each generation. The vacuum of a nontrivial CFT
has correlations between the two intervals, so this value is
positive even though its leading holographic contribution
vanishes~\cite{Headrick}. Since the previously erased region
$G$ contains $K$,
Eq.~\eqref{eq:local-erasure-extension} gives
\[
 \delta_X(J)\ge I(J:GR)\ge I(J:G)\ge I(J:K).
\]
Beyond some generation, every erasure therefore adds at least
half the vacuum value of $I(J:K)$ to the budget. Under this
assumption, correlations among the gaps alone make $b_N$ grow
at least linearly with $N$. For recovery we must ask how much
more an observer who already holds $G$ can learn about the
microstate by acquiring $J$. This is measured by $I(J:R\mid G)$,
for which the argument gives no positive lower bound.

Thus the geometric construction familiar from
uberholography~\cite{PastawskiPreskill,AgeevUberholography,BaoNaskarFractal,BhattacharjeeNaskar}
leaves three questions at finite entropy. Is the reference information
available to the erased region uniformly small along the sequence?
Can we also fit a common purifier in
each retained region? This requires control of the capacity.
Finally, even if we have accurate decoders at every finite
stage, we still have to construct a decoder on the intersection
of the decreasing algebras of the retained regions.

\subsection{Beyond a single shell: G-ETH and full ETH}
\label{sec:geth-beyond-shell}

How does G-ETH extend beyond a single sharp shell?
Even within a narrow window the equilibrium state varies
with the conserved charges. To describe dynamical correlations
we must also allow transitions between different shells.

Let $\mathcal W_r$ be nearby energy-and-charge shells approaching
the same thermodynamic macrostate. Each contains exponentially
many eigenstates and is narrow enough to resolve the transfers
of interest. For eigenstates $|r,a\rangle$ with charges
$\mathbf q_{r,a}$, define
\begin{equation}
 \begin{aligned}
 K_{G;rs}^{ab}
 &=\operatorname{Tr}_{A}|r,a\rangle\langle s,b|,\\
 \overline{\mathbf q}
 &=\frac{\mathbf q_{r,a}+\mathbf q_{s,b}}{2},
 &\boldsymbol\nu&=\mathbf q_{r,a}-\mathbf q_{s,b}.
 \end{aligned}
 \label{eq:geth-between-shells}
\end{equation}
The case $r=s$ gives the kernels within one shell, whereas
$r\ne s$ describes transitions between shells.
The energy component of $\boldsymbol\nu$ is the frequency.
We require $G$ to remain in a compact subset of
$\operatorname{Int}\bigcap_r\mathfrak D_m(\mathbf q_r)$,
where $\mathbf q_r$ is the center of each shell involved.
The number of intervals and spatial resolution remain fixed.

For a finite window $\mathcal W$, the diagonal comparison now
uses the equilibrium state $\omega_G(\mathbf q_a)$ at each
eigenstate's charges, with
$\operatorname{Tr}_{G\setminus Y}\omega_G(\mathbf q)=\omega_Y(\mathbf q)$.
Let $\widetilde E_G^{aa}=K_G^{aa}-\omega_G(\mathbf q_a)$ and
$\overline\omega_G=D^{-1}\sum_a\omega_G(\mathbf q_a)$.
The proposed extension bounds the microscopic error
$\widetilde\varepsilon_G^{\rm d}$ by
$C^{\rm d}_{m,\mathcal K}e^{-\Gamma_{\rm d}}$,
using the smallest diagonal exponent across the window.
The deviation from the common microcanonical marginal is
bounded by the microscopic error and the variation across
the window:
\begin{align}
 \widetilde\varepsilon_G^{\rm d}
 &=\left[D^{-1}\sum_a\|\widetilde E_G^{aa}\|_1^2\right]^{1/2},
 \label{eq:regional-smooth-errors}\\
 \Delta_G^{\rm eq}
 &=\left[D^{-1}\sum_a
   \|\omega_G(\mathbf q_a)-\overline\omega_G\|_1^2\right]^{1/2},
 \label{eq:regional-equilibrium-spread}\\
 \varepsilon_G^{\rm d}
 &\le2\widetilde\varepsilon_G^{\rm d}+\Delta_G^{\rm eq}.
 \label{eq:regional-drift-bound}
\end{align}
For the same exponential bound to follow from this estimate
with $\sigma_G$ as the reference, the spread $\Delta_G^{\rm eq}$
must itself be $O(e^{-\Gamma_{\rm d}})$. Neither recovery
nor the geometric hierarchy requires such a narrow window.
Appendix~\ref{app:reference-comparison} proves the comparison and
its compatibility with restriction.

We further propose a smooth description of the covariances and
cyclic moments of the transition kernels in the mean charges and
charge transfers, at each fixed finite order. The RMS trace norm of kernels
connecting distinct states has the normalization
$e^{-S(\overline{\mathbf q})/2}f_G(\overline{\mathbf q},\boldsymbol\nu)$,
with spectral envelope $f_G$. For transitions within a single shell we assume that $f_G$
remains bounded as the frequency tends to zero. The regional moments respect the
exact restriction law
$K_{Y;rs}^{ab}=\operatorname{Tr}_{G\setminus Y}K_{G;rs}^{ab}$.
For $n\ge2$ distinct eigenstate labels and bounded operators
supported on $G$, full ETH uses the cyclic normalization
\cite{FoiniKurchan,PappalardiFritzschProsen}
\begin{equation}
 \overline{(O_1)_{i_1i_2}\cdots(O_n)_{i_ni_1}}
 \simeq e^{-(n-1)S(\overline{\mathbf q})}
 F^{(n)}_{G;O_1,\ldots,O_n}
 (\overline{\mathbf q};\boldsymbol\nu_1,\ldots,\boldsymbol\nu_{n-1}).
 \label{eq:geth-spectral-cycles}
\end{equation}
Here $(O_j)_{ik}=\langle i|O_j|k\rangle$,
$\overline{\mathbf q}=n^{-1}\sum_j\mathbf q_{i_j}$,
$\boldsymbol\nu_j=\mathbf q_{i_j}-\mathbf q_{i_{j+1}}$,
and $i_{n+1}=i_1$; the transfers sum to zero.
$S(\overline{\mathbf q})$ is the thermodynamic shell entropy,
and the overbar denotes an average over narrow charge windows.
These moments follow by contracting averaged tensor products
of regional kernels with the probes, using
$\operatorname{Tr}_G(O K_G^{ji})=\langle i|O|j\rangle$.

The case $n=2$ gives the usual ETH covariance. At $n=4$,
correlations among four linked matrix elements enter four-point
functions; independent matrix elements would miss them.
Repeated indices involve lower-order moments and their corrections.
The geometric content specifies where this description holds for
all bounded regional observables. The cyclic order $n$ counts
eigenstate labels, whereas $m$ in
Section~\ref{sec:geth-connected-eth} counts spatial components.

If matrix-element statistics are invariant under rotations among
states in narrow energy windows, diagonal fluctuations are related
to the off-diagonal covariance near zero frequency
\cite{ValliniFoiniPappalardi2026}.
An average over all pairs in a finite window need not have the
same scale as an average restricted to low frequency.
The spectral functions may depend on a frequency scale that
shrinks with entropy, as motivated by fading ergodicity.
Averages within a sharp shell must satisfy the regional
bounds in Section~\ref{sec:regional-kernels}.

Four-index spectral data enter out-of-time-order correlation
functions. With additional assumptions on spectral functions
and thermal correlations, ETH has been used to constrain
Lyapunov growth~\cite{MurthySrednicki2019Chaos}.
Deriving the Lyapunov bound within this regional framework,
and understanding its saturation, remain open questions.

We have used G-ETH to relate the geometric erasure domains
to the suppression of microscopic fluctuations. It remains
to understand what fixes the sharp thresholds and their
spacing in the microscopic theory. Heredity gives
$L_{m+1}^{\rm F}\le L_m^{\rm F}$, while the leading
holographic entropies determine the strict ordering and
the threshold values in
Section~\ref{sec:geth-exact-recovery}. The geometric calculation
offers an intriguing clue. For rotating BTZ, at fixed $m>1$
and fixed chiral temperatures, the large-circle result
\eqref{eq:btz-hierarchy-rotating-collapse} gives
\begin{equation}
 L_1-L_m=O\!\left(\kappa^{-1}e^{-\kappa C/m}\right),
 \qquad \kappa=2\min(\mu_+,\mu_-),
 \qquad \frac{\kappa C}{m}=\frac{12S_<}{cm},
 \label{eq:geth-hierarchy-bottleneck}
\end{equation}
where $S_\pm=cC\mu_\pm/6$ at leading order.
For $m=2$, this reproduces the $e^{-6S_</c}$ dependence of
the separation between $L_{\rm UV}=L_1$ and $L_{\rm QC}=L_2$
in~\cite{Gannouji:2025nmh}.
The smaller chiral sector thus controls the approach of the
geometric thresholds, and it is also the sector that sets the
diagonal ETH rate in the bottleneck argument. If, as we expect
away from extremality, the shell singles out no preferred basis,
the diagonal rate is $S_{\mathcal W}/2$, and the colder sector
leaves its imprint only on the geometric ladder. If instead the
bottleneck argument is correct, so that Assumption A2 of
Section~\ref{sec:regional-kernels} fails across chiral sectors,
this suggests a common microscopic origin for the statistical
suppression and the organization of information across spatial
scales. An additional principle governing
locality and correlations under Wilsonian coarse graining may
explain this connection, following the RG interpretation
of~\cite{Gannouji:2025nmh}. Constructing such a flow from the
regional algebras and compatible recovery maps, as discussed
in Section~\ref{sec:discussion}, could provide a microscopic
account of the strict hierarchy and its dependence on interval
separations.

\section{Conclusions and future directions}
\label{sec:discussion}

Black holes hide their microstates the way closed chaotic systems do,
but with a geometry. We have proposed geometrized ETH as the principle
behind that geometry. G-ETH quantifies how closely the full regional transition kernels,
including coherences, satisfy the conditions for exact erasure.
We formulate it on unions of intervals whose reference information
remains bounded. Holographically, these are the regions whose complements
admit a minimizing HRT surface containing the horizon.
Building on the link between information hiding
and Araki--Lieb saturation found in~\cite{Gannouji:2025nmh}, this turns
ETH from a statement about one subsystem into a statement about a net
of forgetting algebras. Along this net the ETH errors, the leaked
information and the errors of recovery and common purification
decrease together, in step with the heredity of the geometric
domains.

With the leading interval entropies as input, the net recovers the
architecture of HRT surfaces in black-hole backgrounds. The
G-ETH framework thus predicts new gravitational theorems, which
we have proved. We found a single corona containing the wedges
of all finite erasures, FCEW heredity, the sharp ranked hierarchy
$g_{(k)}\le L_k$ with its balanced optimizers, and the compression
of maximum erasure to the fully connected class.

How little of the boundary must we retain? For any fixed finite
number of gaps, every optimum contains precisely one gap of length
$L_1$. The unequal two-gap optimum is the first instance of a
general result. Successive two-interval optimizations give the
global maximum of the total erased length
(Theorem~\ref{thm:global-family}).

Two conceptual results stand out. The first
is the existence of two thresholds. At leading order, eigenstate labels
stay hidden on intervals up to half the circle, while the Araki--Lieb
plateau ends at $L_{\rm UV}$. In between, information leaks through
the coherences between eigenstates. Their squared Hilbert--Schmidt
norms are the overlaps of the reduced states on the complement.
Individually these coherences can be exponentially small, yet enough
information leaks to rule out faithful recovery of the shell.
In general, arbitrary superpositions within the shell can be
faithfully recovered only from the complement of a G-ETH domain,
never from half the circle.

The second is ranked G-ETH. How many intervals of length at least
$x$ can we probe jointly while G-ETH still guarantees exponential
suppression of the microstate dependence of their correlations?
Whenever $L_{n(x)+1}\ge L_1/2$, the hierarchy gives $n(x)$ as
an upper bound (Section~\ref{sec:finite-connected-order}). Near the lower edge
of each step, equally spaced intervals can first lose this
protection at order $n(x)+1$, while closely spaced intervals
can lose it earlier. Whether a measurable signal appears is a
separate question.

Knowing all the HRT surfaces of the microcanonical
ensemble would still leave a fundamental question unanswered.
Which microstates can we superpose and recover from the
remaining boundary after an erasure? G-ETH gives a remarkable
answer. Under the conditions of
Proposition~\ref{prop:geth-typical-subcode}, we can choose
exponentially many energy eigenstates at random and, with
exponentially high probability, recover every superposition
of them from a boundary region whose entanglement wedge
contains the horizon. Heredity ensures that the same choice
works for an entire family of such regions. Every observable
acting on these microstates thus admits different boundary
representations, each supported entirely on a region whose
wedge contains the horizon. This is a simple realization of
entanglement wedge reconstruction for the microscopic degrees
of freedom of the black hole.

Exact common purification gives the
corona--buffer--interior split an operational meaning. One factor
of the buffer codespace purifies the corona and the other purifies
the black-hole interior. The additive information budget gives a
sufficient condition for recovery at each finite step towards a
retained set of vanishing length. We emphasize that the information
identities hold for any finite shell and do not use conformal symmetry.
The explicit
hierarchy uses planar interval entropies and extends to nonconformal
QFT$_2$ realizations with the same properties.

\subsection*{Testing and deriving G-ETH}

The spatial domains of G-ETH are now derived, and its two suppression
rates rest on assumptions that can each be stated concisely. A
bounded weighted deficit $\widetilde\iota_2$, Assumption A3, gives the
off-diagonal clause in every eigenbasis
(Proposition~\ref{prop:weighted-renyi2}). If the eigenbasis of a sharp
shell also has Haar second moments, Assumption A2, the diagonal and
off-diagonal weighted errors are equal on average, and both ensemble RMS
errors fall as $e^{-S_{\mathcal W}/2}$
(Theorem~\ref{thm:rotational-geth}). At leading Cardy order this rate is
at least $S_<$. The statistics of heavy OPE
coefficients~\cite{CollierMaloneyMaxfieldTsiares2020,
ChandraCollierHartmanMaloney2022} and connected replica
geometries~\cite{PeningtonShenkerStanfordYang2022,PeningtonRath2025}
motivate A2 in holography.

One can ask if A2 is true in a single physical shell. We expect this to be the case away from
extremality. Primaries of an irrational CFT have no chiral product
structure for the eigenbasis to align with, and the known replica saddles
are weighted by the full horizon entropy. But random-matrix behavior sets
in only below a Thouless
scale~\cite{GharibyanHanadaShenkerTezuka2018,Dymarsky2022Bound}, and
correlations among eigenstates that share chiral data, the mechanism
behind the bottleneck of~\cite{Gannouji:2025nmh}, would give the slower
rate $e^{-S_<}$. This is why the conjecture keeps the weaker rate. One can test this cleanly. Fix both chiral energies and measure the diagonal
fluctuations together with $\widetilde\iota_2$. Under A2, a diagonal
error of order $e^{-S_<}$ forces $\widetilde\iota_2\ge|S_+-S_-|$,
Eq.~\eqref{eq:bottleneck-test}. Fluctuations at the rate
$S_{\mathcal W}/2$ support A2, and fluctuations of order $e^{-S_<}$ with
bounded $\widetilde\iota_2$ support the bottleneck. Near extremality,
where $S_<$ is small, the difference is stark.

To identify the value of $\widetilde\iota_2$ itself we note that its replica geometry
has no conical excess at the endpoints of $G$, which suggests that the
weighted plateau coincides with the Araki--Lieb plateau. The
microcanonical R\'enyi entropies of short intervals already pass the
consistency check $\iota_2\le S_2(\sigma_G)+O(1)$ implied by
A3~\cite{Dong2019HighEnergyRenyi,GuoLinZhang2019Renyi}. The shell of
primaries is the remaining gravitational computation.

Two further predictions can be made. Under A2 and A3, the Holevo
information of a sharp shell is exponentially small on the weighted
plateau, with rate $S_{\mathcal W}$, Eq.~\eqref{eq:rotational-holevo}, and
between $L_{\rm UV}$ and half the circle it still vanishes at leading order while
$\iota-\chi$ grows linearly in $c$. Ranked G-ETH, in turn, tells us to look for a microstate signal
in the connected correlation of $n(x)+1$ equally spaced regions
whose lengths lie just above a step of the
staircase~\eqref{eq:intro-staircase}
(Section~\ref{sec:finite-connected-order}). Whether a signal appears
there is a sharp question about higher-point functions in heavy states.

\subsection*{Recovery from a set of vanishing length}

The fractal construction erases almost the entire circle, yet every
finite stage keeps a positive retained length. It is then natural to ask if the microstate information can be recovered from the limiting set.
A uniformly small information
budget $b_N$ guarantees accurate recovery of the shell entangled
with its reference at every finite stage, and if the retained region
also has room for both a common purifier and the logical factor,
there is an accurate common purifier as well.
As we saw in
Section~\ref{sec:geth-cantor-paradox}, correlations among the
gaps alone can make $b_N$ grow without bound. The question is
how much the gaps together reveal about the microstate. Even
if this information remains small, we still need a decoder
that acts on the limiting set, that is, on the intersection
of the algebras of the successive retained regions.

\subsection*{Where hidden information lives: junctions and fuzzballs?}

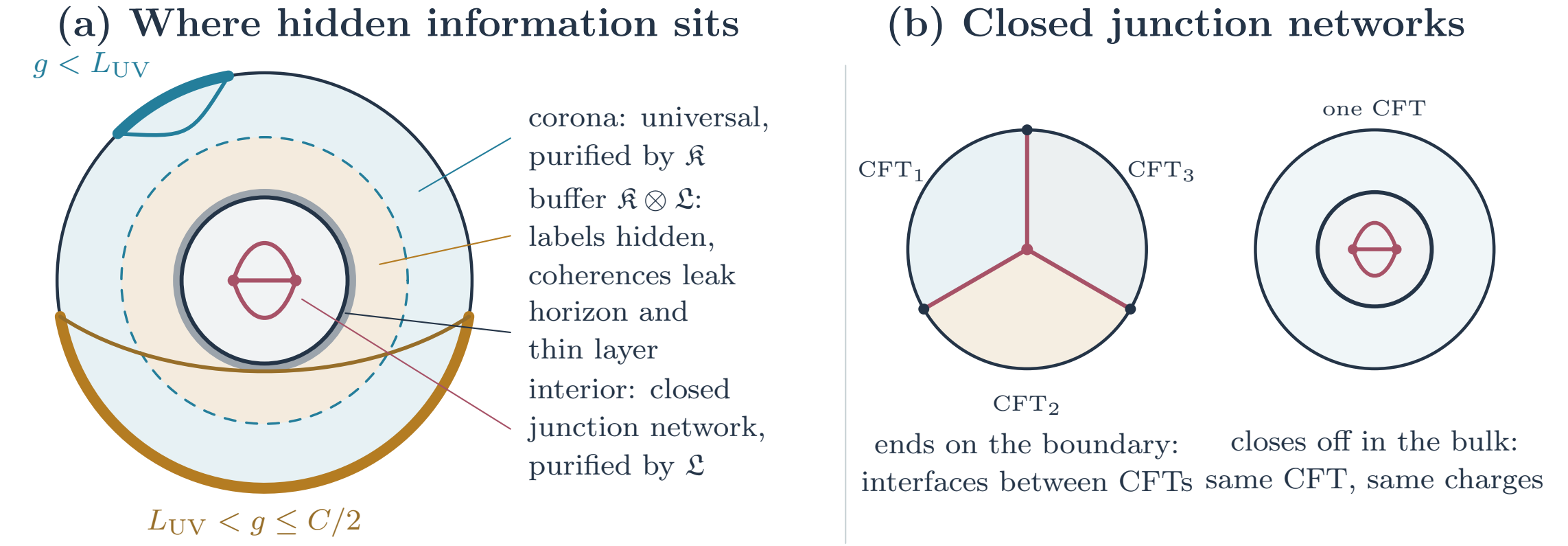
\begin{figure}[tbp]
\centering
\begin{tikzpicture}[x=1cm,y=1cm,font=\small,>=Stealth,
 every node/.style={text=gethInk},line cap=round,line join=round]
\path[use as bounding box] (-.05,-.30) rectangle (14.35,5.25);
\node[anchor=west,font=\bfseries] at (0,5.00)
 {(a) Where hidden information sits};
\coordinate (O) at (2.15,2.55);
\fill[gethBlue!11] (O) circle (2.00);
\fill[gethGold!15] (O) circle (1.38);
\fill[gethMuted!9] (O) circle (.80);
\draw[gethBlue,dashed,line width=.65pt] (O) circle (1.38);
\draw[gethInk,line width=.85pt] (O) circle (2.00);
\draw[gethInk!45,line width=2.4pt] (O) circle (.84);
\draw[gethInk,line width=1.1pt] (O) circle (.80);
\draw[gethBlue,line width=3pt]
 ($(O)+(100:2.00)$) arc[start angle=100,end angle=135,radius=2.00];
\draw[gethBlue,line width=1.05pt]
 ($(O)+(100:2.00)$) .. controls ($(O)+(117.5:1.55)$) .. ($(O)+(135:2.00)$);
\node[text=gethBlue,font=\scriptsize,anchor=south east] at ($(O)+(117.5:2.05)$)
 {$g<L_{\rm UV}$};
\draw[gethGold,line width=3pt]
 ($(O)+(190:2.00)$) arc[start angle=190,end angle=350,radius=2.00];
\draw[gethGold!80!gethInk,line width=1.05pt]
 ($(O)+(190:2.00)$) .. controls ($(O)+(-.90,-1.05)$) and ($(O)+(.90,-1.05)$)
 .. ($(O)+(350:2.00)$);
\node[text=gethGold!80!gethInk,font=\scriptsize] at ($(O)+(267.5:2.33)$)
 {$L_{\rm UV}<g\le C/2$};
\coordinate (V1) at ($(O)+(-.30,0)$);
\coordinate (V2) at ($(O)+(.30,0)$);
\draw[gethRose,line width=1.15pt] (V1)--(V2);
\draw[gethRose,line width=1.15pt]
 (V1) .. controls ($(O)+(-.15,.48)$) and ($(O)+(.15,.48)$) .. (V2);
\draw[gethRose,line width=1.15pt]
 (V1) .. controls ($(O)+(-.15,-.48)$) and ($(O)+(.15,-.48)$) .. (V2);
\fill[gethRose] (V1) circle (1.6pt);
\fill[gethRose] (V2) circle (1.6pt);
\draw[gethBlue,thin] ($(O)+(30:1.72)$)--(4.52,3.92);
\node[anchor=west,align=left,font=\scriptsize] at (4.56,3.92)
 {corona: universal,\\ purified by $\mathfrak K$};
\draw[gethGold,thin] ($(O)+(8:1.12)$)--(4.52,2.98);
\node[anchor=west,align=left,font=\scriptsize] at (4.56,2.98)
 {buffer $\mathfrak K\otimes\mathfrak L$:\\ labels hidden,\\ coherences leak};
\draw[gethInk,thin] ($(O)+(-22:.84)$)--(4.52,2.05);
\node[anchor=west,align=left,font=\scriptsize] at (4.56,2.05)
 {horizon and\\ thin layer};
\draw[gethRose,thin] ($(O)+(.36,-.18)$)--(4.52,1.12);
\node[anchor=west,align=left,font=\scriptsize] at (4.56,1.12)
 {interior: closed\\ junction network,\\ purified by $\mathfrak L$};
\draw[gethMuted!35] (7.75,.02)--(7.75,4.62);
\node[anchor=west,font=\bfseries] at (8.00,5.00)
 {(b) Closed junction networks};
\coordinate (P) at (9.50,2.85);
\fill[gethBlue!10] (P)--($(P)+(90:1.15)$)
 arc[start angle=90,end angle=210,radius=1.15]--cycle;
\fill[gethGold!13] (P)--($(P)+(210:1.15)$)
 arc[start angle=210,end angle=330,radius=1.15]--cycle;
\fill[gethMuted!12] (P)--($(P)+(330:1.15)$)
 arc[start angle=330,end angle=450,radius=1.15]--cycle;
\draw[gethInk,line width=.85pt] (P) circle (1.15);
\foreach \ang in {90,210,330}{
 \draw[gethRose,line width=1.15pt] (P)--($(P)+(\ang:1.15)$);
 \fill[gethInk] ($(P)+(\ang:1.15)$) circle (1.5pt);}
\fill[gethRose] (P) circle (1.6pt);
\foreach \ang/\k in {150/1,270/2,30/3}{
 \node[font=\tiny] at ($(P)+(\ang:1.50)$) {CFT$_{\k}$};}
\node[align=center,font=\scriptsize] at (9.50,.80)
 {ends on the boundary:\\ interfaces between CFTs};
\coordinate (Q) at (12.85,2.85);
\fill[gethBlue!7] (Q) circle (1.15);
\fill[gethMuted!9] (Q) circle (.55);
\draw[gethInk,line width=.85pt] (Q) circle (1.15);
\draw[gethInk,line width=1.1pt] (Q) circle (.55);
\coordinate (W1) at ($(Q)+(-.21,0)$);
\coordinate (W2) at ($(Q)+(.21,0)$);
\draw[gethRose,line width=1.05pt] (W1)--(W2);
\draw[gethRose,line width=1.05pt]
 (W1) .. controls ($(Q)+(-.10,.34)$) and ($(Q)+(.10,.34)$) .. (W2);
\draw[gethRose,line width=1.05pt]
 (W1) .. controls ($(Q)+(-.10,-.34)$) and ($(Q)+(.10,-.34)$) .. (W2);
\fill[gethRose] (W1) circle (1.4pt);
\fill[gethRose] (W2) circle (1.4pt);
\node[font=\tiny] at ($(Q)+(90:1.36)$) {one CFT};
\node[align=center,font=\scriptsize] at (12.85,.80)
 {closes off in the bulk:\\ same CFT, same charges};
\end{tikzpicture}
\caption{Where hidden information can live.
(a) Geodesics of intervals shorter than $L_{\rm UV}$ stay in the corona,
while those of longer intervals up to half the circle cross the buffer,
coming exponentially close to the horizon as the length approaches $C/2$. Eigenstate labels are hidden on all
these intervals, so classical differences between microstates must be
invisible to their RT lengths, and given a rigidity argument, they can sit
only behind the horizon or in the thin layer at it. The buffer carries
their quantum partners, where $\mathfrak K$ purifies the corona and
$\mathfrak L$ the interior.
(b) The gravitational junctions studied so far end on the boundary, where they are
dual to interfaces between conformal field theories. Microstates of one
shell would require multi-junctions that close off in the bulk, leaving
the dual theory and the asymptotic charges unchanged. The networks are
schematic.}
\label{fig:discussion-hidden-information}
\end{figure}

The two thresholds also tell us where in the bulk microstate
information can sit (Fig.~\ref{fig:discussion-hidden-information}).
Suppose a typical microstate had its own classical bulk geometry, with
holographic entanglement entropies given by the RT formula.
Subsystem ETH up to half the
system~\cite{DymarskyLashkariLiu,KudlerFlamRelativeEntropy2021}, whose
holographic form is the vanishing Holevo information, implies that its
interval entropies up to half the circle agree with those of the shell
at leading order. Its geodesic lengths must then agree with those of
BTZ, and in BTZ these geodesics reach to within a proper distance
$\simeq2\ell_{\rm AdS}e^{-\pi C/(2\beta)}$ of the horizon. Any classical
differences between typical microstates must therefore be invisible to
all these equal-time RT lengths at leading order. Concluding that the
geometries agree with BTZ throughout the region the geodesics reach
would require a rigidity argument for the class of metrics considered.
Granting this, classical differences are confined to the interior and to an
exponentially thin layer at the horizon, which contains the
entanglement shadow that no minimal geodesic
reaches~\cite{FreivogelEtAlShadows,BalasubramanianEtAlEntwinement}.
The buffer, however, is different. It has a fixed thickness of about
$1.76\,\ell_{\rm AdS}$, Eq.~\eqref{eq:plateau-buffer-thickness}, and it
is probed by exactly the intervals between $L_{\rm UV}$ and $C/2$, on
which labels are hidden but coherences leak. Given the same rigidity
argument, its microstate dependence must be quantum, and in the bulk
interpretation it is carried by the buffer factor that purifies the
interior, not by a classical geometry.

Explicit microstate models show how near-horizon degrees of freedom can
play this role. When the near-horizon region of a near-extremal black
hole fragments into AdS$_2$ throats, gravitational hair delocalized over
the throats, with support outside the horizon, records the infalling
information and then decouples from the
interior~\cite{KibeMukhopadhyaySolovievSwain2020,
KibeMondkarMukhopadhyaySwain2023}. The decoupled hair mirrors the
infalling information, and decoding it requires no knowledge of the
interior configuration~\cite{KibeMondkarMukhopadhyaySwain2023}. This is
the division of labor that common purification predicts: degrees of
freedom outside the horizon carry the quantum information tied to the
interior, while the corona stays universal.

What, then, could carry the microstate data behind the horizon?
Gravitational junctions offer a candidate made of pure gravity. For
two-way junctions in three dimensions, the matching conditions give a
Nambu--Goto description of the gluing
data~\cite{BanerjeeMukhopadhyayPolicastroJunction}. An $n$-way junction
carries $n-1$ coupled string degrees of freedom, which survive the
tensionless limit for
$n\ge3$~\cite{ChakrabortyKibeMolinaMukhopadhyayPolicastroJunction}. The
junctions studied so far end on the boundary, where they are dual to
interfaces between conformal field theories. Microstates of a single
shell need something different: multi-junctions that close off in the
bulk without reaching the boundary, so that neither the dual theory nor
the asymptotic charges change. Without tension, such a network can
change how bulk pieces are glued together while leaving the asymptotic
charges fixed, which is what distinct microstates of one shell require.
By the argument above, a classical network of this kind must be
invisible to the equal-time RT lengths of all intervals up to half the
circle, and given a rigidity argument, it must sit behind the horizon or in
the thin layer at it, with its quantum partners in the buffer. See \cite{Dai:2026kot} for a related construction.

G-ETH turns this possibility into sharp tests. A junction model
realizing G-ETH must satisfy the regional RMS bounds of
Section~\ref{sec:regional-kernels} for admissible unions
$G\in\mathfrak D_m$. The junction connectivity must
realize the logical factor while leaving the fixed purifier unchanged.
Junction data may become visible only where G-ETH no longer protects
them, i.e.,  beyond $L_{\rm UV}$, or in joint correlations of order at most
$n(x)+1$. And the number of closed junction
configurations must account for $S_{\mathcal W}$. We do not identify
any existing junction solution with a black-hole microstate.

The same picture suggests a crossover. Smooth horizonless microstate
geometries are best understood for supersymmetric, extremal
states~\cite{Mathur2005Fuzzball,BenaWarnerFoaming}, and the
fragmentation models above also live near extremality. In exactly this
limit the bottleneck exponent $\Gamma_{\rm d}=S_<$ vanishes as the
colder chiral sector freezes. If the bottleneck is realized, the
diagonal protection of G-ETH vanishes with it, and microstate structure
may become geometrically resolvable near extremality while staying
hidden in coherences away from it. If instead the shell singles out no
preferred basis, the rate $S_{\mathcal W}/2$ stays large, but
Assumption A2 must then be revisited, since the colder sector has few
states near extremality. Testing this requires the extremal limit of
the thresholds, which we have not analyzed.

\subsection*{Highly efficient renormalization group and G-ETH}

The monotonicity of the ETH errors under inclusion, extended in
Section~\ref{sec:geth-exact-recovery} to every coarse-graining channel,
is the property one expects of a renormalization group flow. In a
related spirit, holographic entropy inequalities can be recast as
statements that some entanglement wedges reach deeper than others, and
so as constraints that protect the holographic RG~\cite{CzechShuai2026RG}.
Our monotonicity points more specifically to holography as a highly
efficient RG flow~\cite{BehrKupersteinMukhopadhyayRGI,
BehrMukhopadhyayRGII,MukhopadhyayRGReview,
KibeMandayamMukhopadhyayReview}. In this framework, coarse-graining is a
sequence of completely positive unital maps, parametrized by a scale
$\Lambda$, acting on the single-trace operators of a strongly coupled
large-$N$ theory, starting with the energy-momentum tensor. The flow is
highly efficient if the Ward identities keep their form at every scale.
The coarse-grained energy-momentum tensor $t_{\mu\nu}(\Lambda)$ is
conserved with respect to an effective metric $g_{\mu\nu}(\Lambda)$, and
the other single-trace operators couple to effective sources. Both are
redefined at each scale as state-independent functionals of the
coarse-grained single-trace operators, which absorb the contributions of
multi-trace operators. The effective metric and sources thereby become
dynamical. With the radial coordinate identified with $\Lambda^{-1}$,
they become the bulk metric in Fefferman--Graham gauge and the dual bulk
fields, and preserving the Ward identities along the flow guarantees the
emergence of classical gravity in one higher dimension. The flow
naively becomes singular at the scale of the horizon. After a universal
rescaling of time and scale, this singularity becomes a fixed point
described by incompressible Navier--Stokes dynamics. Requiring the flow
to end at this fixed point determines it uniquely for a given gravity
theory and reconstructs a spacetime with a regular
horizon~\cite{KupersteinMukhopadhyaySpacetimeRG,
BehrKupersteinMukhopadhyayRGI,BehrMukhopadhyayRGII}. The principle is
formulated for general states and operators. It was first realized
explicitly in the hydrodynamic sector, where the radial evolution of the
Brown--York stress tensor is the RG flow of a relativistic
fluid~\cite{KupersteinMukhopadhyayRGFluid,KupersteinMukhopadhyaySpacetimeRG}.

The present framework supplies microscopic counterparts of these
requirements. The coarse-graining maps already have the right form, since the
channels under which our errors decrease are the Schr\"odinger-picture
duals of completely positive unital maps. On the forgetting domains, G-ETH provides state independence.
The regional kernels are the same in every microstate, and one common
purifier serves the whole shell. 
Efficiency matches the way G-ETH keeps connected correlations of
fixed order universal, while microstate data are pushed into coherences
and high-order joint correlations, as in ranked G-ETH. Irreversibility
is the monotonicity of $\iota$, of the ETH errors and of the recovery
errors. The infrared fixed point at the horizon matches the role of the
horizon as the common inner boundary of every retained surface. Finally,
the ladder $L_1>L_2>\cdots$, whose rungs approach $L_1$ as $e^{-12S_</(cm)}$,
offers a discrete scale controlled by the colder chiral sector,
Eq.~\eqref{eq:geth-hierarchy-bottleneck}, the same sector that sets the
diagonal rate if the bottleneck argument is correct. This scale, and its
possible common origin with the diagonal suppression, is what an RG
interpretation, anticipated in~\cite{Gannouji:2025nmh}, should explain.

Several steps are open. One must construct coarse-graining maps, such as
conditional expectations or recovery maps that compose consistently,
promote the discrete order to a continuous scale, show that the
energy-momentum tensor and the conserved charges close under these maps
with Ward identities of the original form, and derive the infrared
fixed-point condition from the forgetting structure. Achieving this
would let the information architecture select the highly efficient flow
and its gravitational equations.

\subsection*{Towards deriving semiholography}

Many interacting systems are strongly coupled only in part. In the
quark--gluon plasma at a few times the deconfinement temperature, hard
modes remain weakly coupled while the soft sector is strongly coupled.
In strange metals, quasiparticles near the Fermi surface coexist with a
critical sector. Semiholography describes such systems by coupling a
weakly self-interacting sector, treated perturbatively, to a strongly
self-interacting sector with a classical gravity dual at large $N$. The
nomenclature goes back to Faulkner and Polchinski, who coupled a dynamical field
to an infrared CFT with a holographic dual to describe non-Fermi
liquids~\cite{FaulknerPolchinski2011}. This approach has since grown
into an effective framework for strange metallic
transport~\cite{MukhopadhyayPolicastro2013,
DoucotMukhopadhyayPolicastroSamantaSwain2024}.

The formulation we have in mind instead couples the two sectors
democratically~\cite{IancuMukhopadhyay2015,
BanerjeeGaddamMukhopadhyay2017,KurkelaMukhopadhyayPreisRebhanSoloviev2018,
MitraEtAl2026}. It was first proposed for heavy-ion collisions, where
hard gluons source the gravitational dual of the soft sector, which in
turn feeds back on them~\cite{IancuMukhopadhyay2015}. Each sector lives
in its own effective metric, a local function of the energy-momentum
tensor of the other. Each energy-momentum tensor is then conserved in
its own effective metric, while the total one is conserved in the
physical background, because only the diagonal diffeomorphisms remain a
symmetry of the full system. Requiring this conservation fixes the
couplings up to hard--soft coupling
constants~\cite{BanerjeeGaddamMukhopadhyay2017,
KurkelaMukhopadhyayPreisRebhanSoloviev2018}. At large $N$ the effective
metrics do not fluctuate, and the quantum evolution becomes a nonlinear
unitary channel, in which each sector evolves unitarily in a background
set by the other~\cite{MitraEtAl2026}.

This hybrid system thermalizes in a striking way. At large $N$ each
sector carries its own entropy current, so the two can settle into a
pseudo-equilibrium at different temperatures. Yet at fixed total energy
the global equilibrium, in which both sectors share one temperature, is
the unique maximum of the entropy, and typical non-equilibrium states of
the isolated system relax to it when the energy density is large
compared with the scale set by the coupling~\cite{MitraEtAl2026}. When
the strongly coupled sector is a black brane, energy in typical
homogeneous configurations first flows out of the brane into the
perturbative sector and then drains back slowly, while the entropy
rises~\cite{MondkarEtAl2021}. Semiholography thus describes a closed
system with an open black-hole sector.

The corona--buffer--interior split suggests why such a division is
natural for a black hole, and where to make it.
The state of
the corona is universal throughout the microcanonical shell,
and the same factor $\mathfrak K$ of the buffer purifies it
in every microstate. Its bulk operators
can be reconstructed on intervals shorter than $L_{\rm UV}$, so it
encodes the short-distance physics of the boundary. Everything that
distinguishes the microstates lies in the interior and in the buffer
factor $\mathfrak L$ that purifies it. At leading order, the geometry
therefore separates into a universal exterior with an explicit
description, which plays the role of the resolved sector, and a
black-hole sector that carries the microstate. This mirrors the
separation of hard and soft scales on which semiholography is built.

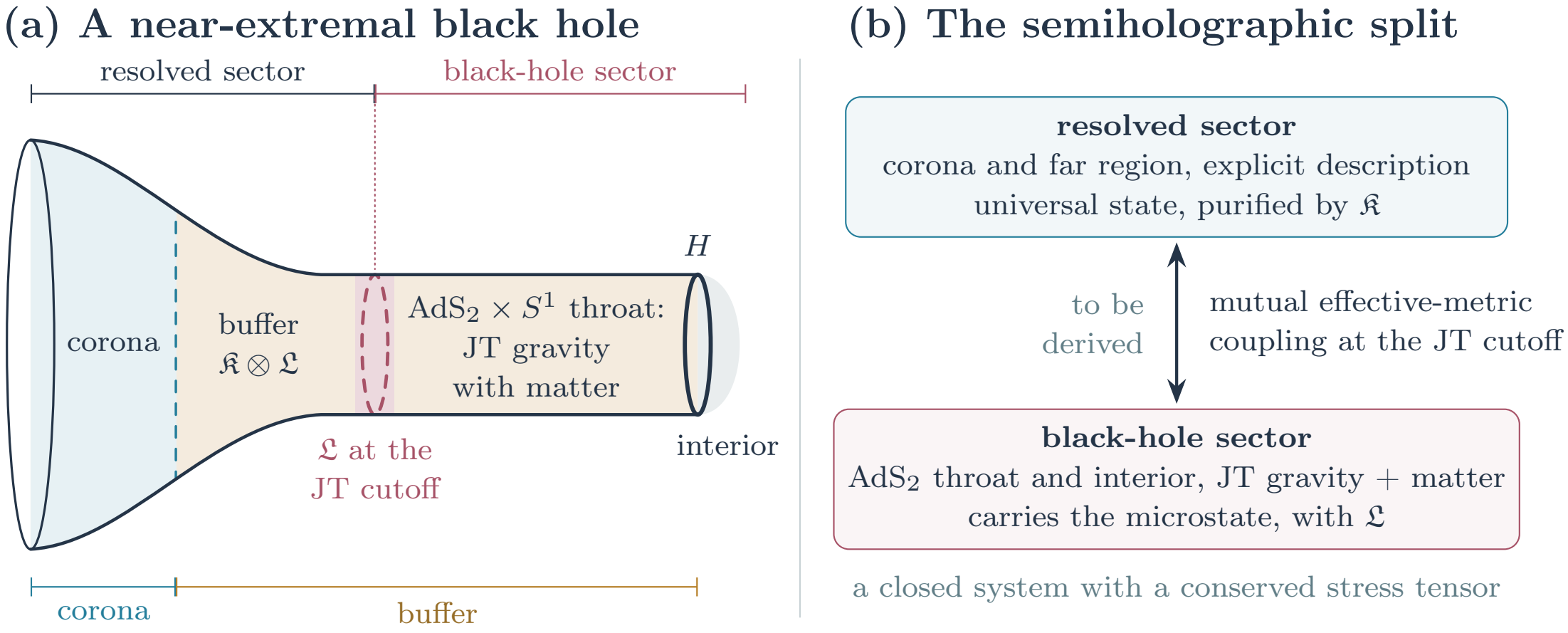
\begin{figure}[tbp]
\centering
\begin{tikzpicture}[x=1cm,y=1cm,font=\small,>=Stealth,
 every node/.style={text=gethInk},line cap=round,line join=round]
\path[use as bounding box] (-.05,-.25) rectangle (14.35,5.75);
\node[anchor=west,font=\bfseries] at (0,5.50)
 {(a) A near-extremal black hole};
\fill[gethGold!15]
 (0.40,4.45) .. controls (1.30,4.40) and (2.10,3.25) .. (3.10,3.20)
 -- (6.60,3.20) -- (6.60,1.90) -- (3.10,1.90)
 .. controls (2.10,1.85) and (1.30,0.70) .. (0.40,0.65) -- cycle;
\begin{scope}
\clip (0,0) rectangle (1.75,5);
\fill[gethBlue!11]
 (0.40,4.45) .. controls (1.30,4.40) and (2.10,3.25) .. (3.10,3.20)
 -- (6.60,3.20) -- (6.60,1.90) -- (3.10,1.90)
 .. controls (2.10,1.85) and (1.30,0.70) .. (0.40,0.65) -- cycle;
\end{scope}
\begin{scope}
\clip
 (0.40,4.45) .. controls (1.30,4.40) and (2.10,3.25) .. (3.10,3.20)
 -- (6.60,3.20) -- (6.60,1.90) -- (3.10,1.90)
 .. controls (2.10,1.85) and (1.30,0.70) .. (0.40,0.65) -- cycle;
\draw[gethBlue,dashed,line width=.65pt] (1.75,0)--(1.75,5);
\end{scope}
\fill[gethRose!22] (3.42,1.90) rectangle (3.78,3.20);
\draw[gethRose,dashed,line width=.9pt] (3.60,2.55) ellipse[x radius=.12,y radius=.65];
\fill[gethMuted!14] (6.60,3.20) .. controls (7.12,3.20) and (7.12,1.90) .. (6.60,1.90) -- cycle;
\draw[gethInk,line width=.85pt]
 (0.40,4.45) .. controls (1.30,4.40) and (2.10,3.25) .. (3.10,3.20) -- (6.60,3.20);
\draw[gethInk,line width=.85pt]
 (0.40,0.65) .. controls (1.30,0.70) and (2.10,1.85) .. (3.10,1.90) -- (6.60,1.90);
\draw[gethInk,line width=.6pt] (0.40,2.55) ellipse[x radius=.22,y radius=1.90];
\draw[gethInk,line width=1.1pt] (6.60,2.55) ellipse[x radius=.12,y radius=.65];
\node[font=\scriptsize,align=center] at (1.17,2.55) {corona};
\node[font=\scriptsize,align=center] at (2.52,2.55) {buffer\\ $\mathfrak K\otimes\mathfrak L$};
\node[font=\scriptsize,align=center] at (5.10,2.55)
 {AdS$_2\times S^1$ throat:\\ JT gravity\\ with matter};
\node[font=\scriptsize] at (6.60,3.47) {$H$};
\node[font=\scriptsize] at (6.88,1.62) {interior};
\node[font=\scriptsize,text=gethRose,align=center] at (3.60,1.40)
 {$\mathfrak L$ at the\\ JT cutoff};
\draw[{Bar[width=5pt]}-{Bar[width=5pt]},gethInk,thin] (0.40,4.88)--(3.60,4.88);
\node[font=\scriptsize] at (2.00,5.10) {resolved sector};
\draw[{Bar[width=5pt]}-{Bar[width=5pt]},gethRose,thin] (3.60,4.88)--(7.05,4.88);
\node[font=\scriptsize,text=gethRose] at (5.32,5.10) {black-hole sector};
\draw[gethRose,densely dotted,thin] (3.60,4.88)--(3.60,3.25);
\draw[{Bar[width=5pt]}-{Bar[width=5pt]},gethBlue,thin] (0.40,.30)--(1.75,.30);
\node[font=\scriptsize,text=gethBlue] at (1.08,.06) {corona};
\draw[{Bar[width=5pt]}-{Bar[width=5pt]},gethGold,thin] (1.75,.30)--(6.60,.30);
\node[font=\scriptsize,text=gethGold!80!gethInk] at (4.18,.06) {buffer};
\draw[gethMuted!35] (7.55,.02)--(7.55,5.20);
\node[anchor=west,font=\bfseries] at (7.85,5.50)
 {(b) The semiholographic split};
\node[draw=gethBlue,rounded corners,fill=gethBlue!6,
 minimum width=6.15cm,minimum height=1.30cm,align=center,font=\scriptsize]
 at (11.05,4.20)
 {\textbf{resolved sector}\\ corona and far region, explicit description\\
  universal state, purified by $\mathfrak K$};
\node[draw=gethRose,rounded corners,fill=gethRose!6,
 minimum width=6.15cm,minimum height=1.30cm,align=center,font=\scriptsize]
 at (11.05,1.30)
 {\textbf{black-hole sector}\\ AdS$_2$ throat and interior, JT gravity + matter\\
  carries the microstate, with $\mathfrak L$};
\draw[<->,thick,gethInk] (11.05,3.50)--(11.05,2.00);
\node[anchor=west,align=left,font=\scriptsize] at (11.22,2.75)
 {mutual effective-metric\\ coupling at the JT cutoff};
\node[anchor=east,align=right,font=\scriptsize,text=gethMuted] at (10.88,2.75)
 {to be\\ derived};
\node[font=\scriptsize,text=gethMuted] at (11.05,.28)
 {a closed system with a conserved stress tensor};
\end{tikzpicture}
\caption{Semiholography from the corona--buffer--interior split.
(a) Near extremality, a long AdS$_2\times S^1$ throat develops in front
of the horizon $H$, described by JT gravity coupled to
matter~\cite{GhoshMaxfieldTuriaci2020}. We propose that the buffer
factor $\mathfrak L$, which purifies the interior, sits at the JT
cutoff (shaded), the natural place for the semiholographic cut.
(b) The resulting resolved and black-hole sectors, coupled through
mutual effective metrics. The coupling scheme still has to be derived.
The geometry is schematic.}
\label{fig:discussion-semiholography}
\end{figure}

The remaining issue is where to place the cut. In general, $\mathfrak K$ and
$\mathfrak L$ are factors of the same buffer rather than spatial layers.
Near extremality, however, $\mathfrak L$ acquires a natural location. A
near-extremal rotating BTZ black hole develops a long near-horizon
throat with nearly AdS$_2\times S^1$ geometry. Its strongly coupled
dynamics is captured by the Schwarzian theory, that is, by JT gravity
coupled to a U(1) field and to matter, and it is matched to the
AdS$_3$ region through an effective
cutoff~\cite{GhoshMaxfieldTuriaci2020,Turiaci2023NearExtremal}. We
propose that the buffer factor purifying the interior lives at this JT
cutoff, which is then the natural place for the semiholographic cut
(Fig.~\ref{fig:discussion-semiholography}). The near-extremal microstate
models discussed above, in which AdS$_2$ throats interact with
gravitational hair that carries information outside the horizon,
illustrate this structure
dynamically~\cite{KibeMukhopadhyaySolovievSwain2020,
KibeMondkarMukhopadhyaySwain2023}. The coupling scheme itself, however,
has so far been postulated rather than derived. The split described
here, together with the Ward-identity-preserving metric redefinitions of
highly efficient RG, of which the mutual effective-metric coupling is
the two-sector version, is the natural starting point for a derivation.

This brings us back to the thermalization problem with which we began,
but now the black-hole sector can exchange information with a physical
observer. The appropriate shell is defined by the full coupled theory, so the
marginal state of the strongly interacting sector need not be confined
to a sharp energy shell of its isolated Hamiltonian.
G-ETH formulated in this joint
shell would quantify what the resolved sector can learn about the
microscopic state. In particular, it would bound the microstate
dependence of the coarse-grained single-trace stress tensor that
enters the effective-metric coupling. The hybrid thermalization
dynamics then provides a setting in which to follow both the approach
to equilibrium and the transfer of information between the sectors.
As information becomes accessible to the resolved sector, regions
that previously hid it may cease to do so. Understanding this
evolution of the forgetting domains could connect semiholography
to islands and the Page
curve~\cite{Penington2019,AlmheiriEngelhardtMarolfMaxfield2019,
AlmheiriMahajanMaldacenaZhao2020}.

\subsection*{Three outstanding problems}

We close with three problems that G-ETH brings into focus. The first is
chaos. Black holes saturate the bound $\lambda_L\le2\pi/\beta$ on the
growth of out-of-time-order correlators~\cite{MaldacenaShenkerStanford}.
In ETH, this bound is tied to the high-frequency decay of the
off-diagonal envelope and to correlations among off-diagonal matrix
elements beyond their
variance~\cite{MurthySrednicki2019Chaos,FoiniKurchan,PappalardiFoiniKurchan}.
Deriving maximal chaos from G-ETH would require extending its regional
statements from kernels to these higher correlations, and explaining why
the geometry that organizes forgetting also saturates the bound. 

The second is the interior. Common purification identifies the buffer factor
that purifies the interior, but not how interior operators are
represented on it, nor how this representation relates to
state-dependent reconstruction~\cite{PapadodimasRaju2014,
KibeMandayamMukhopadhyayReview}. 

The third, and perhaps the deepest, is
dynamical. A single-sided black hole formed by collapse is not an energy
eigenstate, and once coupled to a bath, for instance semiholographically,
it radiates. Do the infalling and radiated quantum fields get absorbed
into the regional universality of G-ETH, so that over a Page time the
black hole and its radiation come to look like a typical state of a
shell~\cite{PageInformation1993,Penington2019,
AlmheiriEngelhardtMarolfMaxfield2019,AlmheiriMahajanMaldacenaZhao2020}?
We believe this question requires numerical simulations. Effects that
are small at any moment accumulate over times that grow with the
entropy, so no fixed order of the semiclassical expansion controls the
state. The quantum extremal surface prescription yields fine-grained
entropies, not the real-time state. And typicality emerges through
dephasing among exponentially many eigenstates, beyond the reach of any
single saddle. Finite-$N$ models with an explicit black-hole sector,
such as the microstate and semiholographic models discussed
above~\cite{KibeMondkarMukhopadhyaySwain2023,MitraEtAl2026}, offer a
tractable setting in which this merger can be followed in real time.

\begin{acknowledgments}
AC appreciates the warm hospitality extended by AM and Instituto de F\'{\i}sica, Pontificia Universidad Cat\'{o}lica de Valpara\'{\i}so, Chile, and also the support from AM's FONDECYT grant mentioned below. TK is supported by a Simons Foundation fellowship through the Targeted Grant to Instituto Balseiro. AM acknowledges support from  FONDECYT regular grant no. 1240955 of La Agencia Nacional de Investigaci\'{o}n y Desarrollo (ANID), Chile.

During the preparation of this manuscript, the authors used LLMs to assist with drafting and editing, improving technical arguments, and making figures. Every mathematical and physical statement has been independently checked by the authors who take full responsibility for every part of this manuscript.
\end{acknowledgments}


\appendix

\section{HRT comparisons and erasure proofs}
\label{app:erasure-geometric-proofs}

This appendix supplies the geometric proofs used in
Sections~\ref{sec:disconnected-erasures} and~\ref{sec:maximum-erasure}.
We first justify the classification of HRT candidates and the
recursion that compares all allowed pairings of boundary endpoints.
The classification also explains the counting of curves in the
proof of the balanced gap hierarchy in
Theorem~\ref{thm:notes-maxmin}. We then show how erasing additional
short intervals relates the optima for exactly and at most $m$ gaps,
and why the retained length cannot approach zero at fixed $m$.
Finally, we complete the derivation of the Hausdorff dimension of
the limiting retained set.

Throughout, we use the assumptions stated with the corresponding
results in the main text. In particular, an anchored curve with a
boundary span of length $x$ contributes $s_0(x)$ when it is chosen
to be shortest in that class. The geometric comparisons are made on
a static RT slice or on the appropriate minimizing achronal slice
of a valid maximin construction. The boundary arguments relating the
local entropy deficit to further erasures are given in
Section~\ref{sec:erasures-fragmented-support}.

\subsection{Why minimizing curves do not cross}
\label{app:erasure-noncrossing}

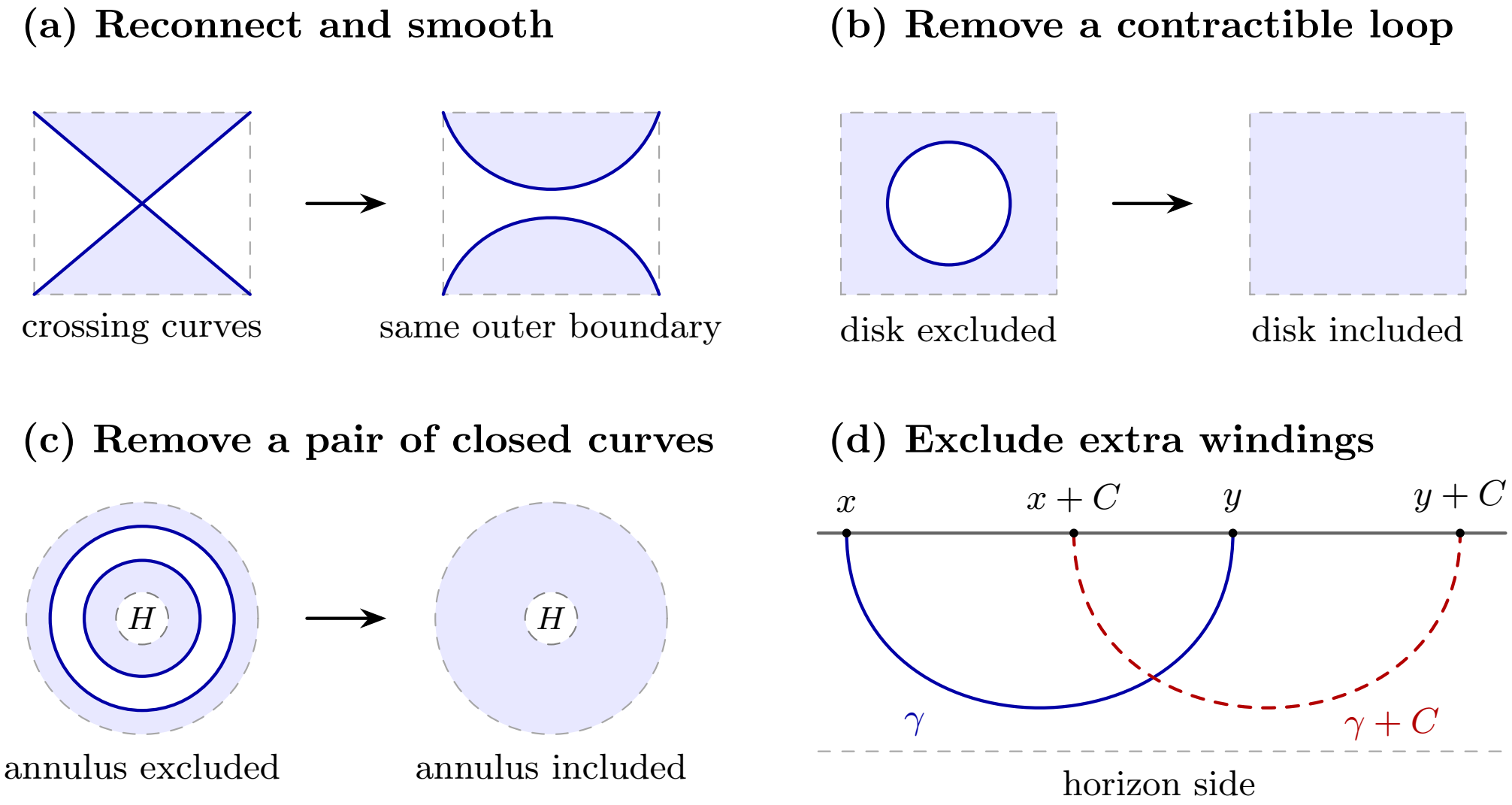
\begin{figure}[t]
 \centering
 \begin{tikzpicture}[x=1cm,y=1cm,font=\footnotesize,>=Stealth,
  line cap=round,line join=round]
  \path[use as bounding box] (0,-6.8) rectangle (13.45,.65);
  \node[anchor=west,font=\bfseries\small] at (0,.45)
   {(a) Reconnect and smooth};
  \fill[blue!9] (.25,-.3)--(2.15,-.3)--(1.2,-1.1)--cycle;
  \fill[blue!9] (.25,-1.9)--(2.15,-1.9)--(1.2,-1.1)--cycle;
  \draw[black!35,dashed] (.25,-1.9) rectangle (2.15,-.3);
  \draw[blue!65!black,thick] (.25,-.3)--(2.15,-1.9);
  \draw[blue!65!black,thick] (.25,-1.9)--(2.15,-.3);
  \draw[->,thick] (2.65,-1.1)--(3.35,-1.1);
  \fill[blue!9] (3.85,-.3)--(5.75,-.3)
   .. controls (5.45,-1.2) and (4.15,-1.2) .. (3.85,-.3);
  \fill[blue!9] (3.85,-1.9)--(5.75,-1.9)
   .. controls (5.45,-1.0) and (4.15,-1.0) .. (3.85,-1.9);
  \draw[black!35,dashed] (3.85,-1.9) rectangle (5.75,-.3);
  \draw[blue!65!black,thick] (3.85,-.3)
   .. controls (4.15,-1.2) and (5.45,-1.2) .. (5.75,-.3);
  \draw[blue!65!black,thick] (3.85,-1.9)
   .. controls (4.15,-1.0) and (5.45,-1.0) .. (5.75,-1.9);
  \node at (1.2,-2.2) {crossing curves};
  \node at (4.8,-2.2) {same outer boundary};
  \begin{scope}[xshift=7.1cm]
   \node[anchor=west,font=\bfseries\small] at (0,.45)
    {(b) Remove a contractible loop};
   \fill[blue!9] (.25,-1.9) rectangle (2.15,-.3);
   \fill[white] (1.2,-1.1) circle (.54);
   \draw[blue!65!black,thick] (1.2,-1.1) circle (.54);
   \draw[black!35,dashed] (.25,-1.9) rectangle (2.15,-.3);
   \draw[->,thick] (2.65,-1.1)--(3.35,-1.1);
   \fill[blue!9] (3.85,-1.9) rectangle (5.75,-.3);
   \draw[black!35,dashed] (3.85,-1.9) rectangle (5.75,-.3);
   \node at (1.2,-2.2) {disk excluded};
   \node at (4.8,-2.2) {disk included};
  \end{scope}
  \begin{scope}[yshift=-3.65cm]
   \node[anchor=west,font=\bfseries\small] at (0,.45)
    {(c) Remove a pair of closed curves};
   \foreach \x in {1.2,4.8}{
    \fill[blue!9] (\x,-1.1) circle (1.02);
    \draw[black!35,dashed] (\x,-1.1) circle (1.02);
   }
   \fill[white] (1.2,-1.1) circle (.81);
   \fill[blue!9] (1.2,-1.1) circle (.51);
   \draw[blue!65!black,thick] (1.2,-1.1) circle (.81);
   \draw[blue!65!black,thick] (1.2,-1.1) circle (.51);
   \foreach \x in {1.2,4.8}{
    \fill[white] (\x,-1.1) circle (.23);
    \draw[black!50,dashed] (\x,-1.1) circle (.23);
    \node[font=\scriptsize] at (\x,-1.1) {$H$};
   }
   \draw[->,thick] (2.65,-1.1)--(3.35,-1.1);
   \node at (1.2,-2.4) {annulus excluded};
   \node at (4.8,-2.4) {annulus included};
  \end{scope}
  \begin{scope}[xshift=7.1cm,yshift=-3.65cm]
   \node[anchor=west,font=\bfseries\small] at (0,.45)
    {(d) Exclude extra windings};
   \draw[black!60,thick] (.05,-.35)--(6.1,-.35);
   \draw[black!35,dashed] (.05,-2.27)--(6.1,-2.27);
   \draw[blue!65!black,thick] (.3,-.35)
    .. controls (.3,-2.4) and (3.7,-2.4) .. (3.7,-.35);
   \draw[red!70!black,thick,dashed] (2.3,-.35)
    .. controls (2.3,-2.4) and (5.7,-2.4) .. (5.7,-.35);
   \foreach \x/\lab in {.3/x,2.3/{x+C},3.7/y,5.7/{y+C}}{
    \fill (\x,-.35) circle (1.1pt);
    \node[above] at (\x,-.3) {$\lab$};
   }
   \node[blue!65!black] at (.9,-2.03) {$\gamma$};
   \node[red!70!black] at (5.1,-2.03) {$\gamma+C$};
   \node at (3.05,-2.55) {horizon side};
  \end{scope}
 \end{tikzpicture}
 \caption{Why the classification of HRT candidates in
 Section~\ref{sec:erasures-planar-channels} is sufficient.
 The shaded part denotes the bulk homology region.
 (a) Reconnection leaves its boundary outside the indicated
 neighborhood unchanged, and smoothing shortens the curves.
 (b,c) Including an excluded disk or annulus removes its boundary
 curves without changing the boundary region $Z$. Conversely,
 a disk or annulus that is included can be excluded to remove
 the same curves. (d) In the covering strip, the endpoints of
 a curve and its translated copy alternate when $y-x>C$, since
 $x<x+C<y<y+C$. The curves must then intersect, giving a
 self-intersection on the annulus. All comparisons are made on
 a slice, and the curves obtained by reconnection need not be
 extremal.}
 \label{fig:erasures-topological-reductions}
\end{figure}

Let us prove Proposition~\ref{thm:achronal-noncrossing}.
Suppose that two curves intersect on the minimizing slice. We can
cut the curves near the intersection and reconnect them so that the
boundary of the homology region outside this neighborhood remains
unchanged; see panel~(a) of
Fig.~\ref{fig:erasures-topological-reductions}. Reconnection does
not change the total length, but smoothing the resulting corners
strictly decreases it. Thus the original configuration cannot be
minimal~\cite{HeadrickTakayanagiSSA}.

The same argument rules out self-intersections. We will also use it
when constructing comparison surfaces. If a collection of comparison
curves intersects, we can remove the intersections without increasing
the total length or changing the prescribed boundary region. Its
length therefore gives an upper bound on the minimum on that slice.
The comparison curves need not themselves be extremal. In the
covariant problem, however, the comparison must be made on the
appropriate minimizing slice of a valid maximin
construction~\cite{WallMaximin}. Each comparison below invokes the
minimality of the HRT surface of one region, and we make it on the
maximin slice $\Sigma$ of that region.
For a prescribed span we use the representatives
specified in Section~\ref{sec:erasures-planar-channels}.
Reconnecting them on $\Sigma$ gives the required comparison
even when the original extremal curves do not lie on a common
slice, as can happen in rotating BTZ.

\subsection{Closed components and extra winding}
\label{app:erasure-annular-reductions}

Let $Z$ be a union of $m$ boundary intervals. Its $2m$ endpoints
must be paired by $m$ anchored curves. A candidate surface can also
contain closed curves. To see which of these can occur in a minimum,
recall that we can change the homology region in the bulk while
leaving its prescribed boundary part $Z$ unchanged.

A contractible closed curve encloses a disk. Choose an innermost such
curve, so that there are no other surface components inside the disk.
If the disk is excluded from the homology region, include it, and if
it is included, exclude it. In either case the closed curve is no
longer part of the boundary of the homology region, and the total
length decreases. Panel~(b) of
Fig.~\ref{fig:erasures-topological-reductions} illustrates the first
possibility. Note that we are changing the homology region, not the
spacetime geometry.

Similarly, two neighboring closed curves surrounding the horizon
bound an annulus with no other surface component inside it. Including
or excluding the annulus removes both curves, as illustrated in
panel~(c) of Fig.~\ref{fig:erasures-topological-reductions}.
Thus a minimum contains at most one closed curve surrounding the
horizon. Under our assumptions about the black-hole exterior, the
shortest curve in this homology class is $H$. We are left with two
possibilities: a surface excluding the horizon, or a surface containing
$H$ in addition to the anchored curves.

An anchored curve with additional winding must intersect itself.
To see this, unwrap the annulus into a strip. If a lift of the curve
joins $x$ to $y$ with $y-x>C$, its endpoints alternate with those of
its translate by one circumference:
\[
 x<x+C<y<y+C.
\]
The two curves must intersect, as shown in panel~(d) of
Fig.~\ref{fig:erasures-topological-reductions}. After identifying the
points of the strip periodically, this becomes a self-intersection
of the original curve. The same argument applies to the opposite
orientation. The boundary span of a minimizing anchored curve must
therefore have length less than $C$. Together with the noncrossing
property, this justifies the classification into the horizon-containing
and horizon-excluding sectors in Eq.~\eqref{eq:erasures-two-sectors}.

\subsection{Why the endpoint enumeration is complete}
\label{app:erasure-pairing-completeness}

In a horizon-excluding candidate, each anchored curve and its
boundary span enclose a bulk disk. As explained in
Section~\ref{sec:erasures-planar-channels}, these disks are disjoint
or nested. Starting from the horizon side, crossing a curve takes
us alternately into and out of the homology region. In panel~(a)
of Fig.~\ref{fig:erasures-nested-regions}, $Z_1$ and $Z_3$ therefore
meet one connected component of the homology region, while $Z_2$
meets another. All three intervals nevertheless belong to the
boundary span of the same outermost curve.

The boundary span of each outermost curve contains a group of
consecutive intervals of $Z$. If the group contains $k$ intervals,
it has $2k$ endpoints. The outermost curve uses two of them, so the
disk it bounds contains exactly $k-1$ further curves, irrespective
of how these curves are nested. In particular, for balanced retained
intervals of length $a$ separated by gaps of length $g$, this boundary
span has length $ka+(k-1)g=a+(k-1)p$, where $p=a+g$; see panel~(b)
of Fig.~\ref{fig:erasures-nested-regions}. This is the count used
in the proof of Theorem~\ref{thm:notes-maxmin}.

At least one interval in the complement of $Z$ lies outside the
boundary spans of all the outermost curves. Cut the boundary circle
in such an interval and order the endpoints as $x_1<\cdots<x_{2m}$,
starting at an interval of $Z$. The curves then give a noncrossing
pairing of the ordered endpoints. Conversely, each such pairing
determines the homology region by the alternating assignment
explained above. For every prescribed boundary span, choose a shortest
curve. The reconnection argument allows these curves to be chosen
without crossings.

Every horizon-excluding minimum admits at least one such cut.
Enumerating all noncrossing pairings for a cut in each complementary
interval therefore includes every minimum. Some candidates may be
counted more than once, but this does not affect the result.
This proves the completeness of the classification used in
Eq.~\eqref{eq:global-pairing-recursion}. The endpoints are held fixed
in this comparison; their positions can then be varied to maximize
the total erased length.

\subsection{The complete endpoint-pairing recursion}
\label{app:erasure-pairing-algorithm}

The classification above reduces the HRT comparison at fixed
endpoints to a finite problem. Let $Z$ consist of $m$ intervals.
Cut the circle in one of the complementary intervals and order the
endpoints as $x_1<\cdots<x_{2m}$. For a range with an even number
of endpoints, let $W_{ij}$ be the minimum entropy contribution
among the noncrossing pairings of $x_i,\ldots,x_j$, excluding the
horizon. We set $W_{ij}=0$ for an empty range. Once we choose the
partner of the first endpoint, the endpoints between this pair and
those to its right can be paired independently. This gives the
following recursion.

\begin{theorem}[Comparing all noncrossing HRT candidates]
\label{thm:global-pairing}
For resolved endpoints in the annular entropy description,
\begin{align}
 W_{ij}&=\min_{k=i+1,i+3,\ldots,j}
 \{s_0(x_k-x_i)+W_{i+1,k-1}+W_{k+1,j}\},
 \label{eq:global-pairing-recursion}\\
 F_Z&=\min_{\text{complementary cuts}}W_{1,2m}.
 \label{eq:appendix-matching-recursion}
\end{align}
Including the horizon-containing candidates and varying the endpoints gives
\begin{equation}
 E_{\le m}^{\max}
 =\sup_{\substack{1\le n\le m,\ g_i,a_i>0\\
                  \sum_i(g_i+a_i)=C\\
                  F_A-F_G\ge S_H^{(0)}}}\sum_i g_i.
 \label{eq:exact-global-erasure}
\end{equation}
At fixed spatial resolution, every erased and retained interval must
be longer than the resolution scale. In taking the continuum supremum,
we remove the regulator so that every finite configuration remains
resolved, as in Section~\ref{sec:erasures-total}. The same recursion
applies to boundary entropies given by the minimum over these pairings.
\end{theorem}
\begin{proof}
If $x_i$ is paired with $x_k$, the endpoints between them must be
paired among themselves to avoid crossings. The same is true of
the endpoints to the right of $x_k$. Both ranges must contain an
even number of endpoints, which explains why
$k=i+1,i+3,\ldots,j$. The minimum contributions from these two ranges
add to $s_0(x_k-x_i)$, the contribution of the curve joining $x_i$
to $x_k$. Applying this argument recursively gives all noncrossing
pairings and no crossing ones.

As shown in Appendix~\ref{app:erasure-pairing-completeness}, taking
the minimum over all complementary cuts gives the minimum over the
horizon-excluding sector. Including the horizon-containing sector
through Eq.~\eqref{eq:erasures-two-sectors} gives the condition
$F_A-F_G\ge S_H^{(0)}$ for geometric erasability. Maximizing the
erased length over the endpoint positions and over the number of
gaps then gives Eq.~\eqref{eq:exact-global-erasure}.
\end{proof}
The pairing recursion tests a specified arrangement of endpoints,
as in Table~\ref{tab:appendix-constructions}. The length recursion of
Theorems~\ref{thm:local-price-recursion-new} and~\ref{thm:global-family}
optimizes over their positions.

\paragraph{The two-interval comparison at the transition.}
We can check Eq.~\eqref{eq:boundary-two-interval-split} directly,
including when the initial interval admits two minimizing surfaces.
Use the lengths $u,x,v$ of Section~\ref{sec:erasures-fragmented-support}
and let $w=C-\ell$, where $\ell=u+x+v\le\ell_0$. Abbreviate
$s_0$ by $s$ and $S_H^{(0)}$ by $h$. The three horizon-excluding
costs for $U\cup V$ are
\[
 s(u)+s(v),\qquad s(\ell)+s(x),\qquad s(C-x)+s(w).
\]
The three costs with the horizon are
\[
 h+s(x)+s(w),\quad h+s(C-u)+s(v),\quad h+s(C-v)+s(u).
\]
For any $z\le\ell_0$, $h+s(C-z)\ge s(z)$. Hence the first of
the latter three costs is at least $s(\ell)+s(x)$ and the other
two are at least $s(u)+s(v)$. Finally
\[
 s(C-x)+s(w)-s(u)-s(v)
 \ge [s(\ell)-s(u)]+[s(C-x)-s(v)]-h>0 .
\]
The positive length increments sum to $C$, and the mean slope
on each interval exceeds $h/C$ by
Eq.~\eqref{eq:erasures-entropy-assumptions}. This leaves precisely
the two contributions used in the disk rule.

\subsection{Adding short erased intervals}
\label{app:erasure-small-hole}

We first prove Lemma~\ref{lem:small-hole}, which allows us to erase
an additional short interval without losing the fully connected
entanglement wedge of the recovery region. We then use it to compare
the optima for exactly and at most a prescribed number of gaps.
The lemma is also used to establish the sharpness of the ranked
bounds in Section~\ref{sec:erasures-ranked-hierarchy}.
Let $J$ lie strictly inside a retained interval $X$, and shorten $J$
while keeping it away from the endpoints of $X$. All entropy
comparisons are made with the same regulator, which is removed so
that $|J|/\epsilon\to\infty$.

\begin{proof}[Proof of Lemma~\ref{lem:small-hole}]
Among the HRT candidates for $X\setminus J$ containing the geodesic
$\gamma(J)$, the minimum contribution is $S_X^{(0)}+s_0(|J|)$.
Indeed, removing $\gamma(J)$ from such a candidate gives a surface
for $X$. Conversely, adding $\gamma(J)$ to a minimizing surface
for $X$ attains this contribution. The argument also applies when
the minimizing surface for $X$ contains $H$.

There are finitely many noncrossing configurations for the four
endpoints of $X\setminus J$. As $|J|\to0$, the contributions from
configurations not containing $\gamma(J)$ have finite limits after
the common endpoint divergences have been subtracted. Those containing
$\gamma(J)$ have an additional logarithmic term tending to $-\infty$.
For sufficiently short $J$, the latter configurations therefore give
the minimum, and
\[
 S_{X\setminus J}^{(0)}=S_X^{(0)}+s_0(|J|).
\]
Note that this argument compares entropies with the same regulator
and does not require taking $J$ to be smaller than the cutoff.

We now extend the local comparison to the entire recovery region
$A$. Strong subadditivity, in Eq.~\eqref{eq:erasures-split-SSA},
together with the equality just obtained, gives
$S_{A\setminus J}^{(0)}\ge S_A^{(0)}+s_0(|J|)$.
Araki--Lieb gives the opposite inequality, so equality holds.
Adding $\gamma(J)$ to the original minimizing surface for $A$
attains this entropy. The new surface consists of the horizon and
the individual geodesics associated with the erased intervals.
Hence $A\setminus J$ still has an FCEW.
If a horizon-excluding candidate for the enlarged erased region had
a smaller contribution than the individual geodesics, adding $H$
would contradict the minimality of the surface for $A\setminus J$.
\end{proof}

\paragraph{Exactly and at most a fixed number of gaps.}
\label{app:erasure-fixed-number}

Compression can reduce the number of erased intervals.
Lemma~\ref{lem:small-hole} allows us to restore their prescribed
number by erasing additional short intervals from the recovery region.
In the continuum limit, these intervals can shrink to zero while
remaining much longer than the regulator.

\begin{proof}[Proof of Corollary~\ref{cor:exact-atmost}]
Choose a configuration approaching the supremum $E_{\le m}^{\rm FC}$.
If it has fewer than $m$ gaps, use Lemma~\ref{lem:small-hole} to erase
the requisite number of additional intervals. Their total length can
be arbitrarily small, and the recovery region retains a fully connected
entanglement wedge. Thus
$E_m^{\rm FC}\ge E_{\le m}^{\rm FC}=E_{\le m}^{\max}$, where the
equality follows from Eq.~\eqref{eq:erasures-total-FC}. By definition,
\[
 E_m^{\rm FC}\le E_m^{\rm AL}\le E_{\le m}^{\max}.
\]
This proves Eq.~\eqref{eq:Emax-exact-atmost}. The equality for at most
$m$ gaps follows from compression alone and remains valid at fixed
spatial resolution, provided all the resulting intervals and
separations remain resolved.
\end{proof}
Note that we restore the number of gaps by erasing short intervals
from the recovery region, not by restoring short retained intervals
within existing gaps. The latter operation need not preserve the
FCEW of the recovery region.

\subsection{Why a fixed number of gaps leaves a positive length}
\label{app:erasure-positive-price}

Every configuration with finitely many resolved gaps has positive
retained length. To prove Corollary~\ref{prop:finite-component-price},
we must also rule out a sequence of geometrically erasable regions
with a fixed number of gaps for which the retained length tends to
zero.

\begin{proof}[Proof of Corollary~\ref{prop:finite-component-price}]
Suppose such a sequence exists with at most $m$ gaps. By compression,
we can take every recovery region in the sequence to have a fully
connected entanglement wedge, without increasing the retained length.
Pass to a subsequence with a fixed number of gaps on which all gap
lengths converge. The sum of their limiting lengths is $C$. Each
length is bounded by $L_1<C/2$, so at least two gaps have positive
limiting lengths.

Among the gaps with positive limiting lengths, choose two consecutive
ones, of lengths $g,h$. The separation $\xi$ between them includes
retained intervals and possibly gaps whose lengths tend to zero.
Both contributions vanish in the limit, so $\xi\to0$ while $g,h$
approach positive values. Restoring every other erased interval
preserves the FCEW of the recovery
region by Theorem~\ref{thm:FCEW-heredity}. The individual geodesics
of the two remaining gaps must therefore have no greater total
contribution than the alternative consisting of a geodesic with
boundary span of length $g+\xi+h$, together with a geodesic
anchored at the endpoints of the intervening interval:
\[
 s_0(g)+s_0(h)\le s_0(g+\xi+h)+s_0(\xi).
\]
After cancelling the common regulator terms, the left side has a
finite limit, whereas the logarithmic behavior of $s_0(\xi)$ makes
the right side tend to $-\infty$. The alternative would therefore
have a smaller entropy contribution, contradicting minimality.
This proves a strictly positive lower bound on the retained length
at fixed $m$.
\end{proof}

\subsection{The dimension of the limiting retained set}
\label{app:erasure-fractal-dimension}

Theorem~\ref{thm:fractal-erasure} establishes the limiting ratio
of the lengths in successive generations and shows that the total
retained length tends to zero. To compute the Hausdorff dimension,
let $r=\sqrt2-1$ and let $\ell_n$ be the common length of the $2^n$
intervals retained at generation $n$. Since
$\ell_{n+1}/\ell_n\to r$,
\[
 \log\ell_n=n\log r+o(n).
\]
At sufficiently late generations, the central erased interval
occupies a fraction of the original interval bounded away from
zero. Thus the separation of the two retained intervals is at least
a fixed positive fraction of the length before erasure.

For $d>d_H=\log2/|\log r|$, the generation-$n$ intervals cover the
limiting set, and the sum of the $d$th powers of their lengths is
\[
 2^n\ell_n^d
 =\exp\{n(\log2+d\log r)+o(n)\}\longrightarrow0.
\]
Since $\ell_n\to0$, the Hausdorff dimension is at most $d_H$.

To obtain the opposite bound, assign a probability measure to the
limiting set by giving each of the two retained intervals half the
probability of the interval from which it was obtained. Every
interval at generation $n$ has probability $2^{-n}$. Consider any
test interval of small length $a$, and choose $n$ so that
$\ell_n\le a<\ell_{n-1}$. Since $\ell_n/\ell_{n-1}$ stays bounded
away from zero, $a/\ell_n$ is uniformly bounded. Furthermore, the
separations between the generation-$n$ intervals are bounded below
by a fixed positive multiple of $\ell_n$. A test interval of length
$a$ can therefore intersect at most $M$ of these intervals, with
$M$ independent of $n$, and has probability at most $M2^{-n}$.
For any $d<d_H$, we have $2^{-n}/\ell_n^d\to0$. Since $\ell_n\le a$,
the probability of the test interval is bounded by $C_d a^d$, with
$C_d$ independent of the interval. By the mass-distribution principle,
the Hausdorff dimension is at least $d$. Taking $d\uparrow d_H$
completes the proof.

The argument requires only the limiting ratio and the lower bound
on the relative separation of the intervals, not exact self-similarity
at finite length. For BTZ, Appendix~\ref{app:btz-cutoff} establishes
the stronger result $\ell_n/r^n\to\ell_*>0$ and uses it to determine
how far the construction can proceed at fixed spatial resolution.

\section{BTZ formulas and numerical checks}
\label{app:entropy-BTZ}

Here we give explicit formulas for the successive erasures of
Section~\ref{sec:maximum-erasure} in the BTZ geometry. We first
consider the symmetric construction, obtaining the total retained
length and its dependence on spatial resolution. We then express
the optimization allowing unequal retained lengths at each step as
a one-variable recursion. Finally, we compare the total erased length
in explicit recursive and balanced configurations. In the nonrotating
case we use $\mu=\pi/\beta$, and all entropy comparisons use the
same boundary regulator.

\subsection{Symmetric recursive splits}
\label{app:btz-symmetric-splits}

Let us erase a central interval of length $h(\ell)$ from an interval
of length $\ell$, leaving two intervals of equal length $u=(\ell-h)/2$.
Equality of the two HRT contributions in
Eq.~\eqref{eq:erasures-symmetric-BTZ-split} gives
\cite{AgeevUberholography,BhattacharjeeNaskar}
\begin{equation}
 h(\ell)=\frac1\mu
 \log\!\left[
 \frac{\cosh(\mu\ell)+3\sinh(\mu\ell)}
      {1+2\sqrt2\,\sinh(\mu\ell)}\right].
 \label{eq:appendix-BTZ-symmetric}
\end{equation}
To obtain the formula, substitute $2u=\ell-h$ into the split condition
and solve the resulting quadratic equation for $e^{\mu h}$. The
physical root satisfies $0<h<\ell$.
For the two-gap optimum $x_*=h(C-L_1)$.
To check the small gain in Section~\ref{sec:erasures-two-gap},
put $t=e^{-\mu C}$. Expanding Eqs.~\eqref{eq:btz-hierarchy-nonrotating}
and~\eqref{eq:appendix-BTZ-symmetric} gives
\[
 \mu(L_1-L_2)=\tfrac12 t+O(t^2),\qquad
 \mu(L_1+x_*-2L_2)=\tfrac12 t^2+O(t^3).
\]
This gives the coefficient $2\mu$ multiplying $(L_1-L_2)^2$.

Begin with an erased interval $G_0$ of length $L_{\rm UV}$ and
split every retained interval in this way. After $n$ generations
there have been $N=2^n-1$ additional erasures. The retained region
$A_N$ consists of $m=2^n$ intervals of common length $\ell_n$.
The erased region $G_N=\bar A_N$ also has $m$ components,
including $G_0$. Starting from $\ell_0=C-L_{\rm UV}$,
the iteration gives
\begin{equation}
 \ell_{n+1}=\frac{\ell_n-h(\ell_n)}2,\qquad
 |A_N|=2^n\ell_n,\qquad |G_N|=C-2^n\ell_n.
 \label{eq:appendix-BTZ-iteration}
\end{equation}
The argument in Section~\ref{sec:erasures-fragmented-support}
shows that the horizon-excluding and horizon-containing HRT candidates
for $A_N$ both remain minimal after every finite number of splits.
Thus each stage lies at the transition between these two phases.

\subsection{Retained length at finite spatial resolution}
\label{app:btz-cutoff}

We now prove the BTZ estimates in
Eqs.~\eqref{eq:appendix-Cantor-scaling} and~\eqref{eq:appendix-Cantor-cutoff}.
Let us write $r=\sqrt2-1$. Expanding Eq.~\eqref{eq:appendix-BTZ-symmetric}
at short distances gives
\[
 h(\ell)=r^2\ell+O(\mu^2\ell^3),\qquad
 \frac{\ell_{n+1}}{r\ell_n}=1+O(\mu^2\ell_n^2).
\]
Since $\ell_{n+1}<\ell_n/2$, the series $\sum_n\mu^2\ell_n^2$
converges. The product of the positive factors
$\ell_{n+1}/(r\ell_n)$ therefore converges to a nonzero limit.
Since $\ell_n/r^n$ equals $\ell_0$ times the product of the first
$n$ factors, we obtain
\[
 \ell_*=\lim_{n\to\infty}\frac{\ell_n}{r^n}>0,\qquad
 |A_N|\sim\ell_*(2r)^n=\ell_*m^{-\alpha},\qquad
 \alpha=\frac{\log(1+\sqrt2)}{\log2}-1.
\]
The value of $\ell_*$ depends on the entire iteration, including the
initial generations for which the temperature is important. The
exponent, on the other hand, is fixed by the short-distance ratio
$r$ and is independent of temperature.

Let us now impose a minimum resolved length $\ell_{\min}\gg\epsilon$
on both retained and erased intervals. Each interval erased at
generation $n$ has length
\[
 h(\ell_{n-1})\sim r^2\ell_{n-1}\sim r\ell_n.
\]
It is shorter than the two intervals left on either side and thus
reaches $\ell_{\min}$ first. Intervals erased in earlier generations are
larger once the iteration has reached the short-distance regime.
The finitely many generations before this regime do not affect the
asymptotics as $\ell_{\min}\to0$. The last generation that can be resolved
satisfies $\ell_* r^{n+1}\asymp\ell_{\min}$. With
$d_H=\log2/|\log r|$, this gives
\[
 2^n\asymp(\ell_*/\ell_{\min})^{d_H},\qquad
 2^n\ell_n\asymp\ell_*^{d_H}\ell_{\min}^{1-d_H}.
\]
Here $\asymp$ allows multiplicative constants independent of
$\ell_{\min}$, including those due to stopping at an integer generation.
These estimates concern the symmetric construction, not the optimum
over all possible arrangements. The regulator is removed with
$\epsilon/\ell_{\min}\to0$, so all intervals remain longer than the cutoff.

\subsection{Unequal splits and the one-variable recursion}
\label{app:btz-recursion}

To find the global optimum we must allow unequal splits and
vary the number of further erasures on either side.
Theorem~\ref{thm:global-family} permits us to impose equality
at each split. It is useful to check also the stronger assumptions
of Appendix~\ref{app:recursion-contraction}, which allow us to
compare constructions at different length scales.

For rotating BTZ the connected-geodesic contribution is
\begin{equation}
 s_0(x)=\frac c6\log\prod_{\sigma=\pm}
          \frac{\sinh(\mu_\sigma x)}{\mu_\sigma\epsilon},\qquad
 S_H^{(0)}=\frac{cC}{6}(\mu_++\mu_-).
  \label{eq:btz-rotating-cost}
\end{equation}
Here $\mu_\pm=\pi/\beta_\pm>0$, where $\beta_\pm$ are the chiral
inverse temperatures, and $\rho_H=S_H^{(0)}/C$. The function $s_0$
satisfies the assumptions of Eq.~\eqref{eq:erasures-entropy-assumptions}:
\[
 s_0'(x)=\frac c6\sum_\sigma\mu_\sigma\coth(\mu_\sigma x)>\rho_H,
 \qquad
 s_0''(x)=-\frac c6\sum_\sigma\mu_\sigma^2
                      \operatorname{csch}^2(\mu_\sigma x)<0.
\]
The function $q(x)=x s_0'(x)$ is nondecreasing and convex because,
for $z>0$,
\[
 (z\coth z)'=\coth z-z\operatorname{csch}^2z>0,\qquad
 (z\coth z)''=2\operatorname{csch}^2z\,(z\coth z-1)>0.
\]
Let $\ell$ be the parent length, $x$ the erased length and
$u,v$ the two retained lengths. At a saturated split,
\[
 \prod_{\sigma=\pm}\sinh(\mu_\sigma\ell)\sinh(\mu_\sigma x)
 =\prod_{\sigma=\pm}\sinh(\mu_\sigma u)\sinh(\mu_\sigma v),
 \qquad u+x+v=\ell.
\]

For nonrotating BTZ, let us set
$z=e^{2\mu\ell}$, $z_u=e^{2\mu u}$ and $z_v=e^{2\mu v}$.
Solving this equality for the second retained length gives
\begin{equation}
 z_v=\mathcal D_z(z_u)
     =\frac{z(z_u+z-2)}{2z_uz-z_u-z},\qquad 1<z_u<z.
 \label{eq:btz-D-map}
\end{equation}
On this range $z_v>1$ and $z_uz_v<z$, so $u,v,x$ are all positive.
Recall that $\mathcal P_m(\ell)$ is the infimum of the total retained
length obtained by successive erasures leaving $m$ intervals. Define
\[
 Q_m(z)=\exp[2\mu\mathcal P_m((\log z)/(2\mu))].
\]
The recursion in Eq.~\eqref{eq:erasures-family-recursion} then becomes
\begin{equation}
 Q_1(z)=z,\qquad
 Q_m(z)=\min_{1\le k<m}\inf_{1<z_u<z}
          Q_k(z_u)Q_{m-k}(\mathcal D_z(z_u)).
 \label{eq:btz-Q-recursion}
\end{equation}
The initial interval has
$z_0=e^{2\mu(C-L_1)}=(e^{2\mu C}+1)/2$. Hence
\begin{equation}
 E_{\le m}^{\max}=C-\frac{\log Q_m(z_0)}{2\mu}.
 \label{eq:btz-tree-erasure}
\end{equation}
This is the unrestricted maximum for every finite $m$ by
Theorem~\ref{thm:global-family}. A numerical implementation must
compare all local minima and the limiting values as $z_u\downarrow1$
and $z_u\uparrow z$. A single golden-section search is not sufficient
to establish global optimality unless unimodality has been proved
separately.

\subsection{Numerical checks}
\label{app:btz-numerics}

Recall that $F_G$ and $F_A$ are the minimum entropy contributions
from horizon-excluding candidates for $G$ and $A$, respectively.
For each fixed arrangement of endpoints, we compute them using the
recursion in Appendix~\ref{app:erasure-pairing-algorithm}. We then
include the horizon-containing candidates through
Eq.~\eqref{eq:erasures-two-sectors}. This compares all HRT
candidates for the chosen endpoints. Optimizing the positions
requires the additional minimization in Eq.~\eqref{eq:btz-Q-recursion}.

Table~\ref{tab:appendix-constructions} compares balanced configurations
with successive symmetric erasures at $\mu C=6$. The balanced column uses
Eq.~\eqref{eq:btz-hierarchy-nonrotating}. The last column uses
Eq.~\eqref{eq:appendix-BTZ-iteration}. For these symmetric splits
the surface comparison verifies $F_G=\sum_i s_0(g_i)$ and
$F_A=S_H^{(0)}+F_G$ to numerical precision. For the displayed
cases with $m>1$, the central erasures give more total length
than the balanced gaps. For $m=1,2$ they attain the maximum.
For $m=4,8$ we have evaluated only the specified arrangements,
so both entries give lower bounds.

\begin{table}[htbp]
 \centering
 \begin{tabular}{c@{\qquad}c@{\qquad}c}
  \hline
  $m$ & Equal spacing, $\mu mL_m$
      & Symmetric splits, $\mu|G|$\\
  \hline
  $1$ & $0.346571$ & $0.346571$\\
  $2$ & $0.690671$ & $0.690675$\\
  $4$ & $1.289120$ & $1.291257$\\
  $8$ & $1.966936$ & $2.019195$\\
  \hline
 \end{tabular}
 \caption{Two explicit erasure constructions for $\mu C=6$.
 The last column uses central splits for $n$ generations,
 with $m=2^n$, and includes the initial gap $g_0=L_{\rm UV}$.
 The minimization over unequal splits is left out of this table.}
 \label{tab:appendix-constructions}
\end{table}

\section{Properties of recursive erasure}
\label{app:geometric-completion}
\label{app:family-bellman}

In Section~\ref{sec:constructive-bellman}, we minimize the retained
length obtainable by successive erasures satisfying the local entropy
condition in Eq.~\eqref{eq:erasures-local-split}. Here we establish
several properties that simplify this optimization. Enlarging either
of the two retained intervals preserves the local inequality. With an
additional assumption on the entropy derivative, reducing all lengths
by the same factor also preserves it. This gives an independent
argument for saturation and permits the comparison of different
initial lengths even in the formally extended recursion.
Finally we exhibit admissible configurations outside the recursive
family. Theorem~\ref{thm:global-family} excludes them as maximizers.

\subsection{Enlarging the retained intervals}
\label{app:recursion-enlargement}

Consider an interval from which we erase an interval of length $x$,
leaving two intervals of lengths $u$ and $v$. Let us define
\[
 \Delta(u,x,v)=s_0(u)+s_0(v)-s_0(u+x+v)-s_0(x).
\]
The local entropy condition is $\Delta\ge0$: the nested geodesics
associated with the original and erased intervals must have no
greater entropy contribution than the individual geodesics associated
with the two retained intervals. Note that $\Delta$ compares these
two leading geometric contributions and is not the exact boundary
deficit $\delta_X(J)$.

\begin{proposition}[Preservation of the local entropy condition under enlargement]
\label{prop:local-extension}
Under strict concavity of $s_0$, increasing either $u$ or $v$ while
holding the erased length $x$ fixed preserves $\Delta\ge0$, as long
as all lengths remain in the assumed range.
\end{proposition}
\begin{proof}
By strict concavity, $s_0'$ is strictly decreasing, and hence
\[
 \partial_u\Delta=s_0'(u)-s_0'(u+x+v)>0,\qquad
 \partial_v\Delta=s_0'(v)-s_0'(u+x+v)>0.
\]
Enlarging either retained interval therefore increases $\Delta$.
\end{proof}
This result concerns a single erasure. It does not imply that every
geometrically erasable configuration can be obtained by successive
erasures obeying the disk rule.

\subsection{Rescaling and saturation of the local entropy inequality}
\label{app:recursion-contraction}

To compare different choices of the initial erased length, we use
the same recursion defining $\mathcal P_m(\ell)$ for $0<\ell<C$.
Recall that its geometric interpretation in the main text has been
established for $\ell\le\ell_0=C-L_1$. Here we extend the definition
only for the purpose of comparing the lengths obtained by the recursion.
We retain the assumptions that $s_0$ is increasing and strictly concave,
and consider initial lengths for which the recursive family is nonempty.
The following comparisons are made in the continuum; at fixed spatial
resolution, all the intervals must remain resolved when their lengths
are reduced.

\begin{proposition}[Rescaling and the optimal initial erased length]
\label{lem:general-scale-contraction}
\label{cor:price-monotone}
\label{prop:general-node-saturation}
\label{prop:general-root-saturation}
Suppose also that $q(x)=x s_0'(x)$ is nondecreasing and convex.
If an erasure satisfies the local entropy inequality, multiplying
all its lengths by a common factor $0<t\le1$ preserves that inequality.
For each fixed finite $m$, $\mathcal P_m(\ell)$ is positive and
strictly increasing. In any configuration attaining the infimum,
every erasure with positive lengths saturates the local entropy
inequality. Consequently,
\begin{equation}
 \inf_{0<g\le L_1}\mathcal P_m(C-g)=\mathcal P_m(C-L_1).
 \label{eq:family-root-saturation}
\end{equation}
This comparison concerns the extended recursion. The inclusion of
all geometric maximizers in the recursive family follows separately
from Theorem~\ref{thm:global-family}.
\end{proposition}
\begin{proof}
Let $\ell=u+x+v$. After multiplying all lengths by $t$, the
difference of the two entropy contributions becomes
\[
 \Delta_t=s_0(tu)+s_0(tv)-s_0(t\ell)-s_0(tx).
\]
Differentiating gives
\[
 t\Delta_t'=q(tu)+q(tv)-q(t\ell)-q(tx)\le0.
\]
Indeed, $t\ell\ge\max\{tu,tv\}$ and $t\ell+tx\ge tu+tv$.
Monotonicity and convexity of $q$ then give
$q(t\ell)+q(tx)\ge q(tu)+q(tv)$. Since $\Delta_t$ is nonincreasing
in $t$, reducing $t$ preserves the inequality $\Delta_t\ge0$.
Applying the same rescaling at every stage preserves all the local
entropy inequalities of the construction.

To establish that $\mathcal P_m(\ell)>0$, suppose instead that there
is a sequence of constructions leaving $m$ intervals whose total
length tends to zero. There are only finitely many binary tree shapes
for fixed $m$, so we can pass to a subsequence with the same tree
shape on which all interval lengths converge. Every final retained
interval then has zero limiting length, whereas the initial interval
has length $\ell>0$. Choose an interval at the latest generation
with positive limiting length $\ell_\dagger$. The two retained intervals
obtained from it must have zero limiting lengths, while the erased
interval tends to length $\ell_\dagger$. The local inequality would require
$2s_0(\ell_\dagger)\le2s_0(0^+)$, contradicting strict monotonicity of $s_0$,
including when $s_0(0^+)=-\infty$.

Now consider $0<\ell_1<\ell_2$. For any $\varepsilon>0$, choose a
construction starting from length $\ell_2$ whose retained length is at
most $\mathcal P_m(\ell_2)+\varepsilon$. Reducing all its lengths by
the factor $t=\ell_1/\ell_2$ gives
\[
 \mathcal P_m(\ell_1)
 \le t[\mathcal P_m(\ell_2)+\varepsilon].
\]
Taking $\varepsilon\downarrow0$ and using positivity gives
$\mathcal P_m(\ell_1)<\mathcal P_m(\ell_2)$.

Finally, suppose that a configuration attaining the infimum contains
an erasure with positive lengths for which the local inequality is
strict. We could enlarge the erased interval slightly by shortening
one retained interval, keeping the total length fixed and preserving
the inequality. Reducing all the lengths in the subsequent construction
within this shortened interval by the same factor would preserve the
later inequalities and strictly decrease its final retained length.
This contradicts optimality. To optimize the initial erased length
$g$, recall that the remaining length $C-g$ is smallest for $g=L_1$.
Since $\mathcal P_m$ is increasing, this proves
Eq.~\eqref{eq:family-root-saturation}.
\end{proof}

We can restrict the optimization to erasures saturating the local
inequality even when the infimum is not attained. Start with any
finite construction satisfying all the local inequalities. At a stage
where the inequality is strict, keep $\ell,v$ fixed, decrease $u$,
and increase $x=\ell-u-v$. Reduce the lengths of the subsequent
construction within the interval of length $u$ by the same factor.
All its inequalities remain valid and its final retained length
decreases. As $u\downarrow0$,
\[
 \Delta(u,\ell-u-v,v)\longrightarrow
 s_0(0^+)+s_0(v)-s_0(\ell)-s_0(\ell-v)<0,
\]
with the limit understood as $-\infty$ when $s_0(0^+)=-\infty$.
By continuity, the local inequality can be saturated before $u$
reaches zero. Apply this operation starting with the first split and
then proceeding to later stages. Each later change keeps the total
length of the interval being split fixed, so the entropy inequalities
saturated at earlier stages remain saturated. Since there are finitely
many splits, we obtain a construction saturating every local inequality
and leaving no greater total retained length. Applying this procedure
to constructions arbitrarily close to the infimum justifies the
restriction used in Appendix~\ref{app:btz-recursion}, without assuming
that the infimum is attained.

\subsection{Configurations that cannot be obtained by recursive erasure}
\label{app:recursion-counterexample}

Theorem~\ref{thm:global-family} characterizes the maximizers.
How much larger is the set of geometrically erasable configurations?
Consider two equally spaced gaps of length $g=L_2$, separated by
retained intervals of length $a=C/2-g$. Their threshold equation gives
\[
 S_H^{(0)}+2s_0(g)=2s_0(a).
\]
Since $g<L_1$, the single-gap inequality is strict:
\[
 s_0(C-g)-s_0(g)>S_H^{(0)},\qquad
 s_0(C-g)+s_0(g)>2s_0(a).
\]
Whichever gap we erase first, the second would have to be erased
from an interval of length $C-g$, leaving two intervals of length $a$.
The last inequality is the opposite of the disk rule
\eqref{eq:erasures-local-split}. Neither order of erasure is
therefore allowed within the recursive family, although
Theorem~\ref{thm:notes-maxmin} shows that the recovery region has an
FCEW. At $g=L_2$, the corresponding
minimizing surface coexists with a horizon-excluding minimizer.
The strict inequality forbidding the second erasure in the family persists
by continuity for $g$ slightly below $L_2$. In this range, the
comparison in Eq.~\eqref{eq:erasures-balanced-block} is strict, so the
horizon-containing candidate has a smaller contribution than every
horizon-excluding candidate. Thus some configurations even in the interior
of the fully connected phase do not belong to the recursive family.

The difficulty comes from using the disk rule beyond its domain.
Since $C-g>\ell_0$, the parent $X$ of the second erasure is in
the horizon phase. Its physical entropy gives
\[
 S_X^{(0)}=S_H^{(0)}+s_0(g),\qquad
 S_{X\setminus J}^{(0)}=S_H^{(0)}+2s_0(g)\quad(g\le L_2),
\]
where the second equality uses the balanced comparison. With
$S_J^{(0)}=s_0(g)$, the leading local deficit of
Theorem~\ref{thm:local-erasure-extension} vanishes for every $g\le L_2$.
The general local test thus certifies the second erasure at
leading order, even though the disk rule does not apply. Neither
gap reaches $L_1$, so the pair cannot maximize total erased length.

\section{Regional reference states and reconstruction of the geometric hierarchy}
\label{app:regional-reference}

In Section~\ref{sec:regional-kernels}, we formulated G-ETH for a sharp
shell, comparing each eigenstate with the same reduced microcanonical
state. We first establish the bound used in
Section~\ref{sec:geth-beyond-shell} to extend this comparison to a finite
energy and charge window. We then explain why controlling the regional
transition kernels is stronger than controlling the matrix elements of
any fixed observable.

The remaining subsections establish the information-theoretic properties
underlying the spatial hierarchy of Section~\ref{sec:geth-exact-recovery}.
Using the holographic entropy formula, we recover the geometric results
of Sections~\ref{sec:disconnected-erasures} and~\ref{sec:maximum-erasure}.

\subsection{Equilibrium states across a finite window}
\label{app:reference-comparison}

Consider the finite energy and charge window of
Section~\ref{sec:geth-beyond-shell}. We compare the reduced state
$K_G^{aa}$ of each eigenstate with the equilibrium state
$\omega_G(\mathbf q_a)$ at its own charges. We wish to bound its
deviation from the reduced microcanonical state $\sigma_G$ of the
entire window.

Recall the equilibrium spread defined in
Eq.~\eqref{eq:regional-equilibrium-spread}. Let us write
$\widetilde E_G^{aa}=K_G^{aa}-\omega_G(\mathbf q_a)$ and use an overbar
for the uniform average over the eigenstates in the window. Since
$\sigma_G=\overline\omega_G+\overline{\widetilde E_G}$, we have exactly
\begin{equation}
 E_G^{aa}=\widetilde E_G^{aa}-\overline{\widetilde E_G}
       +\omega_G(\mathbf q_a)-\overline\omega_G.
 \label{eq:regional-reference-decomposition}
\end{equation}
Minkowski's inequality and
$\|\overline{\widetilde E_G}\|_1\le
[D^{-1}\sum_a\|\widetilde E_G^{aa}\|_1^2]^{1/2}$ give
\begin{equation}
 \varepsilon_G^{\rm d}
 \le2\widetilde\varepsilon_G^{\rm d}+\Delta_G^{\rm eq}.
 \label{eq:app-smooth-common-reference}
\end{equation}
One contribution to the bound comes from the deviation of each
eigenstate from its own equilibrium state, and another from the
difference between the averages of the eigenstate marginals and
their equilibrium states. Each is bounded by
$\widetilde\varepsilon_G^{\rm d}$. The remaining contribution is the
variation of the equilibrium states across the window, measured by
$\Delta_G^{\rm eq}$. The argument uses norm inequalities, not a
Hilbert-space variance identity for the trace norm.

Thus the finite-window estimate implies the same exponential bound
relative to the common microcanonical marginal if
\begin{equation}
 \sup_{G\in\mathcal K}\Delta_G^{\rm eq}=O(e^{-\Gamma_{\rm d}}).
 \label{eq:regional-sharpness}
\end{equation}
This is an additional condition on the width of the window and the
charge dependence of the equilibrium states. The finite-window
formulation subtracts this smooth charge dependence, as in subsystem
ETH~\cite{DymarskyLashkariLiu}. The sharp-shell conjecture in
Section~\ref{sec:regional-kernels} instead bounds the deviation from
$\sigma_G$ directly.

Suppose that $\|\omega_G(\mathbf q)-\omega_G(\mathbf q')\|_1
\le L_G\|\mathbf q-\mathbf q'\|$ throughout the charge neighborhood.
For any fixed charge vector $\mathbf q_*$ in this neighborhood,
\begin{equation}
 \Delta_G^{\rm eq}\le2L_G
 \left[D^{-1}\sum_a\|\mathbf q_a-\mathbf q_*\|^2\right]^{1/2}.
 \label{eq:app-drift-lipschitz}
\end{equation}
The norm and $L_G$ use the same fixed units. The entropy
$S_{\mathcal W}=\log D$ must count the states in the window actually
used. Narrowing the window exponentially may change this entropy at
leading order. One must therefore check that the narrowed window still
contains exponentially many eigenstates with the assumed entropy
scaling. The smooth-reference formulation allows us to consider wider
windows without requiring exponential agreement with a single
equilibrium state.

It is useful to estimate how large the two effects of the window are.
Let $\delta E=[\operatorname{Var}(E_a)]^{1/2}$ be the spread of energies
in the window, and let $F_G$ be the Bogoliubov--Kubo--Mori Fisher
information of the family $\omega_G(E)$ with respect to energy, the
monotone metric that governs the second-order term of relative
entropy~\cite{Petz1996}. To leading order in the width, the trace-norm
drift and the contribution of the drift to the Holevo information are
\begin{equation}
 \Delta_G^{\rm eq}\lesssim F_G^{1/2}\,\delta E,\qquad
 \chi_{\rm drift}\approx\tfrac12F_G\,\delta E^2.
 \label{eq:app-drift-size}
\end{equation}
The first is linear in the width and the second quadratic, because
relative entropy is quadratic in small changes of state. The trace-norm
bound uses the symmetric-logarithmic-derivative Fisher information,
which is no larger than $F_G$. For a region of
length $\ell$ in a homogeneous thermal state, up to boundary terms,
$F_G\approx(\ell/C)\,\sigma_E^{-2}$, where $\sigma_E^2$ is the canonical
energy variance of the whole system, which grows as $cC/\beta^3$ in a
CFT$_2$. Hence
\begin{equation}
 \Delta_G^{\rm eq}\sim\frac{\delta E}{\sigma_E}\Bigl(\frac{\ell}{C}\Bigr)^{1/2},
 \qquad
 \chi_{\rm drift}\sim\Bigl(\frac{\delta E}{\sigma_E}\Bigr)^2\frac{\ell}{C}.
 \label{eq:app-drift-scaling}
\end{equation}
For any window that is narrow on thermodynamic scales, $\delta E\lesssim\sigma_E$,
so $\chi_{\rm drift}$ is bounded and leaves the leading-order
information conditions untouched. The trace-norm drift, by contrast, is
small only by powers of $1/c$ and $C$; for a shell with $\Delta h=O(1)$,
$\delta E$ is of order $1/C$. This is why the recovery and hierarchy
results never require the window to be thinner than the ETH errors,
while the diagonal clause is stated relative to the equilibrium state at
each eigenstate's own charges.

Compatible smooth references give
$\overline\omega_Y=\operatorname{Tr}_{G\setminus Y}\overline\omega_G$
and
\begin{equation}
 \widetilde E_Y^{aa}=\operatorname{Tr}_{G\setminus Y}\widetilde E_G^{aa},
 \qquad
 \widetilde\varepsilon_Y^{\rm d}\le\widetilde\varepsilon_G^{\rm d}.
 \label{eq:geth-smooth-heredity}
\end{equation}
Contractivity also gives $\Delta_Y^{\rm eq}\le\Delta_G^{\rm eq}$.
Thus the finite-window errors have the same monotonicity under spatial
restriction as the sharp-shell errors. The recovery conditions, however,
must still be formulated using $\rho_{GR}$ and the actual microcanonical
marginal $\sigma_G$, since the recovery operation must act on the entire
logical space of the chosen window.

\subsection{Fixed probes, complete kernels and coherent recovery}
\label{app:fixed-probe-kernels}

For each pair of eigenstates, trace-norm duality gives
\begin{equation}
 \left|\langle b|O_G|a\rangle
 -\delta_{ab}\operatorname{Tr}(\sigma_G O_G)\right|
 \le\|O_G\|_\infty
 \begin{cases}
  \|E_G^{aa}\|_1,&a=b,\\
  \|K_G^{ab}\|_1,&a\ne b.
 \end{cases}
 \label{eq:regional-observables}
\end{equation}
Squaring and averaging proves
Proposition~\ref{prop:geth-bounded-operator-ETH}. Replacing
$\sigma_G$ by $\omega_G(\mathbf q_a)$ and $E_G^{aa}$ by
$\widetilde E_G^{aa}$ proves the smooth-reference extension.

It is useful to understand why the off-diagonal estimate in G-ETH is
stronger than an RMS estimate for one fixed bounded observable. The
latter follows simply from the dimension of the shell:
\begin{equation}
 \sum_{a,b\in\mathcal W}|\langle b|O|a\rangle|^2
 =\|P_{\mathcal W}OP_{\mathcal W}\|_2^2\le D\|O\|_\infty^2.
 \label{eq:app-fixed-probe-counting}
\end{equation}
Omitting the diagonal terms and dividing by $D^2$ gives an
off-diagonal RMS bound of $D^{-1/2}\|O\|_\infty$. This estimate does not
require ETH.

In G-ETH, however, we take the trace norm of each regional transition
kernel before computing the RMS. The bounded observable which attains
this norm by trace-norm duality can be different for each pair $(a,b)$.
The fixed-observable estimate therefore does not imply the
trace-norm estimate of G-ETH.

For recovery, we must control the correlations of the entire shell
with the reference $R$, rather than the matrix elements of a particular
observable. Using the purification introduced in
Section~\ref{sec:plateau-information}, we have
\[
 \rho_{GR}-\sigma_G\otimes\pi_R
 =D^{-1}\sum_{a,b}E_G^{ab}\otimes|a\rangle\langle b|_R.
\]
The triangle inequality bounds the trace norm by the sum of the norms
of the individual terms. Applying Cauchy--Schwarz separately to the
$D$ diagonal terms and the $D(D-1)$ off-diagonal terms gives
$\varepsilon_G^{\rm d}$ and
$\sqrt{D(D-1)}\varepsilon_G^{\rm o}$, respectively, proving
Eq.~\eqref{eq:regional-kernel-sum}. This bound need not be small when
the shell contains exponentially many states, even if the regional RMS
errors are exponentially suppressed. This is why the recovery theorem
in Section~\ref{sec:regional-common-purification} uses the information
deficit $\iota(G)$ directly.

\subsection{Spatial restriction and the stable forgetting domains}
\label{app:regional-heredity-proof}

We prove here that the stability requirement introduced in
Section~\ref{sec:algebraic-fcew} is preserved under spatial restriction.
Recall that membership in $\mathfrak D_m$ or $\mathfrak F_m$ requires
the corresponding information deficits to remain bounded uniformly
under sufficiently small displacements of the endpoints.

Let $Y\subseteq G\in\mathfrak D_m$ be a resolved union of $j$ intervals.
Data processing gives $\iota(Y)\le\iota(G)$. To establish stability,
enlarge each component of $G$ slightly, obtaining
$G^+\in\mathfrak D_m$. Such an enlargement is possible by the
definition of the stable domain, provided the number of components
and the resolution conditions are preserved. Every sufficiently small
deformation $Y'$ of $Y$ remains inside $G^+$. Consequently,
\[
 \iota(Y')\le\iota(G^+)=O(\mathcal C^0)
\]
The bound holds uniformly in a neighborhood of the endpoints of $Y$.
Thus $Y\in\mathfrak D_j$, as required in
Theorem~\ref{thm:geth-hereditary-support}.

For the kernels, linearity gives
$K_Y^{ab}=\operatorname{Tr}_{G\setminus Y}K_G^{ab}$ and
$\sigma_Y=\operatorname{Tr}_{G\setminus Y}\sigma_G$.
For the finite-window extension, compatible smooth references give
the same identity for $\widetilde E^{aa}$.
The partial trace contracts the trace norm also for
non-Hermitian transition kernels: by duality,
\[
 \|\operatorname{Tr}_{G\setminus Y}X\|_1
 =\sup_{\|O_Y\|_\infty\le1}
   |\operatorname{Tr}[X(O_Y\otimes\mathbf1)]|
 \le\|X\|_1.
\]
Applying this inequality to every diagonal and off-diagonal kernel and
then taking the corresponding RMS gives the error bounds stated in the
theorem. The same enlargement argument establishes uniform bounds for
families of smaller regions when the estimates hold uniformly for the
regions containing them.

Let us now consider the additional requirement that the erased
intervals be mutually uncorrelated. As discussed in
Section~\ref{sec:algebraic-fcew}, the absence of both microscopic
information and correlations among the erased intervals is equivalent
to a product form for $\rho_{GR}$. More generally, expanding the
logarithm of the product state gives the exact identity
\begin{equation}
 D\!\left(\rho_{GR}\middle\|
       \left(\bigotimes_i\sigma_{G_i}\right)\otimes\pi_R\right)
 =\iota(G)+\mathcal T(G)=\mathcal T_R(G).
 \label{eq:app-joint-forgetting-deficit}
\end{equation}
The reference and all the erased components are independent in the
comparison state on the left-hand side. Let $G_S=\bigcup_{i\in S}G_i$
for a nonempty subset $S$ of the original intervals. Tracing out the
omitted components preserves the product form of the comparison state,
so the relative entropy cannot increase. In particular,
\begin{equation}
 \mathcal T(G_S)
 =D\!\left(\sigma_{G_S}\middle\|\bigotimes_{i\in S}\sigma_{G_i}\right)
 \le D\!\left(\sigma_G\middle\|\bigotimes_{i=1}^{m}\sigma_{G_i}\right)
 =\mathcal T(G).
 \label{eq:app-FCEW-total-correlation}
\end{equation}
Small displacements of the endpoints of $G_S$ can also be regarded as
displacements of the endpoints of $G$, keeping the other intervals
fixed. The uniform bounds for the original configuration therefore
give uniform bounds for the remaining intervals. This establishes
membership in $\mathfrak F_{|S|}$.

The same information inequalities preserve the vanishing of the
leading deficits at geometric transition points. Such points need not
themselves belong to the stable domains and are included by taking the
limits described below. This is the distinction used in recovering
Theorem~\ref{thm:FCEW-heredity} from the boundary description.

For one connected interval the total correlation is identically zero.
If the state is homogeneous and $\mathfrak D_1$ is nonempty,
admissibility depends only on the interval length. By spatial
restriction, whenever a length is admissible, every shorter resolved
length is admissible. The allowed lengths form an open interval in
the allowed length range, with positive-length closure
$(0,L_1^{\rm F}]$ in the resolved continuum convention. No derivative
condition on $s_0$ is needed. At fixed resolution, we consider only
lengths above that scale.

\subsection{Recovering the geometric hierarchy from boundary entropies}
\label{app:boundary-reconstruction}

Lemma~\ref{lem:geth-entropy-correspondence} relates the vanishing of
the leading information deficits to the geometric phases of
Sections~\ref{sec:disconnected-erasures} and~\ref{sec:maximum-erasure}.
We now explain why this correspondence also identifies the suprema of
the erased lengths, even though the boundary domains are defined by
stability under small deformations.

\begin{proof}[Stable domains and limits in
Lemma~\ref{lem:geth-entropy-correspondence}]
The holographic entropy formula assigns the same entropy contribution
to each candidate in the boundary calculation and in the geometric
description. Since the comparison includes all allowed noncrossing
pairings in the horizon-containing and horizon-excluding sectors, the
same candidates minimize the entropy in both descriptions, including
at transitions where several candidates attain the minimum. The
replacement of one set of curves by another in the geometric proofs
therefore gives the same entropy comparison in the boundary
description.

On a resolved neighborhood where the leading reference information
vanishes, locally uniform $O(\mathcal C^0)$ corrections to the entropies
make the exact $\iota$ uniformly bounded. The same argument applies to
$\iota$ and $\mathcal T$ together. Conversely, membership in
$\mathfrak D_m$ or $\mathfrak F_m$ requires such bounds on a neighborhood;
a positive leading deficit anywhere in that neighborhood would violate
them. Thus these domains are the stable interiors of the appropriate
leading zero-deficit sets. The assumed local entropy control also covers
internal changes of minimizing pairing that leave those conditions zero.

Consider a geometrically erasable union $G=\bigcup_i G_i$ whose
intervals can be shortened without reaching the resolution bound.
If we also require the recovery region to have a fully connected
entanglement wedge, then $\mathcal T^{(0)}(G)=0$.

Move both endpoints of every $G_i$ slightly inward to obtain intervals
$G_i^-\Subset G_i$. Every sufficiently small deformation of these
shorter intervals remains within the corresponding original intervals.
Since reference information cannot increase under spatial restriction,
its leading contribution remains zero throughout this neighborhood.
For the fully connected phase, applying partial trace separately to
each component also gives
\[
 \mathcal T(G^-)
 =D\!\left(\sigma_{G^-}\middle\|\bigotimes_i\sigma_{G_i^-}\right)
 \le D\!\left(\sigma_G\middle\|\bigotimes_i\sigma_{G_i}\right)
 =\mathcal T(G).
\]
The leading total correlation therefore vanishes throughout the same
neighborhood. With the assumed uniform bounds on subleading entropy
corrections, the shorter intervals belong to $\mathfrak D_m$ or
$\mathfrak F_m$, respectively.

By taking the inward displacements to zero, we approach the original
configuration without changing the number of erased intervals. The
suprema of the continuous length objectives are thus unchanged by
including these limiting configurations. If an interval has already
reached the minimum resolved length, we use the regulator-removal and
phase-closure convention stated in the main text. This argument does
not assert approximation at an unchanged hard cutoff.

The original transition configuration need not itself belong to the
stable domain. Moreover, exact factorization as in
Eq.~\eqref{eq:algebraic-fcew-factorization} requires the exact deficits
to vanish, not merely that their subleading contributions remain bounded.
\end{proof}

\subsubsection{Connectedness, the span bound and the common corona}
\label{app:boundary-corona-proof}

\begin{proof}[Proof of Theorem~\ref{thm:geth-corona-reconstruction}(a)]
The first part follows from Lemma~\ref{lem:geth-entropy-correspondence}.
Let $X$ be the boundary span of an outermost curve in a minimizing
horizon-excluding configuration for $G$. The comparison in
Theorem~\ref{thm:notes-corona-containment} replaces this curve together
with the horizon, leaving every other contribution unchanged. It
therefore gives Eq.~\eqref{eq:boundary-corona-comparison}, from which
$|X|\le L_1$ follows. The inequality is strict if the original AL
comparison is strict.

As shown in the proof of that theorem, the bulk homology region of
$G$ is contained in the disks bounded by its outermost curves and
their boundary spans. Since these spans have lengths at most $L_1$,
their domains of dependence belong to the common corona.

Conversely, the corona is generated by the entanglement wedges of
admissible single intervals. The limiting intervals of length $L_1$
can be approached from the stable one-interval domain. The closure in
Eq.~\eqref{eq:geth-corona-exhaustion} therefore gives the entire corona,
using the same resolved continuum limit on both sides.

Finally, the separation condition in
Proposition~\ref{prop:notes-FCEW-characterization} excludes any
outermost curve whose boundary span contains two neighboring erased
intervals. The individual geodesics $\gamma(G_i)$ then minimize $F_G$,
and by the lemma the recovery region has a fully connected
entanglement wedge.
\end{proof}

\subsubsection{The balanced configuration and sharpness of the ranked bounds}
\label{app:boundary-hierarchy-proof}

\begin{proof}[Threshold limits in
Theorem~\ref{thm:geth-CFT-hierarchy}(b)]
The upper bound in Eq.~\eqref{eq:erasures-smallest-gap-bound} applies
to every configuration in $\mathfrak F_m$, so that $L_m^{\rm F}\le L_m$.
The comparison of all allowed HRT candidates in
Theorem~\ref{thm:notes-maxmin}, with the endpoint classification proved
in Appendix~\ref{app:erasure-pairing-completeness}, shows that balanced
configurations with $g<L_m$ approach the threshold from within the
fully connected phase. With the stated control of subleading entropy
corrections, these configurations belong to $\mathfrak F_m$. Hence
$L_m^{\rm F}=L_m$, without requiring the transition itself to belong
to the stable domain. The equality conditions of the same theorem
establish uniqueness of the balanced configuration at the threshold,
while Eq.~\eqref{eq:erasures-hierarchy-derivative} establishes strict
ordering of the thresholds.

The ranked inequalities were derived from heredity in
Eq.~\eqref{eq:geth-intrinsic-ranked}. To study equality at rank $k$,
restore all but the $k$ largest erased intervals. If $g_{(k)}=L_k$,
the remaining configuration must be balanced.

Conversely, we can approach this value at any fixed number $m\ge k$
of erased intervals. Begin with a balanced configuration of $k$ gaps
just below its threshold, and erase $m-k$ additional short intervals
from the recovery region, using Lemma~\ref{lem:small-hole}. Choose the
new intervals to be shorter than the original ones and the configuration
to remain in the fully connected phase. With the stated subleading
control, the approximating configurations can be taken in the stable
interior, and the length of the $k$th largest erased interval approaches
$L_k$. Each finite configuration is resolved before removing the
regulator. This establishes sharpness of each ranked bound separately;
it does not imply simultaneous saturation of all bounds. The added
intervals are erased from the recovery region, rather than created by
restoring short intervals within previously erased regions.
\end{proof}

\subsubsection{Compression and maximum-erasure bounds}
\label{app:boundary-compression-proof}

\begin{proof}[Proof of Theorem~\ref{thm:geth-max-erasure-FCEW}(c)]
Theorem~\ref{thm:notes-block-compression} shows that compression can
increase the total erased length without increasing the number of
erased intervals, and gives a recovery region with a fully connected
entanglement wedge. The entropy correspondence preserves this
comparison.

By slightly shortening each of the new erased intervals as described
above, we obtain configurations in the corresponding stable domain
with total erased lengths approaching the compressed length, within
the stated resolution convention. This proves
$E_{\le m}^{\rm AL}\le E_{\le m}^{\rm F}$, while
$\mathfrak F\subseteq\mathfrak D$ gives the reverse inequality.

The balanced family supplies the lower bound $mL_m$. Summing the
intrinsic ranked inequalities after the identification $L_k^{\rm F}=L_k$
bounds the erased length of a compressed $n\le m$ configuration by
$\sum_{k=1}^mL_k$, and total length is at most $C$. Every configuration attaining the leading geometric maximum must have
a recovery region with an FCEW, since
compression would otherwise strictly increase the erased length.

If fewer than $m$ erased intervals remain after compression, we can
restore their prescribed number by erasing additional short intervals
from the recovery region, using the short-distance hypothesis of
Lemma~\ref{lem:small-hole}. As established in
Corollary~\ref{cor:exact-atmost} and
Appendix~\ref{app:erasure-fixed-number}, their total length can be
arbitrarily small in the resolved regulator-removal limit. This gives
the same suprema for exactly $m$ erased intervals. The comparison with
at most $m$ intervals does not require this additional short-distance
assumption, provided compression stays in the stated resolved range.
\end{proof}

\subsection{R\'enyi-2 sum rules and the diagonal clause}
\label{app:renyi2-diagonal}

This subsection collects the proofs of the statements in
Section~\ref{sec:regional-kernels} that relate the G-ETH errors to
R\'enyi-2 quantities, together with the holographic estimates quoted
there. Throughout, $\pi_R=\mathbf 1_R/D$ and
$\rho_{GR}=D^{-1}\sum_{a,b}K_G^{ab}\otimes|a\rangle\langle b|_R$.

\begin{proof}[Proof of Proposition~\ref{prop:renyi2-sum-rules}]
Write $\tau=\sigma_G\otimes\pi_R$. From
$\rho_{GR}=D^{-1}\sum_{a,b}K_G^{ab}\otimes|a\rangle\langle b|_R$ and
purity of $GAR$,
$\operatorname{Tr}\rho_{GR}^2=D^{-2}\sum_{a,b}\|K_G^{ab}\|_2^2
=\operatorname{Tr}\sigma_A^2$, while
$\operatorname{Tr}\tau^2=\operatorname{Tr}\sigma_G^2/D$. Hence
$e^{\iota_2}=\operatorname{Tr}\rho_{GR}^2/\operatorname{Tr}\tau^2$.
Dephasing $R$ in the eigenbasis removes the terms with $a\ne b$ and
replaces $\iota_2$ by $\chi_2$. Since $\sum_aK_G^{aa}=D\sigma_G$,
expanding the squares gives
$D^{-1}\sum_a\|K_G^{aa}-\sigma_G\|_2^2
=\operatorname{Tr}\sigma_G^2\,(e^{\chi_2}-1)$ and
$D^{-1}\sum_{a,b}\|K_G^{ab}-\delta_{ab}\sigma_G\|_2^2
=\operatorname{Tr}\sigma_G^2\,(e^{\iota_2}-1)$. Their difference is the
off-diagonal identity, and nonnegativity of both left-hand sides orders
$\chi_2$ and $\iota_2$. Finally, writing
$|a\rangle=\sum_{g,\alpha}a_{g\alpha}|g\rangle_G|\alpha\rangle_A$, both
sides of the overlap identity equal
$\sum_{g,g',\alpha,\beta}a_{g\alpha}a^*_{g\beta}b_{g'\beta}b^*_{g'\alpha}$.
\end{proof}

\begin{proof}[Proof of Proposition~\ref{prop:weighted-renyi2}]
With $\tau^{-1/4}=\sigma_G^{-1/4}\otimes D^{1/4}\mathbf1_R$, the
computation in the proof of Proposition~\ref{prop:renyi2-sum-rules}
gives $e^{\widetilde\iota_2}=D^{-1}\sum_{a,b}
\operatorname{Tr}(K_G^{ab}\sigma_G^{-1/2}K_G^{ba}\sigma_G^{-1/2})$, and
the same sum restricted to $a=b$ for $e^{\widetilde\chi_2}$. Expanding
the squares with $\sum_aK_G^{aa}=D\sigma_G$ and
$\operatorname{supp}K_G^{ab}\subseteq\operatorname{supp}\sigma_G$ gives
Eq.~\eqref{eq:weighted-sum-rules}. For any $X$ whose range and corange lie
in $\operatorname{supp}\sigma_G$, H\"older's inequality gives
$\|X\|_1=\|\sigma_G^{1/4}(\sigma_G^{-1/4}X\sigma_G^{-1/4})\sigma_G^{1/4}\|_1
\le\|\sigma_G^{-1/4}X\sigma_G^{-1/4}\|_2$. The orderings hold because
sandwiched R\'enyi divergences increase with the order~\cite{MullerLennert}.
Monotonicity follows from the data-processing inequality for
$\widetilde D_2$~\cite{FrankLieb2013}, which commutes with dephasing the
reference, and from contractivity of the monotone metric
$\operatorname{Tr}(X^\dagger\sigma^{-1/2}X\sigma^{-1/2})$~\cite{Petz1996}.
\end{proof}

\begin{proof}[Proof of Theorem~\ref{thm:rotational-geth}]
Let $\mathcal F$ swap the two copies of $\mathcal H_{\mathcal W}$,
$\mathcal F_G$ swap only their $G$ factors, and
$\mathcal Q=(\sigma_G^{-1/2}\otimes\sigma_G^{-1/2})\mathcal F_G$. The
weighted overlaps are
$\operatorname{Tr}(\rho_G^a\sigma_G^{-1/2}\rho_G^b\sigma_G^{-1/2})
=\operatorname{Tr}[(|a\rangle\langle a|\otimes|b\rangle\langle b|)\mathcal Q]$
and
$\operatorname{Tr}(K_G^{ab}\sigma_G^{-1/2}K_G^{ba}\sigma_G^{-1/2})
=\operatorname{Tr}[(|a\rangle\langle a|\otimes|b\rangle\langle b|)
\mathcal F\mathcal Q]$. With $P$ the projector onto $\mathcal W$, the
second-moment Weingarten formulas~\cite{CollinsSniady2006} read
$\mathbb E\,|a\rangle\langle a|^{\otimes2}=(P\otimes P+\mathcal F
P\otimes P)/D(D+1)$ and, for $a\ne b$,
$\mathbb E\,|a\rangle\langle a|\otimes|b\rangle\langle b|
=(P\otimes P-\mathcal FP\otimes P/D)/(D^2-1)$. Inserting
$\operatorname{Tr}[(P\otimes P)\mathcal Q]=D^2$ and
$\operatorname{Tr}[\mathcal F(P\otimes P)\mathcal Q]=De^{\widetilde\iota_2}$
gives Eq.~\eqref{eq:rotational-equipartition}, and
Proposition~\ref{prop:weighted-renyi2} gives the trace-norm bounds. Under
orthogonal invariance, the diagonal average acquires one more contraction,
$\sum_{a,b}\operatorname{Tr}(K_G^{ab}\sigma_G^{-1/2}K_G^{ab}\sigma_G^{-1/2})$
divided by $D(D+2)$; by the Cauchy--Schwarz inequality it is bounded by the
$\mathcal F$ term, which yields the factor of two.
\end{proof}

\paragraph{Heavy OPE statistics and the connected two-replica saddle.}
In a holographic CFT$_2$, the statistics of the regional kernels within a
shell of primaries are governed by those of the OPE coefficients
$C_{abp}$, whose universal Gaussian variance is the same smooth function
of the dimensions for $a=b$ and $a\ne b$, up to the time-reversal
factor~\cite{CollierMaloneyMaxfieldTsiares2020,
ChandraCollierHartmanMaloney2022}. The unweighted
overlaps make the mechanism explicit. For primaries,
$\operatorname{Tr}(\rho_Y^a\rho_Y^b)$ is a conformally normalized four-point
function $\langle\mathcal O_a^\dagger\mathcal O_a\mathcal O_b^\dagger
\mathcal O_b\rangle$ at a cross ratio fixed by
$Y$~\cite{AlcarazBerganzaSierra2011,SarosiUgajin2016}. In the channel where
the two operators of each copy fuse, distinct microstates share on
average only the vacuum module, while a single microstate also receives
$\sum_p\operatorname{Var}(C_{aap})\,\mathcal F_p\bar{\mathcal F}_p$. The
Virasoro fusion kernel resums this sum into the identity block of the
complementary channel, which is the block that gives the overlap of
distinct microstates on $A$. In the bulk, the excess of a single
microstate is the connected two-replica saddle, in which the copies share
the microstate and the replica surface is homologous to $A$; it has the
same action as the geometry computing the overlap of distinct microstates
on $A$. Virasoro descendants of a common primary share chiral data and
break this invariance, which is why the shell must be sharp in the qKdV
charges (Assumption A1).

\paragraph{A lower bound on the weighted deficit.}
For a density matrix $\sigma_G$, the operator $\sigma_G^{-1/4}$ is at
least the identity on the support of $\sigma_G$. For every $X$ supported
there,
\[
 \|X\|_2\le\|\sigma_G^{1/4}\|_\infty^2\,
 \|\sigma_G^{-1/4}X\sigma_G^{-1/4}\|_2
 \le\|\sigma_G^{-1/4}X\sigma_G^{-1/4}\|_2.
\]
Applied to the kernels, the
expressions in the proofs above give
\begin{equation}
 e^{\widetilde\iota_2}
 =\frac1D\sum_{a,b}\|\sigma_G^{-1/4}K_G^{ab}\sigma_G^{-1/4}\|_2^2
 \ge\frac1D\sum_{a,b}\|K_G^{ab}\|_2^2
 =D\operatorname{Tr}\sigma_A^2,
 \label{eq:app-weighted-lower-bound}
\end{equation}
which is Eq.~\eqref{eq:weighted-unweighted-bound}. A bounded weighted
deficit therefore implies $\iota_2(G)\le S_2(\sigma_G)+O(1)$. At fixed
$G$ and $c$, $S_2(\sigma_G)$ stays bounded as the circumference grows,
although it can grow with the central charge. For a short interval in the microcanonical ensemble of a
large-$c$ CFT$_2$, the R\'enyi entropies of the complement equal those of
the interval plus the total entropy, with no dependence on the R\'enyi
index~\cite{Dong2019HighEnergyRenyi,GuoLinZhang2019Renyi}. Hence
$\iota_n$ vanishes at leading order for every $n$, and the bound places
no obstruction on Assumption A3. These calculations fix only the energy.
The shell of primaries, sharp in the qKdV charges, requires a separate
calculation.

\section{Connected ETH and modular correlations}
\label{app:geth-connected-estimates}
\suppressfloats[t]

In Section~\ref{sec:regional-correlations}, we studied the dependence
of connected correlations on the choice of microstate. Even when
measurements cannot distinguish different microstates, the observables
can have nonvanishing connected correlations. G-ETH constrains the
variation of these correlations across the shell, rather than their
magnitudes.

We first establish bounds on the connected density operators and then
on correlation functions of bounded observables. We also examine how
the bounds change as the number of regions increases and prove the
universality of the modular correlation functions introduced in the
main text.

\subsection{Connected density operators and trace-norm estimates}
\label{app:connected-polynomial-proof}

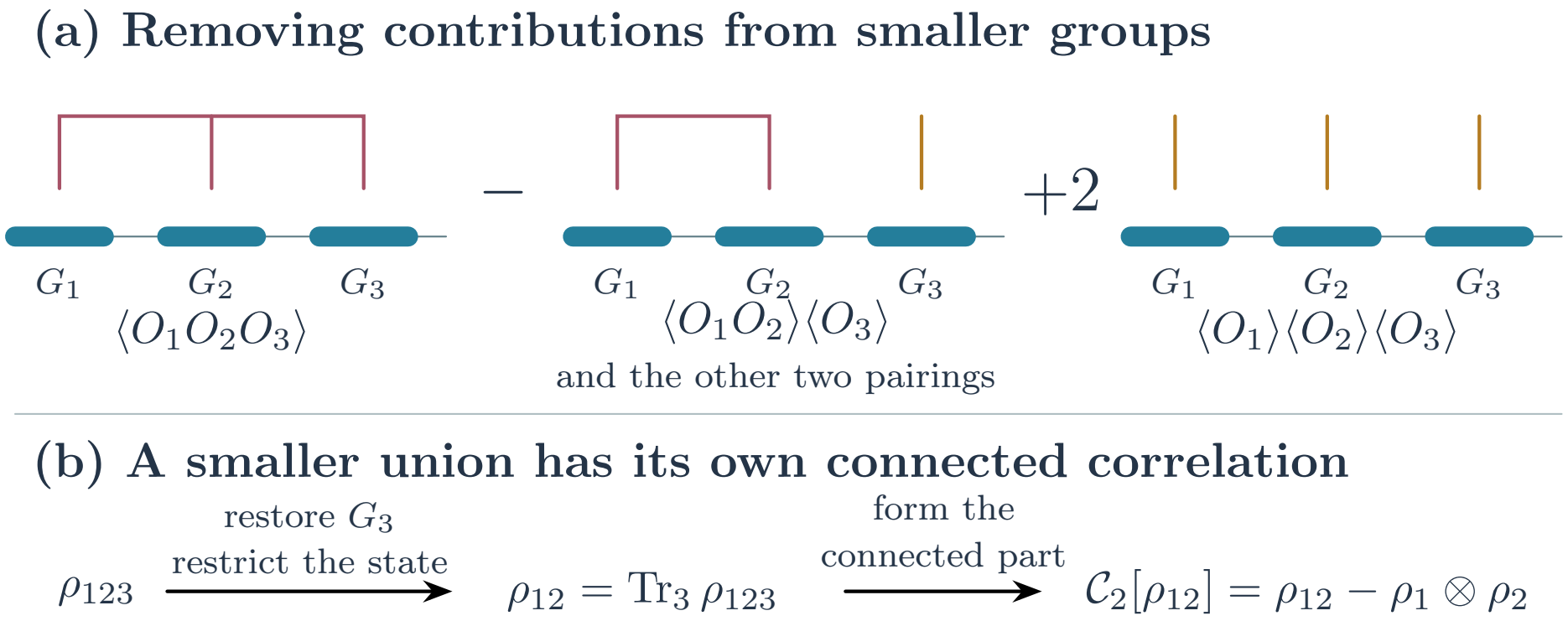
\begin{figure}[htbp]
\centering
\begin{tikzpicture}[x=1cm,y=1cm,font=\small,>=Stealth,
 every node/.style={text=gethInk},line cap=round]
\path[use as bounding box] (-.2,-2.4) rectangle (12.8,2.7);
\node[anchor=west,font=\bfseries] at (0,2.4)
 {(a) Removing contributions from smaller groups};
\foreach \base in {0,4.4,8.8}{
 \draw[gethMuted,thin] (\base,.8)--(\base+3.4,.8);
 \foreach \i/\shift in {1/0,2/1.2,3/2.4}{
  \draw[gethBlue,line width=4.5pt] (\base+\shift,.8)--(\base+\shift+.7,.8);
  \node[below,font=\scriptsize] at (\base+\shift+.35,.68) {$G_{\i}$};
 }
}
\draw[gethRose,thick] (.35,1.18)--(.35,1.75)--(2.75,1.75)--(2.75,1.18);
\draw[gethRose,thick] (1.55,1.18)--(1.55,1.75);
\node at (1.55,.05) {$\langle O_1O_2O_3\rangle$};
\node[font=\Large] at (3.85,1.15) {$-$};
\draw[gethRose,thick] (4.75,1.18)--(4.75,1.75)--(5.95,1.75)--(5.95,1.18);
\draw[gethGold,thick] (7.15,1.18)--(7.15,1.75);
\node[align=center] at (6.0,-.07)
 {$\langle O_1O_2\rangle\langle O_3\rangle$\\[-1pt]
  \scriptsize and the other two pairings};
\node[font=\Large] at (8.25,1.15) {$+2$};
\foreach \x in {9.15,10.35,11.55}{\draw[gethGold,thick] (\x,1.18)--(\x,1.75);}
\node at (10.35,.05) {$\langle O_1\rangle\langle O_2\rangle\langle O_3\rangle$};
\draw[gethMuted!50] (0,-.6)--(12.2,-.6);
\node[anchor=west,font=\bfseries] at (0,-1.0)
 {(b) A smaller union has its own connected correlation};
\node[anchor=west] at (.2,-2.0) {$\rho_{123}$};
\draw[->,thick] (1.2,-2.0)--(3.45,-2.0)
 node[midway,above,font=\scriptsize,align=center]
 {restore $G_3$\\restrict the state};
\node at (4.95,-2.0) {$\rho_{12}=\operatorname{Tr}_3\rho_{123}$};
\draw[->,thick] (6.55,-2.0)--(8.1,-2.0)
 node[midway,above,font=\scriptsize,align=center]
 {form the\\connected part};
\node at (10.2,-2.0) {$\mathcal C_2[\rho_{12}]=\rho_{12}-\rho_1\otimes\rho_2$};
\end{tikzpicture}
\caption{Connected correlations and smaller erased unions.
(a) The three-region connected correlation subtracts the three
products of two-point and one-point functions and adds twice
the product of one-point functions. G-ETH bounds its deviation from the corresponding
reference correlation; neither correlation is assumed to vanish.
(b) To obtain the connected correlation of a subunion, one first
restricts the state and then forms its connected part. Tracing the
three-region connected density operator itself would give zero.}
\label{fig:connected-eth-regions}
\end{figure}

Let us denote by $\Pi_m$ the partitions of $\{1,\ldots,m\}$ and
 $G_B=\bigcup_{i\in B}G_i$. With tensor factors returned to their original
 order, define
\begin{equation}
 \mathcal C_m[\rho]
 =\sum_{\pi\in\Pi_m}(-1)^{|\pi|-1}(|\pi|-1)!
       \bigotimes_{B\in\pi}\rho_{G_B}.
 \label{eq:geth-connected-map}
\end{equation}
Taking the trace of $\mathcal C_m[\rho]$ with $\bigotimes_iO_i$
gives the connected correlation function of the $m$ observables.
The sum over partitions removes contributions that can be expressed
as products of correlation functions involving fewer observables.
Note that $\mathcal C_m[\rho]$ is not itself a density matrix for
$m>1$. For three regions, we obtain
\begin{equation}
 \mathcal C_3[\rho]=\rho_{123}-\rho_{12}\otimes\rho_3
 -\rho_{13}\otimes\rho_2-\rho_{23}\otimes\rho_1
 +2\rho_1\otimes\rho_2\otimes\rho_3.
 \label{eq:app-connected-three}
\end{equation}
Figure~\ref{fig:connected-eth-regions} illustrates both this subtraction
 and the order in which restriction must be performed.

Recall the sharp-shell residuals of Section~\ref{sec:regional-correlations}
and the corresponding smooth-reference version for a finite window:
\begin{align}
 E_G^{a,{\rm conn}}
 &=\mathcal C_m[K_G^{aa}]-\mathcal C_m[\sigma_G],
 &\widetilde E_G^{a,{\rm conn}}
 &=\mathcal C_m[K_G^{aa}]-\mathcal C_m[\omega_G(\mathbf q_a)],\nonumber\\
 E_G^{ab,{\rm conn}}
 &=\left.\frac d{dt}\mathcal C_m[\sigma_G+tK_G^{ab}]\right|_{t=0}
 =\mathcal C'_{m,\sigma_G}[K_G^{ab}],&&a\ne b.
 \label{eq:geth-connected-offdiag}
\end{align}
The off-diagonal residual is defined by expanding the connected
density operator about $\sigma_G$ and retaining the term linear in
$K_G^{ab}$. Since $\mathcal C_m$ is a polynomial in its argument, this
derivative is well defined even though $\sigma_G+tK_G^{ab}$ need not
be a density matrix. In the finite-window extension of
Section~\ref{sec:geth-beyond-shell}, we may instead expand about a
compatible equilibrium state, for example
$\omega_G((\mathbf q_a+\mathbf q_b)/2)$. The same bounds apply.

Let us compare the connected density operators of two states
$\rho$ and $\tau$. Consider a partition into $k$ groups of regions.
We replace the reduced states of $\rho$ by those of $\tau$ one at a
time, expressing the difference of the two tensor products as a sum
of $k$ terms. Each contains one difference of reduced density matrices,
while all other factors are density matrices of trace norm one.
Using the multiplicativity of the trace norm under tensor products and
its contractivity under partial trace, we obtain
\begin{equation}
 \left\|\bigotimes_{B\in\pi}\rho_{G_B}
        -\bigotimes_{B\in\pi}\tau_{G_B}\right\|_1
 \le\sum_{B\in\pi}\|\rho_{G_B}-\tau_{G_B}\|_1
 \le k\|\rho-\tau\|_1.
 \label{eq:app-connected-telescoping}
\end{equation}
Each partition contributes a factor $k$ from the above bound and has a
coefficient of magnitude $(k-1)!$ in Eq.~\eqref{eq:geth-connected-map}.
Summing over all partitions therefore gives
\begin{equation}
 \|\mathcal C_m[\rho]-\mathcal C_m[\tau]\|_1\le B_m\|\rho-\tau\|_1,
 \qquad B_m=\sum_{k=1}^m k!\,\genfrac{\{} {\}}{0pt}{}{m}{k}.
 \label{eq:app-connected-lipschitz}
\end{equation}
For a trace-class direction $E$, differentiation of a $k$-block product
 instead gives
\[
 \sum_{B\in\pi}E_{G_B}\otimes\bigotimes_{B'\ne B}\tau_{G_{B'}}.
\]
The same estimate, including non-Hermitian $E$, proves
\begin{equation}
 \|\mathcal C'_{m,\tau}[E]\|_1\le B_m\|E\|_1.
 \label{eq:app-connected-variation}
\end{equation}
Apply these inequalities to each eigenstate or transition kernel.
For $G_T\subseteq G_S$, the trace norm of each error on $G_T$ is no
larger than that on $G_S$, by partial trace. Squaring and averaging
proves Theorem~\ref{thm:geth-hereditary-connected-ETH}.

The smooth and common-reference versions also remain compatible.
 Their connected residuals differ by
 $\mathcal C_m[\omega_G(\mathbf q_a)]-\mathcal C_m[\sigma_G]$.
 Since $\sigma_G=\overline\omega_G+\overline{\widetilde E_G}$,
 Eq.~\eqref{eq:app-connected-lipschitz} bounds the RMS of this difference
 by $B_m(\Delta_G^{\rm eq}+\widetilde\varepsilon_G^{\rm d})$.
 Together with the smooth estimate, this gives
 $B_m(\Delta_G^{\rm eq}+2\widetilde\varepsilon_G^{\rm d})$,
 consistently with Eq.~\eqref{eq:regional-drift-bound}.

\subsection{Probe norms and restriction to a smaller union}
\label{app:connected-operator-proof}

Adding a multiple of the identity to an observable changes its
expectation value but cannot change its connected correlations with
other observables. For bounded observables on distinct factors, the
connected correlation is obtained by taking a mixed derivative of
\[
 \log\operatorname{Tr}\!\left(\rho\,\bigotimes_i e^{t_iO_i}\right)
\]
at zero. Replacing $O_i$ by $O_i-z_i\mathbf1$ adds only a term linear
in $t_i$. It therefore leaves the mixed derivative with respect to all
$m$ variables unchanged for $m\ge2$. In particular, the connected
correlation vanishes if one of the observables is the identity. This
also holds for its first variation in a trace-zero direction $E$.
For $m=1$, we are comparing one-point functions, and the invariance
follows because the difference of the two states, or the off-diagonal
kernel, has zero trace.

After these shifts, trace-norm duality gives
\[
 \left|\operatorname{Tr}\!\left(E^{\rm conn}
       \bigotimes_i(O_i-z_i\mathbf1)\right)\right|
 \le\|E^{\rm conn}\|_1\prod_i\|O_i-z_i\mathbf1\|_\infty.
\]
Take the separate infima over $z_i$ and then the RMS over shell labels.
 This proves Theorem~\ref{thm:geth-norm-controlled-connected-ETH}.

For $m\ge2$, contraction with an identity also shows
$\operatorname{Tr}_{G_i}\mathcal C_m[\rho]=0$.
To obtain the connected correlation of a smaller collection of regions,
we must first reduce the density matrix to their union and then
construct its connected density operator; see panel~(b) of
Fig.~\ref{fig:connected-eth-regions}. The bound is inherited because
the trace norm of the original kernel cannot increase under this
restriction. Tracing out a component of the higher-order connected
density operator itself would instead give zero. For three regions,
the estimates count $1+6+6=13$ replacements of reduced density
matrices, explaining $B_3$, rather than merely counting the five
terms of Eq.~\eqref{eq:app-connected-three}.

\subsection{Bounds for an increasing number of regions}
\label{app:connected-counting}

The ordered Bell, or Fubini, numbers have exponential generating function
\begin{equation}
 \sum_{m\ge1}\frac{B_mz^m}{m!}=\frac{e^z-1}{2-e^z},\qquad
 B_m\sim\frac{m!}{2(\log2)^{m+1}}.
 \label{eq:geth-Bm-asymptotic-cantor}
\end{equation}
Indeed, partitions into $k$ blocks contribute $(e^z-1)^k/k!$.
Multiplying by $k!$ and summing over $k$ gives the generating function
in Eq.~\eqref{eq:geth-Bm-asymptotic-cantor}. Its singularity nearest
the origin is a simple pole at $z=\log2$, with singular part
$[2(\log2-z)]^{-1}$. This gives the stated asymptotic behavior of
$B_m$. Stirling's formula then gives
$\log B_m=m\log[m/(e\log2)]+O(\log m)$.

Suppose that the regional G-ETH estimates remain uniform as the number
of intervals increases. The bound $B_mC_me^{-S_*}$ then tends to zero
precisely when $S_*-\log B_m-\log C_m\to+\infty$. This is a condition
on the bound, not a necessary condition for the fluctuations themselves
to vanish. If the growth of $\log C_m$ is negligible compared with
that of $\log B_m$, we can estimate the value of $m$ at which the
combinatorial factor compensates the exponential suppression by
solving the leading equation
\begin{equation}
 m\log\frac{m}{e\log2}=S_*,\qquad
 m_0\simeq\frac{S_*}{W_0(S_*/(e\log2))}\sim\frac{S_*}{\log S_*}.
 \label{eq:geth-m0-Lambert}
\end{equation}
Here $W_0$ is the positive real branch of the Lambert function:
$W_0(x)e^{W_0(x)}=x$ for $x>0$. The operator norms give additional
factors as in Eq.~\eqref{eq:geth-connected-operator-budget}.

\begin{table}[t]
\centering
\begin{tabular}{c@{\qquad}rrrrrr}
\toprule
$S_*$&30&50&100&200&500&1000\\
\midrule
first $m$ with $\log B_m\ge S_*$&15&21&34&58&120&212\\
\bottomrule
\end{tabular}
\caption{The smallest number of regions for which
$\log B_m\ge S_*$, with all other prefactors and normalized operator
norms set to one. At these values, the bound no longer guarantees
small connected fluctuations. This does not establish a transition
in quantum recovery.}
\label{tab:fubini-crossings}
\end{table}
The table and panel~(b) of Fig.~\ref{fig:cantor-paradox-resolution}
illustrate the same estimate. As explained in
Section~\ref{sec:geth-cantor-paradox}, applying it to the Cantor
construction would also require uniform regional G-ETH estimates
as the number of intervals increases. Such uniformity is not assumed
in our conjecture.

\subsection{Proof of modular-correlation universality}
\label{app:modular-correlation-proof}
The modular Hamiltonian $-\log\rho$ can change substantially under a
small change of $\rho$, especially when some eigenvalues approach
zero. We therefore cannot infer continuity of modular evolution in
operator norm from the trace-norm estimates of G-ETH.

The correlation functions defined in
Eq.~\eqref{eq:regional-modular-correlator} also contain square-root
powers of the density matrix. These suppress the contributions from
eigenvectors with small eigenvalues, even when their modular phases
change substantially. This allows us to establish continuity of the
correlation functions at fixed modular time and bounded operator
norms, without imposing a lower bound on the nonzero eigenvalues.
Let us prove Proposition~\ref{prop:geth-modular-correlations} using
the Powers--St\o rmer inequality~\cite{PowersStormer1970}.

\begin{proof}[Proof of Proposition~\ref{prop:geth-modular-correlations}]
Let $\rho,\sigma$ be positive trace-class density operators on the same
regulated Hilbert space. Set
$\delta=\|\rho-\sigma\|_1$ and $c_s=\sqrt{1+4s^2}$. The scalar function
$f_s(x)=x^{1+2is}$, continued by zero at $x=0$, is Lipschitz because
$|f_s'(x)|=c_s$ for $x>0$. Although the derivative of the phase grows as $x\to0$, its
contribution is multiplied by $x$. Consequently, the derivative of
$f_s$ remains bounded. For $X=\sqrt\rho$, $Y=\sqrt\sigma$, eigenvalues
$x_i,y_j$ and orthonormal eigenvectors $u_i,v_j$,
\begin{equation}
 \begin{split}
 \|f_s(X)-f_s(Y)\|_2^2
 &=\sum_{i,j}|f_s(x_i)-f_s(y_j)|^2|\langle u_i,v_j\rangle|^2\\
 &\le c_s^2\sum_{i,j}|x_i-y_j|^2|\langle u_i,v_j\rangle|^2
 =c_s^2\|X-Y\|_2^2.
 \end{split}
 \label{eq:modular-complex-power-HS}
\end{equation}
The nonnegative sums justify the same calculation for trace-class states
in an infinite-dimensional separable space. Since
$f_s(\sqrt\rho)=\rho^{1/2+is}$, the Powers--St\o rmer inequality
\cite{PowersStormer1970} gives
\begin{equation}
 \|\rho^{1/2+is}-\sigma^{1/2+is}\|_2
 \le c_s\|\sqrt\rho-\sqrt\sigma\|_2\le c_s\sqrt\delta.
 \label{eq:modular-power-continuity}
\end{equation}
Each density power has Hilbert--Schmidt norm one. Replacing the two
factors in $F_\rho$ separately and using Cauchy--Schwarz for the
Hilbert--Schmidt norm bounds the change in $F_\rho$ by
$2c_s\sqrt\delta$ times $\|O_1\|_\infty\|O_2\|_\infty$.
The change in the product of the two one-point functions is bounded
by $2\delta$ times the same product of operator norms.
Since $F_\rho^c$ is unchanged by scalar shifts of either probe, taking
the two infima gives
\begin{equation}
 |F_\rho^c-F_\sigma^c|
 \le2\|O_1\|_{\rm c}\|O_2\|_{\rm c}[c_s\sqrt\delta+\delta].
 \label{eq:modular-correlation-pointwise}
\end{equation}
Minkowski and
$[D^{-1}\sum_a\delta_a]^{1/2}\le[D^{-1}\sum_a\delta_a^2]^{1/4}$,
with $\delta_a=\|K_G^{aa}-\sigma_G\|_1$, prove the RMS
bound. The same proof with $\omega_G(\mathbf q_a)$ in place of
$\sigma_G$ gives the finite-window smooth-reference version.

For an admissible subregion, first restrict both states. Their trace
distance decreases by partial-trace contraction. Apply the same
complex-power estimate to these reduced states to obtain the subregion
bound, using the error for the original region on the right-hand side. The modular powers
are formed from the reduced states after restriction; this argument
requires no intertwining of modular flow with partial trace.
\end{proof}

The square-root dependence cannot generally be improved. For
$\rho=\operatorname{diag}(1,0)$,
$\sigma_\eta=\operatorname{diag}(1-\eta,\eta)$ and
$O_1=O_2=\sigma_x$ at $s=0$,
\[
 F_\rho^c=0,\qquad F_{\sigma_\eta}^c=2\sqrt{\eta(1-\eta)},\qquad
 \|\rho-\sigma_\eta\|_1=2\eta.
\]
The change in the connected correlation is of order $\sqrt\eta$,
whereas the trace-norm difference of the states is of order $\eta$.
The square-root dependence of the bound is therefore unavoidable in
general.

The same conclusion holds even if both states are faithful. Indeed,
replacing $\rho$ by $\operatorname{diag}(1-\eta^2,\eta^2)$ changes its
connected correlation by an amount of order $\eta$, while the
difference between the two correlation functions is still of order
$\sqrt\eta$ and the trace-norm difference is of order $\eta$.
The universality statement keeps the modular time, operator norms and
spatial resolution fixed. Removing the regulator or allowing those
quantities to grow requires uniform control along the chosen sequence.

\section{Recovery and compatible common purifiers}
\label{app:geth-recovery-proofs}

Section~\ref{sec:regional-common-purification} addresses two questions
concerning recovery at finite error. First, how accurately can a
quantum operation on the recovery region recover the state of the
shell together with its correlations with the reference? Second, can
the recovery region itself accommodate both the purification of the
erased region and the entire logical Hilbert space, as in the exact
common-purifier theorem of
Section~\ref{sec:plateau-common-purifier}?

We establish the corresponding bounds and show how common purifications
are related when erased degrees of freedom are restored to the recovery
region. We then apply these results to successive erasures, discuss
worst-case recovery, and explain the construction of a common
representation of the regional algebra.

We express the recovery error in terms of the information
deficit and determine when the recovery region has enough
Hilbert space to support a common purification. Where
Hilbert-space dimensions and ranks enter, we use the finite-dimensional
truncations compatible with the regional tensor factors specified in
the main text.

\subsection{Recovery of the state entangled with the reference}
\label{app:reference-recovery-proof}

Let $V_{\mathcal W}$ be the encoding isometry,
$V_{\mathcal W}|a\rangle_\Lambda=|a\rangle_{GA}$. An observer with access
only to the erased region $G$, or only to the recovery region $A$,
sees the output of one of the two complementary channels
\begin{equation}
 \mathcal N_G(X)=\operatorname{Tr}_A(V_{\mathcal W}XV_{\mathcal W}^\dagger),
 \qquad
 \mathcal N_A(X)=\operatorname{Tr}_G(V_{\mathcal W}XV_{\mathcal W}^\dagger).
 \label{eq:encoding-complementary-channels}
\end{equation}
To quantify recovery, begin with the maximally entangled state
$\Phi_{R\Lambda}$ of the logical system and the reference. After
encoding, erasure and application of a completely positive
trace-preserving recovery channel $\mathcal R:A\to\Lambda$, the
smallest possible purified distance from this initial state is
\begin{equation}
 \epsilon_{\rm corr}^{\rm mc}(G)
 =\inf_{\mathcal R}P\!\left(
 (\operatorname{id}_R\otimes\mathcal R\circ\mathcal N_A)(\Phi_{R\Lambda}),
 \Phi_{R\Lambda}\right).
 \label{eq:geth-corr-mc}
\end{equation}
The two privacy errors are defined in Eq.~\eqref{eq:geth-privacy-mc}.
The decoder may introduce an auxiliary environment of arbitrary size;
that environment need not be a physical factor of $A$.

\begin{proof}[Proof of Theorem~\ref{thm:geth-recovery-bound}]
By Stinespring's theorem~\cite{Stinespring}, a recovery channel can be
represented by an isometry from $\mathcal H_A$ into $\Lambda\otimes E$,
followed by tracing out the auxiliary system $E$. Applying this
isometry to $|\Psi\rangle_{GAR}$ gives a purification of the recovered
state on $R\Lambda$.

Since the target state $|\Phi\rangle_{R\Lambda}$ is pure, every
purification of it has the product form
$|\Phi\rangle_{R\Lambda}\otimes|\xi\rangle_{GE}$. Maximizing the
absolute overlap with such a product gives the fidelity with the
target state.

Now regard these same two pure states as purifications of states on
$GR$. The first purifies $\rho_{GR}$, whereas the second purifies
$\tau_G\otimes\pi_R$, with
$\tau_G=\operatorname{Tr}_E|\xi\rangle\langle\xi|$. We may enlarge
$E$ to accommodate a purification of any $\tau_G$. Uhlmann's theorem
then identifies the optimization over recovery channels with the
optimization over these product states. Consequently,
\begin{equation}
 \epsilon_{\rm corr}^{\rm mc}(G)=\epsilon_{\rm dec}^{\rm mc}(G).
 \label{eq:geth-reference-complementarity}
\end{equation}
This is privacy--correctability complementarity for the specified
reference input~\cite{Uhlmann,KretschmannKribsSpekkens,BenyOreshkov}.
Choosing $\tau_G=\sigma_G$ gives the privacy upper bound. Finally,
$D(\rho_{GR}\|\sigma_G\otimes\pi_R)=\iota(G)$ and
$F(\rho,\tau)^2\ge e^{-D(\rho\|\tau)}$~\cite{MullerLennert} imply
\begin{equation}
 F(\rho_{GR},\sigma_G\otimes\pi_R)\ge e^{-\iota(G)/2}.
 \label{eq:geth-relative-entropy-fidelity}
\end{equation}
Using $P^2=1-F^2$ and $1-e^{-x}\le x$ proves
Eq.~\eqref{eq:geth-recovery-P-bound}. Since the target is pure,
$1-F_e^{\rm opt}=(\epsilon_{\rm corr}^{\rm mc})^2$.
\end{proof}

\subsection{The Hilbert space available for common purification}
\label{app:capacity-proof}

In contrast to the preceding recovery problem, we now require both
the logical Hilbert space and the purifying partners of $G$ to be
accommodated within $\mathcal H_A$. After reserving a $D$-dimensional
logical factor, the purifying factor can have dimension at most
$r_A=\lfloor d_A/D\rfloor$. The quantity $\theta_A(G)$ introduced in the
main text measures how much of the spectrum of $\sigma_G$ can be
accommodated in such a purification. For $r_A\ge1$, it has the following
characterization:
\begin{equation}
 \theta_A(G)=
 \max_{\substack{\widehat\sigma_G\ \mathrm{state}\\
                 \operatorname{rank}\widehat\sigma_G\le r_A}}
 F(\sigma_G,\widehat\sigma_G)^2.
 \label{eq:geth-capacity-fidelity-form}
\end{equation}
To see this, let $Q$ project onto the support of $\widehat\sigma_G$.
Measuring $\{Q,\mathbf1-Q\}$ and using fidelity monotonicity gives
$F^2\le\operatorname{Tr}(Q\sigma_G)\le\theta_A$.
Projecting $\sigma_G$ onto the subspace spanned by eigenvectors
with the $r_A$ largest eigenvalues and normalizing the result attains
equality (we take the full support if its dimension is smaller). Thus the optimal state is obtained by keeping
the largest $r_A$ eigenvalues of $\sigma_G$ and normalizing the resulting
state. The discarded eigenvalues have total weight $1-\theta_A(G)$.

\begin{proof}[Proof of Proposition~\ref{prop:geth-capacity-bound}]
Let $\tau_{GR}=\sigma_G\otimes\pi_R$. Its eigenvalues are $s_i/D$, each
repeated $D$ times. Because $A$ purifies $GR$,
$\operatorname{rank}\rho_{GR}\le d_A$. If $Q$ is its support projector,
the same two-outcome measurement gives
$F(\rho_{GR},\tau_{GR})^2\le\operatorname{Tr}(Q\tau_{GR})$.
Ky Fan's principle~\cite{KyFan} bounds the last quantity by
\[
 \sum_{j=1}^{d_A}\lambda_j^\downarrow(\tau_{GR})
 =\theta_A(G)+\frac{q_A}{D}s_{r_A+1}.
\]
The sum contains $r_A$ complete groups of $D$ eigenvalues and $q_A$
entries of the next group. Equation~\eqref{eq:geth-relative-entropy-fidelity}
gives the lower bound. If $\iota(G)=0$, then
$\rho_{GR}=\sigma_G\otimes\pi_R$, whose rank is
$D\,\operatorname{rank}\sigma_G$. Since this state is purified by $A$,
we necessarily have $d_A\ge D\,\operatorname{rank}\sigma_G$. This is
the dimension requirement of the exact common-purifier theorem.
\end{proof}
The requirement concerns a factorization within the physical Hilbert
space of $A$. Introducing auxiliary degrees of freedom during recovery
does not enlarge the Hilbert space originally available in $A$ for
this factorization.

\subsection{One approximate purifier for the whole shell}
\label{app:common-purifier-proof}

In Eq.~\eqref{eq:geth-hatDelta-def}, we seek the best approximation
to all the shell basis states using the same purifying state and the
same isometry. The mean-square error over these basis states is
precisely the squared norm of the difference between two purifications
involving the reference $R$. We can therefore use Uhlmann's theorem
to determine the optimal common purification.

\begin{proof}[Proof of Theorem~\ref{thm:geth-common-purifier}]
Fix an admissible $\widehat\sigma_G$ and a minimal purification
$|\phi_{\widehat\sigma_G}\rangle_{GI}$. The product
$|\phi_{\widehat\sigma_G}\rangle_{GI}\otimes|\Phi\rangle_{\Lambda R}$
purifies $\widehat\sigma_G\otimes\pi_R$. For any admissible $W_G$,
\begin{align*}
 &\left\||\Psi\rangle_{GAR}-(\mathbf1_G\otimes W_G\otimes\mathbf1_R)
 (|\phi_{\widehat\sigma_G}\rangle_{GI}\otimes|\Phi\rangle_{\Lambda R})
 \right\|^2\\
 &\hspace{7mm}=
 \frac1D\sum_a\left\||a\rangle_{GA}-(\mathbf1_G\otimes W_G)
 (|\phi_{\widehat\sigma_G}\rangle_{GI}\otimes|a\rangle_\Lambda)
 \right\|^2.
\end{align*}
Multiplying $W_G$ by an overall phase, common to all shell states, makes
the overlap of the two purifications real and nonnegative. Minimizing
the squared norm of their difference is then equivalent to maximizing
the overlap.

For a fixed $\widehat\sigma_G$, the condition
$D\,\operatorname{rank}\widehat\sigma_G\le d_A$ allows the product
purification to be embedded in $\mathcal H_A$. Uhlmann's theorem gives
the largest possible overlap as
$F(\rho_{GR},\widehat\sigma_G\otimes\pi_R)$. Optimizing also over
$\widehat\sigma_G$ gives Eq.~\eqref{eq:geth-hatDelta-Uhlmann}. At the
stated finite-dimensional truncation the rank-constrained set is
compact and fidelity is continuous, so the maximum is attained.

Choose $\widehat\sigma_G$ attaining
Eq.~\eqref{eq:geth-capacity-fidelity-form}. Its purified distance from
$\sigma_G$ is $\sqrt{1-\theta_A(G)}$. The triangle inequality gives
\[
 P(\rho_{GR},\widehat\sigma_G\otimes\pi_R)
 \le\epsilon_{\rm priv}^{\rm mc}(G)+\sqrt{1-\theta_A(G)}.
\]
Using $2(1-F)\le2(1-F^2)$ in the variational identity gives
Eq.~\eqref{eq:geth-hatDelta-privacy-capacity}.
\end{proof}

At zero error, this is the exact form from Section~\ref{sec:plateau-common-purifier}:
\begin{equation}
 |a\rangle_{GA}=(\mathbf1_G\otimes W_G)
 (|\phi_\sigma\rangle_{GI}\otimes|a\rangle_\Lambda).
 \label{eq:regional-exact-common-purifier}
\end{equation}
For an arbitrary encoded logical density matrix,
\begin{equation}
 \omega_A=W_G(\sigma_I\otimes\omega_\Lambda)W_G^\dagger,
 \qquad S(\omega_A)=S(\sigma_G)+S(\omega_\Lambda).
 \label{eq:regional-interior-entropy}
\end{equation}
We thus recover the entropy decomposition of
Section~\ref{sec:plateau-common-purifier}. The uniform mixture of
logical states contributes $\log D$ to the entropy of $A$, whereas a
pure logical state contributes zero. In either case, the fixed
contribution $S(\sigma_G)$ comes from the purification of the erased
region.

As emphasized in Section~\ref{sec:regional-domains}, the tensor product
describes the image of $W_G$ within $\mathcal H_A$. Its identification
with the corona, buffer and interior uses the geometric interpretation
of the two factors given in Section~\ref{sec:plateau-common-purifier}.

\subsection{Common purification for smaller erased regions}
\label{app:inherited-purifier-proof}

Suppose that we have constructed a common purification for an erased
region $X$. If we now restore a part of $X$ to the recovery region,
can we use the original purification to construct one for what remains
erased?

Let $Y\subseteq X$, $Z=X\setminus Y$, and $A_Y=Z\cup A_X$.
At the tensor-compatible truncation $d_{A_Y}=d_Zd_{A_X}$.

\begin{proof}[Proof of Theorem~\ref{thm:geth-hereditary-common-purifier}]
Consider first the spectral weight $\theta_{A_X}(X)$. The claim is
immediate if $r_{A_X}=0$. Otherwise choose a state
$\widehat\sigma_X$ attaining the maximum in
Eq.~\eqref{eq:geth-capacity-fidelity-form} and set
$\widehat\sigma_Y=\operatorname{Tr}_Z\widehat\sigma_X$. Then
\[
 \operatorname{rank}\widehat\sigma_Y
 \le d_Z\operatorname{rank}\widehat\sigma_X
 \le d_Z\lfloor d_{A_X}/D\rfloor
 \le\lfloor d_{A_Y}/D\rfloor.
\]
This is an admissible state for $Y$. Fidelity monotonicity under partial
trace, followed by optimization, proves
$\theta_{A_Y}(Y)\ge\theta_{A_X}(X)$.

Now consider an admissible common purification for $X$, with
$d_{A_X}\ge D$. The state $|\phi_{\widehat\sigma_X}\rangle_{YZI_X}$,
originally regarded as a purification of $X=Y\cup Z$, also purifies
$\widehat\sigma_Y=\operatorname{Tr}_Z\widehat\sigma_X$. From this
second point of view, the restored degrees of freedom in $Z$ become
part of the purifying system of $Y$.

Let $|\phi_{\widehat\sigma_Y}\rangle_{YI_Y}$ be a minimal purification
of $\widehat\sigma_Y$. Uniqueness of purification gives an isometry
$U_{Y|X}:I_Y\to Z\otimes I_X$ satisfying
\[
 |\phi_{\widehat\sigma_X}\rangle
 =(\mathbf1_Y\otimes U_{Y|X})|\phi_{\widehat\sigma_Y}\rangle.
\]
We can therefore embed the new purifying factor into the enlarged
recovery region by first applying $U_{Y|X}$ and then using the original
embedding $W_X$:
\begin{equation}
 W_Y=(\mathbf1_Z\otimes W_X)(U_{Y|X}\otimes\mathbf1_\Lambda).
 \label{eq:geth-WY-inherited}
\end{equation}
The map $W_Y$ is an isometry and gives exactly the same approximating
physical state for every shell basis vector. Its error is unchanged,
and optimizing the common purification for $Y$ can only decrease it.
Similarly, a decoder on $A_Y$ can discard $Z$ and use a decoder on
$A_X$, proving the recovery comparison.

To establish compatibility under successive restorations, fix one
common purification for the original erased region and choose a
minimal purifier for each of its reduced states. For $Y\subseteq X\subseteq V$,
minimality of the purifier on $YI_Y$ gives, after the natural ordering of
spatial tensor factors,
\begin{equation}
 U_{Y|V}=(\mathbf1_{X\setminus Y}\otimes U_{X|V})U_{Y|X}.
 \label{eq:geth-purifier-composition}
\end{equation}
Both sides of Eq.~\eqref{eq:geth-purifier-composition} reconstruct the
same original purification on $V I_V$ from
$|\phi_{\widehat\sigma_Y}\rangle_{YI_Y}$. Since its minimal purification has
full Schmidt rank on $I_Y$, the two isometries must agree. Thus it
does not matter whether we restore the degrees of freedom in several
stages or restore them all at once.

For all subunions of the original erased region, let us write
\begin{equation}
 G_S=\bigcup_{i\in S}G_i,\qquad A_S=\overline{G_S},\qquad
 \varnothing\ne S\subseteq[m].
 \label{eq:geth-subunion-def}
\end{equation}
Restoring erased intervals reduces the erased region and enlarges its complement:
\begin{equation}
 T\subseteq S\ \Longrightarrow\ G_T\subseteq G_S,\quad A_T\supseteq A_S.
 \label{eq:geth-subset-order-reversal}
\end{equation}
Spatial isotony gives
\begin{equation}
 Y\subseteq X\ \Longrightarrow\ \mathcal A(Y)\subseteq\mathcal A(X),
 \label{eq:geth-isotony}
\end{equation}
so the algebra available for recovery obeys
\begin{equation}
 \mathcal A(A_T)\supseteq\mathcal A(A_S).
 \label{eq:geth-recovery-net}
\end{equation}
Theorem~\ref{thm:geth-hereditary-support} shows that both the spatial
conditions and the bounds on regional kernels are inherited by these
subunions. The preceding construction gives
\begin{equation}
 \widehat\Delta_{G_T}\le\widehat\Delta_{G_S}
 \qquad(d_{A_S}\ge D),
 \label{eq:geth-Delta-poset}
\end{equation}
together with the capacity and recovery inequalities. This proves the
simultaneous statement for all $2^m-1$ nonempty subunions.
\end{proof}

The common purifications constructed in this way are compatible
because they describe the same approximating physical states, with
the degrees of freedom divided differently between the erased and
recovery regions. The logical state is unchanged.

We could instead optimize the approximation independently for each
smaller erased region and possibly obtain a smaller error. The
resulting optimal purifications, however, need not be related by the
above isometries. This is why the theorem distinguishes compatibility
of the inherited purifications from monotonicity of the optimal error.

\subsection{Further erasures and the finite-stage recovery bound}
\label{app:constructive-recovery-proof}

We give the uniformity argument used in
Section~\ref{sec:geth-constructive-erasure} and specify the
limits in the comparison of the two optimization problems.

\begin{proof}[Proof of Corollary~\ref{cor:geth-constructive-domains}]
Consider a fixed finite sequence of erasures, beginning with a
configuration in $\mathfrak D$ or $\mathfrak F$. By
Theorem~\ref{thm:local-erasure-extension}, $\iota(G_N)$ and
$\mathcal T_R(G_N)$ are bounded by $b_N$ and
$b_N+\mathcal T(G_0)$, respectively.

For each of these terms, the assumed bound holds uniformly in a
sufficiently small neighborhood of the endpoints involved in the
construction. Since there are only finitely many terms, we can choose
a common neighborhood in which all these bounds hold. We take it
sufficiently small to preserve the ordering of the endpoints,
containment of the intervals and the resolution conditions. The
information budget then gives a uniform $O(\mathcal C^0)$ bound
throughout this neighborhood, establishing membership in the
corresponding stable domain.

If each local deficit vanishes exactly, the nonnegative information
increments vanish, preserving initial exact privacy and, when present,
zero total correlation. The same argument for the leading terms preserves
their vanishing. Bounded subleading corrections remain a separate input.
G-ETH then gives the regional and connected estimates on compact
families inside the resulting domains.
\end{proof}

\paragraph{Endpoint limits and statistical domains.}
Lemma~\ref{lem:geth-entropy-correspondence} identifies the leading AL
condition and the fully connected phase for a fixed arrangement of
resolved endpoints. For intervals of positive length, each of the
finitely many entropy contributions associated with the allowed
pairings, and the total length being optimized, is continuous in the
endpoints. Thus the specified limits from the stable interiors
preserve the suprema of erased length. To see this explicitly,
choose a positive inward displacement of both endpoints of every
gap smaller than half the shortest gap. Use the argument in
Theorem~\ref{thm:geth-constructive-optima} at each fixed
displacement. The loss of length is twice the displacement
times the number of gaps. This tends to zero without requiring
the subleading estimates to be uniform in the displacement.

To compare the suprema for exactly and at most $m$ erased intervals,
we erase additional short intervals from the recovery region, as in
Appendix~\ref{app:erasure-fixed-number}. At each finite stage, all
entropies use the same regulator, which is removed so that the
additional intervals and their separations remain resolved. Intervals
of arbitrarily small length cannot be erased at fixed spatial
resolution. Under the hypotheses of Theorem~\ref{thm:global-family}
the leading maximum itself uses all $m$ gaps. Its attainment
in the phase closure is consistent with the limiting argument
for the stable domains.

The results in the large-circle thermal limit, including the
convergence of each erased length, follow from
Section~\ref{app:geom-thermal-limit} at fixed $m$ under its stated
assumptions, with $L_\infty>0$.

\subsection{Recovery of the shell--reference state and worst-case recovery}
\label{app:channel-errors}

The recovery error in Eq.~\eqref{eq:geth-corr-mc} is defined using
the maximally entangled state of the logical system and the reference.
At finite error, accurate recovery of this particular state does not
necessarily imply equally accurate recovery of every logical input.

To quantify the largest possible error, including for inputs entangled
with an auxiliary system, we can instead use the diamond norm. With
the complementary channels of Eq.~\eqref{eq:encoding-complementary-channels}
and the constant channel
$\mathcal C_{\tau_G}(X)=\operatorname{Tr}(X)\tau_G$, we define
\begin{align}
 \epsilon_{\rm priv}^{\diamond}(G)
 &=\tfrac12\inf_{\tau_G}\|\mathcal N_G-\mathcal C_{\tau_G}\|_\diamond,\\
 \epsilon_{\rm corr}^{\diamond}(G)
 &=\tfrac12\inf_{\mathcal R}
 \|\mathcal R\circ\mathcal N_A-\operatorname{id}_\Lambda\|_\diamond.
\end{align}
Information--disturbance theorems relate these
distances~\cite{KretschmannKribsSpekkens,BenyOreshkov}. When bounding the
diamond-norm difference of two channels using the trace-norm difference
of their normalized Choi states, the conversion can introduce a factor
$D=e^{S_{\mathcal W}}$. Thus a small error for the shell--reference
state need not give a useful worst-case bound in an exponentially
large shell. In particular, the regional RMS estimates of G-ETH do not
by themselves establish a dimension-independent worst-case bound.

At zero error, however, the distinction disappears: the exact privacy
condition is equivalent to recovery of every state in the shell, as
shown in Section~\ref{sec:plateau-exact-recovery}.

\subsection{From common expectations to the regional representation}
\label{app:common-regional-representation}
\label{app:pure-word-typicality}
\label{app:pure-kms-equivalence}

In Section~\ref{sec:regional-domains}, we observed that an exactly
correctable erasure gives the same inner products
$\langle\psi|X^\dagger Y|\psi\rangle$ for all shell states, where $X,Y$
are bounded regional observables; see
Eq.~\eqref{eq:forgetting-common-purifier}. These inner products
determine the representation of the algebra on the states obtained
by acting with regional observables on $|\psi\rangle$.

We now ask whether G-ETH allows us to construct a common representation
in a suitable limit, even when privacy is not exact. For this, we need
both the concentration of reduced eigenstates about $\sigma_G$ and
the convergence of the expectation values in $\sigma_G$ itself.
Chebyshev's inequality first gives
\begin{equation}
 D^{-1}\#\{a:\|K_G^{aa}-\sigma_G\|_1>\delta\}
 \le(\varepsilon_G^{\rm d})^2/\delta^2.
 \label{eq:stage2-eigenstate-concentration}
\end{equation}
Identify the regulated observables with a common regional $*$-algebra.
For each fixed product $X$ of observables supported in a region on
which the estimates hold uniformly, assume uniformly bounded operator
norms and a limit of the microcanonical expectation values:
\begin{equation}
 \left|\operatorname{Tr}(\sigma_G X)-\omega(X)\right|
 \longrightarrow0.
 \label{eq:geth-uniform-reference-limit}
\end{equation}
The limits agree on overlaps and define a positive normalized functional
$\omega$ on the common algebra. Choose $\delta$ tending to zero more
slowly than $\varepsilon_G^{\rm d}$, so that
$\varepsilon_G^{\rm d}/\delta\to0$. By
Eq.~\eqref{eq:stage2-eigenstate-concentration}, the fraction of
eigenstates with trace-norm error greater than $\delta$ tends to zero.

For the remaining eigenstates, the difference between the expectation
value of a fixed product $X$ and its microcanonical expectation is
bounded by $\delta\|X\|_\infty$. Together with
Eq.~\eqref{eq:geth-uniform-reference-limit}, this gives a common
limiting expectation value for a fraction of eigenstates tending to
one. In particular, considering products $X^\dagger Y$ gives the common
limiting inner products.

A union bound gives the same conclusion for any fixed finite collection
of products. By a diagonal argument, one can obtain convergence for
every member of a prescribed countable collection. This does not give
uniform control over the entire algebra. The supports and the numbers
of operator insertions remain fixed, and the products must be supported
in regions where the estimates hold. There are no intermediate
projections onto the shell: an observable may connect an eigenstate
to states outside the shell, as discussed in
Section~\ref{sec:geth-beyond-shell}.
For the finite-window extension, the same argument uses
$\widetilde\varepsilon_G^{\rm d}$ and requires the expectations
in $\omega_G(\mathbf q_a)$ to approach the same limit uniformly
across the window.

The GNS representation of the limiting functional $\omega$ is
determined by the inner products
$\langle[X],[Y]\rangle=\omega(X^\dagger Y)$. Consequently, any two
cyclic representations of this functional have identical inner
products, including the same null vectors. The map
$\pi_1(X)\Omega_1\mapsto\pi_2(X)\Omega_2$ is therefore well defined and
isometric on the dense subspaces generated by the algebra acting on
the cyclic vectors. It extends to a unitary relating the two
represented algebras, their von Neumann closures and their
distinguished vectors. If the cyclic vectors are also separating for
the corresponding von Neumann algebras, this unitary intertwines the
Tomita maps $X\Omega\mapsto X^\dagger\Omega$ and hence their closures
and modular objects. This establishes the common representation.

The exact common-purifier theorem also identifies a factor within the
recovery region whose modular action does not depend on the logical
state. Recall from Eq.~\eqref{eq:regional-interior-entropy} that the
state on the image of $W_G$ is the tensor product of $\sigma_I$ and
$\omega_\Lambda$. The state $\sigma_I$ is fixed throughout the shell,
whereas $\omega_\Lambda$ is free to vary.

To include pure logical states, we restrict the modular action to the
support of the density matrix. Let $p_I,p_\Lambda$ denote the support
projectors of $\sigma_I,\omega_\Lambda$, respectively. For an operator
$X_I=p_IX_Ip_I$ on the purifying factor, define its representative on
the support of the physical state by
$\widehat X_I=W_G(X_I\otimes p_\Lambda)W_G^\dagger$. Then
\begin{equation}
 \omega_A^{is}\widehat X_I\omega_A^{-is}
 =W_G(\sigma_I^{is}X_I\sigma_I^{-is}\otimes p_\Lambda)W_G^\dagger.
 \label{eq:common-purifier-modular-action}
\end{equation}
All density-matrix powers in this equation act on their respective
supports. The logical modular phases cancel because
$\omega_\Lambda^{is}p_\Lambda\omega_\Lambda^{-is}=p_\Lambda$. The action
on $X_I$ is therefore determined entirely by the fixed state $\sigma_I$.

For a faithful logical state, $p_\Lambda=\mathbf1_\Lambda$, whereas for
a pure logical state it has rank one. The modular action on the
purifying factor is independent of the logical state when represented
on the appropriate support, although the physical support itself can
depend on the logical state. This identity does not establish
state-independence of the full Tomita generators or of the modular
Hamiltonian of the recovery region. Nor does it imply operator-norm
continuity of density-matrix logarithms at finite error.

\bibliographystyle{JHEP}
\bibliography{references}

\end{document}